\pdfoutput=1
\documentclass[aps,prb,reprint,superscriptaddress,nofootinbib,floatfix]{revtex4-2}
\usepackage{amsmath,amssymb,amsthm,mathtools,bm}
\usepackage{graphicx}
\usepackage{booktabs}
\usepackage{tikz}
\usetikzlibrary{arrows.meta,decorations.pathreplacing}
\usepackage{xcolor}
\usepackage[colorlinks=true,linkcolor=blue!60!black,citecolor=green!40!black,urlcolor=blue!60!black]{hyperref}
\usepackage{orcidlink}

\theoremstyle{plain}
\newtheorem{proposition}{Proposition}

\newcommand{\ket}[1]{\lvert #1\rangle}
\newcommand{\bra}[1]{\langle #1\rvert}
\newcommand{\braket}[2]{\langle #1\vert #2\rangle}
\newcommand{\dd}{\mathrm{d}}
\newcommand{\ii}{\mathrm{i}}
\newcommand{\ee}{\mathrm{e}}
\newcommand{\JJ}{\mathcal{J}}
\newcommand{\Kry}{\mathcal{K}}
\newcommand{\Ball}{\mathcal{B}}
\newcommand{\Order}{\mathcal{O}}
\newcommand{\eps}{\varepsilon}
\newcommand{\Dstr}{D_{\rm str}}
\newcommand{\Dg}{D_{\rm g}}
\newcommand{\ind}{\mathbf{1}}
\DeclareMathOperator{\Var}{Var}
\DeclareMathOperator{\sgn}{sgn}
\DeclareMathOperator{\supp}{supp}
\DeclareMathOperator{\intr}{int}
\DeclareMathOperator{\PV}{P.V.}

\begin{document}

\title{Krylov complexity of confined strings: every band counts}

\author{Ajit Prasad Mahapatra\,\orcidlink{0009-0002-0199-9066}}
\email{a25ph09001@iitbbs.ac.in}
\affiliation{School of Basic Sciences, Indian Institute of Technology Bhubaneswar, Argul, Odisha 752050, India}
\author{Abhishek Chowdhury\,\orcidlink{0000-0003-0948-4817}}
\email{achowdhury@iitbbs.ac.in}
\affiliation{School of Basic Sciences, Indian Institute of Technology Bhubaneswar, Argul, Odisha 752050, India}

\begin{abstract}
The kinks of a confined string stay bound, yet the Krylov complexity of the string can grow without limit. Krylov complexity, the mean depth a state reaches along the chain of states generated by the Hamiltonian, has been proposed as a diagnostic of confinement. We determine what this complexity measures for strings in the Ising chain in transverse and longitudinal fields. For a spectral measure on finitely many bands obeying a Szeg\H{o} condition and mild regularity conditions, each energy component $E$ moves along the chain at the asymptotic velocity $1/[\pi\omega(E)]$, with $\omega$ the equilibrium charge density of the bands viewed as conductors. Reweighting the measure by a relative amount $\delta$ changes the complexity by at most the fraction $\delta$. A band of any weight $\eta>0$ raises the velocities on all other bands and, when separated by a gap, alters the chain beyond a depth of order $\ln(1/\eta)$. In the two-kink model a string of fixed momentum has bounded complexity. A localized string has a complexity that grows faster than linearly on the infinite meson ladder, by a factor whose logarithm is of order $\sqrt{\ln(\chi t)}$, with $\chi$ the string tension. In the full chain a block of flipped spins has complexity bounded uniformly in volume over finite times on the exact ground state, but extensive at all but isolated times on the polarized state. In rings of 12 to 18 sites, vacuum kink pairs with under 1\% of the weight stretch the late-time complexity of a bare string by factors from 2.2 (strong confinement) to 4.6 (weak) relative to the two-kink model. Krylov complexity thus measures where the spectral support of a confined string lies. The tension shows instead in the relative motion of the kinks and, for strings longer than one site in the two-kink model, in a short-time excess, proportional to $\chi^2t^4$, of the complexity over the number of elementary moves.
\end{abstract}

\maketitle

\section{Introduction}\label{sec:intro}

Confinement binds the domain walls, or kinks, of a ferromagnetic Ising chain with exchange coupling $J$ into bound pairs, effective particles called mesons by analogy with the binding of quarks. A transverse field $h_x$ lets the kinks move, and a longitudinal field $h_z$ gives a reversed domain an energy $\chi=2h_z$ per reversed spin, the string tension, so the two kinks bounding such a string are held together by a linear potential, as quarks are by a flux tube~\cite{mccoywu1978,shiba1980quantization,kjall2011bound,kormos2017}. The resulting ladder of meson states has been observed by neutron scattering and terahertz spectroscopy in the quasi-one-dimensional magnets CoNb$_2$O$_6$ and BaCo$_2$V$_2$O$_8$~\cite{coldea2010,morris2014hierarchy,grenier2015zeeman}, and spin simulators prepare strings by local spin flips and track their motion~\cite{tan2021,vovrosh2021}. Trapped-ion and Rydberg experiments also resolve string breaking in related spin and lattice gauge realizations~\cite{de2026string,gonzalezcuadra2025}, and a superconducting processor has imaged string dynamics in a two-dimensional lattice gauge theory~\cite{cochran2025}. Krylov methods give a complementary view of the same dynamics. Starting from a state $\ket\psi$, the Lanczos recursion generated by the Hamiltonian $H$ builds orthonormal Krylov vectors $\ket{K_n}$, $n=0,1,2,\dots$, by orthonormalizing the vectors $H^m\ket\psi$, $m=0,1,2,\dots$, in turn. Since $H\ket{K_n}$ lies in the span of $\ket{K_{n-1}}$, $\ket{K_n}$ and $\ket{K_{n+1}}$, they form a half-infinite chain, along which the evolving state $\ee^{-\ii Ht}\ket\psi$ moves like a particle hopping away from the end of the chain, the site index $n$ measuring the depth of the particle. The mean position $K(t)=\sum_nn\,|\braket{K_n}{\ee^{-\ii Ht}\psi}|^2$ is the Krylov, or spread, complexity~\cite{parker2019,balasubramanian2022,nandy2025review,rabinovici2025review}. After quenches of confined Ising chains from the fully polarized state, the spread complexity of that state oscillates at the meson masses and shows suppressed growth on small rings~\cite{jiang2026prd,jiang2026lr}. These findings, together with oscillations in holographic models of confinement~\cite{fatemiabhari2026univ}, have made Krylov complexity a candidate probe of confinement. In large-$N$ gauge theories on a compact space the Krylov complexity of operators separates confinement from deconfinement through the continuity of the spectrum~\cite{anegawa2024}. We show that for a confined string Krylov complexity measures where the spectral support lies, including components of negligible weight. The geometry of the occupied energy bands sets a velocity along the Krylov chain at every energy, and the spectral weights only decide how much of the state moves at each velocity. The confining force enters instead through the relative motion of the kinks and through the first moves of the string. We follow the Krylov spread of prepared spin states and compare it with their motion in real space.\footnote{For an operator, the general results apply to the spectral function that fixes its Lanczos coefficients whenever that function meets the same hypotheses, whereas for a local operator in the infinite chain the support contains the multi-particle continua and is unbounded.}

What Krylov complexity measures is controlled by the spectral measure $\mu$ of the state, its distribution over energies, which fixes the hopping amplitudes along the chain, the Lanczos coefficients. For random-matrix ensembles whose eigenvalue density fills a single interval, one-cut ensembles, Krylov complexity grows linearly, at the mean group velocity of that band~\cite{qu2026geodesic}. A string is different. A string prepared at a given position, a localized string, superposes all momenta, so that its energies fill an infinite ladder of meson bands. The higher bands are narrow, and the weight of the prepared string on them falls factorially with the band index, by hundreds of orders of magnitude over the first hundred bands. Any computation keeps finitely many of these bands, and the question is whether the bands left out, though of negligible weight, change how fast the string spreads. For finite-gap Szeg\H{o} measures, which live on finitely many intervals with a density whose logarithm is integrable and with isolated levels that approach the intervals fast enough (Sec.~\ref{sec:general_theorem}), the Lanczos coefficients approach quasi-periodic sequences~\cite{turchi1982recursion}, and Ref.~\cite{murugan2026spectral} proposes that the complexity then grows at twice their mean. We show that the late-time slope is instead the velocity averaged over the state, which in general differs from twice the mean Lanczos coefficient already for a single band (Sec.~\ref{sec:general_theorem}).

For finitely many bands, under the hypotheses of Proposition~\ref{prop:velocity}, a Szeg\H{o} condition with a density locally bounded outside finitely many points and atoms outside the band interiors, the depth reached by the state, divided by time, has a limiting distribution, and each energy component moves along the chain at the asymptotic Krylov velocity
\begin{equation}\label{eq:v_intro}
v(E)=\frac{1}{\pi\omega(E)},
\end{equation}
where $\omega$ is the density of the equilibrium measure of the bands, the distribution that a unit charge adopts on the bands regarded as conductors in two-dimensional electrostatics. The Krylov vectors are $\ket{K_n}=p_n(H)\ket\psi$, with $p_n$ the orthonormal polynomials of the spectral measure, whose zeros repel one another like charges on a conductor and, for every regular measure (Sec.~\ref{sec:general_eq}), have limiting coarse-grained density $n\omega(E)$ at degree $n$, independent of the weights. Heuristically, such a grid can follow the plane wave $\ee^{-\ii Et}$ only while the grid samples each period of the wave at least twice, so the component at energy $E$ lies deeper than $n$ once $t>\pi n\omega(E)$. Proposition~\ref{prop:velocity} gives more than the slope known for a single band or the oscillating Lanczos coefficients known for several bands. The proposition gives the whole distribution of depth divided by time, with a velocity at every energy of every band (Sec.~\ref{sec:general_theorem} compares the proposition with ballistic transport in periodic and quasi-periodic chains). Isolated levels have zero velocity, and $K(t)/t$ tends to the velocity averaged over the absolutely continuous part $\mu_{\rm ac}$ of the state.

The limiting distribution separates spectral weight from spectral geometry (Proposition~\ref{prop:measure}). A relative change of at most $\delta$ in the spectral density changes the Krylov complexity by at most the same relative amount. A new band instead draws equilibrium charge from the existing bands and raises their asymptotic velocities however small its weight $\eta$, so the late-time slope changes at order one while the return amplitude, the Fourier transform of the spectral measure, changes by at most $2\eta$. The chain resolves a component separated from the bands at the depth $n_*=\ln(1/\eta)/(2g_*)$, to leading order as $\eta\to0$, where $g_*$ is the largest value on the component of the Green function of the original bands. Outside the bands this Green function is positive, and it measures how fast a polynomial that stays small on the bands can grow, as $\ee^{ng}$ at degree $n$, so the polynomials need a degree near $n_*$ before they can concentrate on a component of weight $\eta$. A Krylov complexity reconstructed from a measured return amplitude therefore depends on the noise floor, the error with which that amplitude is known, since a component hidden below that error still enters the chain at the depth $n_*$. The reconstructed complexity also depends on which bands the reconstruction retains, through the energy window of a filter or of a fit (Sec.~\ref{sec:dyn_robust}).

\begin{figure*}[t]
\centering
\includegraphics[width=\textwidth]{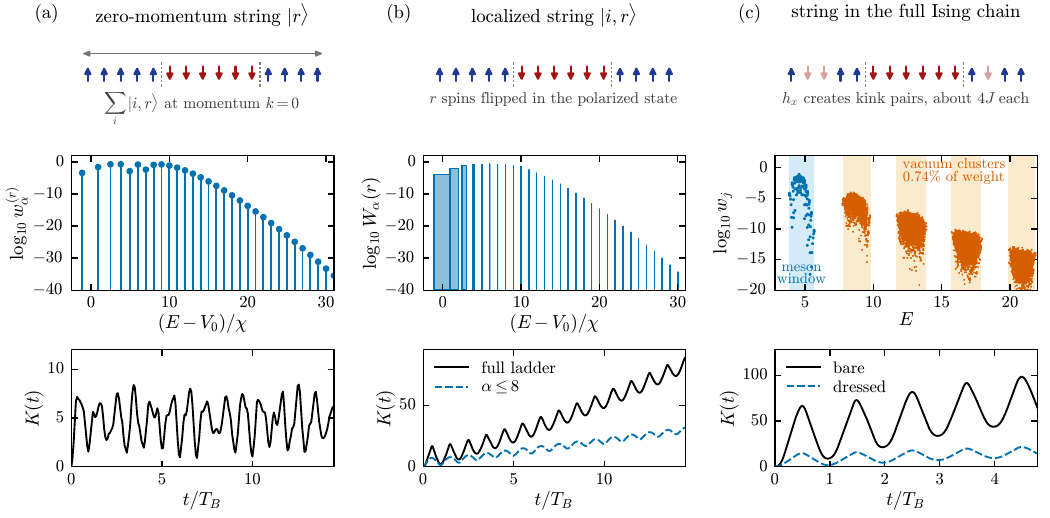}
\caption{Three preparations of a confined string and what Krylov complexity sees, at $x=2h_x/h_z=4$, $r=6$, $h_x=0.1$ and $h_z=0.05$. Columns show (a) the zero-momentum string $\ket r$, which lives in a single momentum fibre of the two-kink model, (b) the localized string $\ket{i,r}$, whose spectral measure is the average~\eqref{eq:fibre} over all fibres, and (c) the bare localized string in the full Ising chain, on a ring of $L=16$ sites. The top row shows the preparation, with up and reversed spins and the two kinks dashed. The product state in (c) is that of (b), and the light reversed spins stand for the vacuum kink pairs that the transverse field creates in the full chain. The middle row shows spectral weights against energy. In (a) atoms sit at the meson levels $E_\alpha=V_0+\chi\nu_\alpha(x)$ with the weights $w^{(r)}_\alpha$ of Eq.~\eqref{eq:lommel_w}, which fall faster than exponentially away from the string's own level. In (b) band $\alpha$ runs from $V_0+\chi\nu_\alpha(x)$ to $V(\alpha+1)$ and carries the weight $W_\alpha(r)$. The widths shrink factorially, below $10^{-3}\chi$ beyond $\alpha=6$, and the ladder continues to arbitrarily high energy, with $W_\alpha(r)$ near $10^{-240}$ at $\alpha=100$. In (c) the exact weights $w_j$ split into the meson window, the eigenstates whose mean number of kinks lies between one and three, with $99.26\%$ of the weight (blue hull), and vacuum clusters with $4$ to $10$ kinks within the plotted range (orange hulls), each about $4J$ above the previous one. In (c) $E$ is measured from the energy of the polarized state. The bottom row shows the Krylov complexity against time in Bloch periods $T_B=2\pi/\chi$. In (a) it is bounded and almost periodic. In (b) it outgrows the complexity of the bands $\alpha\le8$ alone (dashed), which grows linearly at late times by Proposition~\ref{prop:velocity}, and on the full ladder of the two-kink model the growth is faster than linear, Eq.~\eqref{eq:ladder_log_growth}. In (c) the complexity of the bare string (solid) is the complexity of the dressed string (dashed), the normalized projection of the bare string onto the meson window, stretched on average by $\kappa\simeq4.5$ on this ring, a factor that grows with $L$, whereas a block flipped on the exact ground state has complexity bounded uniformly in $L$ on fixed time intervals (Sec.~\ref{sec:fullchain}).}
\label{fig:orient}
\end{figure*}

Two motions of a confined string are natural candidates for what Krylov complexity measures. The relative motion of its two kinks is bounded, the string length oscillating with the Bloch period $2\pi/\chi$ for long strings, while the meson as a whole moves at the group velocities of its bands. Krylov complexity tracks neither, and the general results show why. The two-kink model, the Ising chain restricted to states with a single pair of kinks, makes the spectral support of a string explicit, and Fig.~\ref{fig:orient} previews the answer for three preparations. A string of fixed centre-of-mass momentum, such as the zero-momentum string, the translation-invariant sum over the positions of a string, lives in a single momentum fibre, where the meson levels are discrete and the string's weights fall off faster than exponentially away from its own level, so its complexity stays bounded uniformly in time and in the length of the string (Sec.~\ref{sec:fibre}). For long strings the Krylov chain converges to that of an explicit measure, the Stark--Bessel chain, whose complexity is periodic with the Bloch period, and strong confinement dimerizes the Krylov chain, leaving an edge mode at the end of the chain (Secs.~\ref{sec:fibre_deep} and~\ref{sec:fibre_strong}).

A localized string averages these fibres over momentum, so its energies fill meson bands, and its Krylov complexity grows without bound. Our principal result is the scale of this growth on the infinite meson ladder of the two-kink model. We prove that $\ln(K/\tau)/\sqrt{\ln\tau}$, with $\tau=\chi t$, has a positive liminf and a limsup at most $\sqrt2$, so the complexity grows faster than $\tau$ times any power of $\ln\tau$ but slower than any power $\tau^{1+\epsilon}$ (Sec.~\ref{sec:dyn_ladder}). The growth comes from the factorially narrow bands of the ladder, which extend to arbitrarily high energy. Each of them, though almost unoccupied, draws equilibrium charge from the occupied bands and so raises their Krylov velocities, and since the ladder never ends this screening never saturates. For the mobile string of Fig.~\ref{fig:orient}, bands that together carry less than $10^{-86}$ of the weight already change the complexity by seven percent after four Bloch periods, and by more later (Sec.~\ref{sec:dyn_robust}). In real space the length of a localized string stays bounded and its centre of mass spreads ballistically at long times, although over the computed times long strings return almost exactly to their initial configuration at every Bloch period while shorter strings move away, two regimes anticipated in Ref.~\cite{lerose2020}, the regime of almost exact returns already for a single domain wall~\cite{mazza2019suppression}. The complexity of these long strings, which nearly revive over many Bloch periods, eventually grows as well, so the limits of long strings and long times do not commute (Sec.~\ref{sec:dyn_ladder}). The infinite ladder idealizes a string at fixed kink number. In the full chain additional kink sectors can contribute at much smaller depths, since the first Krylov shell of the bare product string already creates an extra kink pair (Secs.~\ref{sec:dyn_growth} and~\ref{sec:dyn_ladder}).

In the full Ising chain the preparation matters already at fixed time. We prove that any unitary acting on a block of sites of the exact ground state $\ket\Omega$, such as a block of flipped spins, has Krylov complexity bounded uniformly in the system size on every fixed time interval, whereas the same block flipped on the polarized state, the bare string that quantum simulators prepare, has complexity of order the system size at all but isolated times. Krylov complexity is bounded below by the mean number of spin flips that separate the evolving configuration from the initial one~\cite{west2025}, with an explicit excess (Sec.~\ref{sec:general_short}). On the polarized background every spin away from the block flips with probability $h_x^2t^2+\Order(t^4)$, so this number is extensive, whereas on the exact ground state the disturbance is confined to the block at first and spreads from its two ends at finite speed, independently of the system size. Applied to the quench of the whole chain from the polarized state, the same argument shows that the suppressed growth reported for nearest-neighbour couplings on a ring of $14$ sites~\cite{jiang2026prd}, where $Lh_x^2/(4J+2h_z)^2$ is a few percent, pertains to rings in which one-pair excitations dominate the quench, and that in larger rings only the complexity per site can stay bounded (Sec.~\ref{sec:local_vacuum}). Power-law couplings fall outside this argument. Finite rings show the electrostatic mechanism at work. In rings of twelve to eighteen sites, vacuum clusters, groups of eigenstates with extra kink pairs, carry under one percent of the weight of a bare string but, at weak confinement, most of the equilibrium charge of its support, and they stretch its complexity, relative to the two-kink model on the same ring, from about twofold at strong to nearly fivefold at weak confinement, by factors that grow only slowly with the ring (Sec.~\ref{sec:fc_localized}). Even the block flipped on the exact ground state remains stretched at late times in these rings, a regime that the volume bounds do not reach.

The confining force shows elsewhere, in the bounded relative motion of the kinks and in the first moments of the evolution. Krylov complexity and the mean number of elementary moves both start as $b_1^2t^2$, with $b_1$ the first hopping amplitude of the Krylov chain. In the two-kink model they first differ at order $t^4$ for strings of length at least two, with a coefficient proportional to the squared tension, which splits the energies of the configurations one move away from the initial configuration, whereas for a bare string the cost of creating a kink pair dominates the same coefficient. Within the two-kink model a bounded complexity signals confinement for states of fixed centre-of-mass momentum, whose spectral measures are pure point, whereas a localized string on the infinite chain samples continuous bands and has unbounded complexity, and in the full chain any weight on multi-meson continua also makes the complexity unbounded. For a localized string the fingerprint of confinement is instead its local density of states, the density of its spectral measure, which we obtain in closed form on the meson bands, with Van Hove exponents that depend on the length of the string and with exact zeros (Sec.~\ref{sec:bands}).

Section~\ref{sec:general} treats Krylov depth as a problem of polynomial approximation on the spectral support and solves it by electrostatics (Propositions~\ref{prop:velocity} and~\ref{prop:measure}). Sections~\ref{sec:model} to~\ref{sec:dynamics} apply the results to the two-kink model, ending with the asymptotic growth on the full meson ladder (Sec.~\ref{sec:dyn_ladder}), and Sec.~\ref{sec:fullchain} to the full chain, where we also prove the volume bounds (Sec.~\ref{sec:local_vacuum}). Section~\ref{sec:discussion} draws the consequences for confinement diagnostics and lists open problems. Proofs and numerical methods are in Apps.~\ref{app:velocity} to~\ref{app:methods}.

\section{How a state spreads on its Krylov chain}\label{sec:general}

This section holds for any time-independent Hamiltonian $H$ and normalized state $\ket\psi$ whose spectral measure has bounded support.\footnote{A Hamiltonian $H(t)=a(t)H_0+b(t)$ keeps the Krylov chain of $H_0$, with $t$ replaced by $\int_0^ta(s)\,\dd s$ and a common phase that drops out. A general drive needs its own Krylov construction~\cite{cm2026driven}.} The two general results of this section concern spectra made of bands. By Proposition~\ref{prop:velocity}, under a Szeg\H{o} condition on the spectral measure, each energy component of the state moves along the Krylov chain at a velocity fixed by the electrostatics of the spectral support. By Proposition~\ref{prop:measure}, the growth is stable under changes of the spectral weights but not of the support, where a weak separated band raises the velocity on every other band and enters the chain at a depth logarithmic in its weight. We first set up the Krylov chain as a tight-binding problem and introduce the electrostatics that defines the velocity, and we close with an identity that relates Krylov complexity to graph distance at short times.

\subsection{The Krylov chain as a tight-binding chain}\label{sec:general_chain}

The spectral measure $\mu$ of $\ket\psi$ is the probability measure on the real line defined by $\bra\psi f(H)\ket\psi=\int f\,\dd\mu$. The measure $\mu$ describes how the state is distributed over energies. The support of $\mu$ is the smallest closed set of energies that carries all of the weight, an \emph{atom} is a single energy carrying positive weight (an eigenvalue of $H$ with nonzero overlap), and its absolutely continuous part $\mu_{\rm ac}$ has a density $w(E)$, the local density of states of $\ket\psi$. The Lanczos recursion, known in condensed-matter physics as the recursion method~\cite{viswanath1994recursion},
\begin{equation}\label{eq:lanczos}
H\ket{K_n}=b_{n+1}\ket{K_{n+1}}+a_n\ket{K_n}+b_n\ket{K_{n-1}},
\end{equation}
started from $\ket{K_0}=\ket\psi$ with $b_0=0$ and $b_n>0$, writes $H$ on the Krylov basis as a tridiagonal (Jacobi) matrix $\JJ$, describing a particle on a half-infinite chain, the Krylov chain, with on-site energies $a_n$ and hopping amplitudes $b_n$, starting at the end site $n=0$ (for a finitely supported measure the recursion terminates after $|\supp\mu|$ sites). The Krylov vectors are $\ket{K_n}=p_n(H)\ket\psi$, where $p_n$ are the orthonormal polynomials of $\mu$~\cite{muck2022}, $\int p_mp_n\,\dd\mu=\delta_{mn}$, and the Krylov amplitudes and the Krylov complexity are
\begin{equation}\label{eq:K_def}
\begin{gathered}
\varphi_n(t)=\int p_n(E)\,\ee^{-\ii Et}\,\dd\mu(E),\\
K(t)=\sum_{n\ge0}n|\varphi_n(t)|^2 .
\end{gathered}
\end{equation}
We call $n$ the \emph{depth} and $\Phi_\ell(t)=\sum_{n\le\ell}|\varphi_n(t)|^2$ the probability that the state has not gone deeper than $\ell$, so that $K=\sum_{\ell\ge0}(1-\Phi_\ell)$. The first amplitude, $\varphi_0(t)=\braket{\psi}{\ee^{-\ii Ht}\psi}$, is the return amplitude, the Fourier transform of $\mu$, and $|\varphi_0|^2$ is the return probability.

For a uniform chain, $a_n=a$ and $b_n=b$, the component at energy $E=a+2b\cos\Theta$ is a Bloch wave that runs away from the end with group velocity $2b\sin\Theta=\sqrt{4b^2-(E-a)^2}$, and $K(t)/t$ tends to the average of this velocity over $\mu$, the slope that Qu obtains for normalizable one-cut random-matrix ensembles~\cite{qu2026geodesic}. In the finite-gap Szeg\H{o} class introduced below, several bands lead instead to asymptotically quasi-periodic coefficients, with frequencies fixed by the equilibrium measure of the bands~\cite{turchi1982recursion,murugan2026spectral}, and the question is what replaces the group velocity.

To answer this question we characterize depth by polynomials. Because the first $\ell+1$ Krylov vectors span $\{f(H)\ket\psi:\deg f\le\ell\}$, staying within depth $\ell$ is a polynomial approximation problem for $\ee^{-\ii Ht}$ on $\supp\mu$. Since $\varphi_n(t)$ is the coefficient of the function $\ee^{-\ii Et}$ along $p_n$ in $L^2(\mu)$, the space of functions of energy square-integrable against $\mu$,
\begin{equation}\label{eq:depth_projection}
1-\Phi_\ell(t)=\min_{\deg f\le\ell}\int\big|\ee^{-\ii Et}-f(E)\big|^2\dd\mu(E).
\end{equation}
The state has reached depth $\ell$ only to the extent that polynomials of degree $\ell$ fail to represent the plane wave $\ee^{-\ii Et}$ on the support of $\mu$. The minimizing polynomial is the projection of the plane wave onto polynomials of degree $\le\ell$, whose kernel is the \emph{Christoffel--Darboux kernel} $\mathsf K_\ell(E,E')=\sum_{n\le\ell}p_n(E)p_n(E')$. Its diagonal value $\mathsf K_\ell(E,E)$ is the inverse of the \emph{Christoffel function}, which measures how strongly a polynomial of degree $\ell$ can concentrate at the energy $E$. All statements below about depth are statements about this projection.

For a measure of bounded support, depth is reached at a finite asymptotic speed. Let $c$ be the midpoint and $\Lambda_{\rm c}$ the half-width of the smallest interval containing the support of $\mu$. In the expansion of $\ee^{-\ii Ht}$ in the Chebyshev polynomials $T_m$ of $(H-c)/\Lambda_{\rm c}$, the $m$th term, applied to $\ket\psi$, reaches only the first $m+1$ Krylov sites, and its coefficient, the Bessel function $J_m(\Lambda_{\rm c}t)$, becomes exponentially small in $m$ once $m$ exceeds $\Lambda_{\rm c}|t|$ by a fixed factor. The expansion is that of the plane wave on $-1\le s\le1$, $\ee^{-\ii zs}=J_0(z)+2\sum_{m\ge1}(-\ii)^mJ_m(z)T_m(s)$, which the spectral theorem carries to $(H-c)/\Lambda_{\rm c}$, so nothing here depends on the Hamiltonian beyond the interval that contains its spectrum. The weight beyond depth $\Lambda_{\rm c}|t|$ times any fixed factor larger than one is thus exponentially small in $|t|$ (App.~\ref{app:velocity}), and no component of the state moves faster than $\Lambda_{\rm c}$, a bound that we call the \emph{Krylov light cone}. Every limiting depth distribution is therefore supported in a bounded velocity interval, and the exponential tails guarantee convergence of $K(t)/t$ whenever the distributions converge.

Every upper bound on depth tails in this paper is an instance of Eq.~\eqref{eq:depth_projection}, which bounds $1-\Phi_\ell(t)$ by $\int|\ee^{-\ii Et}-f|^2\dd\mu$ for any polynomial $f$ of degree at most $\ell$. Three choices of $f$ recur. A partial Chebyshev sum gives the light cone for every spectral measure of bounded support (App.~\ref{app:velocity}). A Taylor polynomial gives tails uniform on fixed time intervals when the moments grow slowly enough, as for long strings and for spin flips in the full chain (Apps.~\ref{app:fibre} and~\ref{app:depth}). A Lagrange interpolant at the atoms gives tails uniform in time for pure-point measures whose weights fall fast enough (Apps.~\ref{app:fibre} and~\ref{app:strong}).

\subsection{Resolution and electrostatics}\label{sec:general_eq}

The orthogonal polynomials carry the state down the chain, and their zeros organize the energy axis. The monic orthogonal polynomial minimizes the $L^2(\mu)$ norm $\int\prod_{j=1}^n|E-z_j|^2\,\dd\mu=\int\exp(2\sum_j\ln|E-z_j|)\,\dd\mu$ among monic polynomials of its degree. To keep this integral small everywhere on the support, the zeros $z_j$ spread until their logarithmic potential $\sum_j\ln|E-z_j|$ is as flat as possible across the support. A flat potential on conductors is electrostatic equilibrium, so, heuristically, the zeros arrange themselves like charges that repel one another logarithmically in two dimensions, and they lie in the convex hull of the support of $\mu$, at most one in each gap.\footnote{For the Jacobi polynomials the zeros are exactly the equilibrium positions of unit charges in the field of two fixed charges at the ends of the interval, a result of Stieltjes~\cite{stieltjes1885lame}. For general measures the statement holds asymptotically in the degree, which is all that the velocity requires.} A measure is \emph{regular} when its orthonormal polynomials have leading coefficients growing like the inverse $n$th power of the \emph{logarithmic capacity} of the support, a two-dimensional analogue of capacitance equal to a quarter of the length for a single interval (App.~\ref{app:measure}). For a regular measure the normalized zero counts converge to the equilibrium measure of the support, the distribution of a unit charge on the bands, viewed as conductors, that minimizes the logarithmic energy $-\iint\ln|E-E'|\,\dd\sigma(E)\dd\sigma(E')$. The weights of $\mu$ do not enter. For a finite union of bands, positivity of the density almost everywhere on those bands suffices for regularity~\cite{stahl1992general}.

Let the support of $\mu$ consist of a finite union of disjoint closed intervals of positive length, $e=\bigcup_{j=1}^{N_b}[E_j^-,E_j^+]$ ($E_j^-<E_j^+$), which we call bands, together with isolated atoms outside $e$. With $R(E)=\prod_j(E-E_j^-)(E-E_j^+)$, the \emph{equilibrium density} is
\begin{equation}\label{eq:omega}
\omega(E)=\frac{|q(E)|}{\pi\sqrt{|R(E)|}},\qquad E\in\intr e,
\end{equation}
where $q$ is the monic polynomial of degree $N_b-1$ fixed by $\int_{E_j^+}^{E_{j+1}^-}q(E)|R(E)|^{-1/2}\dd E=0$ in every gap~\cite{simon2007equilibrium}. These $N_b-1$ conditions, one for each gap, fix the $N_b-1$ free coefficients of $q$ uniquely, since the difference of two solutions would have degree at most $N_b-2$ and would have to change sign in every gap. These gap conditions say that the electrostatic potential takes the same value on every band, as it does on conductors joined by a wire. Like charge on a conducting strip, the density crowds at the band edges as an inverse square root, and each band carries the charge it can hold in the presence of the others. Equivalently, $\omega(E)\,\dd E$ is the probability that a Brownian path in the complex energy plane, started far from the bands, first touches them near $E$. This probability is the \emph{harmonic measure} of the bands seen from infinity. Figure~\ref{fig:velocity}(a) shows the resulting Krylov velocity $1/[\pi\omega(E)]$, introduced below, for two sets of bands.

One analytic function contains both the equilibrium charge and the electrostatic potential. For $z=E+\ii y$ in the upper half-plane let $G(z)=\int_{E_{N_b}^+}^{z}q(\zeta)\,\dd\zeta/\sqrt{R(\zeta)}$, with the branch of $\sqrt R$ that grows as $z^{N_b}$ at large $|z|$. The real part $g$ of $G$, continued to the lower half-plane by reflection, is the \emph{Green function} of the bands in the sense of potential theory, the electrostatic potential of their equilibrium charge~[Fig.~\ref{fig:electrostatics}(a)]. The Green function vanishes on every band, which is what the gap conditions impose, is positive off the bands, and grows as $\ln|z|$ far from the bands. On the bands, approached from above, $G$ is purely imaginary, $G(E+\ii0)=\ii\Theta(E)$, with
\begin{equation}\label{eq:quasimomentum}
\Theta(E)=\pi\int_E^\infty\omega(E')\,\dd E',
\end{equation}
$\pi$ times the equilibrium charge above $E$.\footnote{$\Theta(E)$ is the rotation number of the limiting chain, the angle by which the phase of its solutions turns per site, counted from the top of the spectrum, that is, $\pi$ minus the rotation number counted from below. The angle $\Theta$ is constant in each gap, where it equals $\pi$ times the charge on the bands above the gap. For a periodic chain these values are multiples of $\pi$ divided by the period.} The Cauchy--Riemann equations then give $\partial_yg(E+\ii0)=-\dd\Theta/\dd E=\pi\omega(E)$, identifying the equilibrium charge with the electric field at the surface of the grounded bands.\footnote{In the language of finite-gap integration, $q(z)\,\dd z/\sqrt{R(z)}$ is the abelian differential of the third kind on the hyperelliptic curve $y^2=R(E)$, with simple poles at the two points over infinity and purely imaginary periods, which is what the gap conditions impose. The band charges are its periods around the bands, divided by $2\pi\ii$, and the isospectral torus introduced below is a real torus in the Jacobian of this curve.} For a regular measure on $e$, zero counting and the leading coefficient give $n^{-1}\ln|p_n(z)|\to g(z)$ outside the convex hull of $e$, and the harmonic conjugate $\Theta$ is the phase advanced per site in the finite-gap problem. Heuristically, $p_n\sim\ee^{nG}$ is the discrete WKB form of a solution with complex quasi-momentum $G$, whose real part $g$ sets the growth off the bands. In the finite-gap Szeg\H{o} class, defined in Sec.~\ref{sec:general_theorem}, the Lanczos coefficients approach those of a periodic or quasi-periodic chain whose spectrum is exactly $e$~\cite{remling2011jacobi,christiansen2011szego}. These limiting chains form a family labelled by one phase per gap, the isospectral torus of $e$~\cite{christiansen2010torus}, and their density of states is $\omega$.\footnote{The Green function $g$ is the Lyapunov exponent of these chains, the exponential growth rate of their solutions at fixed energy, given by the Thouless formula~\cite{thouless1972relation}.} On the bands the orthogonal polynomials oscillate, $\sqrt w\,p_n\simeq\mathrm{Re}(B_n\ee^{\ii n\Theta})$, with complex amplitudes $B_n(E)$ bounded on compact band interiors, in the sense of a local $L^2$ approximation.

The depth reached by each energy component now follows by stationary phase. The amplitude $\varphi_n(t)=\int p_n(E)\,\ee^{-\ii Et}\dd\mu$ superposes the waves $\ee^{\pm\ii n\Theta(E)-\ii Et}$, whose phase is stationary where $n|\dd\Theta/\dd E|=t$, that is, at $n=t/(\pi\omega(E))$. The component at energy $E$ therefore sits at depth $v(E)\,t$, with the \emph{Krylov velocity}
\begin{equation}\label{eq:velocity}
v(E)=\frac{1}{\pi\,\omega(E)}=\frac{\sqrt{|R(E)|}}{|q(E)|}=\Big|\frac{\dd E}{\dd\Theta}\Big| ,
\end{equation}
the inverse of the field $\partial_yg$ at the surface of the bands. In the energy domain the same statement is a Nyquist condition. Polynomials of degree $n$ resolve energy on the scale of their zero spacing $1/(n\omega)$~\cite{last2008fine,totik2009}, and they follow the plane wave $\ee^{-\ii Et}$, whose period in energy is $2\pi/t$, only while they sample it at least twice per period, $t<\pi n\omega(E)$. The velocity vanishes at every band edge, where the charge crowds, and is real-analytic inside each band. For a single band $[a-2b,a+2b]$, $\omega(E)=1/(\pi\sqrt{4b^2-(E-a)^2})$, Eq.~\eqref{eq:quasimomentum} gives the Bloch momentum $\Theta(E)=\arccos[(E-a)/2b]$ of the uniform chain, and $v=2b\sin\Theta$ is its group velocity. For the periodic or quasi-periodic chains associated with these bands, $v(E)=|\dd E/\dd\Theta|$ plays the role of the group velocity, the magnitude of the derivative of the energy with respect to the phase advanced per site, in sites per unit time.

\subsection{\texorpdfstring{The Krylov velocity distribution}{The Krylov velocity distribution}}\label{sec:general_theorem}

The sampling picture becomes exact under a mild condition on the density. The condition gives \emph{Szeg\H{o} asymptotics}, the oscillatory form of the orthogonal polynomials on the bands written in Sec.~\ref{sec:general_eq}, and with these asymptotics convergence of the Lanczos coefficients to the \emph{isospectral torus} of reflectionless quasi-periodic chains, in which waves at band energies pass without reflection, as in a periodic crystal. A measure $\mu=w\,\dd E+\mu_{\rm s}$, with singular part $\mu_{\rm s}$, whose support is $e$ together with isolated points outside $e$, is in the \emph{finite-gap Szeg\H{o} class} $\mathrm{Sz}(e)$ if $\int_e\ln w(E)\,\omega(E)\dd E>-\infty$ and if the eigenvalues of $\JJ$ outside $e$ satisfy $\sum_k{\rm dist}(E_k,e)^{1/2}<\infty$~\cite{christiansen2011szego}. The first condition allows the density to vanish or diverge as a power at isolated energies, as at Van Hove singularities, but not to vanish on a set of positive length or so fast near a point that $\ln w$ fails to be integrable. The second allows isolated levels outside the bands, if they approach the band edges fast enough.

\begin{proposition}[Krylov velocity distribution]\label{prop:velocity}
Let $\mu=w\,\dd E+\mu_{\rm pp}\in\mathrm{Sz}(e)$, where the singular part $\mu_{\rm pp}$ is a pure-point measure carried by energies outside the interiors of the bands, and let $w$ be bounded on compact subsets of $\intr e$ away from a finite set. Then for every $u>0$
\begin{equation}\label{eq:velocity_law}
\lim_{t\to\infty}\sum_{n<ut}|\varphi_n(t)|^2=\mu_{\rm ac}\big(\{E:v(E)<u\}\big)+\mu_{\rm pp}(\mathbb R),
\end{equation}
and
\begin{equation}\label{eq:slope}
\lim_{t\to\infty}\frac{K(t)}{t}=\int_e\frac{w(E)}{\pi\,\omega(E)}\,\dd E .
\end{equation}
\end{proposition}

Equation~\eqref{eq:velocity_law} says that the component of the state at energy $E$ moves along the Krylov chain at the velocity $v(E)$, while isolated levels have zero velocity. The proof (App.~\ref{app:velocity}) makes the sampling argument of Sec.~\ref{sec:general_eq} exact. By the Christoffel--Darboux formula the projection in Eq.~\eqref{eq:depth_projection} is built from the two polynomials $p_{\ell+1}$ and $p_\ell$. On every band these are asymptotically plane waves in $E$ with phase $(\ell+1)\Theta(E)$, which is the $L^2$ form of Szeg\H{o}'s asymptotics for this class. The projection kernel is then locally the band-limiting (sine) kernel of signal processing, and the Nyquist condition of Sec.~\ref{sec:general_eq} becomes exact. The kernel passes the plane wave $\ee^{-\ii Et}$ where $t<\pi\ell\,\omega(E)$ and removes it where $t>\pi\ell\,\omega(E)$. Setting $\ell=ut$ gives Eq.~\eqref{eq:velocity_law}, and the finite speed of Sec.~\ref{sec:general_chain} upgrades this law to Eq.~\eqref{eq:slope}.

\begin{figure*}[t]
\centering
\includegraphics[width=\textwidth]{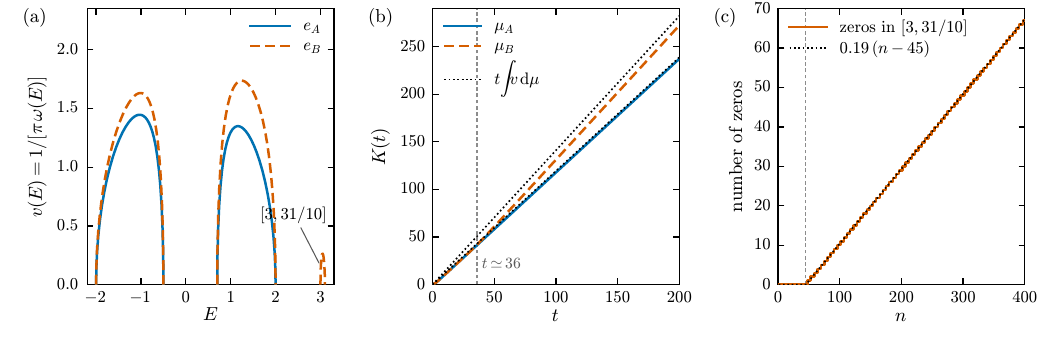}
\caption{Krylov velocity. (a) Velocity function $v(E)=1/[\pi\omega(E)]$, with equilibrium density $\omega(E)$, for the bands $e_A=[-2,-\frac12]\cup[\frac{7}{10},2]$ (solid) and for $e_B=e_A\cup[3,\frac{31}{10}]$ (dashed). The added band raises the velocity at every interior point of $e_A$ (Proposition~\ref{prop:measure}(b)). (b) Krylov complexity of exact Krylov chains for semicircle profiles on $e_A$ with weights $\frac{7}{10}$ and $\frac{3}{10}$ (measure $\mu_A$), and for the same measure with a third band of weight $10^{-40}$ on $[3,\frac{31}{10}]$ (measure $\mu_B$). Dotted lines show $t\int v\,\dd\mu$ from Eq.~\eqref{eq:slope}, with no fitted parameter. For $\mu_A$ the computed curve agrees with its asymptotic line at the resolution of the plot. Measure $\mu_B$ follows $\mu_A$ until the chain resolves the weak band, near the time $t\simeq36$ (vertical dashed line), comparable to the time $t\simeq38$ at which the Krylov complexity of $\mu_A$ reaches the resolution depth $n_*\simeq44$ of Proposition~\ref{prop:measure}(c). The curve of $\mu_B$ then grows $18\%$ faster and runs parallel to the asymptotic line of $\mu_B$. The marked time is the observed crossover for these parameters. (c) Number of zeros of the orthogonal polynomial $p_n$ of $\mu_B$ inside the weak band against the degree $n$. The first zero arrives at $n=48$, shortly after the resolution depth $n_*=\ln(10^{40})/(2g_*)\simeq44.1$ of Proposition~\ref{prop:measure}(c), with $g_*\simeq1.044$ the maximum on the band of the Green function of $e_A$. The dashed line marks the slightly larger value $45.1$ obtained with the Green function at the band midpoint $E=3.05$. The dotted guide has slope $0.190$, the equilibrium charge of the band.}
\label{fig:velocity}
\end{figure*}

Proposition~\ref{prop:velocity} is the counterpart, for a single state on a half-line, of ballistic transport in periodic, limit-periodic (uniform limits of periodic) and quasi-periodic chains~\cite{asch1998motion,damanik2015quantum,fillman2017ballistic,ge2023ballistic}. The proposition differs from these results in three respects. The chain is the Krylov chain of one state, whose coefficients only approach a quasi-periodic sequence, whereas the cited results concern operators whose coefficients or potentials are themselves periodic, limit-periodic or quasi-periodic. The hypotheses concern the spectral measure alone, the finite-gap Szeg\H{o} class under the conditions of Proposition~\ref{prop:velocity}, atoms outside the band interiors included. And the conclusion is the limiting distribution of the depth, with the velocity at each energy identified as $1/[\pi\omega(E)]$ through the equilibrium measure and obtained from the Christoffel--Darboux kernel (App.~\ref{app:velocity}). The equilibrium measure of the support takes the place of the density of states, and the two coincide whenever the Lyapunov exponent vanishes on the spectrum~\cite{simon2007equilibrium}. The slope~\eqref{eq:slope} is not twice the mean of the Lanczos coefficients $b_n$, the value proposed in Ref.~\cite{murugan2026spectral}, for two reasons. Even on a single band the slope averages the group velocity over the occupied energies, and for a semicircle of half-width $2b$ it is $16b/(3\pi)=[8/(3\pi)]\times2b\simeq0.85\times2b$, below the speed $2b$ of the front. On several bands, quasi-periodic modulation of $a_n$ and $b_n$ opens spectral gaps through Bragg reflection, flattening $\dd E/\dd\Theta$ near the band edges, which here slows the front itself below the speed $2\bar b$ of a uniform chain whose hopping $\bar b$ is the mean of the $b_n$. As a generic two-band test without accidental symmetry, take the measure of Fig.~\ref{fig:velocity}(b), with semicircle profiles of weights $\tfrac{7}{10}$ and $\tfrac{3}{10}$ on $e_A=[-2,-\tfrac12]\cup[\tfrac{7}{10},2]$. Equation~\eqref{eq:slope} gives $1.193981$, the exact Krylov chain grows with slope $1.19397\pm0.00002$, and $2\bar b\simeq1.95$. The speed of the Krylov front, $\max_ev\simeq1.4465$ here, is also smaller than $2\bar b$.\footnote{The slope and the front speed both lie below the half-width $\Lambda_{\rm c}=2$ of the smallest interval containing $e_A$, which bounds every Krylov velocity, as the light cone of Sec.~\ref{sec:general_chain} requires. Proposition~\ref{prop:measure}(b) below, applied to $e$ inside that interval, gives $v(E)\le\sqrt{\Lambda_{\rm c}^2-(E-c)^2}$, the velocity of a single band of the same half-width.}

Two exact cases illustrate Eq.~\eqref{eq:slope}. For the equilibrium measure itself, $\mu=\omega\,\dd E$, the formula gives $K(t)/t\to|e|/\pi$, with $|e|$ the total length of the bands. This limit is the time--bandwidth count of Landau, Pollak and Slepian for the phases $\ee^{-\ii t'E}$ with $|t'|\le t$ and $E\in e$~\cite{landau1962prolate,slepian1983comments}. In the same terms Krylov complexity counts polynomial degrees of freedom, the degree $t/[\pi\omega(E)]$ that the sampling argument of Sec.~\ref{sec:general_eq} assigns to the component at $E$. The complexity therefore responds to the support, which fixes $\omega$, while the weights enter only through the average over the velocities. For a multi-cut matrix model, whose limiting eigenvalue density $w$ vanishes as a square root at the edges of its cuts and is positive inside them, Proposition~\ref{prop:velocity} applies to $w\,\dd E$ and gives the slope $\int w/(\pi\omega)\,\dd E$, with $\omega$ the equilibrium density of the cuts, which extends the one-cut result quoted in Sec.~\ref{sec:general_chain}. For a matrix of finite size $N$ we expect this slope to describe times well below the saturation of its chain, the limit $N\to\infty$ being taken at fixed $t$.

Imaginary-time filtering gives a further exact case. The normalized state $\ee^{-\beta H/2}\ket\psi$ has the spectral measure $\ee^{-\beta E}\mu/Z$, with $Z=\int\ee^{-\beta E}\dd\mu$, on the same support, so the velocities $v(E)$ are unchanged. The Lanczos coefficients of this state move along a Toda flow, the motion of the Lanczos coefficients under exponential reweighting of the measure~\cite{dymarsky2020chaos}, and approach the same isospectral torus~\cite{christiansen2010torus}, since the reweighted measure stays in $\mathrm{Sz}(e)$. By Proposition~\ref{prop:velocity} its complexity grows with the slope $\int\ee^{-\beta E}v\,\dd\mu_{\rm ac}/Z$. As $\beta\to\infty$ the slope concentrates at the lowest occupied energy. At a band edge $E_1^-$ with $w\propto(E-E_1^-)^\gamma$, $\gamma>-1$, averaging $v\propto(E-E_1^-)^{1/2}$ gives a slope of order $\beta^{-1/2}$, while an isolated atom below the bands suppresses it exponentially in the gap.

\subsection{Weights versus support}\label{sec:general_measure}

Because $v$ depends on the support alone, the dependence of Krylov growth on the measure separates into the dependence on the density, which is mild, and the dependence on the support, which is not. A band of negligible weight shifts the equilibrium charge on every other band, whereas a smooth reweighting leaves the charge untouched. The chain also needs a definite depth to notice a weak component. A polynomial of degree $n$ that is of order one on the original bands can grow to $\ee^{ng}$ on a separated component, with $g$ the Green function of Sec.~\ref{sec:general_eq}, so the polynomial can collect on a component of weight $\eta$ the weight $\eta\,\ee^{2ng}$, which becomes of order one at $n_*=\ln(1/\eta)/(2g_*)$, with $g_*$ the largest value of $g$ on the component. Proposition~\ref{prop:measure} makes these statements precise.

\begin{proposition}[Density and support]\label{prop:measure}
\emph{(a) Stability.} If $\tilde\mu=\rho\mu$ is a probability measure with $1-\delta\le\rho\le1+\delta$ and $0\le\delta<1$, then $|\tilde\Phi_\ell-\Phi_\ell|\le\delta(1-\Phi_\ell)$ and $|\tilde K-K|\le\delta K$ at all depths and times.

\emph{(b) Monotonicity in the support.} If $e\subset e'$ are finite unions of intervals of positive length, then $\omega_{e'}\le\omega_e$ on $\intr e$, so $v_{e'}\ge v_e$ there, with strict inequality on $\intr e$ whenever $e'\ne e$.

\emph{(c) Resolution depth.} Let $\mu_0$ be regular on its support $e_0$, a compact set regular for the Dirichlet problem, which means that the Green function of $e_0$, the potential of the equilibrium charge of $e_0$, vanishes continuously on $e_0$, a condition that every finite union of intervals of positive length meets. Add a compact component $F=\supp\mu_F$ separated from $e_0$ by positive distance, with $\mu_\eta=(1-\eta)\mu_0+\eta\mu_F$ and both component measures normalized. Write $g_*$ for the maximum on $F$ of the Green function of $e_0$ and $n_*=\ln(1/\eta)/(2g_*)$. The largest weight on $F$ that a normalized vector in the span of the first $n+1$ Krylov vectors of $\mu_\eta$ can carry is
\begin{equation}\label{eq:resolution_fraction}
S_n(\eta)=\max_{\substack{\deg p\le n\\\int |p|^2\dd\mu_\eta=1}}
\eta\int_F|p|^2\,\dd\mu_F .
\end{equation}
As $\eta\to0$, $S_n(\eta)\to0$ for $n\le(1-\theta_1)n_*$ and $S_n(\eta)\to1$ for $n\ge(1+\theta_1)n_*$, for every fixed $0<\theta_1<1$. The Lanczos coefficients $a_j$ with $0\le j<n$ and $b_j$ with $1\le j\le n$ of $\mu_\eta$ and $\mu_0$ differ by at most $C_\theta\eta\,\ee^{2n(g_*+\theta)}$ for each $\theta>0$. For sufficiently small $\eta$, at least one coefficient differs by an amount bounded away from zero by depth $\lceil(1+\theta_1)n_*\rceil$. The supremum of $|K^{(\eta)}(t)-K^{(0)}(t)|$ over $|t|\le(1-\theta_1)n_*/\Lambda_{\rm c}$ tends to zero, where $\Lambda_{\rm c}$ is half the width of the convex hull of $e_0\cup F$.

\end{proposition}

\begin{figure}[t]
\centering
\includegraphics[width=\columnwidth]{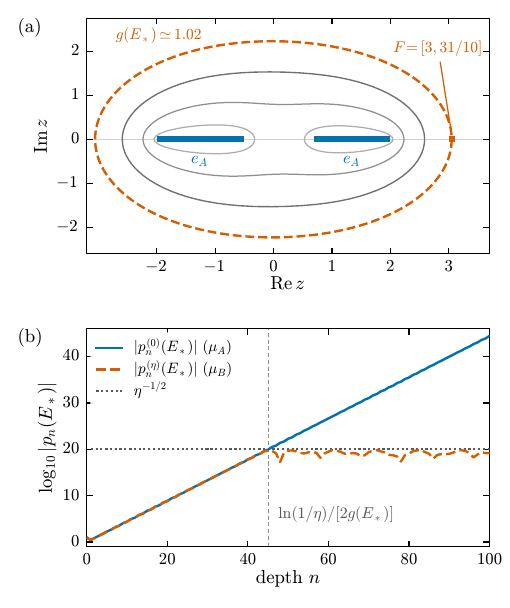}
\caption{Electrostatics and resolution depth for the test bands of Fig.~\ref{fig:velocity}. (a) Equipotentials $g(z)=\text{const}$ of the conducting bands $e_A=[-2,-\frac12]\cup[\frac{7}{10},2]$ in the complex energy plane. The weak band $F=[3,\frac{31}{10}]$ lies between the equipotentials $g\simeq1.00$ and $1.04$, and its midpoint $E_*=3.05$ lies on $g(E_*)\simeq1.02$ (dashed). (b) Exact orthogonal polynomials $|p_n^{(0)}(E_*)|$ of $\mu_A$ and $|p_n^{(\eta)}(E_*)|$ of $\mu_B$ ($\eta=10^{-40}$) at the midpoint $E_*$ of $F$. The unperturbed polynomials grow as $\ee^{ng(E_*)}$, whereas the perturbed ones stop growing near $\eta^{-1/2}$ (dotted), which they reach near the pointwise scale $\ln(1/\eta)/[2g(E_*)]\simeq45.1$ (dashed), slightly above the resolution depth $n_*=\ln(1/\eta)/(2g_*)\simeq44.1$ set by the maximum $g_*\simeq1.044$ of $g$ on $F$. By $n=90$ the two differ by twenty orders of magnitude.}
\label{fig:electrostatics}
\end{figure}

Part (a) compares the same polynomial approximation error under the two measures in Eq.~\eqref{eq:depth_projection}. A relative bound on the weights controls every depth tail and therefore the Krylov complexity itself (App.~\ref{app:measure}). Part (b) is a property of the equilibrium (harmonic) measure~\cite{simon2007equilibrium}. A larger set of conductors has a smaller Green function, by the minimum principle. Both functions vanish on the old bands, so the field $\partial_yg=\pi\omega$ there can only decrease, and Hopf's lemma, by which a positive harmonic function that vanishes on a smooth boundary has a strictly positive normal derivative there, makes the decrease strict. Adding conductors thus draws charge away from the existing bands, since the added conductors intercept Brownian paths that would otherwise have reached the existing bands [Fig.~\ref{fig:velocity}(a); Fig.~\ref{fig:electrostatics}(a)].

The transition in part (c) concerns the ability of the Krylov space to concentrate on the added component. A normalized polynomial whose degree lies a fixed fraction below $n_*$ carries vanishing weight on $F$ as $\eta\to0$, whereas above $n_*$ a polynomial can select a neighbourhood in $F$ where the Green function is large enough to overcome the small initial weight $\eta$. This forces a change of the Lanczos coefficients, even for an isolated atom or for a component in a gap of the old support.\footnote{For an added point mass at $E_*$ the perturbation of the Gram matrix in App.~\ref{app:measure} has rank one, $M=\frac{\eta}{1-\eta}\,vv^{\rm T}$ with $v_j=p^{(0)}_j(E_*)$, so the largest weight that a normalized polynomial of degree $\le n$ carries on the atom is $\|M\|/(1+\|M\|)$, with $\|M\|=\frac{\eta}{1-\eta}\,\mathsf K_n^{(0)}(E_*,E_*)$ the factor of Uvarov's formula~\cite{uvarov1969connection} and the superscript $(0)$ marking the Christoffel--Darboux kernel of $\mu_0$. The weight concentrates on the atom, and the orthogonal polynomials change at order one, once this factor is of order one. For an atom outside the convex hull of $e_0$ this happens at the depth $\ln(1/\eta)/[2g(E_*)]$, the resolution depth with $g_*=g(E_*)$.} An interval also changes the equilibrium measure and hence the velocity on the old bands, and the window of agreement in time follows from the finite speed of the Krylov front (App.~\ref{app:measure}).

Figure~\ref{fig:electrostatics}(b) illustrates the related pointwise mechanism at an energy $E_*$ of $F$ outside the convex hull of the old support. Without the added component the orthogonal polynomials grow there as $\ee^{ng(E_*)}$. With a density bounded below near $E_*$, the Christoffel variational principle, by which $1/\mathsf K_n(E_*,E_*)$ for $\mu_\eta$ is the smallest value of $\int|f|^2\dd\mu_\eta$ among polynomials $f$ of degree at most $n$ with $f(E_*)=1$, bounds the squared magnitude $|p_n^{(\eta)}(E_*)|^2$ of the new polynomials by a constant times $n^2/\eta$ (App.~\ref{app:measure}), so the two behaviours meet near the pointwise scale $\ln(1/\eta)/[2g(E_*)]$. Proposition~\ref{prop:measure}(c) uses the maximum $g_*$ of $g$ on the component instead, because a Krylov vector can choose where on $F$ to concentrate.

A ray picture, in which each spectral component travels down the chain at its own velocity, accounts for the late growth of $\mu_B$ in Fig.~\ref{fig:velocity}(b). Write $v_A$ and $v_B$ for the velocity functions of $e_A$ and $e_B$, and $K_A$ and $K_B$ for the complexities of $\mu_A$ and $\mu_B$. The component at energy $E$ moves at $v_A(E)$ until the chain has resolved the weak band, near the depth $n_*$, and at $v_B(E)$ afterwards, so at late times it lies at depth $v_B(E)\,t-n_*[v_B(E)/v_A(E)-1]$. Averaged over $\mu_A$, this depth gives a late-time line for $K_B$ with the slope $1.411505$ that Eq.~\eqref{eq:slope} gives for $\mu_B$ up to a correction of order $\eta$, and an intercept that moves by $-n_*[\int(v_B/v_A)\,\dd\mu_A-1]=-0.18913\,n_*$ when the resolution depth changes. The intercept is a heuristic prediction of the ray picture and goes beyond Proposition~\ref{prop:measure}. Fits of the computed curves give the slope $1.411499$. Fits for the three weights $\eta=10^{-20}$, $10^{-40}$ and $10^{-60}$ give intercepts that change by $-0.19317$ per unit of $\ln(1/\eta)/(2g_*)$, about two percent more than the predicted $-0.18913$, so the observed shift follows the resolution-depth scale over this range.\footnote{The two coefficients agree when the depth is measured with the Green function $g(E_*)=1.02182$ at the band midpoint $E_*=61/20$, the pointwise scale of Fig.~\ref{fig:electrostatics}(b), instead of its maximum $g_*=1.04364$, since $0.18913\,g_*/g(E_*)=0.19317$. Both fitted lines also carry an intercept of order one that the ray picture, like Proposition~\ref{prop:velocity}, does not fix, $-1.40$ for $\mu_B$ beyond its shift and $-1.55$ for $\mu_A$.}

Together, parts (b) and (c) of Proposition~\ref{prop:measure} make Krylov growth discontinuous in total variation, the largest difference between the probabilities that two measures assign to a set of energies.\footnote{A different discontinuity occurs on circulant graphs, where an infinitesimal chiral phase lifts an exact spectral degeneracy and makes the infinite-time average of $K$ jump~\cite{ferretti2026}. Here the slope $K(t)/t$ jumps because the support grows.}
Let $F$ be an interval and suppose that $\mu_0$ and $\mu_\eta$ meet the hypotheses of Proposition~\ref{prop:velocity} on their respective supports. Then $\mu_\eta$ and $\mu_0$ differ by at most $\eta$ in total variation, yet by Proposition~\ref{prop:velocity} their slopes differ by $\int_{e_0}(v_{e_0\cup F}-v_{e_0})\,\dd\mu_{0,\rm ac}>0$ as $\eta\to0$, although part (c) makes the two time traces agree as $\eta\to0$ for $|t|\le(1-\theta_1)n_*/\Lambda_{\rm c}$, a window logarithmic in $1/\eta$. In Fig.~\ref{fig:velocity}(b), placing weight $\eta=10^{-40}$ on $[3,\tfrac{31}{10}]$ sets the resolution depth well inside the linear regime of $\mu_A$, while changing every expectation value $\bra\psi f(H)\ket\psi$ with $|f|\le1$, the return amplitude included, by at most $2\times10^{-40}$. The band takes $19\%$ of the equilibrium charge and raises the slope from $1.194$ to $1.412$. The Green function of $e_A$ [Fig.~\ref{fig:electrostatics}(a)] predicts at leading order the resolution depth $n_*=\ln(10^{40})/(2g_*)\simeq44.1$ at which the Lanczos coefficients change at order one. The exact coefficients first change at order $0.1$ at $b_{45}$, and the first zero of $p_n$ enters the band at $n=48$, after which the count trends towards the band's share of the equilibrium charge [Fig.~\ref{fig:velocity}(c)]. The crossover visible in Fig.~\ref{fig:velocity}(b), near $t\simeq36$, comes shortly before the Krylov complexity of $\mu_A$ reaches $n_*$, near $t\simeq38$. The fastest component, at $\max_ev\simeq1.4465$, reaches $n_*$ already near $t\simeq30.5$, and Proposition~\ref{prop:measure}(c), a statement about the limit $\eta\to0$, sets the agreement window on the scale $n_*/\Lambda_{\rm c}\simeq17$, a conservative window, since the half-width $\Lambda_{\rm c}=51/20$ of the smallest interval containing $e_A\cup F$ bounds the speed of every component. Adding a component of finite weight can still lower the slope, since the added weight also changes the averaging measure. For example, a semicircle on $[-2,2]$ has slope $16/(3\pi)\simeq1.698$, and moving $30\%$ of its weight onto $[\tfrac52,\tfrac{13}{5}]$ lowers the slope to $1.429$ (reproduced by the exact chain to $4\times10^{-5}$, App.~\ref{app:methods}), because the narrow band is slow.

\subsection{Krylov complexity and graph distance at short times}\label{sec:general_short}

Late-time Krylov growth depends on the global positions of the bands and the weights they carry. At short times the Krylov chain is compared most naturally with a physical notion of distance, and the comparison measures the energy spread of the first moves. Suppose that $H=\sum_{s'}E_{s'}\ket{s'}\!\bra{s'}+X$ on an orthonormal basis of configurations $\ket{s'}$, where the off-diagonal part $X$ moves a configuration by one step on a graph, and let $\ket\psi=\ket s$ be a configuration. Let $\Ball_\ell$ be the span of the configurations within graph distance $\ell$ of $s$, and $\Kry_\ell$ the span of $H^j\ket s$ with $j\le\ell$. Since $H$ moves by at most one step, $\Kry_\ell\subseteq\Ball_\ell$, and writing the mean graph distance as $\Dg=\sum_\ell(1-\|\Pi_{\Ball_\ell}\psi(t)\|^2)$ gives
\begin{equation}\label{eq:gap_identity}
K(t)-\Dg(t)=\sum_{\ell\ge1}\big\|\Pi_{\Ball_\ell\ominus\Kry_\ell}\,\psi(t)\big\|^2\ge0,
\end{equation}
the \emph{Krylov excess}, which is the weight of the evolving state in the part of each ball that the Krylov space has not reached. Equation~\eqref{eq:gap_identity} is the graph-ball form of the identity for nested subspaces of Ref.~\cite{cm2026christoffel} and turns the lower bound of Krylov complexity by the mean graph distance~\cite{west2025} into an identity with an explicit excess. The leading term comes from the first ball. If $X$ is real and no two configurations of the \emph{first shell}, those at graph distance one from $s$, are connected by $X$, then
\begin{equation}\label{eq:first_shell}
K(t)-\Dg(t)=\tfrac14\,b_1^2\Var_{w}(E_{s'})\,t^4+\Order(t^6),
\end{equation}
where $b_1^2=\sum_{s'}X_{s's}^2$ is the hopping strength out of $s$ and $\Var_w$ is the variance of the first-shell energies $E_{s'}$ with weights $X_{s's}^2/b_1^2$.

The coefficient follows from the first two powers of $H$. The space $\Kry_1\ominus\Kry_0$ is spanned by $\sum_{s'}X_{s's}\ket{s'}$, while $H^2\ket s$ has first-shell component $\sum_{s'}X_{s's}(E_{s'}+E_s)\ket{s'}$, so the part orthogonal to $\Kry_1$ is $\sum_{s'}X_{s's}(E_{s'}-\bar E)\ket{s'}$, with $\bar E=\sum_{s'}X_{s's}^2E_{s'}/b_1^2$ the mean first-shell energy, populated at order $t^2$, and the real $t^2$ and imaginary $t^3$ amplitudes do not interfere.\footnote{With complex hopping, for instance a flux through four-cycles, the two amplitudes interfere and a $t^5$ term appears.} The Krylov excess thus starts at order $t^4$, with a coefficient that measures how unevenly the first shell is spread in energy. When the first-shell energies differ by a potential gradient, as for a particle hopping in a field, the coefficient is a quarter of the squared gradient times the hopping strength $b_1^2$. When the force alone splits the first shell, as in the two-kink model for strings longer than one site, the coefficient therefore gives the squared force from data local to the initial configuration, namely the squared amplitudes of the hops out of this configuration, which sum to $b_1^2$, and the energies of its neighbours. When another process also splits the first shell, as the creation of a kink pair does for a string prepared on a product state, the coefficient measures that process instead, and for the bare zero-momentum string at the weakly confined point A of Sec.~\ref{sec:fc_weights} it exceeds the tension term by three orders of magnitude.

\section{Confined strings in the Ising chain}\label{sec:model}

Confined strings test the statements of Sec.~\ref{sec:general} sharply. The same Hamiltonian gives a string of fixed momentum a spectrum of isolated levels and a localized string a ladder of bands on which its weight falls factorially with the band index, by hundreds of orders of magnitude, so the roles of weights and support separate cleanly. This section sets up the model and the two kinds of string.

\label{sec:model_chain}

\paragraph*{Model and tension.} We consider the ferromagnetic Ising chain with transverse and longitudinal fields,
\begin{equation}\label{eq:H}
H=-J\sum_i\sigma^z_i\sigma^z_{i+1}-h_x\sum_i\sigma^x_i-h_z\sum_i\sigma^z_i,
\end{equation}
with $J>0$ and $h_x,h_z>0$.\footnote{Numerical work sets the energy unit $J=1$. A Bessel function $J_\nu$ always carries its index, which distinguishes it from the coupling $J$.} In the polarized state all spins point up. A string $\ket{i,n}$ has the $n$ spins $i,\dots,i+n-1$ reversed. It contains two domain walls, or kinks, and its energy above the polarized state is
\begin{equation}\label{eq:V}
V(n)=4J+2h_zn=V_0+\chi n,\quad V_0=4J,\quad\chi=2h_z .
\end{equation}
The longitudinal field thus acts as a linear potential, whose slope $\chi$ is the string tension, that binds the two kinks into mesons~\cite{mccoywu1978}.

\paragraph*{Meson chain.} Projecting the transverse field onto the two-kink sector keeps single-kink hops. This projected Hamiltonian defines the two-kink model, valid when the creation of additional kink pairs is off resonance. At $L=16$ and $h_z=0.05$ it reproduces the two-kink levels of the exact zero-momentum spectrum to between $5.0\times10^{-2}$ and $2.2\times10^{-4}$ for $h_x$ from $0.2$ to $0.0125$, and its second-order completion (App.~\ref{app:sw}) to $5.0\times10^{-4}$ at $h_x=0.1$, with residuals approaching an $h_x^4$ scaling. On a ring of $L$ sites translation invariance conserves the centre-of-mass momentum $k$, and in the basis $\ket{k,n}=L^{-1/2}\sum_i\ee^{-\ii k(i+n/2)}\ket{i,n}$ the length ranges over $1\le n\le L-1$. In the infinite-chain limit each fibre is a half-line walk with Hamiltonian~\cite{fogedby1978,rutkevich2008,rutkevich2010}
\begin{equation}\label{eq:meson_chain}
H_k=\sum_{n\ge1}\Big[V(n)\ket n\!\bra n+h_k\big(\ket n\!\bra{n+1}+\ket{n+1}\!\bra n\big)\Big],
\end{equation}
the meson chain, where $h_k=h\,|\cos(k/2)|$ with $h=2h_x$ (the hopping vanishes at $k=\pm\pi$ because left- and right-kink moves shift the centre of mass by $\mp\frac12$ and interfere destructively).\footnote{The sign of the hopping is removed by the gauge transformation $\ket n\to(-1)^n\ket n$, which produces the signs $(-1)^n$ of the meson wave functions and of the orthogonal polynomials $p_n$ in Sec.~\ref{sec:fibre}.} The hard wall at $n=1$ expresses that a string has length at least one. The hop from $n=1$ towards $n=0$ would annihilate the two kinks and leave the two-kink sector, so the recurrence carries the boundary condition $\psi(0)=0$. The only dimensionless parameter of $H_k$ is
\begin{equation}\label{eq:x}
x_k=\frac{2h_k}{\chi}=x\,|\cos(k/2)|,\qquad x=\frac{2h}{\chi}=\frac{2h_x}{h_z},
\end{equation}
the number of sites over which the potential of the tension rises by the half-bandwidth $2h$ of the free walk, and hence the Wannier--Stark spread of the string length. Small $x$ is strong confinement. The eigenstates of $H_k$ are the mesons, with energies $E_\alpha(k)$, $\alpha=0,1,\dots$. At fixed $k$ the potential grows without bound, so the spectrum of each $H_k$ is a sequence of isolated levels.

\paragraph*{Validity.} Second-order corrections in $h_x/J$ add a next-nearest-neighbour hop and shift the endpoint energies. We derive them in App.~\ref{app:sw} and use them in Sec.~\ref{sec:fullchain}. They also renormalize the tension to $\chi^{(2)}=\chi-h_x^2h_z/(4J^2-h_z^2)$, because a virtual spin flip costs $4J+2h_z$ outside the string and $4J-2h_z$ inside it, so that virtual flips lower the energy more on each reversed spin than on an unreversed one.\footnote{As $h_z\to0$ the renormalized tension reduces to $2h_z(1-h_x^2/8J^2)$, twice the longitudinal field times the spontaneous magnetization $(1-h_x^2/J^2)^{1/8}$ of the transverse-field chain~\cite{pfeuty1970} to this order, which is the tension of a reversed domain in the ordered phase.} The string-breaking length of the full chain is about $2J/h_z$~\cite{verdel2020}. A pair costs $4J$, while restoring $m$ spins inside a string saves $2h_zm$. A resonance requires an allowed integer $m$ near this balance and a coupling between the two configurations. At $h_z=0.05$ this length is $40$ sites. Meson $\alpha$ sweeps out a band as the momentum varies, whose top edge, at $k=\pm\pi$ where the hopping vanishes, is the energy $V(\alpha+1)$ of the string of length $\alpha+1$ (Sec.~\ref{sec:bands_structure}). For the bands with $\alpha\gtrsim40$ the computation with a single pair therefore describes only the two-kink model, and extra kink-pair sectors must be included to describe the full chain.

\paragraph*{Two kinds of string and their fibres.}\label{sec:model_strings}\label{sec:model_fibres}

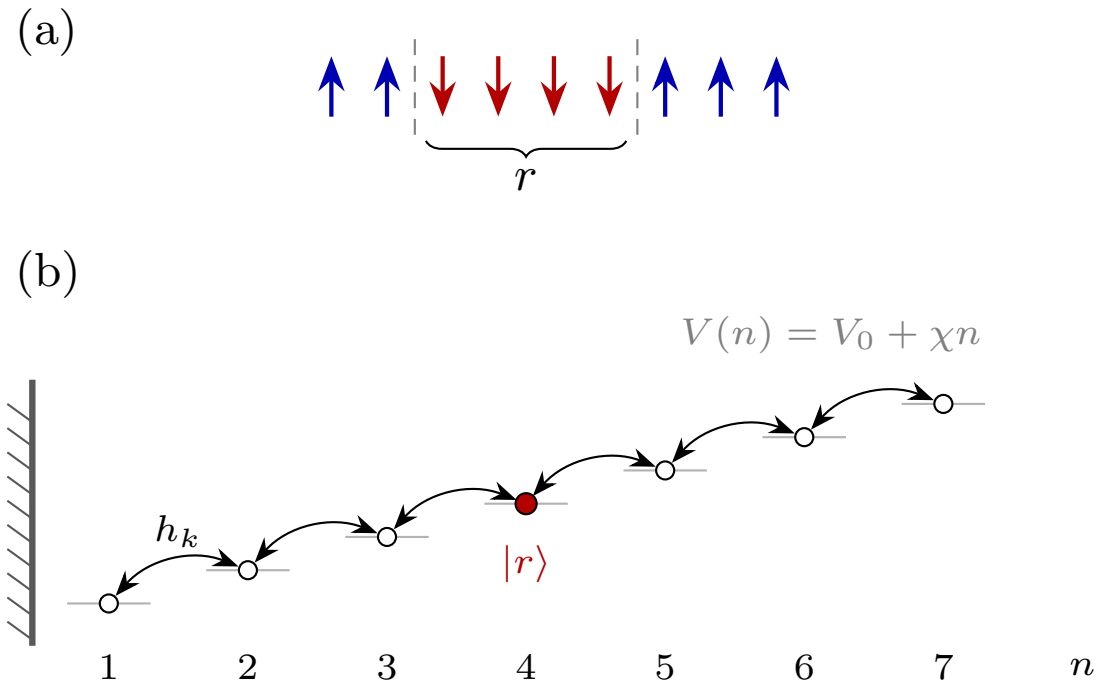
\begin{figure}[t]
\centering
\begin{tikzpicture}[x=0.92cm,y=0.40cm,>=Stealth]
\node[anchor=west,font=\small] at (0.2,10.0) {(a)};
\foreach \i in {0,1,6,7,8}{ \draw[->,thick,blue!70!black] (2.6+0.40*\i,8.6)--(2.6+0.40*\i,9.6); }
\foreach \i in {2,3,4,5}{ \draw[->,thick,red!70!black] (2.6+0.40*\i,9.6)--(2.6+0.40*\i,8.6); }
\draw[densely dashed,gray] (2.6+0.40*1.5,8.3)--(2.6+0.40*1.5,9.9);
\draw[densely dashed,gray] (2.6+0.40*5.5,8.3)--(2.6+0.40*5.5,9.9);
\draw[decorate,decoration={brace,amplitude=3pt,mirror}] (2.6+0.40*1.7,8.2)--(2.6+0.40*5.3,8.2) node[midway,below=2pt,font=\small]{$r$};
\node[anchor=west,font=\small] at (0.2,6.0) {(b)};
\foreach \n in {1,...,7}{
\pgfmathsetmacro{\yy}{0.55*\n}
\draw[gray!60] (\n-0.3,\yy)--(\n+0.3,\yy);
\node[circle,draw,fill=white,inner sep=1.2pt] (s\n) at (\n,\yy) {};
\node[font=\scriptsize] at (\n,-0.5) {$\n$};
}
\node[font=\scriptsize] at (8.0,-0.5) {$n$};
\draw[very thick,gray!70!black] (0.45,-0.15)--(0.45,4.25);
\foreach \yy in {-0.05,0.35,...,3.95}{ \draw[gray!70!black] (0.45,\yy)--(0.27,\yy+0.3); }
\node[circle,draw,fill=red!70!black,inner sep=1.4pt] at (4,2.2) {};
\foreach \n/\m in {1/2,2/3,3/4,4/5,5/6,6/7}{ \draw[<->,thin] (s\n) to[bend left=35] (s\m); }
\node[font=\scriptsize] at (1.5,1.75) {$h_k$};
\node[font=\scriptsize,red!70!black] at (4.0,1.2) {$\ket{r}$};
\node[font=\scriptsize,gray,anchor=east] at (7.4,5.0) {$V(n)=V_0+\chi n$};
\end{tikzpicture}
\caption{(a) A string of $r$ reversed spins bounded by two kinks. (b) The meson chain~\eqref{eq:meson_chain} at momentum $k$, in which the string length $n$ hops with amplitude $h_k$ in the linear potential $V(n)$ with a hard wall at $n=1$. A zero-momentum string is the site $\ket r$ of the $k=0$ chain. A localized string has equal weight in all momentum fibres, so its spectral measure is the average of the fibre measures, Eq.~\eqref{eq:fibre}.}
\label{fig:schematic}
\end{figure}

Two string states will be compared (Fig.~\ref{fig:schematic}). The zero-momentum string $\ket r=\ket{k{=}0,r}$ is the translation-invariant superposition of strings of length $r$.\footnote{A state of fixed momentum is normalizable on a finite ring or within its momentum fibre. In the infinite chain every normalizable state has an absolutely continuous distribution of momenta and hence, since the meson bands disperse, a continuous spectral component.} The zero-momentum string lives in a single \emph{momentum fibre}, so its spectral measure $\mu_{0,r}$ is the spectral measure of $\ket r$ under $H_0$, the meson chain at $k=0$, a sum of atoms at the meson energies. Within the fibre, the string-length basis is the Krylov basis of the shortest string $\ket1$, because $H_0$ is tridiagonal in that basis with $\ket1$ at its end, so that $\ket r=p_{r-1}(H_0)\ket1$ with $p_{r-1}$ the orthonormal polynomials of $\mu_{0,1}$ and $\dd\mu_{0,r}=p_{r-1}^2\,\dd\mu_{0,1}$. Krylov site $n-1$ of $\ket1$ is the string of length $n$, and a longer string is thus a polynomial preparation of the shortest one, in the sense of Ref.~\cite{cm2026christoffel}. Below, $n$ denotes a Krylov depth unless it labels a length state $\ket n$ or the potential $V(n)$. The localized string $\ket{i,r}$ is a product state, prepared in a quantum simulator by flipping $r$ adjacent spins in the polarized state. Its physical displacements are the change of string length, measured by $\Dstr(t)=\sum_n|n-r|\,P_n(t)$ with $P_n$ the probability of length $n$, and the motion of the centre of mass, measured by its standard deviation $\sigma_{\rm cm}(t)$.

The two kinds of string are related exactly. On a ring the localized string has amplitude $L^{-1/2}\ee^{\ii k(i+r/2)}$ on each of the $L$ fibres. The spectral measure of the localized string is the equally weighted sum of the fibre measures. In the infinite-chain limit this sum becomes
\begin{equation}\label{eq:fibre}
\mu_{\rm loc}=\int_{-\pi}^{\pi}\frac{\dd k}{2\pi}\,\mu_{k,r},
\end{equation}
where $\mu_{k,r}$ is the spectral measure of the site $\ket r$ under $H_k$ (App.~\ref{app:fibre}).\footnote{Momentum-resolved meson weights of a single flipped spin appear in Ref.~\cite{krasznai2024}, and the meson bands of a single flipped spin in long-range interacting chains in Ref.~\cite{liu2019confined}.} The fibre measures depend on $k$ only through $x_k$, which runs from $x$ at $k=0$ to $0$ at $k=\pm\pi$. Each fibre contributes isolated atoms, yet the atoms move continuously with $k$, and their average is absolutely continuous as the meson levels sweep out meson bands. The zero-momentum string sees a single fibre and the localized string sees all the fibres, so the zero-momentum string has point spectrum and the localized string band spectrum. The Krylov complexities are not related by the average~\eqref{eq:fibre}, since the Krylov chain of an average of measures is not the average of their chains. In the language of symmetry-resolved Krylov complexity, with momentum as the conserved quantity~\cite{caputa2025symmetry}, the fibres are the resolved sectors. The picture of Section~\ref{sec:general} suggests qualitatively different behaviour in the resolved sectors and in total, bounded in every fibre yet growing in total (proved in Secs.~\ref{sec:fibre} and~\ref{sec:dynamics} by separate arguments, since these measures have unbounded support).

Five preparations appear below, two in the two-kink model and three in the full chain. In the two-kink model they are (i) the zero-momentum string $\ket r$ (Sec.~\ref{sec:fibre}) and (ii) the localized string $\ket{i,r}$ (Secs.~\ref{sec:bands} and~\ref{sec:dynamics}). In the full chain they are (iii) the \emph{bare string}, the product state of $r$ reversed spins in the polarized chain, at zero momentum or localized, (iv) the \emph{dressed string}, a numerical reference state defined as the normalized projection of the bare string onto the \emph{meson window}, the eigenstates whose mean number of kinks lies between one and three, a definition suited to rings in which the exact ground state holds few kink pairs (Sec.~\ref{sec:fc_weights}), and (v) a block of $r$ spins flipped on the exact ground state (Sec.~\ref{sec:fullchain}).

\section{The zero-momentum string in a single fibre}\label{sec:fibre}

We first analyse a single momentum fibre, the zero-momentum string $\ket r$, whose discrete meson spectrum isolates the physics of linear confinement without band spreading. Exact Lommel spectral data govern every string length, the Krylov chains of long strings converge super-exponentially in $r$ to a Bloch-periodic Stark--Bessel chain, the complexity remains uniformly bounded in $r$ and $t$, and strong confinement dimerizes the Stark--Bessel chain, and the dimerized chain binds the string's Wannier--Stark state to the end of the chain as an SSH-like edge mode.

\subsection{Lommel spectral data}\label{sec:fibre_lommel}

A single momentum fibre is exactly solvable, and it is the building block of everything that follows. We describe it at $k=0$. The fibre formulas apply for $|k|<\pi$ with $h\to h_k$ and $x\to x_k$. At $k=\pm\pi$ the hopping vanishes, each length state is an eigenstate and $K(t)=0$. With $E=V_0+\chi\nu$, the meson levels of the zero-momentum meson chain are $E_\alpha=V_0+\chi\nu_\alpha$, where $\nu_\alpha(x)$ are the zeros of the function $\nu\mapsto J_{-\nu}(x)$, and the mesons are $\psi_\alpha(n)\propto(-1)^nJ_{n-\nu_\alpha}(x)$~\cite{rutkevich2010}. The reason is that the meson equation, $h\psi(n+1)+h\psi(n-1)=\chi(\nu-n)\psi(n)$, is the three-term recursion of Bessel functions in their index, so $(-1)^nJ_{n-\nu}(x)$ solves it and the hard wall, $\psi(0)=0$, quantizes $\nu$. At weak confinement, $x\to\infty$, the levels approach $E_\alpha=V_0-2h+z_{\alpha+1}(h\chi^2)^{1/3}$, with $-z_j$ the $j$th zero of the Airy function $\mathrm{Ai}$ (App.~\ref{app:fibre} gives the next order). These levels are the spectrum of two kinks of mass $1/(2h_x)$ at the bottom of their band $2J-2h_x\cos p$, bound by the linear potential of slope $\chi$, as obtained in the continuum in Ref.~\cite{mccoywu1978}. The weight of meson $\alpha$ in the string $\ket r$ is the square of its wave function at length $r$,
\begin{equation}\label{eq:lommel_w}
w^{(r)}_\alpha=|\psi_\alpha(r)|^2=-\frac{2}{x}\,\frac{J_{r-\nu_\alpha}(x)^2}{J_{1-\nu_\alpha}(x)\,\partial_\nu J_{-\nu}(x)\big|_{\nu=\nu_\alpha}},
\end{equation}
a closed form that \v{S}tampach and \v{S}\v{t}ov\'i\v{c}ek give for the Lommel polynomials alongside their Coulomb-wave family~\cite{stampach2014}. The resolvent of the shortest string is $\bra1(H_0-E)^{-1}\ket1=J_{1-\nu}(x)/[h\,J_{-\nu}(x)]$, and its orthonormal polynomials are Lommel polynomials in the order~\cite{maki1968}, $p_n(V_0+\chi\nu)=(-1)^nR_{n,1-\nu}(x)$ (App.~\ref{app:fibre}).\footnote{The Lommel polynomials obey $R_{-1,\nu}=0$, $R_{0,\nu}=1$ and $R_{m+1,\nu}(x)=\tfrac{2(m+\nu)}{x}R_{m,\nu}(x)-R_{m-1,\nu}(x)$, the three-term recursion of $J_{\nu+m}(x)$ in $m$, so that $R_{m,\nu}(x)$ is a polynomial of degree $m$ in the order $\nu$, the variable in which they are orthogonal here.} The weights~\eqref{eq:lommel_w} vanish exactly when $J_{r-\nu_\alpha}(x)=0$, a node of meson $\alpha$ at length $r$ that removes it from the length-$r$ string. Since a nonzero solution of the meson recursion cannot vanish at two consecutive lengths or at $n=1$, every meson is visible from the shortest string and from at least one of any two adjacent lengths. For generic $x$ the node condition $J_{r-\nu_\alpha}(x)=0$ is met only approximately, producing near-nodes, weights of order $10^{-3}$ in the examples of Sec.~\ref{sec:fullchain}, in place of exact zeros.

\subsection{\texorpdfstring{Long strings and the Stark--Bessel chain}{Long strings and the Stark--Bessel chain}}\label{sec:fibre_deep}

A long string does not feel the wall at $n=1$ for a long time. Its moments up to order $2r-1$, and hence its Lanczos coefficients $a_0,\dots,a_{r-1}$ and $b_1,\dots,b_{r-1}$, coincide with those of the two-sided chain on $\mathbb Z$, because a closed walk from length $r$ needs at least $2r$ steps to reach the missing length $0$ and return. The wall first enters through $b_r^2$, which on the half line is lower than on the two-sided chain by $h^{2r}/(b_1\cdots b_{r-1})^2$ (App.~\ref{app:fibre}). For linear tension the two-sided chain has the Wannier--Stark eigenstates of a particle hopping in a uniform field~\cite{wannier1960,fukuyama1973}, $(-1)^nJ_{n-r-m}(x)$, centred at $r+m$, with energies $V(r)+\chi m$. After the shift $E\to E-V(r)$, the measure of a long string is the \emph{Stark--Bessel measure}
\begin{equation}\label{eq:stark_bessel}
\mu_{\rm SB}=\sum_{m\in\mathbb Z}J_m(x)^2\,\delta_{\chi m},
\end{equation}
and the complexity $K_r(t)$ of $\ket r$ tends to the complexity $K_\infty(t)$ of $\mu_{\rm SB}$, uniformly on compact time windows and faster than any exponential in $r$ (App.~\ref{app:fibre}). The return amplitude of $\mu_{\rm SB}$ is the Bloch-oscillation amplitude $J_0(z(t))$ with $z(t)=(4h/\chi)\sin(\chi t/2)$, and the probability of length change $m$ is $J_m(z)^2$~\cite{hartmann2004}. The measure is symmetric, so all $a_n$ vanish, and its first four Lanczos coefficients are the rational functions of $h^2$ and $\chi^2$ in Table~\ref{tab:stark_bessel} (the exact expressions for $b_5^2$ and $b_6^2$ are listed in App.~\ref{app:fibre}). The coefficients show how the tension shapes the chain. The tension first enters through $b_2^2-h^2=\chi^2$, and the coefficients approach $(\sqrt2h,h,h,\dots)$ as $\chi\to0$ and dimerize as $h/\chi\to0$ (Sec.~\ref{sec:fibre_strong}).\footnote{The dimerization is a quantitative form of the staggering that spectral gaps impose on Lanczos coefficients~\cite{turchi1982recursion,camargo2023,avdoshkin2024qft}.} In this deconfined limit, $\chi\to0$ at fixed $t$, a long string becomes a deep site of the free chain, whose Krylov chain is the free chain folded about that site, with a first hop that can go either way~\cite{cm2026christoffel}. The spectral measure of the string tends to the arcsine law on $[-2h,2h]$, and the Krylov sites hold the symmetric combinations of the lengths $r\pm n$, so that the Krylov complexity equals the mean change of length and grows with the slope $4h/\pi=|e|/\pi$ of Sec.~\ref{sec:general_theorem}. The shortest string, the end of the free half-line walk, has the semicircle law and the slope $16h/(3\pi)$. The limits $\chi\to0$ and $t\to\infty$ do not commute, since at every $\chi>0$ the complexity of a long string returns to zero after each Bloch period.

\begin{table}[t]
\caption{First four Lanczos coefficients of the Stark--Bessel measure $\mu_{\rm SB}$ of a long zero-momentum string, Eq.~\eqref{eq:stark_bessel}, for which all $a_n$ vanish. The coefficients $b_n^2$ are ratios of Hankel determinants of the moments obtained by exact symbolic Lanczos ($b_5^2$ and $b_6^2$ are given in App.~\ref{app:fibre}).}
\label{tab:stark_bessel}
\begin{ruledtabular}
\begin{tabular}{cl}
$n$ & $b_n^2$\\\hline
1 & $2h^2$\\
2 & $\chi^2+h^2$\\
3 & $h^2(h^2+9\chi^2)/(h^2+\chi^2)$\\
4 & $(h^6+41h^4\chi^2+12h^2\chi^4+36\chi^6)/[(h^2+\chi^2)(h^2+9\chi^2)]$\\
\end{tabular}
\end{ruledtabular}
\end{table}

\subsection{Bounded complexity and the tension}\label{sec:fibre_short}

A single fibre has a pure-point spectral measure of isolated meson levels, spaced by more than $\chi$ and each lying within $2h$ of the energy $V(\alpha+1)$ of the length state $\ket{\alpha+1}$. Because a confined string overlaps appreciably only the meson levels within a Wannier--Stark spread, about $x$ levels, of its own energy $V(r)$, whatever its distance to the hard wall at $n=1$, its Krylov complexity stays bounded uniformly in both time and string length. To prove this, we bound the minimum in Eq.~\eqref{eq:depth_projection} by interpolating the plane wave $\ee^{-\ii Et}$ at $\ell+1$ consecutive meson levels centred on the level $\alpha=r-1$, which lies within $2h$ below $V(r)$ (App.~\ref{app:fibre}). The interpolated values have unit modulus, so the error at another level is bounded independently of time and grows at most exponentially with the number of levels separating it from $V(r)$, whereas the string's weights on those levels fall faster than any exponential because each hop changes the length by one and costs the tension $\chi$. Summing over $\ell$ gives
\begin{equation}\label{eq:fibre_bound}
\sup_tK_r(t)\le C(x)\qquad\text{for every }r\ge1,
\end{equation}
with $C(x)=\Order(x^2)$ as $x\to0$, depending on the fields only through $x$. Interpolating at the lowest levels instead would make the bound grow exponentially with $r$, since the wall would then act as the reference.

Evaluated numerically at $x=\tfrac12$, $1$ and $2$ for all $r\le48$, the interpolation bound~\eqref{eq:C_bounded} of App.~\ref{app:fibre} exceeds the actual maxima of long strings by at most a factor $2.4$, whereas the closed form of the bound, which proves the uniformity in $r$ for every $x$, is far from sharp. Over twenty Bloch periods,\footnote{Near the wall the beats of $K_r$ are slower. At $x=2$, $r=5$ the maximum over $400$ Bloch periods, $6.27$, lies $11\%$ above the maximum over twenty periods and still below the long-string maximum $7.91$, which a longer interval does not change.} the maximum of $K_r$ rises with $r$ until it reaches the long-string value once the string lies a few Wannier--Stark spreads from the wall ($r\ge5$, $8$ and $14$ for $x=\tfrac12$, $1$ and $2$). The complexity oscillates almost periodically with the meson frequencies, and in the limit of long strings, whose levels are equally spaced, it is exactly periodic with the Bloch period $T_B=2\pi/\chi$.

The tension shows up first at short times. The short-time identity~\eqref{eq:first_shell} applies to the string length as a graph distance, with $\Dg=\Dstr$. For $r\ge2$ the first shell of $\ket r$ consists of $\ket{r\pm1}$, each reached with amplitude $h$, so $b_1^2=2h^2$ and the variance of the two first-shell energies is $\tfrac14[V(r+1)-V(r-1)]^2$. Hence
\begin{equation}\label{eq:tension_k0}
K(t)-\Dstr(t)=\frac{h^2}{8}\big[V(r+1)-V(r-1)\big]^2t^4+\Order(t^6),
\end{equation}
so the local tension $[V(r+1)-V(r-1)]/2$, equal to $\chi$ for the linear potential, appears squared in the first correction. In the meson chain the only direction of the first ball missed by the Krylov space is the antisymmetric mode $A_r=(\ket{r+1}-\ket{r-1})/\sqrt2$, which we call the \emph{tension mode}, since the tension populates it first by splitting the energies of $\ket{r\pm1}$. Equation~\eqref{eq:gap_identity} gives the bound $K-\Dstr\ge|\braket{A_r}{\psi(t)}|^2$ at all times. A constant potential produces no $t^4$ term, so the tension is the leading source of the Krylov excess over the string-length displacement.

\begin{figure*}[t]
\centering
\includegraphics[width=\textwidth]{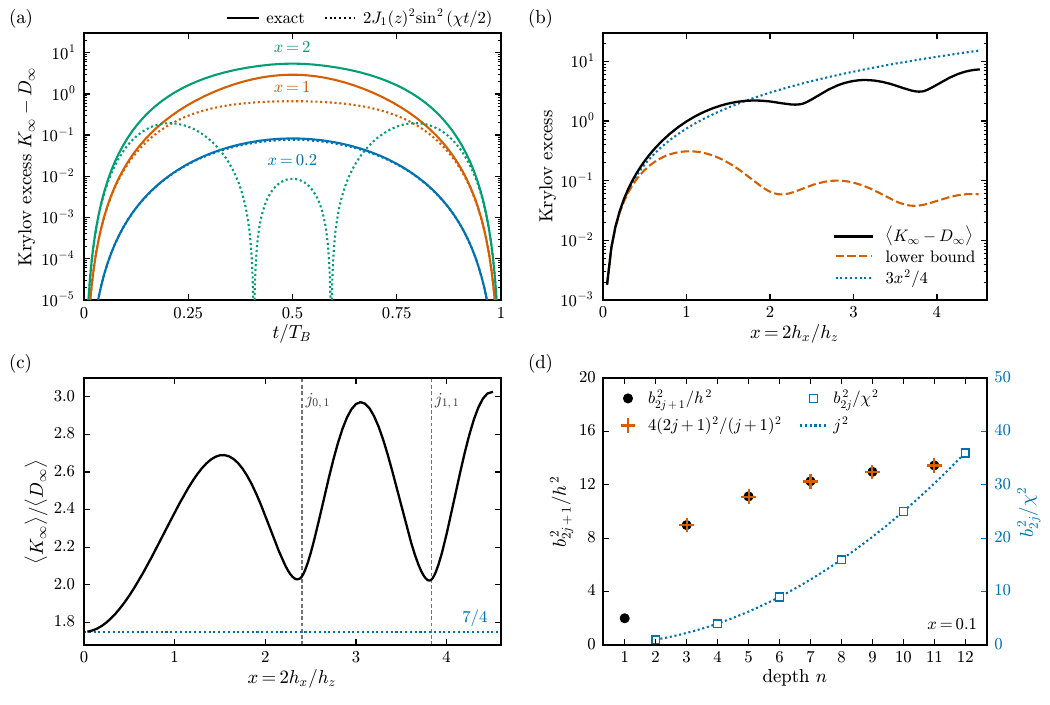}
\caption{Long zero-momentum strings (Stark--Bessel chain, $x=2h/\chi=2h_x/h_z$). (a) Exact Krylov excess $K_\infty-D_\infty$ (solid) and the first-shell bound~\eqref{eq:persistent} (dotted) over one Bloch period for $x=0.2,1,2$, spanning strong to intermediate confinement. (b) Bloch-averaged Krylov excess $\langle K_\infty-D_\infty\rangle$, the first-shell lower bound~\eqref{eq:Gx} and its strong-confinement limit $3x^2/4$. (c) Ratio $\langle K_\infty\rangle/\langle D_\infty\rangle$ of Bloch averages against $x$. The ratio tends to $7/4$ at strong confinement and dips at $x=2.354$ and $3.810$, just below the Bessel zeros $j_{0,1}\simeq2.405$ and $j_{1,1}\simeq3.832$ (dashed lines), where the $m=0$ and $m=\pm1$ Wannier--Stark modes drop out of $\langle K_\infty\rangle$. (d) The dimerized chain at $x=0.1$, showing odd coefficients $b_{2j+1}^2/h^2$ (dots) against Eq.~\eqref{eq:strong_odd} (crosses, $j\ge1$) and even coefficients $b_{2j}^2/\chi^2$ against $j^2$.}
\label{fig:deep}
\end{figure*}

For long strings the tension keeps the Krylov complexity above the displacement at all times. On the full line, with $D_\infty$ the string-length displacement of a long string and $\psi_{\pm1}$ its amplitudes of length change $\pm1$, the tension-mode bound gives $K_\infty-D_\infty\ge\tfrac12|\psi_{+1}-\psi_{-1}|^2$, and the Bloch solution has $\psi_{-1}/\psi_{+1}=\ee^{\ii\chi t}$, so
\begin{equation}\label{eq:persistent}
K_\infty(t)-D_\infty(t)\ge2J_1\big(z(t)\big)^2\sin^2\frac{\chi t}{2},
\end{equation}
so that the Krylov excess averaged over a Bloch period, $\langle K_\infty-D_\infty\rangle$, is at least
\begin{equation}\label{eq:Gx}
\begin{split}
&\frac{2}{\pi}\int_0^\pi J_1(2x\sin\theta)^2\sin^2\theta\,\dd\theta\\
&\qquad=\frac{3x^2}{4}-\frac{5x^4}{8}+\frac{175x^6}{768}-\cdots>0 .
\end{split}
\end{equation}
The tension rotates the relative phase of the two directions of string-length change, and a symmetric Krylov basis cannot follow that rotation. The bound is sharp at strong confinement, where the averaged Krylov excess is $3x^2/4$ to leading order. At weak confinement the string spreads over many Krylov sites beyond the first ball, and the Krylov excess far exceeds the bound. At $x=4$ the excess is $4.08$ against the bound $0.046$ [Fig.~\ref{fig:deep}(b)], while over each Bloch period the bound tracks the shape of the exact excess for $x<j_{1,1}/2\simeq1.92$ [Fig.~\ref{fig:deep}(a), $x=0.2$ and $1$], with $j_{1,1}\simeq3.832$ the first zero of $J_1$. For larger $x$ the bound vanishes at least twice per period, where $z(t)$ passes a zero of $J_1$, while the exact excess stays finite, as at $x=2$. A bound that stays of order one at weak confinement follows from every shell. In shell $\ell$ of the long string the antisymmetric combination $(\ket{r+\ell}-\ket{r-\ell})/\sqrt2$ lies in the ball of radius $\ell$ and is orthogonal to the Krylov space of degree $\ell$, because the $\ell$th power of the Hamiltonian reaches $r\pm\ell$ with equal amplitudes. Applying Eq.~\eqref{eq:gap_identity} to one such direction in each ball gives
\begin{equation}\label{eq:allshell}
K_\infty-D_\infty\ \ge\ 2\sum_{\ell\ge1}J_\ell(z)^2\sin^2\frac{\ell\chi t}{2}=\frac{1-J_0\big(4x\sin^2\frac{\chi t}{2}\big)}{2},
\end{equation}
by Neumann's addition theorem, and Eq.~\eqref{eq:persistent} is its term $\ell=1$. The Bloch average of this bound is $0.4197$ at $x=4$, nine times the first-shell value, and tends to $\tfrac12$ at weak confinement. The excess itself, near $4$ at $x=4$, is larger still, because the Krylov space misses many more directions of each ball than one.

Between strong and weak confinement the ratio $\langle K_\infty\rangle/\langle D_\infty\rangle$ of Bloch averages dips at $x=2.354$ and $3.810$, just below the first zeros $j_{0,1}\simeq2.405$ and $j_{1,1}\simeq3.832$ of $J_0$ and $J_1$ [Fig.~\ref{fig:deep}(c)], where the long string loses its overlap with its own Wannier--Stark state or with those at $r\pm1$. Because the levels of a long string are equally spaced by $\chi$, averaging over a Bloch period removes every cross term between eigenmodes, so $\langle K_\infty\rangle=\sum_mJ_m(x)^2\langle n\rangle_m$, with $\langle n\rangle_m$ the mean depth of the Wannier--Stark eigenmode $m$ of the Krylov chain (App.~\ref{app:strong}). The contribution $J_0(x)^2\langle n\rangle_0$ of the $m=0$ mode vanishes at $j_{0,1}$, since $J_0(x)^2$ vanishes faster than the mean depth $\langle n\rangle_0$ grows, the mode moving deeper into the chain as its weight $w$ on the initial site vanishes (Sec.~\ref{sec:fibre_strong}), but only to depths of order $\ln(1/w)/\ln\ln(1/w)$ (App.~\ref{app:strong}), and the contribution $2J_1(x)^2\langle n\rangle_1$ of the pair $m=\pm1$ vanishes at $j_{1,1}$. These collapses, together with the neighbouring modes, make $\langle K_\infty\rangle$ itself dip while $\langle D_\infty\rangle$ grows monotonically. The dip itself is set by how all modes redistribute near these zeros, not by the collapsing mode alone. A bounded single-fibre complexity is therefore not monotone in the confinement parameter, since $\langle K_\infty\rangle$ itself has minima near $x\simeq2.21$ and $3.77$, and its size does not order the strength of confinement.

\subsection{Strong confinement}\label{sec:fibre_strong}

When $\eps=h^2/\chi^2=x^2/4\ll1$ the weights $J_m(x)^2\simeq\eps^{|m|}/(|m|!)^2$ are strongly hierarchical, and the Krylov chain dimerizes. The even bonds couple the symmetric and antisymmetric combinations of the string lengths $r\pm j$, which the tension splits by $2j\chi$, so $b_{2j}\simeq j\chi$. The odd bonds hop from one pair of lengths to the next and stay of order $h$ [Fig.~\ref{fig:deep}(d)]. Heine's formula turns this picture into numbers. The formula writes each orthogonal polynomial as an average of the polynomials that vanish on $n$ atoms of the measure, weighted by the measure those atoms carry and by their spread. For hierarchical weights the polynomial of degree $n$ vanishes at leading order on the $n$ heaviest atoms, while the first correction trades the lightest of them for the next one (App.~\ref{app:strong}). With $b_1^2=2h^2$ and $b_2^2=\chi^2+h^2$ exact, this expansion gives
\begin{align}
b_{2j}^2&=j^2\chi^2-\frac{4h^2(2j^2-1)}{(j+1)^2}+\Order\Big(\frac{h^4}{\chi^2}\Big)\quad(j\ge2),\label{eq:strong_even}\\
b_{2j+1}^2&=\frac{4h^2(2j+1)^2}{(j+1)^2}+\Order\Big(\frac{h^4}{\chi^2}\Big)\quad(j\ge1).\label{eq:strong_odd}
\end{align}
Strong bonds $b_{2j}\simeq j\chi$ thus alternate with weak bonds. These expansions take $h/\chi\to0$ at fixed $j$, and the leading weak-bond value tends to $4h$ as $j$ increases. The chain is strongly Krylov-localized, its amplitudes staying within the first few sites~\cite{rabinovici2022loc}. The Krylov sites beyond the second add at most $\sum_{\ell\ge2}(1-\Phi_\ell)\le64\eps^2+\Order(\eps^3)$ to $K_\infty$, uniformly in time, a bound the exact chain nearly attains ($63.6\eps^2$ at $x=0.1$). This bound gives
\begin{equation}\label{eq:strong_dyn}
\begin{aligned}
K_\infty&=8\eps\sin^2\frac{\chi t}{2}\Big(1+\sin^2\frac{\chi t}{2}\Big)+\Order(\eps^2),\\
D_\infty&=8\eps\sin^2\frac{\chi t}{2}+\Order(\eps^2).
\end{aligned}
\end{equation}
The ratio of Bloch averages therefore tends to $7/4$, and $\langle K_\infty-D_\infty\rangle=3\eps=3x^2/4$ saturates Eq.~\eqref{eq:Gx} at leading order.

The Krylov vectors explain the ratio. The vectors $\ket{K_{2j-1}}$ and $\ket{K_{2j}}$ both lie in the shell of string-length change $|m|=j$, as the two orthogonal combinations of the lengths $r+j$ and $r-j$, so the Krylov depth advances by two for each unit of length change and $K_\infty=2D_\infty-P_{\rm odd}+\Order(\eps^2)$ with $P_{\rm odd}$ the weight on odd Krylov sites, whereas without tension the Krylov depth equals the length change and $K=\Dstr$. The bookkeeping is exact. With $P_{\le j}$ the probability of $|n-r|\le j$, every single-fibre string obeys
\begin{equation}\label{eq:E_doubling}
K+P_{\rm odd}-2\Dstr=2\sum_{j\ge1}\big(P_{\le j}-\Phi_{2j}\big)
\end{equation}
at all times (App.~\ref{app:strong}). Each term compares the weight $\Phi_{2j}$ of the Krylov ball of radius $2j$, the first $2j+1$ Krylov sites, with the weight $P_{\le j}$ of the physical ball of radius $j$. The two balls hold the same weight when the chain visits every shell twice, which we call \emph{level doubling}, so the right side measures how far the chain departs from level doubling, and for a long string at strong confinement the right side is $16\eps^2\sin^4(\chi t/2)[4\sin^2(\chi t/2)-1]+\Order(\eps^3)$, from the shell $j=1$ alone.

\paragraph*{The string as a Krylov edge mode.} The Stark--Bessel measure is symmetric, so all on-site energies $a_n$ vanish and the chain has the chiral structure of the Su--Schrieffer--Heeger model~\cite{su1979solitons,asboth2016topological}, with weak odd bonds alternating with strong even ones, as do the Krylov chains of almost strong zero modes and boundary operators in spin chains~\cite{yates2020lifetime,yates2020dynamics,menzler2026}. The zero-energy eigenvector of the chain is the string's own Wannier--Stark state, and the recursion at $E=0$ fixes the amplitudes of this state on the Krylov sites. The amplitudes vanish on odd sites and obey $u_{2j}=-(b_{2j-1}/b_{2j})\,u_{2j-2}$ on even ones. Normalizing this vector expresses the weight $J_0(x)^2$ of the string on its own Wannier--Stark state directly through the Lanczos coefficients,
\begin{equation}\label{eq:edge_mode}
J_0(x)^{-2}=\sum_{j\ge0}\prod_{l=1}^{j}\frac{b_{2l-1}^2}{b_{2l}^2}
\end{equation}
(App.~\ref{app:strong}). Equation~\eqref{eq:edge_mode} is the atom-weight identity through orthogonal polynomials, $\sum_np_n(0)^2=1/\mu(\{0\})$~\cite{simon2008cd}, evaluated on the chiral zero-energy solution, so a normalizable zero mode exists whenever $J_0(x)\ne0$.

At strong confinement the ratios are small, $b_1^2/b_2^2=2\eps/(1+\eps)$ and $b_{2j-1}^2/b_{2j}^2\simeq4(2j-1)^2\eps/j^4$ for $j\ge2$, so the mode is bound to the edge of the Krylov chain within a few sites. In the eigenmode decomposition of Sec.~\ref{sec:fibre_short}, it accounts for $4\eps$ of the Bloch-averaged complexity $\langle K_\infty\rangle=7\eps$ in the strong-confinement limit, while the modes at $E=\pm\chi$, which sit half on Krylov site $n=1$ and half on site $n=2$, account for the remaining $3\eps$. As $x$ grows the first ratios exceed one, and the mode moves away from the edge to the depth where the ratios cross one and the dimerization reverses, just as a soliton of the Su--Schrieffer--Heeger chain sits where its dimerization changes sign. As $x$ approaches the first zero $j_{0,1}$ of $J_0$, the mode loses its weight on every fixed set of initial Krylov sites. The loss of weight follows from $u_n=J_0(x)p_n(0)$ up to overall phase, since each fixed polynomial is finite at the zero. The mode peaks at Krylov site $12$ for $x=2$ and at site $24$ for $x=2.39$, and beyond $j_{0,1}$ it returns to site $2$ at $x=4$. The excursion recurs near every zero of $J_0$ for the same reason, and it varies smoothly with $x$, because the Lanczos coefficients are rational functions of the moments and $K_\infty$ is continuous in $x$ by the uniform tail bound of App.~\ref{app:strong}.\footnote{Unlike the edge state of the Su--Schrieffer--Heeger chain, this mode is not topologically protected. Every eigenmode of a pure-point Krylov chain is normalizable, and what singles out the zero mode is chiral symmetry together with its weight.} The long localized string of Sec.~\ref{sec:bands_deep} obeys the identity~\eqref{eq:edge_mode} with $J_0(x)^2$ replaced by the weight $c_0$ of its central atom.

\section{Meson bands of localized strings}\label{sec:bands}

The localized string averages the fibres of Sec.~\ref{sec:fibre} over momentum, Eq.~\eqref{eq:fibre}. Its spectral measure therefore lives on meson bands, and the exact fibre structure determines the bands, their densities and which nodes of the fibres survive. The band structure gives both the direct spectroscopic fingerprints of a localized string, including the spin-flip structure factor, Van Hove exponents and exact density zeros, and the band-edge inputs that Proposition~\ref{prop:velocity} requires. The proofs are collected in App.~\ref{app:bands}.

\paragraph*{Band structure.}\label{sec:bands_structure}

Meson $\alpha$ at momentum $k$ has energy $E_\alpha(k)=V_0+\chi\nu_\alpha(x_k)$~\cite{fogedby1978,rutkevich2008}. The orders $\nu_\alpha(x)$ obey the boundary virial identity
\begin{equation}\label{eq:virial}
\frac{\dd\nu_\alpha}{\dd x}=-\frac{x}{2}\,w^{(1)}_\alpha(x)<0,
\end{equation}
which follows from $[H_k,S-S^\dagger]=\chi(S+S^\dagger)+2h_k\ket1\!\bra1$, with $S$ the shift $\ket n\to\ket{n+1}$. The commutator expectation vanishes in a meson, so by the Hellmann--Feynman theorem the response of the meson energy to the hopping, $\langle S+S^\dagger\rangle$, is fixed by the meson's weight at the wall.\footnote{The identity $\langle[H_k,S-S^\dagger]\rangle=0$ is the lattice counterpart of the hard-wall relation $\int V'|\psi|^2=(\hbar^2/2m)|\psi'(0)|^2$, which balances the mean force of the potential against the pressure on the wall. The hopping $h_k$ plays the role of $\hbar^2/2m$ and the wall weight $w^{(1)}_\alpha$ that of $|\psi'(0)|^2$.} The bands are therefore monotone in $|k|$. Band $\alpha$ runs from the zero-momentum meson $V_0+\chi\nu_\alpha(x)$ at $k=0$ to the energy $V(\alpha+1)$ of the length state $\ket{\alpha+1}$ at $k=\pm\pi$, where the hopping vanishes, and its group velocity is
\begin{equation}\label{eq:group_velocity}
\frac{\partial E_\alpha}{\partial k}=\frac{h_x^2}{h_z}\,\sin k\;w^{(1)}_\alpha(x_k),
\end{equation}
bounded by $h_x^2/h_z$ and vanishing only at the band edges. Since $|\langle S+S^\dagger\rangle|\le2$, the Hellmann--Feynman theorem also gives $|\partial E_\alpha/\partial k|\le2h_x|\sin(k/2)|$, the sharper bound for $x>4$ and the one that survives the limit $h_z\to0$.

Near $k=\pi$ every band is extremely flat, $E_\alpha\simeq V(\alpha+1)-\chi[x(\pi-k)/4]^{2\alpha+2}/[\alpha!(\alpha+1)!]$, and the width of band $\alpha$ falls factorially with $\alpha$ (below), so long strings are almost immobile~\cite{lerose2020}. Cauchy interlacing with the chain restricted to $n\ge2$, which is the same chain shifted by $\chi$, gives $E_{\alpha+1}(k)-E_\alpha(k)>\chi$ for $|k|<\pi$, with equality at $k=\pm\pi$, where the hopping vanishes. Because $\nu_\beta(y)$, the order at the fibre parameter $y=x_k$, decreases strictly from $\beta+1$ as $y$ grows and solves $J_{-\nu}(y)=0$, integer crossings obey the single identity
\begin{equation}\label{eq:cross_main}
\nu_\beta(y)=n\iff y=j_{n,\beta+1-n}\qquad(0\le n\le\beta),
\end{equation}
with $j_{n,s}$ the $s$-th positive zero of $J_n$ (App.~\ref{app:bands}). Two bands $\alpha<\beta$ therefore overlap exactly when the bottom of band $\beta$ falls below the top of band $\alpha$, at $(E-V_0)/\chi=\alpha+1$, which happens when $x>j_{\alpha+1,\beta-\alpha}$. For $x<j_{1,1}\simeq3.832$ all bands are separated by gaps.

\paragraph*{Local density of states and its zeros.}\label{sec:bands_ldos}\label{sec:bands_rules}

\begin{figure}[t]
\centering
\includegraphics[width=\columnwidth]{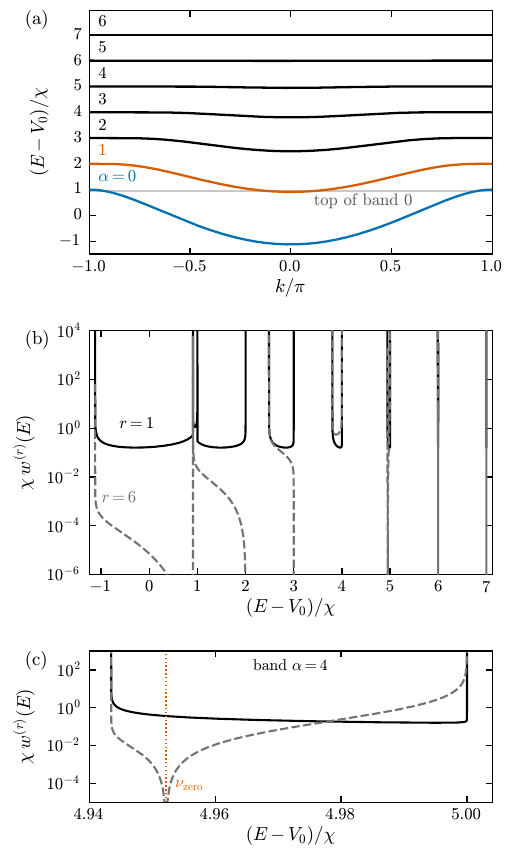}
\caption{Meson bands of a localized string at $x=2h_x/h_z=4$. (a) Band energies $E_\alpha(k)=V_0+\chi\nu_\alpha(x_k)$ against centre-of-mass momentum for $\alpha\le6$. Bands $0$ and $1$ overlap since $x>j_{1,1}$ (the first zero of $J_1$), between $(E-V_0)/\chi=0.909$ and $1$ (thin shaded strip). (b) Densities $\chi w^{(r)}$ of Eq.~\eqref{eq:ldos} on these bands for $r=1$ (solid) and $r=6$ (dashed), carrying $99.995\%$ and $75\%$ of the respective weights, with inverse square-root singularities at band bottoms and the string-dependent exponents~\eqref{eq:vanhove} at band tops. (c) Band $\alpha=4$ enlarged, resolving the interior zero of $w^{(6)}$ at $\nu_{\rm zero}\simeq4.9522$ (dotted line) between the two band-edge divergences. The density $w^{(6)}$ has analogous zeros inside bands $5$ and $6$, at $\nu\simeq5.99994$ and $6.99920$, just below the band tops $6$ and $7$.}
\label{fig:bands}
\end{figure}

Changing variables from $k$ to $y=x_k$ in Eq.~\eqref{eq:fibre} and using Eq.~\eqref{eq:virial} gives the density of the localized string's spectral measure in closed form,
\begin{equation}\label{eq:ldos}
\begin{split}
w^{(r)}(V_0+\chi\nu)&=\frac{4}{\pi\chi}\sum_{\substack{0<y<x\\ J_{-\nu}(y)=0}}\frac{1}{y\sqrt{x^2-y^2}}\\
&\qquad\qquad\times\left[\frac{J_{r-\nu}(y)}{J_{1-\nu}(y)}\right]^2,
\end{split}
\end{equation}
with one term from each band that covers the energy $V_0+\chi\nu$. The bracket is a Lommel polynomial in the order, and for $r=1$ it equals one, since the fibre weight $w^{(1)}_\alpha(y)$ cancels the wall weight of Eq.~\eqref{eq:group_velocity}, leaving a pure kinematic sum. The measure is purely absolutely continuous, and its singularities sit only at band edges. The contribution of each band to the density diverges at its bottom as $(E-E_\alpha(0))^{-1/2}$, a one-dimensional Van Hove singularity, unless the string has a node in that meson at $k=0$, where at a generic, simple node, defined in App.~\ref{app:bands}, it vanishes instead as $(E-E_\alpha(0))^{3/2}$ (and faster at any higher-order node). At the top the contribution behaves as $(V(\alpha+1)-E)^{\gamma}$ with
\begin{equation}\label{eq:vanhove}
\gamma=\frac{2m-2\alpha-1}{2\alpha+2},\qquad m=|r-\alpha-1|,
\end{equation}
and the contribution diverges when $m\le\alpha$. The exponent depends on the string, through $m$. The band top lies where the hopping vanishes, $y=x_k\to0$, and the meson tends to the length state $\ket{\alpha+1}$, so its weight on the prepared length $r$ scales as $y^{2m}$. This weight competes with the density of states of the band, which diverges as $y^{-(2\alpha+1)}$, while the distance in energy from the band top scales as $y^{2\alpha+2}$, and the three powers combine to the exponent of Eq.~\eqref{eq:vanhove}. For the string's own band, $\alpha=r-1$, $\gamma=-(2r-1)/(2r)$. Figure~\ref{fig:bands} shows the bands and densities for $x=4$. For $r=1$ the density~\eqref{eq:ldos} is, within the two-kink model, the local spin-flip structure factor of the polarized state, the momentum integral of the dynamical structure factor whose zero-momentum part terahertz spectroscopy resolves~\cite{morris2014hierarchy}. The band tops of this density carry the exponents $\gamma=-1/(2\alpha+2)$, weak divergences at the energies $V(\alpha+1)$ of the length states $\ket{\alpha+1}$ on bands that narrow super-exponentially with $\alpha$, so that only the lowest few are within spectroscopic reach.

Averaging over momentum removes most, though not all, of the zero-momentum nodes. Every band carries positive weight, $W_\alpha(r)=\int\frac{\dd k}{2\pi}w^{(r)}_\alpha(x_k)>0$, since a fibre weight vanishes only at isolated momenta. For $x<j_{0,1}\simeq2.405$, that is $h_x/h_z<j_{0,1}/2\simeq1.202$, no fibre with nonzero hopping has a node. A node requires $J_{-\nu}(y)=J_{r-\nu}(y)=0$, so that $\nu-r$ is also a meson order, and by Eq.~\eqref{eq:cross_main} every order for $y<j_{0,1}$ lies in $(\alpha,\alpha+1)$ with spacings larger than one, so their differences are never integers. In this regime no zero-momentum string is blind to any meson and no band density has an interior zero. Above $j_{0,1}$ the lowest order turns negative and two orders at the same momentum can differ by an integer. Each coincidence $\nu_\beta(y)-\nu_\alpha(y)=r$ removes the contribution of band $\beta$ at that energy, an exact zero of $w^{(r)}$ wherever no other band covers this energy. At $x=4$ the density of the string with $r=6$ has three such zeros, inside bands $4$, $5$ and $6$ [Fig.~\ref{fig:bands}(c)].

One family follows directly from Eq.~\eqref{eq:cross_main}. At $y=j_{n,s}$ the meson $n-1+s$ has $\nu=n$, and its wave function is the full-line Wannier--Stark state centred at $n$, which vanishes at the wall and, by reflection, at $2n$. As a consequence, for every $x$,
\begin{equation}\label{eq:node_2n}
w^{(2n)}\big(V(n)\big)=0,
\end{equation}
an exact selection rule, meaning that the density of a string of length $2n$ vanishes at the energy of a string of length $n$, because every band covering $V(n)$ has its node there (including as a simple bottom-edge node when $x=j_{n,s}$, App.~\ref{app:bands}) and band $n-1$ ends there with the positive exponent $1/(2n)$. Away from these zeros the near-nodes of the fibre wash out. At $x=4$, zero-momentum weights between $6\times10^{-4}$ and $7\times10^{-3}$ become band weights between $0.12$ and $0.22$. At fixed $x,r$, the logarithm of the band weight is $-2m\ln m+\Order(m)$ as $m=|\alpha+1-r|\to\infty$. The factorial envelope of the meson wave function at the string length controls this tail (App.~\ref{app:bands}).

\paragraph*{Long strings and short times.}\label{sec:bands_deep}

A long localized string consists of two kinks that do not meet, each performing its own Bloch oscillation with the Wannier--Stark parameter $h_x/h_z=x/2$. A single kink hops with amplitude $h_x$, half the hopping $h=2h_x$ of the string length at zero momentum. Because the kinks of a long string barely feel the hard wall at $n=1$, the width of band $\alpha=r-1$ shrinks super-exponentially, as $\chi(x/2)^{2r}/[(r-1)!\,r!]$ for $r\gg x^2$, collapsing the absolutely continuous band measure onto $k$-independent Wannier--Stark atoms. The string-length distribution is the convolution of the two single-kink displacement distributions, and as $r$ grows the measure of a localized string tends to $\sum_mc_m\delta_{\chi m}$ for the energy measured from $V(r)$, with
\begin{equation}\label{eq:cm}
c_m=\sum_{j\in\mathbb Z}J_j(x/2)^2J_{m-j}(x/2)^2=\int\frac{\dd k}{2\pi}J_m(x_k)^2,
\end{equation}
the second form being the momentum average~\eqref{eq:fibre} of the fibre measures~\eqref{eq:stark_bessel}. The two agree by Neumann's formulas for squares of Bessel functions~\cite{watson1944}. The return amplitude is the product of the two single-kink amplitudes, $\ee^{-\ii V(r)t}J_0(z/2)^2$. Every $c_m$ is strictly positive for $x>0$, so the long localized string never loses a Wannier--Stark state. In line with the eigenmode mechanism of Sec.~\ref{sec:fibre_short}, no mode drops out of $\langle K\rangle=\sum_m c_m\langle n\rangle_m$, and numerically the ratio $\langle K\rangle/\langle\Dg\rangle$ has no dips and stays monotone in $x$ across $1.6\le x\le4.4$, the range containing both zero-momentum minima. The Krylov chain starts as $b_1^2=4h_x^2$, $b_2^2=\chi^2+5h_x^2$, $b_3^2=h_x^2(27\chi^2+19h_x^2)/(\chi^2+5h_x^2)$ (App.~\ref{app:bands}), and at strong confinement its odd coefficients are $b_{2j+1}^2=8h_x^2(2j+1)^3/(j+1)^3+\Order(h_x^4/\chi^2)$ for $j\ge1$.\footnote{At $\chi=0$ the first three coefficients become $4h_x^2$, $5h_x^2$ and $19h_x^2/5$, those of a site of the square lattice, since two free kinks hop independently and the moments of the string count closed walks, $\binom{2n}{n}^2h_x^{2n}$. As for one fibre, this limit holds at fixed $t$, since at every $\chi>0$ the Bloch oscillation of the kinks ends their free motion.}

The structural results of Sec.~\ref{sec:fibre} survive the momentum average in modified form. With $\eps=h^2/\chi^2=x^2/4$ and the graph distance $\Dg$ counting kink moves, $K=4\eps\sin^2(\chi t/2)[1+\sin^2(\chi t/2)]+\Order(\eps^2)$ and $\Dg=4\eps\sin^2(\chi t/2)+\Order(\eps^2)$, half the zero-momentum values, so the ratio of Bloch averages again tends to $7/4$. The first ball of the localized string has four directions, one for each kink moving either way. Of the three that lie outside the Krylov space, reflection symmetry keeps two empty. The third, the tension mode, a coherent difference of the outward and inward single-kink combinations, is populated. The weight of this mode gives $K-\Dg\ge4J_0(z/2)^2J_1(z/2)^2\sin^2(\chi t/2)$. The short-time identity~\eqref{eq:first_shell} applies with $b_1^2=4h_x^2$ and four equally weighted first-shell energies $V(r\pm1)$, so for $r\ge2$
\begin{equation}\label{eq:tension_loc}
K(t)-\Dg(t)=\frac{h_x^2}{4}\big[V(r+1)-V(r-1)\big]^2t^4+\Order(t^6),
\end{equation}
half the zero-momentum coefficient~\eqref{eq:tension_k0}, which reads $(h_x^2/2)[V(r+1)-V(r-1)]^2t^4$ in terms of $h_x=h/2$. The shortest string is special. Both moves of its first shell lengthen it, the first-shell energies coincide, and the $t^4$ term vanishes. Its Krylov excess starts as $K-\Dg=\tfrac{1}{24}h_x^4[V(3)-V(1)]^2t^6+\Order(t^8)$, from the second shell, which mixes the translated string at energy $V(1)$ with strings of length $3$.

\section{Krylov dynamics of localized strings}\label{sec:dynamics}

With the closed-form meson bands of Sec.~\ref{sec:bands}, we now follow localized strings in time within the two-kink model. We first separate Bloch-localized from mobile strings by their physical displacements, then test Proposition~\ref{prop:velocity} on band-filtered truncations across over a hundred orders of magnitude in band width, derive the growth on the full meson ladder (Sec.~\ref{sec:dyn_ladder}), and finally ask what an actual Krylov measurement reveals.

\subsection{Bloch-localized and mobile strings}\label{sec:dyn_regimes}

In the two-kink model every quantity depends on the fields only through $x=2h_x/h_z$ once time is measured in Bloch periods $T_B=2\pi/\chi$, because the constant $V_0$ drops out of $K$ and of the displacements. The numbers below set $h_z=0.05$ ($\chi=0.1$, $T_B=20\pi\simeq62.83$) on a $30$-point grid spanning strong to weak confinement and both sides of the mobility crossover, $r\in\{1,2,4,6,10,16\}$ and $x\in\{\tfrac12,1,2,4,8\}$, with $(x=4,r=6)$ as the reference mobile case. The length $r=6=2x-2$ of the reference case is the longest mobile length on the grid at $x=4$ (strings with $r\le2x-2$ are mobile on this grid, as shown below, a threshold resolved only to the spacing of the grid), its bands overlap ($x>j_{1,1}$), and with $h_x=0.1$ it is point A of the full-chain runs in Sec.~\ref{sec:fullchain}. We compute the Lanczos coefficients in multiprecision arithmetic, to depth $400$ on the whole grid and $1200$ for six mobile strings, and the computed window of a string is the time interval over which the end of its truncated chain carries negligible probability (App.~\ref{app:methods}).

The displacements sort strings into the two regimes anticipated in Ref.~\cite{lerose2020}. For a single spin flipped on the exact ground state of the confining chain, escaping fronts of propagating mesons accompany the localized oscillation~\cite{krasznai2024}, the full-chain counterpart of the ballistic centre-of-mass motion of a localized string with $r=1$. The meson wave function $J_{n-\nu}(x_k)$ decays once $|n-\nu|$ exceeds $x_k$, so a band whose index exceeds about $x$ does not feel the wall at $n=1$ and is nearly flat (Sec.~\ref{sec:bands_structure}). A string of length $r$ overlaps the bands within about $x$ of its own band $\alpha=r-1$, the spread of a Wannier--Stark state. The lowest band that such a string overlaps, $\alpha\simeq r-1-x$, reaches the dispersive bands $\alpha\lesssim x$ only for $r\lesssim2x+1$, so on the sampled grid strings with $r\gtrsim2x$ place most of their weight on nearly flat bands. We call this finite-window regime \emph{Bloch localization}, a localization in real space. At the points with $r\ge2x+3$ the return probability at $40T_B$ is within $5\times10^{-5}$ of unity. The Krylov complexity also shows near revivals over the computed window at $x=4$, $r=16$. The repetition is not exact. The localized measure is absolutely continuous, so the weight on any finite part of the Krylov chain eventually decays and $K(t)\to\infty$ for every localized string. For Bloch-localized strings the small weight on appreciably dispersive bands makes this growth invisible over the computed window, and ``bounded'' refers below to these computed windows.

Shorter strings put more weight on dispersive bands and are mobile, their centre of mass moving away ballistically. In the sampled cases with $r\le2x-2$ their return probability drops below one half, and the speed of the centre of mass is set by the rms speed $v_{\rm rms}$, the root mean square of the group velocity over the occupied bands,
\begin{equation}\label{eq:vrms}
v_{\rm rms}=\Big[\sum_\alpha\int\frac{\dd k}{2\pi}\,w^{(r)}_\alpha(x_k)\Big(\frac{\partial E_\alpha}{\partial k}\Big)^2\Big]^{1/2},
\end{equation}
which the observed $\sigma_{\rm cm}/t$ of the mobile strings matches within $1.3\%$. The crossover on this grid lies near $r=2x$ to $2x+2$. The speed $v_{\rm rms}$ is a speed in real space, in lattice sites per unit time, and differs in kind from the Krylov velocity $v(E)$ of Sec.~\ref{sec:general}, measured in Krylov sites per unit time. The group velocity $\partial E_\alpha/\partial k$ moves a meson through the lattice, whereas $v(E)$ moves the energy component $E$ of the state along its Krylov chain and depends on $E$ alone, so two mesons of equal energy in overlapping bands share one Krylov velocity although their group velocities differ.

\begin{figure}[t]
\centering
\includegraphics[width=\columnwidth]{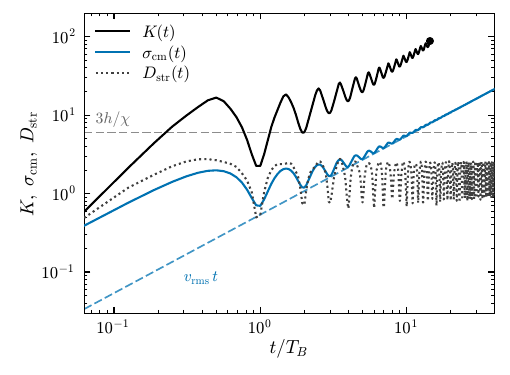}
\caption{Three kinds of dynamics of the reference mobile localized string ($x=4$, $r=6$, $h_z=0.05$) in the two-kink model, on logarithmic axes. The string-length displacement $\Dstr(t)$ (dotted) stays below the bound $3h/\chi$ of Sec.~\ref{sec:dyn_regimes} (grey dashed), so the kinks remain bound. After a few Bloch periods the centre of mass spreads ballistically, with $\sigma_{\rm cm}(t)$ approaching $v_{\rm rms}t$ (blue dashed), where $v_{\rm rms}$ is the rms speed of Eq.~\eqref{eq:vrms}. The Krylov complexity $K(t)$ (solid) grows on Bloch average, with a local exponent that rises above one. The curve ends at the dot, near $14.4\,T_B$, where the depth-$1200$ chain stops converging, while $\Dstr$ and $\sigma_{\rm cm}$ were computed separately up to $40\,T_B$.}
\label{fig:three_dynamics}
\end{figure}

At long times the centre of mass follows the time average of the velocity operator, which is diagonal in the mesons, and reflection symmetry makes the mean velocity vanish for a localized string, so $\sigma_{\rm cm}/t\to v_{\rm rms}$ of Eq.~\eqref{eq:vrms} (App.~\ref{app:bands}). In the infinite two-kink model this speed is positive for every finite $r$ and $h_x,h_z>0$, because every band disperses and carries positive weight, although for a long string the speed can be very small. The deconfined limit of this speed is not the speed of free kinks. Taking $t\to\infty$ before $h_z\to0$ at fixed $h_x$ gives $0.925\,h_x$ at $r=1$, above the free value $h_x/\sqrt2$, and a speed below the free value $h_x$ for every $r\ge2$, because each meson averages the velocity of the free pair over the orbit of the meson before the field is removed.\footnote{The limit is $v_{\rm rms}^2/h_x^2\to(4/\pi)\int_0^\pi\sin^2(qr)(\sin q/q)^2\,\dd q$, against $(4/\pi)\int_0^\pi\sin^2(qr)\cos^2q\,\dd q$ for free kinks, since each meson averages the centre-of-mass velocity $h\sin(k/2)\cos q$ of a free kink pair with relative momentum $q$ over the orbit of the meson in $q$ (App.~\ref{app:bands}). The integral gives $v_{\rm rms}/h_x\to0.925$, $0.950$ and $0.950$ for $r=1$, $2$ and $4$, which the computed values approach slowly, $0.921$, $0.942$ and $0.936$ at $x=1024$.} Meanwhile, the string length stays bounded in mean at all times. The hopping part of the Hamiltonian of the two-kink model has norm at most $4h_x=2h$, and the norm of $(H-V(r))\ket{i,r}$ is at most $2h_x=h$. Since $H$ commutes with $(H-V(r))^2$, the norm of $(H-V(r))\ee^{-\ii Ht}\ket{i,r}$ keeps this bound at all times, and with the bound on the hopping part it bounds the rms length change by $3h/\chi$, which also bounds $\Dstr$. Thus the two kinks stay bound while the meson moves through the lattice. Figure~\ref{fig:three_dynamics} shows the three kinds of dynamics side by side for the reference mobile string, a bounded string length, a ballistic centre of mass and a Krylov complexity that keeps growing.

For long strings the small rms speed of Eq.~\eqref{eq:vrms} has a definite scale. At fixed $x>0$ and tension $\chi$, it obeys
\begin{equation}\label{eq:vrms_long}
\ln(v_{\rm rms}/\chi)=-r\ln r+\Order_x(r),
\end{equation}
with an implied constant that depends on $x$. The wall weight in Eq.~\eqref{eq:group_velocity} makes the band near the prepared length extremely flat. The rms speed is larger than the speed of that band because the state also excites much shorter, more dispersive mesons, even though it overlaps with them very weakly. Appendix~\ref{app:bands} derives the factorial scale from the fibre recurrence.

\subsection{Growth of the Krylov complexity}\label{sec:dyn_growth}

\begin{figure*}[t]
\centering
\includegraphics[width=\textwidth]{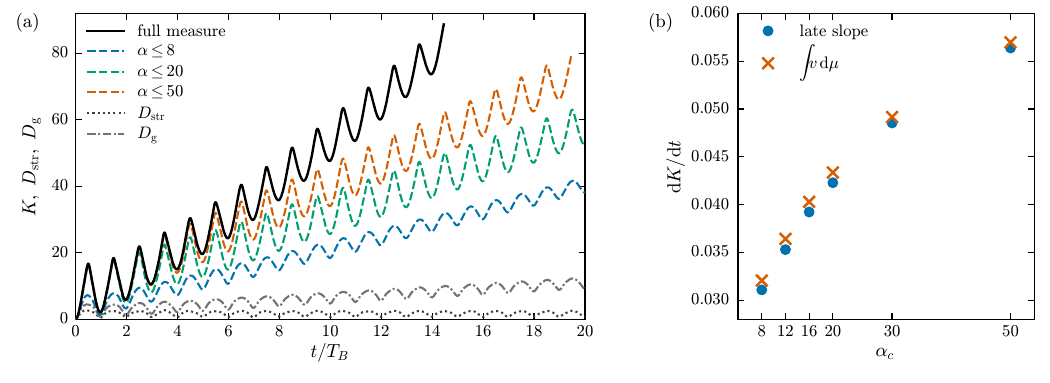}
\caption{Krylov complexity of a localized string at $x=4$, $r=6$ ($h_z=0.05$). (a) $K(t)$ from the numerically propagated Krylov chain of the full localized measure (solid, over the computed window of $14.4\,T_B$, with $K=15.05$, $35.82$ and $60.14$ at $t=250$, $500$ and $750$ (about $4$, $8$ and $12$ Bloch periods)) and of the measures filtered to the bands $\alpha\le\alpha_c$ (dashed), against time in Bloch periods. The string-length displacement $\Dstr$ (dotted) stays bounded, while the mean graph distance $\Dg$ (dash-dotted), the least number of kink moves from the initial string, grows ballistically. (b) Late slopes of the filtered measures against the band cutoff $\alpha_c$ (dots) and the slopes $\int v\,\dd\mu$ predicted by Proposition~\ref{prop:velocity} from the exact equilibrium measure of each band set (crosses), extended to $\alpha_c=30$ and $50$ (band widths down to $9\times10^{-101}\chi$) by solving the gap conditions directly (App.~\ref{app:methods}). Bands beyond $\alpha_c=20$ carry a total weight of $10^{-18}$.}
\label{fig:dynamics}
\end{figure*}

Over the computed times the complexity nearly revives for Bloch-localized strings and grows for mobile ones, yet in the mobile regime it grows in a way the displacements do not. For $x=4$ and $r=6$ the Bloch-averaged slope of $K$ rises from $0.072$ ($4.50/T_B$) at $4T_B$ to $0.107$ ($6.70/T_B$) at $13T_B$ [Fig.~\ref{fig:dynamics}(a)]. At every mobile point the Bloch-averaged slope rises by a factor of two to three between the first Bloch period and the end of the computed window, while the displacements grow at most ballistically.

Proposition~\ref{prop:velocity} explains this growth through finite truncations of the meson ladder. Keep only the bands $\alpha\le\alpha_c$ of the localized measure, choosing cutoffs from $\alpha_c=8$ (the bands above it carry $3\%$ of the weight) to $\alpha_c=50$ (deep in the super-exponential tail). The truncated measure has finitely many bands, a density with power-law Van Hove singularities and no singular part, so the measure lies in $\mathrm{Sz}(e)$ and the Krylov complexity grows linearly with slope $\int v\,\dd\mu$. The computed chains for these filtered measures approach linear growth, and the slope increases at the cutoffs tested here. At $x=4$, $r=6$ the late slope, fitted over the final third of each window sampled up to $20\,T_B$, rises from $0.0311$ for $\alpha_c=8$ to $0.0564$ for $\alpha_c=50$, although the bands beyond $\alpha_c=20$ carry a total weight of $10^{-18}$, and the full measure grows faster still [Fig.~\ref{fig:dynamics}(b)]. We evaluate the equilibrium measure for all six cutoffs by solving the gap conditions directly, with the narrow bands ($\alpha\ge8$) treated through their exact widths (App.~\ref{app:methods}). The late slopes lie between $1$ and $3\%$ below these predictions and are still approaching them from below (App.~\ref{app:methods}). The approach is slow because the bands overlap. Band bottoms with their inverse-square-root singularities then lie inside the support, and a singularity $|E-E_{\rm sing}|^\gamma$ inside the support slows the convergence, heuristically as $t^{-(1+\gamma)}$ because the weight within $1/n$ of the singular energy is of order $n^{-(1+\gamma)}$, a rate that controlled tests confirm (App.~\ref{app:methods}). At $x=8$, $r=1$ the slopes likewise lie $2\%$ below their predictions and are still rising.

Applied band by band, with the band weight $W_\alpha(r)$ in the role of $\eta$, Proposition~\ref{prop:measure}(c) suggests that a separated band affects the chain near depth $\ln[1/W_\alpha(r)]/(2g)$, so bands of ever smaller weight join the dynamics as the depth grows. Despite the super-exponential weight decay $\ln[1/W_\alpha(r)]=2\alpha\ln\alpha+\Order(\alpha)$ at fixed $x,r$, this estimate grows only linearly in the band index, up to logarithmic factors. With the Green function of the occupied bands alone, which grows as $\ln\alpha$ at the energy of band $\alpha$ because a Green function grows logarithmically far from its bands (Sec.~\ref{sec:general_eq}), the estimate gives a depth of order $\alpha$. We call band $\alpha$ \emph{resolved} at depth $n$ once $p_n$ has a zero inside it or in the gap just above it. The narrow bands already resolved lower $g$ further, by the minimum principle, and push the resolution deeper. In the computed chain the largest resolved band has index $\alpha\simeq0.49n$ at $n=1200$. The energies explored by the chain, as measured by its local band edge $\max_{m<n}(a_m+2b_m)$ (App.~\ref{app:methods}), run ahead of the resolved bands. The explored energies reach the band $\alpha\simeq40$, whose top edge is the energy of a string of the string-breaking length $2J/h_z$ of Sec.~\ref{sec:model_chain}, near depth $50$, which is comparable to the observed Krylov complexity after several Bloch periods ($K=15$ at $4T_B$ and $60$ at $12T_B$).

Beyond that depth the two-kink model and the full chain part ways, because physical preparations also carry weight in four-kink sectors about $4J$ above the occupied meson bands (Sec.~\ref{sec:dyn_ladder}). The infinite two-kink ladder is thus the natural model of a confined string at fixed kink number, and the growth on it shows how Krylov complexity follows a spectral support that keeps extending to higher energies. In the full chain the bare string meets the four-kink sector already at its second Krylov site (Sec.~\ref{sec:fc_bare}).

The zeros of the orthogonal polynomials show how the chain resolves the narrow bands. A resolved narrow band attracts one zero, which approaches it from the gap above as the depth grows and enters the band once its distance falls below the band width, as the resolution picture of Sec.~\ref{sec:general_measure} suggests. At $x=4$, $r=6$, the highest zero of $p_{1200}$ lies just above the band $\alpha=586$, and the lower bands hold several zeros each (App.~\ref{app:methods}). Meanwhile the share of the zeros on the lowest group of overlapping bands falls from $0.24$ at $n=50$ to $0.143$ at $n=1200$, so the occupied bands keep losing equilibrium charge as the depth grows, in the same direction as the measured slopes.\footnote{An estimate that places on each group of overlapping bands the equilibrium density of a single interval, an arcsine density, with mass equal to its share of zeros, rises from $0.063$ to $0.113$ as $n$ grows from $100$ to $1200$, while the measured slopes rise from $0.072$ to $0.107$ (App.~\ref{app:methods}). The comparison is qualitative, since at the times measured most of the weight sits at depths well below $1200$.} Within the computed windows the complexity therefore grows faster than linearly because the Krylov chain keeps discovering new meson bands, and Bloch averages give a local exponent $\dd\ln K/\dd\ln t$ that rises from $0.94$ to $1.20$ between $5$ and $13\,T_B$.

\subsection{\texorpdfstring{Asymptotic growth on the full meson ladder}{Asymptotic growth on the full meson ladder}}\label{sec:dyn_ladder}

The principal result of this paper is a two-sided bound on the growth of the complexity of a localized string on the full meson ladder. At fixed string length $r$ and fields $h_x,h_z>0$, with $\tau=\chi t$,
\begin{equation}\label{eq:ladder_log_growth}
c_-\le\liminf_{t\to\infty}\frac{\ln[K(t)/\tau]}{\sqrt{\ln\tau}}\le\limsup_{t\to\infty}\frac{\ln[K(t)/\tau]}{\sqrt{\ln\tau}}\le\sqrt2
\end{equation}
for a constant $c_->0$ that depends on $x$ but not on $r$, and the same bounds hold for every \emph{depth quantile} $n_q(t)=\min\{n:\Phi_n(t)\ge q\}$, the depth below which the state lies with probability $q$, with $0<q<1$. The growth is therefore faster than $\tau(\ln\tau)^p$ for every $p$ and slower than $\tau^{1+\epsilon}$ for every $\epsilon>0$, while the length of the string stays bounded (Sec.~\ref{sec:dyn_regimes}). Both bounds are proved in App.~\ref{app:depth}, and the rest of this subsection explains where the scale $\sqrt{\ln\tau}$ and the constant $\sqrt2$ come from.

The full meson ladder extends to arbitrarily high energy, $V(\alpha+1)\to\infty$, with band widths and weights below $\ee^{-2\alpha\ln\alpha+\Order(\alpha)}$. The weight of a high band falls as fast as its width, and by the closed form~\eqref{eq:ldos} the density per unit of the dimensionless energy $(E-V_0)/\chi$ stays bounded below on an interval of every high band, the one swept by a fixed range of fibre momenta (App.~\ref{app:depth}), and the chain meets these bands as genuine bands of positive density, however narrow. The light cone of Sec.~\ref{sec:general_chain}, which bounds $K(t)/t$ for every spectral measure of bounded support, therefore does not apply, and faster-than-linear growth needs exactly this full ladder. The weights still keep all moments finite, and the moments grow slowly enough for Carleman's criterion, so the measure is determined by its moments, the Krylov basis is complete and the Krylov construction applies (App.~\ref{app:depth}). No finite truncation decides how the complexity grows at late times, and Proposition~\ref{prop:velocity} does not reach the full measure. The narrow high bands control the growth by screening the occupied bands, that is, by intercepting Brownian paths that would otherwise reach them, in the first-contact picture of the equilibrium charge (Sec.~\ref{sec:general_eq}). Below a cutoff $M$ the narrow bands form about $\sqrt{\ln M}$ groups of consecutive bands, each of which catches such a path with a probability bounded away from zero. The charge left on any fixed low-energy window therefore decays at least as $\exp(-\mathrm{const}\times\sqrt{\ln M})$, and the slopes of the truncated measures grow at least as $\exp(\mathrm{const}\times\sqrt{\ln\alpha_c})$ (App.~\ref{app:depth}). With Eq.~\eqref{eq:D_filteredlower}, which bounds the depth tails of the full ladder below by those of its truncations, this already gives $K(t)/t\to\infty$, and the direct estimates below supply the rate.

The size of a group follows from a balance. Where a path arriving from higher energies reaches a group of bands that spans $N$ successive doublings of the energy, the potential of the group, with the charge of the group shared equally among the doublings, is of order $N$, while on the bands of the group, which are factorially narrow, this potential is at most of order $N+(\ln M)/N$. The ratio of these two values is a lower bound on the probability of catching the path and stays of order one once $N$ is of order $\sqrt{\ln M}$, so the roughly $\ln M$ doublings below $M$ hold about $\sqrt{\ln M}$ groups. The bound is a quantitative form of Wiener's criterion of potential theory~\cite{ransford1995}, which decides through the logarithmic capacities of a set in successive dyadic shells whether the set is \emph{thin} at a point, that is, whether Brownian paths approaching the point can avoid the set. Thinness at infinity is thinness at $0$ after the inversion $z\mapsto1/z$. The full ladder is not thin at infinity, so the charge left on every fixed window tends to zero as the cutoff grows.\footnote{A ladder of bands $I_j$ at unit spacing with widths $w_j$ is thin at infinity whenever $\sum_j\ln j/\ln(1/w_j)$ converges, for instance when the widths narrow as $\exp[-j(\ln j)^{2+\epsilon}]$ with $\epsilon>0$. The condition is also necessary (App.~\ref{app:depth}). For widths $\exp[-j(\ln j)^p]$ the ladder is thus thin at infinity exactly when $p>2$. The window would then keep a positive charge as the cutoff grows, and heuristically the slopes of the truncations would stay bounded. The factorial narrowing $\exp(-2j\ln j)$ of the meson ladder is far from this borderline.}

On the full ladder the same screening acts on the evolving state directly and produces the bounds~\eqref{eq:ladder_log_growth}. Heuristically, the scale $\sqrt{\ln\tau}$ follows from the screening. A cutoff that grows as a power of $\tau$ already leaves on the occupied energies a charge that decays as $\exp(-\mathrm{const}\times\sqrt{\ln\tau})$, so the Krylov velocity of the truncated ladder there, and with it $K/\tau$, grows as $\exp(\mathrm{const}\times\sqrt{\ln\tau})$. The lower bound makes this precise. The high bands lower the Green function of the support near the occupied energies, and with it the field $\partial_yg=\pi\omega$ on these energies, so polynomials of degree below $\tau\exp(c_-\sqrt{\ln\tau})$ that are normalized on the spectral measure capture a vanishing part of the plane wave $\ee^{-\ii Et}$ on the occupied energies. The upper bound constructs a polynomial that follows the plane wave on the occupied energies while repeated zeros at the edges of the narrow bands keep the polynomial small on these bands. The constant $\sqrt2$ of the upper bound depends neither on $x$ nor on $r$. The constant comes from the narrowing of the band widths and weights as $\exp(-2j\ln j)$, since the construction works for every exponent $a<2$ in $\exp(-aj\ln j)$ and gives every constant above $2/\sqrt a$, hence every constant above $\sqrt2$. The localized string shows that faster-than-linear growth of the Krylov complexity needs no chaos, in line with the general result that, without locality, growth of the Lanczos coefficients alone cannot diagnose chaos~\cite{cm2026driven}. The computed window of Fig.~\ref{fig:dynamics}, $\tau\lesssim90$ with $\sqrt{\ln\tau}\simeq2.1$, lies far before this asymptotic regime, and the acceleration in this window does not test the constants $c_-$ and $\sqrt2$. In the numerical study of Ref.~\cite{iizuka2023ipmatrix2}, an infinite ladder of semicircle bands of fixed width whose weights decay exponentially with the band index shows linearly growing Lanczos coefficients and a nearly exponential growth of the complexity, and the factorial decay of the meson weights places the full ladder between that case and the at most linear growth of every bounded support, linear under the hypotheses of Proposition~\ref{prop:velocity}.

At $h_z=0.05$ the bands that drive this growth lie beyond the string-breaking length, so Eq.~\eqref{eq:ladder_log_growth} describes the two-kink model (Sec.~\ref{sec:dyn_growth}). Lowering $h_z$ at fixed $x$ moves the band of the string-breaking length $2J/h_z$ to greater depths of the chain. Lowering $h_z$ need not bring the full chain closer to this growth, because physical preparations can also carry a weight $\eta_4$ in four-kink sectors at energies about $4J$ above the occupied meson bands, as the bare product string does from its first Krylov shell. For a block flipped on the exact ground state the weight at these energies is at most of order $h_x^2/J^2$ whatever the ring size, by Chebyshev's inequality, since the first Lanczos coefficient of this preparation is of order $h_x$ and does not grow with the ring (Sec.~\ref{sec:fc_weights}). For a bare string $\eta_4$ is the weight $\eta$ of Sec.~\ref{sec:fc_weights}, of order $Lh_x^2/(4J+2h_z)^2$ in a ring of $L$ sites small enough that this estimate is small, and $\eta_4$ tends to one in larger rings. The Green function of the occupied bands grows at these energies like $\ln(J/h_z)$ as the bands narrow. Applied heuristically, since $\eta_4$ and $g_*$ vary together here, Proposition~\ref{prop:measure}(c) places the resolution depth $\ln(1/\eta_4)/(2g_*)$ at order one for fixed $x$ whenever $\eta_4$ is a power of $h_x/J$, because numerator and denominator are then both logarithms of $J/h_x$, and the second Lanczos coefficient of the bare string confirms that the chain meets the four-kink sector at its second site (Sec.~\ref{sec:fc_weights}).

The growth on the full ladder and the bounded complexity of the Stark limit show that the long-string and long-time limits do not commute. At fixed time the limit $r\to\infty$ gives the two independent Stark kinks of Sec.~\ref{sec:bands_deep}. The hard wall then lies beyond the reach of any fixed number of Lanczos steps, and the uniform depth tail of App.~\ref{app:fibre} permits the limit in the mean. The limiting chain has the Bloch period $T_B$ and bounded complexity. Hence taking $r\to\infty$ first gives $\lim_{t\to\infty}\lim_{r\to\infty}K(t)/t=0$, whereas reversing the limits gives infinity. Long strings can consequently show Bloch revivals over many periods even though at every finite length the Krylov complexity eventually grows faster than linearly.

\subsection{What a Krylov measurement of a string reveals}\label{sec:dyn_robust}

A Krylov measurement of a prepared string starts from its return amplitude $\braket{\psi}{\ee^{-\ii Ht}\psi}$, which single-qubit interferometry measures~\cite{dorner2013extracting,mazzola2013measuring}, and whose Taylor coefficients, the moments of the spectral measure, fix the Lanczos coefficients. A separated component with weight below the absolute noise level $\eta_{\rm noise}$ in the normalized return amplitude can escape detection. For a separated component at that weight, Proposition~\ref{prop:measure}(c) gives the leading resolution depth $\ln(1/\eta_{\rm noise})/(2g_*)$. This depth increases for components close to the old support, where $g_*$ is small. The same logarithmic threshold governs numerical and filtering stability. In double precision, roundoff makes even fully reorthogonalized Lanczos leave the exact Krylov chain~\cite{eckseler2025}, here at depth $84$ for the string of Fig.~\ref{fig:dynamics} (whose $K$ is then $15\%$ too high at $t=750$, App.~\ref{app:methods}), because coefficients at depth $n$ depend on separated weights down to $\ee^{-2ng}$, with $g$ the Green function at those weights, and out-of-window leakage of a Chebyshev energy filter at the $10^{-30}$ level reshapes $K(t)$ in the same way (App.~\ref{app:methods}). An inferred complexity therefore depends on which bands are retained in reconstructing the measure. For a specified finite-band reconstruction satisfying Proposition~\ref{prop:velocity}, its support and estimated weights determine the predicted slope.

What such a measurement adds to the displacements is its response to the support. At $x=4$, $r=6$, deleting all bands beyond $\alpha=50$, a weight below $10^{-86}$, lowers $K(4T_B)$ by $7\%$ and the average of $K$ over the last computed Bloch period, which ends at $14.45\,T_B$, by $32\%$. Deleting those beyond $\alpha=20$, a weight of $9\times10^{-19}$, lowers the first Bloch maximum by $1.2\%$ and $K(4T_B)$ by $30\%$ in the two-kink model. Multiplying the weights of the intermediate resolved bands $13$ to $30$ by $10^{\pm3}$ (varying them by three orders of magnitude up or down without overtaking the occupied bands) changes the late slope little, because these narrow bands are slow and carry little weight even after the change while the support stays fixed, as Proposition~\ref{prop:velocity} expects. Truncating the lowest band from below, which raises the lower edge of the support, lowers the late slope markedly. Deleting bands of total weight $\eta$ changes the mean displacement in length by at most a constant times $(h/\chi)\sqrt\eta$ at all times, since the two states differ in norm by $[2(1-\sqrt{1-\eta})]^{1/2}\le\sqrt{2\eta}$ and both stay within a length change of order $h/\chi$, so the size and late growth of $K$ probe the full extent of the meson ladder, including bands to which the displacements are this insensitive.

Three features do not depend on the weak bands. The displacements share the first two features and therefore check them, and the third is specific to Krylov complexity.
\begin{itemize}
\item Over a computed window, bounded or growing $K$ separates Bloch-localized from mobile strings, with the same criterion as the displacements. The separation holds for strings of the two-kink model and for the corresponding dressed strings in the full chain, whereas a bare string at strong confinement keeps growing slowly through its vacuum clusters, the eigenstates with extra kink pairs, each costing about $4J$, that the full chain adds to its spectral support (Sec.~\ref{sec:fc_localized}).
\item Growth sets in within the first Bloch period for mobile strings, at a time fixed by the dispersive bands.
\item The short-time formula~\eqref{eq:tension_loc} holds at all $25$ points of the grid with $r\ge2$, with fitted and predicted coefficients equal to within $2\times10^{-4}$, while for $r=1$ the $t^4$ coefficient vanishes to $10^{-11}$.
\end{itemize}

\section{The full Ising chain}\label{sec:fullchain}

The two-kink model keeps the leading processes in $h_x/J$. The full chain~\eqref{eq:H} adds the creation of kink pairs out of the polarized state, which costs about $4J$ and mixes every string with clusters of four, six and more kinks. These clusters carry little weight at the fields and ring sizes studied here, but they enlarge the spectral support, which is exactly what Krylov complexity is sensitive to. We test the picture by exact diagonalization of periodic rings of up to $L=20$ sites (App.~\ref{app:methods}) and close with bounds, valid in the thermodynamic limit, that separate a block flipped on the exact ground state from the same block flipped on the polarized state (Sec.~\ref{sec:local_vacuum}). The rings are computed at three parameter points with $h_x/J\le0.1$ that span the regimes of Sec.~\ref{sec:dyn_regimes}, A ($h_x=0.1$, $h_z=0.05$, $x=4$, mobile), B ($h_x=0.1$, $h_z=0.2$, $x=1$, crossover) and C ($h_x=0.05$, $h_z=0.4$, $x=\tfrac14$, Bloch-localized), and at a strong-confinement point ($h_x=0.05$, $h_z=0.45$) for zero-momentum strings.

\subsection{Zero-momentum strings}\label{sec:fc_weights}

\begin{figure*}[t]
\centering
\includegraphics[width=\textwidth]{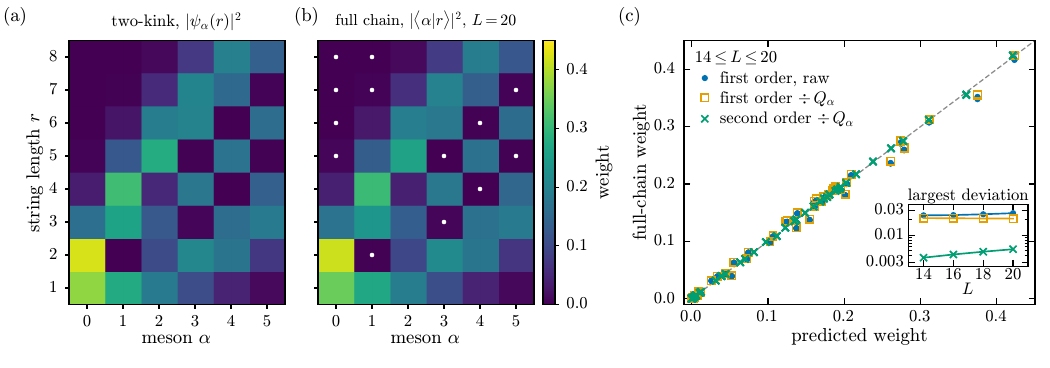}
\caption{Meson weights of zero-momentum strings ($h_x=0.1$, $h_z=0.05$). (a) Two-kink prediction $|\psi_\alpha(r)|^2$, Eq.~\eqref{eq:lommel_w}, for $r=1,\dots,8$ and the six lowest mesons. In (a) and (b) the colour gives the weight on the scale of the colour bar. (b) Exact weights $|\braket{\alpha}{r}|^2$ in the full chain at $L=20$. White dots mark weights below $0.01$, which include the near-nodes and weights that are small because $\alpha$ is far from $r-1$. (c) First- and second-order predictions on the horizontal axis against full-chain weights, raw or overlap-normalized, on the vertical axis for $L$ from $14$ to $20$, with the dashed diagonal marking equality of the exact and predicted weights. The first-order comparison uses both raw and overlap-normalized full-chain weights, and the second-order comparison uses the full-chain weights divided by the squared overlap $Q_\alpha$ of each full-chain meson with the meson of the model it is compared with (Sec.~\ref{sec:fc_weights}). The inset shows the largest deviation against $L$ for all three variants.}
\label{fig:weights}
\end{figure*}

\paragraph*{Meson weights.} At $h_x=0.1$ and $h_z=0.05$ ($x=4$), the overlaps of zero-momentum strings of lengths $r=1,\dots,8$ in rings of $14$ to $20$ sites with the six lowest mesons of the full chain reproduce the weights~\eqref{eq:lommel_w} (Fig.~\ref{fig:weights}). Each meson of the full chain matches one two-kink meson with squared overlap $Q_\alpha=|\braket{\alpha_{\rm full}}{\alpha_{\rm meson}}|^2>0.979$, and the near-nodes survive, with weights of order $10^{-3}$ (App.~\ref{app:methods}). The remaining deviations, about $0.02$, come from the admixture of virtual vacuum pairs to the mesons and from second-order shifts of the meson levels. The second-order meson chain of App.~\ref{app:sw} reduces them to between $0.004$ and $0.005$, and what is left grows with $L$ like the weight of vacuum pairs in the ring (Table~\ref{tab:fs}).

\paragraph*{Bare and dressed strings.}\label{sec:fc_bare}
The bare product string, prepared by reversing $r$ adjacent spins in the polarized state, has two kinks, but its spectral measure also has weight on eigenstates with additional kink pairs. At weak transverse field these form clusters, which we call \emph{vacuum clusters}, at the string energy plus sums of $\Delta_+=4J+2h_z$, the cost of a pair outside the string, and $\Delta_-=4J-2h_z$, the cost of a pair inside it. For $2\le r\le L-2$ second-order perturbation theory gives their total weight as $\eta\simeq h_x^2[(L-r-2)/\Delta_+^2+(r-2)/\Delta_-^2]$, below one percent in the small rings compared at point A ($h_x=0.1$, $h_z=0.05$).\footnote{For $L\gtrsim(\Delta_+/h_x)^2$ the overlap of the polarized state with the exact ground state, $\exp(-Lh_x^2/\Delta_+^2)$ at leading order, vanishes and $\eta\to1$.} The dressed string of Sec.~\ref{sec:model}, the normalized projection of the bare string onto the meson window, serves as the two-kink reference in the full chain. Since the number of kink pairs in the exact ground state grows with the ring, the window defined by kink number is a proxy for the one-meson states that holds while $Lh_x^2/\Delta_+^2\ll1$, as in the rings used here.

A block of $r$ spins flipped on the exact ground state $\ket\Omega$ is $O\ket\Omega$, with $O=\prod_{j=i}^{i+r-1}\sigma_j^x$, as in spectroscopy of a single spin flip ($r=1$) or in a quantum simulator after adiabatic preparation of the ground state. The unitary flip $O$ leaves the reduced state outside the block unchanged at the moment of preparation, although the energy distribution of $O\ket\Omega$ can include several kink sectors. The first Lanczos coefficient of $O\ket\Omega$ obeys $b_1^2(O\Omega)=\Var_\Omega(O^\dagger HO-H)$, because $H\ket\Omega=E_\Omega\ket\Omega$ with $E_\Omega$ the ground-state energy, and only the longitudinal field inside the block and the two boundary bonds enter $O^\dagger HO-H$, so $b_1$ does not grow with $L$. The coefficient $b_1$ is also bounded by the fields alone, $b_1\le8h_x+2rh_z$ for every ring size (App.~\ref{app:depth}), and is therefore of order $h_x$ at fixed $x$. Section~\ref{sec:local_vacuum} uses the same locality to control the whole depth distribution.

\begin{figure*}[t]
\centering
\includegraphics[width=0.96\textwidth]{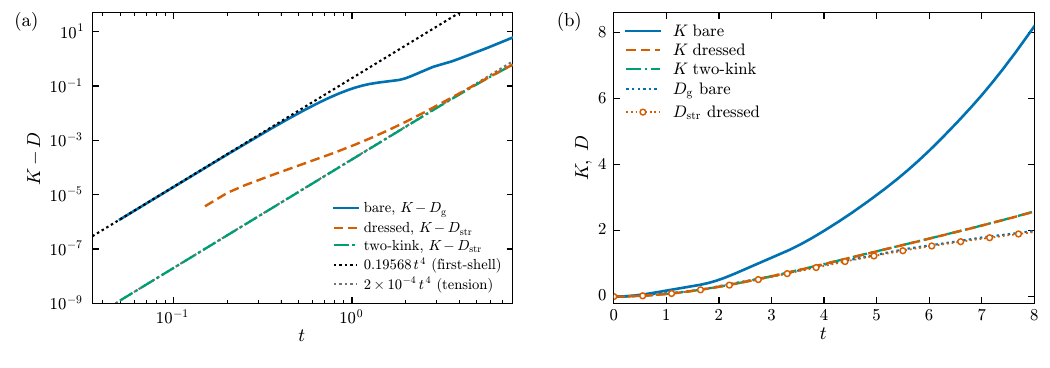}
\caption{Bare, dressed and two-kink zero-momentum strings ($L=16$, $r=6$, $h_x=0.1$, $h_z=0.05$). (a) Krylov complexity minus displacement on logarithmic axes, each curve drawn where it is positive, with the first-shell formula~\eqref{eq:first_shell} (black dotted) and the tension term~\eqref{eq:tension_k0} (grey dotted, which coincides with the meson-chain curve at short times). For the bare string ($\Dg$ counts the spin flips separating the configuration from the nearest translate of the initial string) and the meson chain the difference is the exact Krylov excess~\eqref{eq:gap_identity}. For the dressed string, a projected state, Eq.~\eqref{eq:gap_identity} does not apply, and the difference is shown where it is positive. The dressed $\Dstr$ sums $|n-r|$ over the two-kink configurations with the probabilities of the dressed state, without division by the total probability of these configurations. (b) $K$ and the displacements ($\Dg$ bare and $\Dstr$ dressed lie nearly on top of each other).}
\label{fig:bare}
\end{figure*}

For a zero-momentum string with $L=16$, $r=6$ and $x=4$, the meson window carries $99.26\%$ of the weight of the bare string, yet removing the remaining $0.74\%$ changes its Krylov curve substantially (Fig.~\ref{fig:bare}), as weakly coupled off-resonant states do in other settings~\cite{seetharaman2025}. The short-time identity~\eqref{eq:first_shell} shows why from the first instant, with $\Dg$ the number of spin flips separating a configuration from the nearest translate of the initial string, the natural distance in the zero-momentum basis, where translated configurations are identified. The first shell of the string contains changes of its length and the creation of a kink pair anywhere else in the ring. Of $b_1^2=0.2$, $0.08$ comes from the length changes (two coherent kink moves per length change giving $2(2h_x)^2=8h_x^2$) and $0.12$ from pair creation. In general $b_1^2=(L+4)h_x^2$ for $2\le r\le L-2$, which grows with the ring. Pair creation costs about $4J$, far more than the tension, so the first shell is very uneven in energy, and Eq.~\eqref{eq:first_shell} gives $K-\Dg=\tfrac{1223}{6250}\,t^4+\Order(t^6)\simeq0.19568\,t^4$, whereas the tension alone would give $2h_x^2\chi^2t^4=2\times10^{-4}\,t^4$. The Krylov excess keeps growing, to about ten times that of the meson chain at $t=8$, and the Lanczos coefficients of the bare string grow rapidly. Already $b_2^2=4.28$, against $0.05$ in the meson chain, shows the Krylov chain of the bare string meeting the four-kink sector. For a first shell without internal hopping, $b_2^2$ is the variance $\Var_w$ of the first-shell energies in Eq.~\eqref{eq:first_shell} plus a positive term from the hops into the second shell, and here that variance is $2446/625\simeq3.91$, set by pair creation, which costs about $4J$ and takes $60\%$ of $b_1^2$. The dressed string instead follows the meson chain once $t\gtrsim3$, reaching $K-\Dstr=0.619$ against $0.609$ at $t=8$.

\paragraph*{Strong confinement.}\label{sec:fc_strong} At strong confinement the zero-momentum picture of Sec.~\ref{sec:fibre_strong} survives in the full chain. We take $L=16$, $r=6$, $h_x=0.05$ and $h_z=0.45$, slightly above the point C. At C, creating a kink pair inside the string costs $4J-2h_z=4\chi$, so these four-kink levels are degenerate with the Wannier--Stark atoms without breaking the string. At $h_z=0.45$ the four-kink levels fall between the atoms. The meson spacing gives the effective tension $\chi_{\rm eff}\simeq0.89970$, which the renormalized tension of Sec.~\ref{sec:model_chain}, $\chi^{(2)}=27333/30380\simeq0.89970$ at these fields, reproduces to all five digits. Since two- and four-kink levels interleave here, the meson window is an energy interval around the string's own Wannier--Stark atom, and the window holds the atoms $m=0,\pm1,\pm2$ and, interleaved with these atoms, $25$ faint multi-kink levels (App.~\ref{app:methods}). Restricted to the five Wannier--Stark atoms, the Bloch averages of $\Dstr$ and $K$ agree with those of the Stark--Bessel chain at $x_{\rm eff}=4h_x/\chi_{\rm eff}\simeq0.2223$ to $0.3\%$, and $\langle K\rangle/\langle\Dstr\rangle=1.789$ against $1.790$, on its way to $7/4$. In the chain built from the entire energy window the first two Krylov sites lie $99\%$ and $95\%$ on string lengths $r\pm1$, confirming the doubling of Sec.~\ref{sec:fibre_strong}, two Krylov sites for each unit of length change. The remaining atoms of the window, of total weight $2.8\times10^{-5}$, leave $\langle\Dstr\rangle$ unchanged yet raise $\langle K\rangle$ by $2.5\%$ over a Bloch period, an absolute change about eighty times their weight, and they more than double $b_3^2$, almost all of the change in $b_3^2$ coming from the four-kink cluster about $4J-4h_z$ above the string's own atom, inside the window.

\subsection{Localized strings and the vacuum}\label{sec:fc_localized}

\begin{figure*}[t]
\centering
\includegraphics[width=\textwidth]{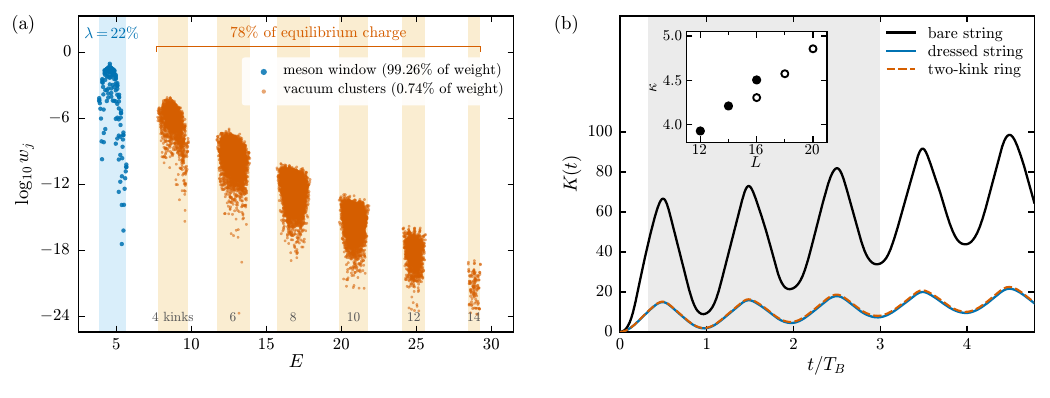}
\caption{Localized string in the full Ising chain at point A ($h_x=0.1$, $h_z=0.05$, $r=6$, $L=16$). The dressed string is the projection of the bare localized string onto the meson window (Sec.~\ref{sec:model}). (a) Exact spectral weights $\log_{10}w_j$ of the bare string against energy $E$, with shaded hulls showing the meson window ($99.26\%$ of the weight, equilibrium charge $\lambda=22\%$) and the vacuum kink-pair clusters of $4$ to $14$ kinks ($0.74\%$ of the weight, $78\%$ of the equilibrium charge). (b) Krylov complexity of the bare string, of the dressed string and of the two-kink model on the same ring against time in Bloch periods. Averaged over $20\le t\le60\pi$ (shaded), the bare complexity is the dressed one stretched by a nearly constant factor $\kappa$. Inset shows $\kappa$ against ring size $L$, with the dressed string (filled) or the two-kink ring (open) as reference (at $L=16$ the ring reference gives a $\kappa$ about $4\%$ lower). All values refer to the rings. The averaging window lies after the two-kink ring has departed from the infinite chain (App.~\ref{app:methods}).}
\label{fig:fullchain}
\end{figure*}

\paragraph*{Regimes and stretching.} Localized strings show the effect of the vacuum clusters with a clean structure (Fig.~\ref{fig:fullchain}). We use rings without momentum projection, in which the localized measure is exactly the average of the $L$ momentum fibres, at the points A, B and C, each with $r=2$, $4$ and $6$.\footnote{At C, and in the strong-confinement test of Sec.~\ref{sec:fc_weights}, $r=6$ exceeds $2J/h_z$, yet no breaking channel is resonant. Restoring four spins is fourth order in $h_x$ and detuned by $0.4J$ at $h_z=0.45$ ($0.8J$ at C), while shorter channels are detuned by at least $1.3J$ and enter only virtually.} Unless stated otherwise, time averages run over $20\le t\le60\pi$, which skips the interval in which the chain resolves the vacuum clusters, and the resolved values and numerical checks behind the statements below are collected in App.~\ref{app:methods}. Three results stand out.
\begin{enumerate}
\item The regimes of Sec.~\ref{sec:dyn_regimes} survive. Over the second and third Bloch periods of A, windows that span eight Bloch periods at B and sixteen at C, $K$ grows at A for all three lengths and at B for $r=2=2x$, and stays bounded and nearly periodic at B for $r=4$, $6$ and at C. This pattern holds for the dressed string, for the two-kink model on the same ring and for the two-kink model on the infinite chain. The zero-momentum string stays bounded in all nine cases.
\item The dressed string tracks the two-kink dynamics. Its window-averaged $K$ agrees with the two-kink model on the same ring to within $8\%$, the largest deviation occurring at B, $r=2$, where second-order shifts of the meson levels matter. The length distribution and the displacements of the bare string agree with the two-kink model to the same accuracy, except for the spread of the string centre at B, $r=2$, which second-order hopping lowers by about $15\%$ (App.~\ref{app:methods}).
\item The Krylov complexity of the bare string is that of the dressed string stretched by a nearly constant factor. The ratio $\kappa$ of their averages over a Bloch period changes by a few percent at most over four Bloch periods at A, although the two curves differ more at the troughs of the oscillation. The values quoted below are ratios of averages over $20\le t\le60\pi$. At $L=16$, $\kappa$ lies between $4.1$ and $4.5$ at A, between $3.1$ and $3.8$ at B and between $2.0$ and $2.5$ at C, although the vacuum clusters carry only between $0.13$ and $0.74\%$ of the weight. The factor $\kappa$ grows with $L$ at all three points between $L=12$ and $16$. With the two-kink ring as reference the ratio rises from $3.95$ at $L=12$ to $4.58$ at $L=18$ at A and from $2.24$ to $2.60$ at C, and at $L=20$ it is about $4.86$ at A and $2.68$ at C [Fig.~\ref{fig:fullchain}(b), inset; Table~\ref{tab:rings}]. These ratios refer to the rings, since most of the averaging window lies after the two-kink ring has departed from the infinite chain (App.~\ref{app:methods}).
\end{enumerate}

\paragraph*{Hull-charge mechanism.} The stretching follows the mechanism of Sec.~\ref{sec:general_measure}, applied heuristically. On a finite ring every measure is pure point, and hulls stand in for bands, the \emph{hull} of a set of levels being the smallest interval containing them. When the off-window eigenstates are grouped by their mean kink number (App.~\ref{app:methods}), the meson window and each vacuum cluster form well-separated intervals at point A [Fig.~\ref{fig:fullchain}(a)]. Treating the dense levels inside each hull as a band is apt while the chain has not yet resolved individual levels. A cluster of weight $\eta_c$, about $4J$ away from the meson window, enters the chain at the resolution depth $\ln(1/\eta_c)/(2g)$, with $g$ the Green function of the window hull evaluated at the cluster, and from then on holds part of the equilibrium charge. The meson window keeps its dynamics, yet its Krylov velocity rises, so the state crosses several Krylov sites for each step of its own motion, keeping the time dependence while stretching the depth.

Two estimates of the stretching factor follow from the equilibrium measure of the full support made of the window and cluster hulls. Counting zeros, the window holds the share $\lambda$ of the equilibrium charge and hence that fraction of the zeros of the bare chain's polynomials, so the window's motion needs $1/\lambda$ times as many Krylov sites and $\kappa\simeq1/\lambda$. Proposition~\ref{prop:velocity} applied to the hulls gives instead the ratio of window-averaged velocities, $\kappa_v=\int v_{\rm full}\,\dd\mu_{\rm win}/\int v_{\rm win}\,\dd\mu_{\rm win}$, which differs from $1/\lambda$ because the clusters sit at a distance comparable to the width of the window and draw its charge unevenly. At point A the equilibrium density is lowered by factors between $0.15$ and $0.29$ across the window.

At point A both estimates lie within about ten percent of the measured $\kappa$ over the tested lengths and ring sizes (Table~\ref{tab:kappa}). At $L=16$ the two estimates bracket the measured values, $\kappa_v<\kappa<1/\lambda$, while at $L=12$ and $L=14$ and for the full measure over the third Bloch period $\kappa$ slightly exceeds $1/\lambda$ (Table~\ref{tab:kappa}). The estimate $\kappa_v$ follows the dependence on $r$, which $1/\lambda$ does not resolve, and $1/\lambda$ follows the growth of $\kappa$ with the ring. The zeros of the orthogonal polynomials of the bare measure confirm the count directly, with the window holding $21$ to $22\%$ of them against $\lambda=22\%$. Truncating the bare measure tests the mechanism further. Discarding atoms below a floor between $10^{-6}$ and $10^{-20}$ lowers the complexity at A, $r=6$, towards that of the dressed string. Every resolved cluster adds stretching, and the resulting $\kappa$ follow the estimates of the truncated supports (lower rows of Table~\ref{tab:kappa}). Scaling the vacuum tail down to a total weight of $10^{-32}$ still doubles $K$, and lowering that weight from $10^{-2}$ to $10^{-32}$ only delays the first detected separation of the bare and dressed curves, from the start of the scan, $t\simeq5$, to $t\simeq21$ (App.~\ref{app:methods}).

\paragraph*{Strong-confinement stretching.} At B and C the hull of the window reaches the four-kink clusters through atoms of tiny weight, so $\lambda$ depends on how these atoms are counted ($1/\lambda$ between $3.3$ and $4.5$ at B). Neither continuum hull estimate is sharp there (App.~\ref{app:methods}).

At C most of the stretching comes from the meson window itself, because pair creation takes the fraction $(L-4)/L$ of the first Krylov site and so pushes the meson-window components of the bare string to deeper Krylov sites than in the dressed chain. At C the dressed string is effectively discrete over the computed window, while the bare complexity still grows slowly. The ratio of the bare to the dressed complexity rises by about $30\%$ over five windows of length $20\pi$, forty Bloch periods, at $L=12$, $r=6$. When the bare string is split into meson-window and out-of-window spectral components, whose cross term is negligible in these averages, the string draws $87\%$ of $\langle K\rangle$ from the window component, itself $1.9$ times the dressed value, and the rest from the four- and six-kink components, a share that grows with time.

A minimal first-shell model that keeps only the initial string, its two length-change moves and the sums of four-kink flips outside the string (energy $\Delta_+$) and inside it ($\Delta_-$) gives $\kappa=1.57$, $1.79$ and $1.88$ at $L=16$ for $r=2$, $4$ and $6$ over $20\le t\le60\pi$, about three quarters of the exact values. In this model the step from $r=2$ to $r\ge4$ comes from the second energy $\Delta_-$, whereas the exact $\kappa$ rises by equal steps of about $0.24$ from $r=2$ to $4$ and from $4$ to $6$. The model keeps only the first Krylov shell, and the remaining lift depends on how the vacuum clusters reorganize the meson part of the chain at later sites. At A that reorganization follows the hull charge of the clusters, but at B and C the clusters are few and interleave with the mesons, so the hulls are no longer separated, and a quantitative account of the lift remains open.

\paragraph*{Ring-size scaling and vacuum preparation.} The stretching factor depends on the ring. Larger rings carry more and wider vacuum clusters, which take a larger share of the equilibrium charge and are increasingly visible in the tested rings. In the perturbative range their weight grows to leading order with $L$, and the measured $\kappa$ increases with $L$ as well. The initial quadratic coefficient is extensive. A bare localized string has $b_1^2=Lh_x^2$, because a pair can be created anywhere in the ring, so $K\simeq Lh_x^2t^2$ at short times.

In a dilute independent-pair model with fixed energy $\Delta_+=4J+2h_z$ per pair, the Poisson limit of the pair count gives a Poisson spectral measure. The Krylov chain of this measure is built from Charlier polynomials and is the chain of a displaced harmonic oscillator, with $K=4(Lh_x^2/\Delta_+^2)\sin^2(\Delta_+ t/2)$, extensive yet returning to zero at the revival times $2\pi m/\Delta_+$. For $\Delta_+\to0$ this complexity reduces to the coherent-state result $K=Lh_x^2t^2$~\cite{caputa2022geometry}. In this model each pair is a single flipped spin and every first-shell configuration has the energy $\Delta_+$, so the Krylov basis is the basis of pair numbers and $K=\Dg$ exactly, as the vanishing $t^4$ term of Eq.~\eqref{eq:first_shell} for a first shell of a single energy requires. In the full chain the kinks of each pair move, the clusters spread over hulls about $2J$ wide, and the revivals wash out, so at A, $L=16$, $r=6$ the minima of the bare and dressed complexities on the sampled window $20\le t\le60\pi$ are about $8.9$ and $1.8$. As $b_1^2$ grows with $L$ and $\kappa$ grows with the ring, vacuum fluctuations throughout the chain increasingly dominate the Krylov complexity of a bare product-state string. At fixed fields the weight of the bare string on eigenstates with mean kink number at most three vanishes as $L\to\infty$, being at most $4h_x^2/(h_z^2L)$ for sufficiently large $L$ (App.~\ref{app:depth}), and the dilute estimate places the crossover near $L\simeq(\Delta_+/h_x)^2$, which is $1681$ sites at point A. The Krylov complexity of the bare string is of order $L$ at fixed time [Eq.~\eqref{eq:volume_bare}], so the stretching factors quoted here are properties of the finite rings.

A block flipped on the exact ground state $\ket\Omega$ can still carry spectral weight in several kink sectors. In rings of $8$ to $18$ sites its complexity exceeds that of the two-kink model on the same ring by factors between $2.47$ and $3.33$ at A and between $1.04$ ($r=2$) and $1.27$ ($r=6$) at C (except $1.47$ at $L=8$, $r=6$, where the block nearly fills the ring). At C the factors do not depend on the ring size in the rings computed. At A they still change with the ring, growing by shrinking steps for $r=2$ and $4$ and peaking at $L=12$ for $r=6$ (Table~\ref{tab:rings}). The late-window stretching of this preparation at weak confinement is therefore established for the rings computed, and the limit $L\to\infty$ is an open problem (Sec.~\ref{sec:disc_short}). At A these factors need multiprecision ground states and Lanczos chains, because in double precision the recurrence gives weights near the rounding level to high-energy tails whose true weights are far smaller, and the chain resolves them within a few dozen sites, by the mechanism of Proposition~\ref{prop:measure}(c). Resolving these spurious tails raises the late-window $K$, whereas discarding weights below a fixed floor lowers it (App.~\ref{app:methods}). The volume bounds of Sec.~\ref{sec:local_vacuum} hold on fixed time intervals and do not constrain these late-window factors.

\begin{table}[t]
\caption{Stretching factor $\kappa$ of the Krylov complexity $K$ for a bare localized string at point A ($h_x=0.1$, $h_z=0.05$) against its two estimates, the ratio $\kappa_v$ of window-averaged velocities obtained by applying the velocity formula of Proposition~\ref{prop:velocity} to the hull intervals (a heuristic, Sec.~\ref{sec:fc_localized}) and $1/\lambda$, where $\lambda$ is the share of equilibrium charge left on the meson window. Upper rows vary ring size $L$ and string length $r$, quoting the bare average $\langle K\rangle$ and bare-to-dressed ratio $\kappa$ over $20\le t\le60\pi$. Lower rows restrict the bare measure at $r=6$, $L=16$ to atoms above a weight floor, averaging over the third Bloch period $40\pi\le t\le60\pi$ against the dressed value $\langle K\rangle=11.5$. The two averaging windows give $\kappa=4.50$ and $4.54$ for the full bare measure. All values refer to the rings, and $\kappa$ grows with $L$ (Sec.~\ref{sec:local_vacuum}).}
\label{tab:kappa}
\begin{ruledtabular}
\begin{tabular}{lcccc}
& $\langle K\rangle$ & $\kappa$ & $\kappa_v$ & $1/\lambda$\\\hline
$L=12$, $r=6$ & $43.8$ & $3.93$ & $3.76$ & $3.79$\\
$L=14$, $r=6$ & $40.5$ & $4.21$ & $4.01$ & $4.19$\\
$L=16$, $r=6$ & $44.6$ & $4.50$ & $4.18$ & $4.52$\\
$L=16$, $r=4$ & $63.9$ & $4.25$ & $3.97$ & $4.52$\\
$L=16$, $r=2$ & $62.6$ & $4.10$ & $3.80$ & $4.52$\\\hline
floor $10^{-6}$ & $21.4$ & $1.87$ & $1.65$ & $2.06$\\
floor $10^{-9}$ & $30.9$ & $2.69$ & $2.42$ & $2.81$\\
floor $10^{-12}$ & $37.6$ & $3.27$ & $3.09$ & $3.34$\\
floor $10^{-16}$ & $44.9$ & $3.91$ & $3.84$ & $4.16$\\
floor $10^{-20}$ & $50.0$ & $4.35$ & $4.18$ & $4.52$\\
all atoms & $52.1$ & $4.54$ & $4.18$ & $4.52$\\
\end{tabular}
\end{ruledtabular}
\end{table}

\begin{table}[t]
\caption{Stretching of the Krylov complexity relative to the two-kink model on the same ring, as ratios of averages over $20\le t\le60\pi$. Upper rows: the bare string with $r=6$ at A and C against the ring size $L$ [open symbols in the inset of Fig.~\ref{fig:fullchain}(b) for A]. Lower rows: a block of $r$ spins flipped on the exact ground state $\ket\Omega$ at A. At C the factors of that block are $1.04$, $1.19$ and $1.27$ for $r=2$, $4$ and $6$ at every $L$ from $10$ to $18$. All values refer to the rings.}
\label{tab:rings}
\begin{ruledtabular}
\begin{tabular}{lcccc}
Bare string, $r=6$ & $L=12$ & $L=16$ & $L=18$ & $L=20$\\\hline
A & $3.95$ & $4.31$ & $4.58$ & $4.86$\\
C & $2.24$ & $2.50$ & $2.60$ & $2.68$\\\hline
Block on $\ket\Omega$, A & $L=8$ & $L=12$ & $L=16$ & $L=18$\\\hline
$r=2$ & $2.47$ & $2.68$ & $2.82$ & $2.88$\\
$r=4$ & $2.73$ & $3.02$ & $3.14$ & $3.18$\\
$r=6$ & $2.87$ & $3.33$ & $3.16$ & $3.13$\\
\end{tabular}
\end{ruledtabular}
\end{table}

\subsection{\texorpdfstring{Volume dependence of the two preparations}{Volume dependence of the two preparations}}\label{sec:local_vacuum}
The finite rings show how weak vacuum weight stretches the complexity of a bare string. In the thermodynamic limit the two preparations separate sharply. A block flipped on the exact ground state obeys the volume-independent bound~\eqref{eq:volume_local} on its depth distribution, whereas the bare string obeys the extensive bounds~\eqref{eq:volume_bare}. Subtracting the ground-state energy turns successive powers of $H$ acting on $O\ket\Omega$ into successive commutators of $H$ with the flip operator $O$, whose spatial support grows only at the two ends of the block~\cite{avdoshkin2020euclidean}, and these commutators bound the spectral moments and, through Eq.~\eqref{eq:depth_projection}, the whole depth distribution. Only the locality of $O$, its unitarity and the eigenvalue equation of $\ket\Omega$ enter, so the same holds for any unitary acting on $r$ consecutive sites, a block of flipped spins being one case. For every such unitary, the state $O\ket\Omega$ obeys, in a ring of any size $L$ and for every $\rho>0$,
\begin{equation}\label{eq:volume_local}
1-\Phi_\ell(t)\le F_r(2J_{\rm loc}\rho)^2\Big(\frac{|t|}{\rho}\Big)^{2\ell+2},
\end{equation}
where the exponential generating function $F_r(z)=\exp[rz+2(\ee^z-1)]$ majorizes the count of nonvanishing nested commutators and $J_{\rm loc}=J+h_x+h_z$ bounds the norm of a bond term of $H$. For a fixed block length $r$ the depth distribution of $O\ket\Omega$ therefore has tails bounded independently of the ring size on every fixed time interval, the Krylov complexity of $O\ket\Omega$ is bounded uniformly in $L$ on that interval and converges uniformly on compact time intervals whenever the ground states converge in all local expectation values. Taking $\rho$ a fixed multiple of $|t|$ larger than one shows that the depth the bound allows grows exponentially with $J_{\rm loc}|t|$, so the bound constrains fixed time intervals only.

\begin{figure*}[t]
\centering
\includegraphics[width=\textwidth]{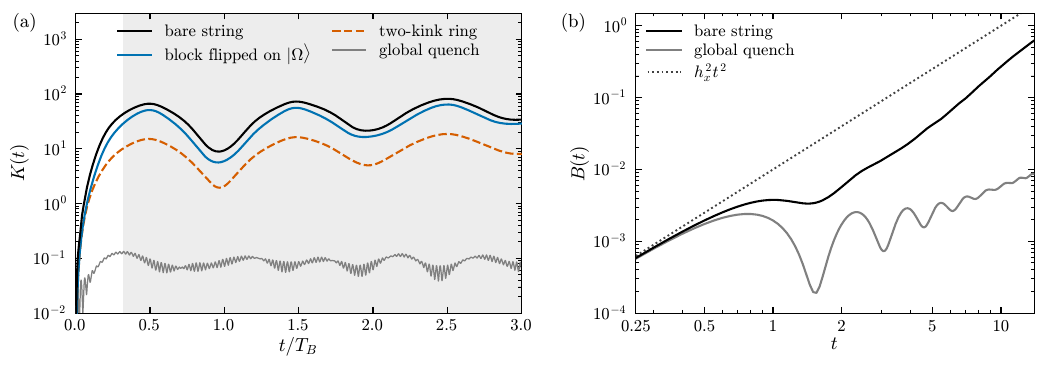}
\caption{Preparations of a string in the full Ising ring, with the global quench for comparison, at point A ($h_x=0.1$, $h_z=0.05$, $r=6$). (a) Krylov complexity on a ring of $L=16$ sites, on a logarithmic axis, for the bare localized string, the same block of spins flipped on the exact ground state $\ket\Omega$, the localized string of the two-kink model on the same ring (dashed) and the global quench from the polarized state. Averaged over $20\le t\le60\pi$ (shaded), the bare string and the block flipped on $\ket\Omega$ exceed the two-kink ring by factors of $4.31$ and $3.16$, whereas the complexity of the global quench stays near $0.1$ on this small ring, where $Lh_x^2/\Delta_+^2\simeq0.01$. (b) Extensive parts $B(t)$ of the bare string and of the global quench, the coefficients of $L$ in fits $K(t;L)=A(t)+B(t)\,L$ over $L=12$, $14$, $16$ and $18$, whose largest residuals stay below $0.4\%$ of $K$ for $t\le14$. Both start as $h_x^2t^2$ (dotted), because $b_1^2=Lh_x^2$ for either state. The quench then follows the dilute-pair value $(4h_x^2/\Delta_+^2)\sin^2(\Delta_+t/2)$ until the motion of the kinks washes out the revivals, while the extensive part of the bare string grows far beyond this value, to about $46$ times the extensive part of the quench at $t=10$. For the block flipped on $\ket\Omega$, not plotted in (b), the four rings give the same $K(t)$ to about $3\times10^{-4}$ for $t\le5$, consistent with the convergence in the volume stated in Sec.~\ref{sec:local_vacuum}.}
\label{fig:preparations}
\end{figure*}

The same flip acting on the polarized product state starts a quench everywhere in the ring. Far from the block each spin flips with the probability $p_{\rm flip}(t)=h_x^2t^2+\Order(t^4)$ of the polarized quench in the infinite chain, a function whose zeros at nonzero times are at most isolated. The total number of flips fluctuates by at most of order $\sqrt L$, and the inclusion of each Krylov space in the graph ball of the same radius (Sec.~\ref{sec:general_short}) turns this extensive displacement into extensive depth. At every fixed time with $p_{\rm flip}(t)>0$, which includes all sufficiently small nonzero times, the Krylov complexity of the bare string and each of its depth quantiles are of order $L$. More precisely, for every $u<p_{\rm flip}(t)$ the probability of a depth below $uL$ tends to zero as $L\to\infty$, so that
\begin{equation}\label{eq:volume_bare}
[p_{\rm flip}(t)-o(1)]\,L\le K(t)\le2J_{\rm loc}L|t|,
\end{equation}
the upper bound holding for every $L$. The bounds~\eqref{eq:volume_local} and~\eqref{eq:volume_bare} are proved in App.~\ref{app:depth}. These bounds extend to the whole evolution the contrast between the first Lanczos coefficients, $b_1^2=Lh_x^2$ for the bare string and $b_1$ bounded uniformly in $L$ for $O\ket\Omega$. Figure~\ref{fig:preparations} shows this contrast on rings of $12$ to $18$ sites. The complexity of the bare string has an extensive part $B(t)$, the coefficient of $L$ in a fit $K(t;L)=A(t)+B(t)\,L$ over $L=12$ to $18$, from the first instant, whereas the curves of the block flipped on $\ket\Omega$, not plotted in panel (b), coincide across the rings at short times, although on each fixed ring both preparations lie well above the two-kink model at late times.

The bare preparation also sits macroscopically high in the energy spectrum. Tilting every spin of the polarized state towards the transverse field lowers the energy per site at first order in the tilt, at the rate $h_x$, so the ground-state energy per site, $E_\Omega/L$, is below that of the polarized product state by a constant at fixed fields. The bare string changes the polarized energy by $V(r)$, independent of $L$, and has variance $Lh_x^2$. Chebyshev's inequality then makes the weight of the bare string in any fixed energy window above $E_\Omega$ vanish as $L$ grows. The product-state concentration bound of Ref.~\cite{anshu2016concentration} gives an upper bound exponentially small in $L$.\footnote{The energy window is measured from $E_\Omega$, whereas the meson window of the finite rings is defined by the mean number of kinks.}

The volume argument behind Eq.~\eqref{eq:volume_bare} also decides the quench of the whole chain from the polarized state, studied for nearest-neighbour~\cite{jiang2026prd} and power-law~\cite{jiang2026lr} couplings. In a ring small enough that one-pair excitations dominate the quench, $Lh_x^2/\Delta_+^2\ll1$ (between $0.03$ and $0.05$ for the nearest-neighbour ring of $14$ sites of the nearest-neighbour study), the polarized state couples to the shortest zero-momentum string with amplitude $\sqrt L\,h_x$, so in the zero-momentum two-kink sector with the polarized state added the Krylov complexity of the quench oscillates within bounds, at the energies of mesons created from the vacuum and with weights selected by the shortest string. A string prepared in an otherwise polarized chain probes differences between meson energies instead. In larger rings the quench creates many pairs, and clusters of four and more kinks, together with continua of two mesons with opposite momenta, enlarge the support, as the vacuum clusters do for prepared strings. In the thermodynamic limit the argument of App.~\ref{app:depth}, which never uses a reversed block, makes the Krylov complexity of the nearest-neighbour quench and each of its depth quantiles, the depths below which a fixed fraction of the state lies, of order $L$ at every fixed time with $p_{\rm flip}(t)>0$. A bounded or suppressed complexity after this quench therefore describes rings with $Lh_x^2/\Delta_+^2\ll1$, or the time dependence of the complexity per site $K/L$, since $K$ itself is of order $L$ in a large chain. Power-law couplings fall outside this argument, which counts commutators of nearest-neighbour terms.

\section{Discussion}\label{sec:discussion}

One mechanism decides what Krylov complexity reports for a confined string, the two-dimensional electrostatics of its spectral support, proved for band spectra and applied heuristically to the level clusters of finite rings. The equilibrium charge sets how fast each energy component travels along the Krylov chain, the Green function sets the depth at which a weak separated component is resolved, and screening by distant bands, which never saturates on an infinite ladder, turns linear growth into faster growth while the kinks stay bound. A confined string makes this visible because its support and its weights come apart. The bands of a localized string carry weights spread over hundreds of orders of magnitude, and bands that the return amplitude and the displacements barely register decide how fast its complexity grows. Krylov complexity therefore tracks neither the bounded relative motion of the kinks nor the motion of the meson as a whole but the extent of the spectral support, and the different time scales of these motions guide the choice of observable and of preparation.

\subsection{Confinement diagnostics and measurement protocol}\label{sec:disc_diag}

For confinement diagnostics the support picture has three consequences, collected in Table~\ref{tab:summary}. First, a bounded complexity reflects the spectral type of the prepared state. Confinement makes the levels of each momentum fibre discrete, while a localized string, the preparation of quantum simulators, spreads over a continuum of momenta. The complexity of a localized string therefore eventually grows however strong the confinement. On the full meson ladder of the two-kink model the complexity grows faster than linearly while the string length stays bounded. Both this growth and a bounded complexity after a global quench of the nearest-neighbour chain hold for a single kink pair, which the two-kink model imposes and a small ring realizes.

Second, the preparation decides what the complexity of a string reports. Flipped on the polarized state, a string carries the vacuum fluctuations of the whole chain, and as $L\to\infty$ its complexity is of order $L$ at every fixed time at which a single spin of the polarized quench has flipped with nonzero probability, $p_{\rm flip}(t)>0$, that is, at all but isolated times. In rings the complexity of the bare string is stretched, relative to the dressed string, by a factor $\kappa$ that grows with $L$, because vacuum clusters of negligible weight hold, at weak confinement, most of the equilibrium charge of the support (Sec.~\ref{sec:fc_localized}). A block flipped on the exact ground state removes the bulk contribution and has complexity bounded uniformly in $L$ on every fixed time interval, although in the rings computed the multi-kink states next to the block still stretch this complexity at late times. A Krylov measurement aimed at meson dynamics therefore calls for a block flipped on the exact ground state and, at late times, a specified energy window.

Third, the short-time Krylov excess of Eq.~\eqref{eq:first_shell} measures the energy spread of the first moves. The excess gives the squared tension where the tension alone splits the first shell, as for strings longer than one site in the two-kink model, whereas for a bare string the cost of a kink pair dominates the excess. The confining force itself is measured most directly by the string displacements and their Bloch period.

\begin{table*}[t]
\caption{Diagnostic comparison across the four preparations of a confined string studied in this paper, contrasting what late-time Krylov complexity $K(t)$, short-time Krylov excess $K-\Dg$, physical displacements ($\Dstr,\sigma_{\rm cm}$), and the local density of states (LDOS) measure. The stretching factor $\kappa$, the charge share $\lambda$ and the velocity estimate $\kappa_v$ are defined in Sec.~\ref{sec:fc_localized}, the displacements $\Dstr$ and $\sigma_{\rm cm}$ in Sec.~\ref{sec:model}, $v_{\rm rms}$ in Sec.~\ref{sec:dyn_regimes} and the points A to C in Sec.~\ref{sec:fullchain}.}
\label{tab:summary}
\begin{ruledtabular}
\begin{tabular}{p{3.0cm}p{4.3cm}p{3.5cm}p{2.9cm}p{2.9cm}}
String setting & Krylov behaviour & Short-time diagnostic & Displacements & LDOS / structure factor\\\hline
{\raggedright Zero-momentum two-kink (Sec.~\ref{sec:fibre})\par} & {\raggedright Bounded uniformly in $r,t$; Bloch-periodic as $r\to\infty$; SSH-like edge mode at small $x$\par} & {\raggedright $2h_x^2\chi^2t^4$ ($r\ge2$), proportional to $\chi^2$ because the tension alone splits the first shell\par} & {\raggedright Bounded $\Dstr$; Bloch period $2\pi/\chi$ for long strings\par} & {\raggedright Pure-point meson atoms; Lommel weights and near-nodes\par}\\[4pt]
{\raggedright Localized two-kink (Secs.~\ref{sec:bands}--\ref{sec:dynamics})\par} & {\raggedright Near revivals of long strings over the computed window; complexity and fixed depth quantiles grow as in Eq.~\eqref{eq:ladder_log_growth} on the full meson ladder\par} & {\raggedright $h_x^2\chi^2t^4$ ($r\ge2$); $t^6$ at $r=1$\par} & {\raggedright Bounded $\Dstr$; $\sigma_{\rm cm}/t\to v_{\rm rms}>0$ at fixed $r$\par} & {\raggedright Closed-form bands; string-dependent Van Hove and exact zeros\par}\\[4pt]
{\raggedright Bare full-chain ring (Sec.~\ref{sec:fullchain})\par} & {\raggedright Bare string stretched, by less than $1\%$ of vacuum weight, two- to fivefold relative to the two-kink ring in rings of $12$ to $20$ sites, with hull-charge estimates of $\kappa$ at A (Sec.~\ref{sec:fc_localized}); of order $L$ as $L\to\infty$ at every fixed time with $p_{\rm flip}(t)>0$\par} & {\raggedright Dominated by $4J$ pair creation ($\tfrac{1223}{6250}\,t^4$ bare versus $2\times10^{-4}t^4$ in the two-kink model, both at $k=0$)\par} & {\raggedright Tracks the two-kink model to within $1$ to $8\%$ ($13$ to $17\%$ for the centre spread at B, $r=2$)\par} & {\raggedright Robust meson peaks; insensitive to exponentially weak tails\par}\\[4pt]
{\raggedright Block flipped on the exact ground state (Secs.~\ref{sec:fc_localized} and~\ref{sec:local_vacuum})\par} & {\raggedright Bounded uniformly in $L$ on each fixed time interval (App.~\ref{app:depth}); stretched about threefold at A relative to the two-kink ring in rings of $8$ to $18$ sites\par} & {\raggedright $b_1$ bounded uniformly in $L$, no extensive pair creation\par} & {\raggedright Not studied\par} & {\raggedright Accessible channels set by local form factors (open)\par}\\
\end{tabular}
\end{ruledtabular}
\end{table*}

In practice, comparing the late-time complexities of different states, phases or models compares their spectral supports, including components of negligible weight. Measurement noise, the finite-precision loss of the exact Krylov chain and the leakage of energy filters (Sec.~\ref{sec:dyn_robust}), and weak off-resonant sectors in finite rings can all affect the Krylov basis. When their effect can be modelled by a weak separated component, Proposition~\ref{prop:measure}(c) gives the leading resolution depth $n_*=\ln(1/\eta)/(2g_*)$. A meaningful comparison therefore compares an explicitly specified set of resolved bands in a common energy window or restricts the evolution to depths below the smallest resolution depth among the excluded components. Numerical studies of such ladders need multiprecision arithmetic beyond the depth at which double precision leaves the exact chain. Where a spectral fingerprint of confinement is wanted, the local density of states of the prepared string retains the meson features of interest. This density is obtained by Fourier transforming the return amplitude. For a single flipped spin the density is, within the two-kink model, the momentum-integrated structure factor, and the Van Hove exponents and exact zeros of the density, such as the zeros of Eq.~\eqref{eq:node_2n}, follow from the meson band structure without needing exponentially weak bands to be resolved.

\subsection{Open problems}\label{sec:disc_short}

The results above pose the following open problems.
\begin{itemize}
\item \emph{Coefficient and crossover on the full meson ladder.} Equation~\eqref{eq:ladder_log_growth} bounds the liminf of the ratio $\ln(K/\tau)/\sqrt{\ln\tau}$ below by $c_-$, the positive constant of the lower bound, and its limsup above by $\sqrt2$, the limit of the constants of the upper bound. Does the ratio converge, and what fixes its limit? We expect it to converge, for the following heuristic reason. The logarithm of the distance of a planar Brownian path from the origin performs a one-dimensional Brownian motion, whose local time across the doublings of the energy is, by the Ray--Knight theorem, a squared Bessel process of dimension two. If each doubling at logarithmic energy $u$ captures the path at a rate of order $1/u$ per unit local time, as factorially narrow bands do, the survival probability decays as $\exp(-\mathrm{const}\times\sqrt{\ln M})$, which reproduces the screening of Sec.~\ref{sec:dyn_ladder} and would fix the limit through a Laplace-transform problem for the squared Bessel process. An optimal placement of polynomial zeros on the narrow bands might instead tie the coefficient to a discrete constrained equilibrium problem~\cite{rakhmanov1996equilibrium,dragnev1997constrained}. The time at which the growth of Eq.~\eqref{eq:ladder_log_growth} sets in, which decides how long a computation in the two-kink model must run to show the superlinear growth, should follow from the band widths.\item \emph{More general compact spectra.} Bulk universality of Christoffel--Darboux kernels gives the local sine-kernel limit, the sampling input of Proposition~\ref{prop:velocity}, on compact spectra with regular interior density~\cite{lubinsky2009,totik2009}. Controlling the projection outside the local scaling window and the singular parts of the measure would carry the velocity distribution to such spectra, including those with infinitely many gaps.
\item \emph{Spectral channels of a local flip.} For a block flipped on the exact ground state of the infinite chain the support consists of the one-meson bands and of multi-meson continua that begin near twice the lightest meson mass and extend, with weights of order $h_x^2/J^2$ and smaller, to arbitrarily high energy, and near the string-breaking length $2J/h_z$ resonant channels can mix the meson bands with four-kink states~\cite{verdel2020}. After an energy filter that keeps finitely many bands, Propositions~\ref{prop:velocity} and~\ref{prop:measure} apply under their hypotheses, and the equilibrium charge that the retained continua draw from the one-meson bands sets the late-time slope. Which channels the block populates, through its matrix elements and selection rules, and how much charge they carry in a specified energy window would therefore turn the finite-time statement of Sec.~\ref{sec:local_vacuum} into a prediction of that slope. The unfiltered complexity is unbounded as soon as the measure has an absolutely continuous part, by the argument of Sec.~\ref{sec:dyn_regimes}, and whether it then grows linearly or superlinearly, as on the full meson ladder of the two-kink model, is open. A reference string built by the Schrieffer--Wolff rotation of App.~\ref{app:sw} must keep its remaining separated weight below $\ee^{-2ng}$ at the depths of interest, with resonant couplings in the retained sector. The first quantity to fix is the limit $L\to\infty$ of the late-window stretching of the block at weak confinement, which still changes with the ring in the rings computed (Table~\ref{tab:rings}).
\item \emph{Vacuum clusters at strong confinement.} At the strongly confined point C a model with two vacuum energies reproduces about three quarters of the stretching factor (Sec.~\ref{sec:fc_localized}). We conjecture that the remaining lift comes from the internal dispersion of the four-kink clusters, which that model omits. Kink hopping inside a cluster widens its energy range, and a wider cluster draws more equilibrium charge from the meson window and so raises the velocities there [Proposition~\ref{prop:measure}(b)]. A model with kink hopping inside the clusters would test this conjecture.
\item \emph{Thermal spectral functions.} Imaginary-time filtering reweights a fixed state by $\ee^{-\beta E}$ and keeps its support and its velocities (Sec.~\ref{sec:general_theorem}). A Gibbs factor is positive at every finite temperature, so the same holds for every thermal reweighting of the eigenstates of a fixed state, including the thermofield-double state evolved with the Hamiltonian of one copy, whereas under the difference of the two Hamiltonians that state does not evolve. The thermal spectral function of an operator, which sets its Krylov chain at finite temperature, behaves differently. In a finite system its support consists of the energy differences $E_n-E_m$ of all pairs of eigenstates that the operator connects (for the Gibbs autocorrelation, which gives the transition from $m$ to $n$ the weight $Z^{-1}\ee^{-\beta E_m}|O_{nm}|^2$), the same set at every positive temperature, where only the weights depend on $T$, whereas at zero temperature only transitions out of the ground state remain. In the infinite chain this support is in general unbounded, as for a local operator at zero temperature (Sec.~\ref{sec:intro}), so an energy filter must precede Proposition~\ref{prop:velocity}. Extending the velocity distribution to such spectral functions, and following it as $T\to0$, is the corresponding problem.
\item \emph{Airy caustics and polynomial simulation.} The depth distribution gives, at each energy of the support, the polynomial degree $t/[\pi\omega(E)]$ that the plane wave needs there (Sec.~\ref{sec:general_theorem}). At a nondegenerate maximum of $v$ with nonvanishing wave amplitude, where two stationary points coalesce, we expect the Krylov front to take the Airy form of a caustic, with a width growing as $t^{1/3}$, and proving this uniform asymptotics is an open problem. The depth $t\max_ev(E)$ of the front is also, by Eq.~\eqref{eq:depth_projection}, an asymptotic upper scale for the degree of a polynomial approximation of $\ee^{-\ii Ht}\ket\psi$ with vanishing norm error, and for a norm error $\epsilon$ the required depth is exactly the depth quantile $n_q$ with $q=1-\epsilon^2$, since $1-\Phi_\ell(t)$ is the squared error of the best approximation of degree $\ell$.
\end{itemize}

\subsection{Broader connections}\label{sec:disc_horizons}

The same potential-theoretic picture points to three broader directions.
\begin{itemize}
\item \emph{Singular continuous spectra and harmonic dimension.} For some quasi-periodic chains at criticality the spectrum is a Cantor set of zero length whose equilibrium measure is singular, so $v=1/(\pi\omega)$ has no pointwise meaning. If the equilibrium charge in an interval of half-width $\delta$ scales as $\omega([E-\delta,E+\delta])\sim\delta^{d_\omega}$, the Nyquist condition sets the polynomial energy resolution at degree $n$ to $\delta_n\sim n^{-1/d_\omega}$. Equating $\delta_n\sim1/t$ then suggests sub-ballistic depth growth $n\sim t^{d_\omega}$ for $d_\omega<1$, tying Krylov spreading to the local dimension $d_\omega$ of the equilibrium (harmonic) measure of the spectrum, just as real-space transport exponents tie to the dimensions of the spectral measure~\cite{guarneri1989spectral,last1996quantum}. This growth is never faster than ballistic, as the light cone of Sec.~\ref{sec:general_chain} requires, and the dimension of harmonic measure, which never exceeds one for planar compact sets of positive capacity~\cite{jones1988hausdorff} and equals one for connected ones~\cite{makarov1985distortion}, would set the exponent only at energies typical for the harmonic measure, which the spectral measure of a state need not favour. Proposition~\ref{prop:measure}(c) needs no such extension, since it holds for regular measures on every compact set regular for the Dirichlet problem, Cantor spectra of that kind included.
\item \emph{Continuum confining field theories.} In the scaling limit the Ising mesons become those of the Ising field theory in a magnetic field~\cite{fonseca2006ising}, and the meson tower of two-dimensional QCD at large $N$ shares the same linear-potential origin~\cite{thooft1974mesons}. At fixed total momentum a pair still superposes a discrete tower there, yet the levels crowd ($M_n^2\propto n$ in two-dimensional QCD) and the weights along the tower depend on the form factors of the preparation. Moreover, unlike the bounded lattice Brillouin zones studied here, each relativistic dispersion $E_\alpha(p)=\sqrt{M_\alpha^2+p^2}$ spans a semi-infinite band $[M_\alpha,\infty)$ that overlaps the bands of all heavier mesons. Comparing fixed-momentum and localized states in continuum confining theories therefore requires smeared states, and whether their complexity stays bounded is decided by the competition between the decay of the weights along the tower and the crowding of the levels.
\item \emph{Mid-gap Krylov edge modes.} The edge mode of Sec.~\ref{sec:fibre_strong} exists for every symmetric spectral measure with dense polynomials and an atom at its symmetry centre (App.~\ref{app:strong}). When the central atom sits in a gap between continuous bands, the identity of App.~\ref{app:strong} still fixes the weight and profile of the edge mode, while, under the hypotheses of Proposition~\ref{prop:velocity}, the band components spread with velocity $v(E)=1/[\pi\omega(E)]$. How the edge weight is approached at finite depth while the rest of the state escapes is a problem of the same kind.
\end{itemize}

Krylov complexity is thus a probe of spectral support. Where return amplitudes can be measured, the logarithmic resolution depth $\ln(1/\eta)/(2g_*)$ turns this into a testable statement about which bands a measured complexity can see, and we expect the same electrostatics to decide what Krylov complexity reports wherever a spectrum splits into bands of very different weights.

\begin{acknowledgments}
A.C. acknowledges the support and hospitality of the International Centre for Theoretical Sciences (ICTS), Bengaluru, during participation in the program \emph{Monopole Moduli 2026} (ICTS/MM2026/09). A.C. also acknowledges support from the AI and High Performance Computing Research Centre (AHRC), IIT Bhubaneswar, through the project \emph{Geometric and Symmetry-Aware AI for Quantum Characterization and Control} (R/PR/2026-2027/346).
\end{acknowledgments}

\section*{Use of large language models}
The authors acknowledge the use of the free versions of ChatGPT (GPT-6 series) and Claude (Claude 5 series) for assistance with organizing the literature, secondary numerical cross-checking, and LaTeX formatting. All primary research, derivations, and conclusions remain the sole work of the authors, who retain full responsibility for the manuscript.

\section*{Data availability}
The programs and data supporting the findings of this study are available from the authors upon reasonable request.

\appendix

\section{Proof of Proposition~\ref{prop:velocity}}\label{app:velocity}

The proof makes the sampling argument of Sec.~\ref{sec:general_eq} exact. On the bands the orthonormal polynomials are plane waves in energy, by finite-gap Szeg\H{o} theory. This local oscillatory form turns the projection onto degrees $\le\ell$ into a threshold at $v(E)=\ell/t$, the light cone normalizes the integrated weight, and excising small neighbourhoods of the exceptional points restores the full measure, atoms included. We work in $L^2(\mu)$, with $\langle f_1,f_2\rangle=\int\bar f_1f_2\,\dd\mu$ and norm $\|\cdot\|$, and $\|\cdot\|_2$ is the norm of $L^2(\mathbb R,\dd E)$. The map $\ket{K_n}\mapsto p_n$ is unitary from the Krylov space onto $L^2(\mu)$. It carries $H$ to multiplication by $E$ and $\ee^{-\ii Ht}\ket\psi$ to the plane wave $\mathcal E_t(E)=\ee^{-\ii Et}$, so $\varphi_n(t)=\langle p_n,\mathcal E_t\rangle$. With $\Pi_\ell$ the orthogonal projection onto the polynomials of degree $\le\ell$, with integral kernel $\mathsf K_\ell$, Eq.~\eqref{eq:depth_projection} reads $\Phi_\ell(t)=\|\Pi_\ell\mathcal E_t\|^2$, and the Christoffel--Darboux formula is
\begin{multline}\label{eq:A_CD}
(E-E')\,\mathsf K_\ell(E,E')\\
=b_{\ell+1}\,(p_{\ell+1}\otimes p_\ell-p_\ell\otimes p_{\ell+1})(E,E'),
\end{multline}
where $(f_1\otimes f_2)(E,E')=f_1(E)f_2(E')$. On the bands we write $f_n=\sqrt w\,p_n$, so that $\int_ef_n^2\,\dd E\le1$, and use the phase $\Theta(E)=\pi\int_E^\infty\omega(E')\,\dd E'$, with $\omega=0$ off $e$, so that $\Theta'=-\pi\omega$ on $\intr e$. For one band $[a-2b,a+2b]$, $\Theta=\arccos[(E-a)/2b]$. A check marks objects of the isospectral torus introduced below, and a superscript $\delta$ marks smoothed objects.

\paragraph*{Light cone.}
Let $c$ and $\Lambda_{\rm c}$ be the midpoint and the half-width of the smallest interval containing $\supp\mu$, so that $\|\JJ-c\|\le\Lambda_{\rm c}$ and every $b_n\le\Lambda_{\rm c}$. The Chebyshev expansion on that interval,
\begin{equation}\label{eq:A_cheb}
\ee^{-\ii t\JJ}=\ee^{-\ii ct}\Big[J_0(\Lambda_{\rm c}t)+2\sum_{j\ge1}(-\ii)^jJ_j(\Lambda_{\rm c}t)\,T_j\Big(\frac{\JJ-c}{\Lambda_{\rm c}}\Big)\Big],
\end{equation}
with $T_j(\cos\vartheta)=\cos(j\vartheta)$, has summands of range $j$ in depth and norm at most $2|J_j(\Lambda_{\rm c}t)|$. Shifting the contour in the integer-order Bessel integral gives $|J_j(z)|\le\exp(-ja+|z|\sinh a)$ for real $z$ and every $a>0$. For $\beta>1$ choose $a$ with $c_\beta=a-\sinh(a)/\beta>0$. Then, for $d=|n-m|\ge\beta\Lambda_{\rm c}|t|$ and $d>0$,
\begin{equation}\label{eq:A_lightcone}
\big|\bra{K_n}\ee^{-\ii Ht}\ket{K_m}\big|\le2\sum_{j\ge d}|J_j(\Lambda_{\rm c}t)|\le C_\beta\,\ee^{-c_\beta d},
\end{equation}
with $C_\beta=2/(1-\ee^{-c_\beta})$. In particular $1-\Phi_\ell(t)\le C_\beta^2\sum_{n>\ell}\ee^{-2c_\beta n}$ when $\ell+1\ge\beta\Lambda_{\rm c}|t|$. These bounds are the light cone of Sec.~\ref{sec:general_chain}. Below we use Eq.~\eqref{eq:A_lightcone} with $\beta=2$.
\paragraph*{Plane-wave asymptotics on the bands.}
The proof uses the following property of $\mu$, which we call (W). There is a finite set $S\subset\intr e$ such that $w$ is bounded on compact subsets of $\intr e\setminus S$, and for every compact $C\subset\intr e\setminus S$ there are functions $B_n$, bounded in $L^\infty(C)$ uniformly in $n$ and forming a precompact set in $L^2(C)$, with
\begin{equation}\label{eq:A_W}
\big\|f_n-\mathrm{Re}\big(B_n\,\ee^{\ii n\Theta}\big)\big\|_{L^2(C)}\to0 .
\end{equation}
On every band $f_n$ is thus a plane wave in energy with phase $n\Theta$ and an amplitude confined to a compact family. We show that the hypotheses of Proposition~\ref{prop:velocity} imply (W), with $S$ the finite set off which $w$ is locally bounded.

For $\mu\in\mathrm{Sz}(e)$, finite-gap Szeg\H{o} theory~\cite{christiansen2010torus,christiansen2011szego} gives the following. Let $\mathfrak x:\mathbb D\to\bar{\mathbb C}\setminus e$ be the universal covering map of the complement of the bands by the unit disk, with $\mathfrak x(0)=\infty$; for $E\in\intr e$ let $z(E)\in\partial\mathbb D$ be the boundary value at $E-\ii0$ of the inverse of $\mathfrak x$ on the fundamental domain; and let $\mathfrak B$ be the Blaschke product over the preimages of $\infty$, with $|\mathfrak B(z)|=\ee^{-g_e(\mathfrak x(z))}$ and $\mathfrak B(z)\simeq\mathrm{cap}(e)/\mathfrak x(z)$ as $z\to0$. Here $g_e$ is the Green function of $e$ with pole at infinity and $\mathrm{cap}(e)$ the logarithmic capacity. (i) The isospectral torus $\mathcal T_e$, the set of reflectionless whole-line Jacobi matrices with spectrum $e$, is compact and shift invariant, and the Jacobi parameters of $\mu$ approach those of one element of $\mathcal T_e$, with off-diagonal parameters $\check b_n$ and half-line spectral measure $\check\mu$. For a measure $\sigma$, $\sigma_n$ denotes the measure whose Jacobi matrix is that of $\sigma$ without its first $n$ rows and columns. Identifying torus elements with their half-line measures, $\check\mu$ and all $\check\mu_n$ lie in $\mathcal T_e\subset\mathrm{Sz}(e)$. (ii) Every $\sigma\in\mathrm{Sz}(e)$ has a Jost function $\mathcal U(\,\cdot\,;\sigma)$, analytic in $\mathbb D$, with $|\mathcal U(z(E);\sigma)|^2=w_{\rm ref}(E)/w_\sigma(E)$ for almost every $E\in e$. Here $w_\sigma$ is the density of $\sigma$, and $w_{\rm ref}$ that of a reference element of $\mathcal T_e$ with Dirichlet data $d_j$, one point in each open gap, continuous and positive on $\intr e$ and proportional to $|R|^{1/2}$ near the band edges. (iii) With $\mathfrak B=\mathfrak B(z(E))$, $\mathcal U_\mu=\mathcal U(z(E);\mu)$ and $\check{\mathcal U}_n=\mathcal U(z(E);\check\mu_n)$, Szeg\H{o} asymptotics hold in $L^2$ (Thm.~8.1 of the second of these references),
\begin{multline}\label{eq:A_CSZ}
\int_e\Big|p_n-\frac{\mathrm{Im}\big(\overline{\mathcal U_\mu}\,\mathfrak B^{n+1}\check{\mathcal U}_{n+1}\big)}{\pi\,\check b_{n+1}w_{\rm ref}}\Big|^2w\,\dd E\to0;
\end{multline}
here $\mathfrak B^{n+1}\check{\mathcal U}_{n+1}/\check b_{n+1}$ is the Jost solution of the torus element. (iv) Every $\sigma\in\mathcal T_e$ has density $w_\sigma=|R|^{1/2}/[\pi|c(\sigma)|\prod_{j=1}^{N_b-1}|E-d_j(\sigma)|]$, with $c(\sigma)\ne0$ and one point $d_j(\sigma)$ in the closure of the $j$th gap, all continuous on $\mathcal T_e$; and $\int_ew_\sigma^{-1}\dd E$, which is $2\pi^2$ times the square of an off-diagonal parameter of $\sigma$, is bounded on $\mathcal T_e$. (v) $\int_{\partial\mathbb D}F(\mathfrak x(\ee^{\ii\theta}))\,\dd\theta/2\pi=\int_eF\omega\,\dd E$, meaning that the covering map carries the uniform measure on the circle to the equilibrium measure. (vi) If $\sigma\in\mathrm{Sz}(e)$ and for every integer $m$ the Jacobi parameters of $\sigma$ at site $n_j+m$ converge to those of $\JJ^\sharp\in\mathcal T_e$ at site $m$, with $\mu^\sharp$ the half-line measure of $\JJ^\sharp$, then $\mathcal U(\,\cdot\,;\sigma_{n_j})\to\mathcal U(\,\cdot\,;\mu^\sharp)$ uniformly on compact subsets of $\mathbb D$.\footnote{The proof below rests on (iii), the $L^2$ Szeg\H{o} asymptotics, which is Thm.~8.1 of the second of these references, with its Thm.~5.2 for the Jost solution and its Lemmas~8.2 and~8.3 for the $H^2$ bound. Item (i) is Thm.~6.1 of the first reference with Thm.~6.5 of the second, (ii) follows from Sec.~5 and Lemma~8.2 of the second, (iv) from Eqs.~(6.7) to~(6.22) and Thm.~6.2 of the first with Lemma~8.3 of the second, (v), a property of the covering map, is Cor.~4.6 of the first, and (vi) is Thm.~5.3 of the second. The properties of $\mathfrak B$ are Thm.~4.4 of the first. Numbers refer to the arXiv versions, arXiv:0810.3273v1 and arXiv:0906.1630v2.}

The phase of $\mathfrak B$ on the bands is $\Theta$,
\begin{equation}\label{eq:A_phase}
\mathfrak B(z(E))=\ee^{\ii\Theta(E)},\qquad E\in\intr e .
\end{equation}
Indeed, with $z$ extended to the lower half-plane as the inverse of $\mathfrak x$, there $\mathfrak B(z(E))=\exp[-\int_{E^+_{N_b}}^Eq(s)R(s)^{-1/2}\dd s]$, that is, $\mathfrak B=\ee^{-G}$ continued to the lower half-plane, with $R^{1/2}>0$ on $(E^+_{N_b},\infty)$. Both sides are analytic, behave as $\mathrm{cap}(e)/E$ for $E\to+\infty$ and have modulus $\ee^{-g_e}$, because $\mathrm{Re}\int_{E^+_{N_b}}^EqR^{-1/2}\dd s$ is harmonic off $e$, grows as $\ln|E|$ and vanishes on $e$, so that it equals $g_e$. The integrand is real on the gaps, whose vanishing integrals of $q|R|^{-1/2}$ return the modulus to $1$, and equals $\ii\pi\omega$ on the lower lip of every band, which gives the phase $\Theta$. On the upper lip the integrand equals $-\ii\pi\omega$, so $\omega(E)=\pi^{-1}\partial_yg_e(E+\ii0)$ on $\intr e$, for every finite union of intervals.

By (ii), $\sqrt w\,\overline{\mathcal U_\mu}=\sqrt{w_{\rm ref}}\,\ee^{-\ii\vartheta_\mu}$ with a measurable phase $\vartheta_\mu$. Inserting this and Eq.~\eqref{eq:A_phase} into Eq.~\eqref{eq:A_CSZ}, with $\mathrm{Im}\,Z=\mathrm{Re}(-\ii Z)$, gives Eq.~\eqref{eq:A_W} on all of $e$, with
\begin{equation}\label{eq:A_Bn}
B_n=\frac{-\ii\,\ee^{\ii(\Theta-\vartheta_\mu)}\check{\mathcal U}_{n+1}}{\pi\check b_{n+1}\sqrt{w_{\rm ref}}},\qquad|B_n|=\frac{1}{\pi\check b_{n+1}\check w_{n+1}^{1/2}},
\end{equation}
where $\check w_n$ is the density of $\check\mu_n$. On a compact $C\subset\intr e$, (iv) bounds $\check w_n$ below uniformly, since the $d_j$ lie in the closed gaps, and compactness of $\mathcal T_e$ bounds $\check b_n$ below. Hence $\sup_n\|B_n\|_{L^\infty(C)}<\infty$.

Precompactness of $\{B_n\}$ in $L^2(C)$ follows from that of $\{\check{\mathcal U}_n\}$, the other factors being a fixed function bounded on $C$ and the bounded numbers $\check b_{n+1}^{-1}$. Given a subsequence $n_j$, first, compactness of $\mathcal T_e$ gives a further subsequence along which the Jacobi matrices of $\check\mu_{n_j}$ converge to some $\JJ^\sharp\in\mathcal T_e$, and (vi), applied to $\check\mu$, gives $\mathcal U(\,\cdot\,;\check\mu_{n_j})\to\mathcal U(\,\cdot\,;\mu^\sharp)$ uniformly on compact subsets of $\mathbb D$; second, by (v), (ii) and (iv), $\int_{\partial\mathbb D}|\mathcal U(\ee^{\ii\theta};\sigma)|^2\dd\theta/2\pi=\int_e(w_{\rm ref}/w_\sigma)\,\omega\,\dd E\le\sup_e(w_{\rm ref}\,\omega)\int_ew_\sigma^{-1}\dd E$ is bounded on $\mathcal T_e$, since $w_{\rm ref}\propto|R|^{1/2}$ and $\omega\propto|R|^{-1/2}$ at the band edges. In finite-gap Szeg\H{o} theory the Jost function is a Blaschke product times an outer function. The Blaschke factor has modulus at most one, and Jensen's inequality bounds the squared modulus of the outer function by the Poisson average of its squared boundary modulus. Integration on concentric circles therefore bounds uniformly the norms in the Hardy space $H^2(\mathbb D)$ of analytic functions with square-integrable boundary values, which, with the first step, gives weak convergence of the boundary values in $L^2(\partial\mathbb D)$; third, on the arcs $A=z(C)$, $|\mathcal U(\,\cdot\,;\sigma)|^2=w_{\rm ref}/w_\sigma$, and $w_{\check\mu_{n_j}}\to w_{\mu^\sharp}$ uniformly on $C$ by (iv), so the $L^2(A)$ norms converge; fourth, weak convergence and convergence of norms give strong convergence in $L^2(A)$, hence in $L^2(C)$, as $z$ is real-analytic on $\intr e$ with nonvanishing derivative. Thus (W) holds.

\paragraph*{Excision and the Christoffel--Darboux representation.}
Two facts localize the problem on the bands. First, $\Pi_\ell$ is a contraction, so $\big|\|\Pi_\ell f_1\|-\|\Pi_\ell f_2\|\big|\le\|f_1-f_2\|$. Second, if $\mu_{\rm pp}=\sum_kc_k\delta_{E_k}$ and $\ind_{\rm pp}$ is the indicator function of the atoms, then $\Pi_\ell(\mathcal E_t\ind_{\rm pp})\to\mathcal E_t\ind_{\rm pp}$ in $L^2(\mu)$, uniformly in $t$, because each atom contributes $\ee^{-\ii E_kt}\,\Pi_\ell\ind_{\{E_k\}}$, which converges by density of polynomials in $L^2(\mu)$, while the atoms with $k>k_0$ carry the small weight $\sum_{k>k_0}c_k$. Now let $\xi\in C_c^\infty(\intr e\setminus S)$ be real, $\Xi_t=\xi\sqrt w\,\ee^{\ii Et}$ and $D_\ell=f_{\ell+1}\otimes f_\ell-f_\ell\otimes f_{\ell+1}$. Since $\mu_{\rm pp}$ does not charge $\intr e$, Eq.~\eqref{eq:A_CD} gives
\begin{multline}\label{eq:A_rep}
\langle\xi\mathcal E_t,\Pi_\ell\,\xi\mathcal E_t\rangle\\
=b_{\ell+1}\!\iint\Xi_t(E)\overline{\Xi_t(E')}\,\frac{D_\ell(E,E')}{E-E'}\,\dd E\,\dd E'.
\end{multline}
The integrand is bounded. If such a kernel is written as a finite sum of terms $h_1(E)h_2(E')/(E-E')$, truncating to $|E-E'|>\epsilon$ and letting $\epsilon\to0$ shows that the integral is the sum of their principal-value integrals, and each obeys
\begin{equation}\label{eq:A_Hilbert}
\Big|\PV\!\iint\frac{h_1(E)\,h_2(E')}{E-E'}\,\dd E\,\dd E'\Big|\le\pi\|h_1\|_2\|h_2\|_2,
\end{equation}
because the Hilbert transform is unitary on $L^2(\mathbb R)$.

\paragraph*{Two oscillatory limits.}
\emph{(R) Non-stationary phase.} Let $\Omega\subset\mathbb R^2$ be a compact rectangle, $\Psi_N\to\Psi$ in $C^1(\Omega)$ with $\nabla\Psi\ne0$ on $\Omega$, and $\mathcal A\subset C(\Omega)$ precompact. Then $\sup_{a\in\mathcal A}|\iint_\Omega a\,\ee^{\ii N\Psi_N}|\to0$. Indeed, $\Omega$ splits into finitely many closed rectangles on each of which one partial derivative of $\Psi$, say $\partial_{E'}\Psi$, has a fixed sign and is bounded away from zero. For large $N$ the map $(E,E')\mapsto(E,\Psi_N)$ is a $C^1$ diffeomorphism of such a rectangle onto its image, converging in $C^1$, and the transported amplitudes ($a$ composed with the inverse of this map, times the Jacobian and the indicator function of the image) form a precompact subset of $L^1(\mathbb R^2)$, on which the Riemann--Lebesgue lemma holds uniformly.

\emph{(P) Plemelj-type limit.} Let $\Omega=I\times I$ with $I$ a compact interval, $\Psi_N\to\Psi$ in $C^2(\Omega)$ with $\Psi_N(E,E)=0$ and $\nabla\Psi\ne0$ on $\Omega$, $\Psi_{\rm d}(E)=\partial_E\Psi(E,E')|_{E'=E}$, and $\mathcal A$ a bounded subset of $C^2_c(\intr\Omega)$. Then, uniformly for $a\in\mathcal A$,
\begin{multline}\label{eq:A_PV}
\PV\!\iint\frac{a\,\ee^{\ii N\Psi_N}}{E-E'}\,\dd E\,\dd E'\\
=\ii\pi\!\int a(E,E)\sgn\Psi_{\rm d}(E)\,\dd E+o(1).
\end{multline}
To see this, write $a(E,E')=a(E,E)\zeta(E-E')+r(E,E')$, with $\zeta\in C_c^\infty(\mathbb R)$ even, of small support and equal to $1$ near $0$. As $\mathcal A$ is bounded in $C^2$, the family $r/(E-E')$ is bounded and equicontinuous, and (R) disposes of it. This step is where two derivatives of the amplitude are needed. In the first term set $E'=E-y$ and change variables to $s=\Psi_N(E,E-y)$. The $y$ derivative of $s$ at zero tends uniformly to $\Psi_{\rm d}(E)$, because $\Psi_N(E,E)=0$. On the compact support of $a(E,E)$ this derivative is bounded away from zero, so a sufficiently small cutoff gives a $C^2$ inverse $y=y_{N,E}(s)$ with a common neighbourhood of $s=0$. Factoring $y(s)=s\int_0^1y'(\lambda s)\,\dd\lambda$ gives
\begin{equation}\label{eq:A_inverse_pv}
\frac{y'(s)}{y(s)}-\frac1s
=\frac{\int_0^1\lambda y''(\lambda s)\,\dd\lambda}{\int_0^1y'(\lambda s)\,\dd\lambda}.
\end{equation}
The denominator is bounded away from zero. The $C^2$ convergence of the phases gives uniform bounds and equicontinuity of this quotient in the transformed neighbourhood. Subtract a fixed smooth even cutoff of $1/s$ there. Away from zero, the remaining transformed density with the transported cutoff is regular, and near zero its regular part is the quotient in Eq.~\eqref{eq:A_inverse_pv}. These densities have uniformly compact support and are precompact in $L^1$, so their oscillatory integrals vanish uniformly. Excluding $|y|\le\epsilon$ gives the same transformed principal value as a symmetric exclusion in $s$, since the two image cutoffs have asymptotically equal absolute lengths. The fixed cutoff of $1/s$ contributes $\ii\pi$, with orientation $\sgn\Psi_{\rm d}(E)$. This proves Eq.~\eqref{eq:A_PV} uniformly in the stated amplitudes.

\paragraph*{Local limit.}
Let $u>0$ and $t_\ell/\ell\to1/u$. The threshold set $T_u=\{E\in\intr e:v(E)=u\}$ is finite, as $\omega$ is real-analytic on each band and diverges at its edges. Let $C\subset\intr e\setminus(S\cup T_u)$ be a finite union of compact intervals, $\xi\in C_c^\infty$ real with $\supp\xi\subset\intr C$, and $\delta>0$. We show that there are smooth functions $B^\delta_n$ and $r_\delta$ on $C$, depending only on $\delta$ and $C$, such that
\begin{multline}\label{eq:A_local}
\langle\xi\mathcal E_{t_\ell},\Pi_\ell\,\xi\mathcal E_{t_\ell}\rangle=\pi\!\int\xi^2r_\delta^2\,b_{\ell+1}\beta^\delta_\ell\,\ind[v<u]\,\dd E\\
+\Order(\delta)+o(1),
\end{multline}
with $\beta^\delta_\ell=\mathrm{Im}(B^\delta_{\ell+1}\overline{B^\delta_\ell}\,\ee^{\ii\Theta})$, $\Order(\delta)$ uniform in $\ell$, and $o(1)$ referring to $\ell\to\infty$ at fixed $\delta$.

\emph{Step 1 (smoothing).} The set $\{B_n\}$ is bounded in $L^\infty(C)$ and precompact in $L^2(C)$, hence uniformly continuous under translations in $L^2$ (the Kolmogorov--Riesz criterion). Mollification at a fixed scale gives $B^\delta_n$ with $\|B_n-B^\delta_n\|_{L^2(C)}\le\delta$, $\|B^\delta_n\|_\infty\le\sup_m\|B_m\|_\infty$ and $\|B^\delta_n\|_{C^2(C)}\le M_\delta$ for all $n$. Likewise $r_\delta\in C^\infty(C)$ with $\|\sqrt w-r_\delta\|_{L^2(C)}\le\delta$ and $\|r_\delta\|_\infty\le\|\sqrt w\|_{L^\infty(C)}$. With $\hat f_n=\mathrm{Re}(B_n\ee^{\ii n\Theta})$, $f^\delta_n=\mathrm{Re}(B^\delta_n\ee^{\ii n\Theta})$ and $\Xi^\delta_t=\xi r_\delta\ee^{\ii Et}$, the identity $\Xi_tf_n-\Xi^\delta_tf^\delta_n=(\Xi_t-\Xi^\delta_t)(f_n-\hat f_n)+(\Xi_t-\Xi^\delta_t)\hat f_n+\Xi^\delta_t(f_n-\hat f_n)+\Xi^\delta_t(\hat f_n-f^\delta_n)$ gives $\|\Xi_tf_n-\Xi^\delta_tf^\delta_n\|_2=o(1)+\Order(\delta)$, uniformly in $t$. The numerator in Eq.~\eqref{eq:A_rep} is a sum of two products $h_1(E)h_2(E')$ of factors with $L^2$ norms at most $\|\xi\sqrt w\|_\infty+\Order(\delta)+o(1)$. Writing $h_1h_2-h^\delta_1h^\delta_2=(h_1-h^\delta_1)h_2+h^\delta_1(h_2-h^\delta_2)$, Eq.~\eqref{eq:A_Hilbert} and $b_{\ell+1}\le\Lambda_{\rm c}$ show that replacing $(\Xi,f)$ by $(\Xi^\delta,f^\delta)$ changes Eq.~\eqref{eq:A_rep} by $\Order(\delta)+o(1)$. Steps~2 to~5 evaluate this smoothed version of Eq.~\eqref{eq:A_rep}.

\emph{Step 2 (decomposition).} Expanding $f^\delta_n=\frac12(B^\delta_n\ee^{\ii n\Theta}+\text{c.c.})$ splits $D^\delta_\ell=f^\delta_{\ell+1}\otimes f^\delta_\ell-f^\delta_\ell\otimes f^\delta_{\ell+1}$ as $D^+_\ell+D^-_\ell$, with $D^\pm_\ell=\frac12\mathrm{Re}\{\Gamma^\pm_\ell\,\ee^{\ii(\ell+1)[\Theta(E)\pm\Theta(E')]}\}$ and
\begin{equation}\label{eq:A_split}
\begin{split}
\Gamma^-_\ell&=B^\delta_{\ell+1}\otimes\big(\overline{B^\delta_\ell}\,\ee^{\ii\Theta}\big)-\big(B^\delta_\ell\,\ee^{-\ii\Theta}\big)\otimes\overline{B^\delta_{\ell+1}},\\
\Gamma^+_\ell&=B^\delta_{\ell+1}\otimes\big(B^\delta_\ell\,\ee^{-\ii\Theta}\big)-\big(B^\delta_\ell\,\ee^{-\ii\Theta}\big)\otimes B^\delta_{\ell+1}.
\end{split}
\end{equation}
On the diagonal $\Gamma^+_\ell(E,E)=0$ and $\Gamma^-_\ell(E,E)=2\ii\beta^\delta_\ell(E)$.

\emph{Step 3 (sum phases).} By the $C^2$ bounds, $\Gamma^+_\ell/(E-E')$ is bounded and equicontinuous. With the factor $\ee^{\ii t_\ell(E-E')}$, $D^+_\ell$ carries the phases $(\ell+1)\{\pm[\Theta(E)+\Theta(E')]+(E-E')/u_\ell\}$, with $u_\ell=(\ell+1)/t_\ell\to u$. Their limits have $\partial_{E'}=-\pi\omega(E')-1/u<0$ for the upper sign and $\partial_E=\pi\omega(E)+1/u>0$ for the lower one, so by (R), with precompactness from the Arzel\`a--Ascoli theorem, $D^+_\ell$ contributes $o(1)$.

\emph{Step 4 (difference phases off the diagonal).} On a diagonal block $I\times I$, with $I$ a component interval of $C$, $[\Gamma^-_\ell(E,E')-\Gamma^-_\ell(E,E)]/(E-E')$ is bounded and equicontinuous. It carries the phases $(\ell+1)\Psi^\pm_\ell$, with $\Psi^\pm_\ell=\pm[\Theta(E)-\Theta(E')]+(E-E')/u_\ell$, whose limits have gradients $\nabla\Psi^\pm=(1/u\mp\pi\omega(E),\pm\pi\omega(E')-1/u)$. $\nabla\Psi^-$ never vanishes, and $\nabla\Psi^+$ vanishes only if $E$ and $E'$ both lie in $T_u$, which $C$ avoids, so (R) gives $o(1)$. On blocks $I\times I'$ with $I\ne I'$ the kernel $1/(E-E')$ is smooth, and the whole smoothed version of Eq.~\eqref{eq:A_rep} is $o(1)$ there by the same gradients.

\emph{Step 5 (diagonal part).} What remains is, on each block $I\times I$,
\begin{multline}\label{eq:A_diag}
-b_{\ell+1}\!\iint\xi(E)\xi(E')r_\delta(E)r_\delta(E')\beta^\delta_\ell(E)\,\ee^{\ii t_\ell(E-E')}\\
\times\frac{\sin\{(\ell+1)[\Theta(E)-\Theta(E')]\}}{E-E'}\,\dd E\,\dd E'.
\end{multline}
Writing $\sin X\,\ee^{\ii Y}=[\ee^{\ii(Y+X)}-\ee^{\ii(Y-X)}]/(2\ii)$ produces the phases $(\ell+1)\Psi^\pm_\ell$ of Step 4, which vanish on the diagonal, with $\Psi^\pm_{\rm d}=1/u\mp\pi\omega$. By (P) the result is $-\frac\pi2b_{\ell+1}\int\xi^2r_\delta^2\beta^\delta_\ell[\sgn(1/u-\pi\omega)-\sgn(1/u+\pi\omega)]\,\dd E+o(1)$, and the bracket equals $-2\,\ind[v<u]$ on $C$, which gives Eq.~\eqref{eq:A_local}.

\paragraph*{Normalization.}
Let $C\subset\intr e\setminus S$ be a finite union of compact intervals, with $B^\delta_n$ and $r_\delta$ as above. For every real $\xi\in C_c^\infty$ with $\supp\xi\subset\intr C$,
\begin{equation}\label{eq:A_norm}
\pi\!\int\xi^2r_\delta^2\,b_{\ell+1}\beta^\delta_\ell\,\dd E=\int\xi^2w\,\dd E+\Order(\delta)+o(1).
\end{equation}
Take $u>\max\{\max_Cv,\,4\Lambda_{\rm c}\}$, so that $T_u\cap C=\emptyset$ and the indicator function in Eq.~\eqref{eq:A_local} equals $1$ on $C$. Equation~\eqref{eq:A_local} with $t_\ell=\ell/u$ then evaluates $\|\Pi_\ell(\xi\mathcal E_{\ell/u})\|^2$ as the left side of Eq.~\eqref{eq:A_norm}. On the other hand, $\xi\mathcal E_t=\mathcal E_t\Pi_m\xi+\mathcal E_t(\xi-\Pi_m\xi)$ with $m=\lfloor\ell/2\rfloor$. The second term has norm $\|\xi-\Pi_m\xi\|\to0$, by density of polynomials. The first is $\ee^{-\ii Ht}$ applied to a vector on the Krylov sites $n\le\ell/2$. For $t=\ell/u\le\ell/(4\Lambda_{\rm c})$ the Krylov sites beyond $\ell$ lie farther than $\ell/2\ge2\Lambda_{\rm c}t$ from the sites $n\le\ell/2$, and by Eq.~\eqref{eq:A_lightcone} with $\beta=2$ the part of the first term beyond site $\ell$ has norm at most $(m+1)^{1/2}\|\xi\|\,C_2\ee^{-c_2\ell/2}(1-\ee^{-2c_2})^{-1/2}\to0$. Hence $\|\Pi_\ell(\xi\mathcal E_{\ell/u})\|^2\to\|\xi\|^2=\int\xi^2w\,\dd E$. The normalization $\pi b_{\ell+1}\beta^\delta_\ell\simeq1$ is never needed pointwise. The normalization enters only in the integrated form~\eqref{eq:A_norm}, fixed by the light cone.

\paragraph*{Conclusion.}
Fix $u>0$. Given $t_k\to\infty$, let $\ell_k=\lceil ut_k\rceil-1$, so that $\sum_{n<ut_k}|\varphi_n(t_k)|^2=\Phi_{\ell_k}(t_k)$, and pass to a subsequence along which the $\ell_k$ increase strictly. Setting $t_\ell=t_k$ for $\ell=\ell_k$ and $t_\ell=(\ell+1)/u$ otherwise gives $t_\ell/\ell\to1/u$. It therefore suffices to show that $\Phi_\ell(t_\ell)\to\mu_{\rm ac}(\{v<u\})+\mu_{\rm pp}(\mathbb R)$ whenever $t_\ell/\ell\to1/u$, since every sequence of times then has a subsequence along which the left side of Eq.~\eqref{eq:velocity_law} converges to this value.

Given $\epsilon>0$, choose $\xi=\xi_++\xi_-\in C_c^\infty(\intr e\setminus(S\cup T_u))$ with $0\le\xi\le1$ and $\mu_{\rm ac}(\{\xi<1\})<\epsilon$, where $\xi_\pm$ have disjoint supports, $\supp\xi_+\subset\{v<u\}$ and $\supp\xi_-\subset\{v>u\}$. Such a choice is possible because $\intr e\setminus(S\cup T_u)$ is a finite union of open intervals, on each of which $v-u$ has a fixed sign, while the finite set $S\cup T_u$ and the band edges carry no weight of $\mu_{\rm ac}$. Fix $\delta$, a finite union $C$ of compact intervals in $\intr e\setminus(S\cup T_u)$ whose interior contains $\supp\xi$, and the corresponding $B^\delta_n$ and $r_\delta$. In $\mathcal E_t=\xi\mathcal E_t+(1-\xi)\mathcal E_t(1-\ind_{\rm pp})+\mathcal E_t\ind_{\rm pp}$ the middle term has norm below $\sqrt\epsilon$, and the cross term between $\xi\mathcal E_t$ and the atoms vanishes in the limit, since $\Pi_\ell(\mathcal E_t\ind_{\rm pp})\to\mathcal E_t\ind_{\rm pp}$ and the supports are disjoint. With $\xi^2\ind[v<u]=\xi_+^2$, the excision facts, Eq.~\eqref{eq:A_local} for $\xi$ and Eq.~\eqref{eq:A_norm} for $\xi_+$, with the same $B^\delta_n$ and $r_\delta$, give
\begin{equation}\label{eq:A_eval}
\Phi_\ell(t_\ell)=\int\xi_+^2w\,\dd E+\mu_{\rm pp}(\mathbb R)+\Order(\sqrt\epsilon+\delta)+o(1),
\end{equation}
and $\int\xi_+^2w\,\dd E$ lies within $\epsilon$ of $\mu_{\rm ac}(\{v<u\})$. Letting $\ell\to\infty$, then $\delta\to0$, then $\epsilon\to0$ proves Eq.~\eqref{eq:velocity_law}.

Each level set of $v$ in $\intr e$ is finite, so the limit $F(u)=\mu_{\rm ac}(\{v<u\})+\mu_{\rm pp}(\mathbb R)$ is continuous for $u>0$, and the depth distribution $\sum_n|\varphi_n(t)|^2\delta_{n/t}$ converges weakly to the image of $\mu_{\rm ac}$ under $v$ plus the mass $\mu_{\rm pp}(\mathbb R)$ at zero. The threshold is thus a statement about the integrated projection $\Phi_\ell$, while individual amplitudes $\varphi_n(t)$ can keep oscillations that $\Phi_\ell$ does not resolve. For the slope, with $F_t(u)=\sum_{n<ut}|\varphi_n(t)|^2$,
\begin{equation}\label{eq:A_layer}
\frac{K(t)}{t}=\sum_n\frac nt\,|\varphi_n(t)|^2=\int_0^\infty\big[1-F_t(u)\big]\,\dd u,
\end{equation}
and Eq.~\eqref{eq:A_lightcone} with $\beta=2$ gives $1-F_t(u)\le C_2^2\ee^{-2c_2ut}/(1-\ee^{-2c_2})$ for $u\ge2\Lambda_{\rm c}$. Dominated convergence gives $K(t)/t\to\int_0^\infty\mu_{\rm ac}(\{v\ge u\})\,\dd u=\int_ev\,w\,\dd E$, which is Eq.~\eqref{eq:slope}.\qed

\section{Proof of Proposition~\ref{prop:measure}}\label{app:measure}

This appendix proves the three parts of Proposition~\ref{prop:measure} in turn, establishing uniform weight stability, strict monotonicity under support enlargement, and the logarithmic resolution depth.

\paragraph*{(a) Stability.}
The measures $\mu$ and $\tilde\mu$ are both probabilities. For every polynomial of degree at most $\ell$, its squared error in approximating $\ee^{-\ii Et}$ under $\tilde\mu$ lies between $1-\delta$ and $1+\delta$ times its squared error under $\mu$. Taking the minima in Eq.~\eqref{eq:depth_projection} preserves both inequalities,
\begin{equation}\label{eq:B_stab}
(1-\delta)(1-\Phi_\ell)\le1-\tilde\Phi_\ell\le(1+\delta)(1-\Phi_\ell).
\end{equation}
Summing gives $(1-\delta)K(t)\le\tilde K(t)\le(1+\delta)K(t)$. The same comparison therefore controls the probability of reaching any depth and the Krylov complexity without a time restriction.\qed
\paragraph*{(b) Monotonicity in the support.}
For a finite union of intervals $e$ of positive length, $g_e$ is continuous on $\mathbb C$, vanishes on $e$, is positive and harmonic off $e$ and equals $\ln|E|-\ln\mathrm{cap}(e)+o(1)$ at infinity. By the computation after Eq.~\eqref{eq:A_phase}, $\omega_e(E)=\pi^{-1}\partial_yg_e(E+\ii0)$ on $\intr e$. The charge density on the bands is the normal derivative of the potential, and both faces of a band contribute equally to this density. Let $e\subset e'$ and $\Delta g=g_e-g_{e'}$. This function is harmonic on $\bar{\mathbb C}\setminus e'$, including at infinity, vanishes on $e$ and equals $g_e\ge0$ on $e'\setminus e$, so $\Delta g\ge0$ by the minimum principle and, for $E\in\intr e$,
\begin{equation}\label{eq:B_mono}
\omega_e(E)-\omega_{e'}(E)=\pi^{-1}\partial_y\Delta g(E+\ii0)\ge0 .
\end{equation}
If $e'\setminus e$ contains an interval, $\Delta g$ is positive there, and by the strong maximum principle on the connected domain $\bar{\mathbb C}\setminus e'$ it is positive everywhere off $e'$. At $E_0\in\intr e$ the Schwarz reflection principle extends $\Delta g$ across $\intr e$ to a harmonic function odd under complex conjugation, $\Delta g=\mathrm{Im}\,\mathcal F$ with $\mathcal F=\sum_{j\ge1}\gamma_j(E-E_0)^j$ holomorphic near $E_0$ and all $\gamma_j$ real, so that $\partial_y\Delta g(E_0+\ii0)=\gamma_1$. If $\gamma_1$ vanished, the first nonzero term would give $\Delta g\simeq\gamma_j\,\mathrm{Im}\,(E-E_0)^j$ near $E_0$ with $j\ge2$, which changes sign in the upper half-plane. Hence $\gamma_1>0$, which is Hopf's lemma in this setting, and $\omega_{e'}<\omega_e$ and $v_{e'}>v_e$ at every point of $\intr e$.

\paragraph*{(c) Resolution depth.}
Superscripts $(0)$ and $(\eta)$ mark quantities of $\mu_0$ and $\mu_\eta$. A probability measure $\mu_0$ whose compact support $e_0$ has positive capacity is regular if $(b_1\cdots b_n)^{1/n}\to\mathrm{cap}(e_0)$, that is, if the leading coefficients $1/(b_1\cdots b_n)$ of its orthonormal polynomials grow at the rate set by the capacity of the support. This property holds, for instance, when $e_0$ is a finite union of intervals of positive length and the density of $\mu_0$ is positive almost everywhere on $e_0$. We take $e_0$ regular for the Dirichlet problem, which means that $g_{e_0}$ is continuous and vanishes on $e_0$. Every finite union of intervals of positive length is regular in this sense. Nothing else about $e_0$ is used below, so part (c) holds for regular measures on every compact set regular for the Dirichlet problem, Cantor sets of that kind included. Let $\JJ_0$ and $\JJ_\eta$ be the Jacobi matrices of $\mu_0$ and $\mu_\eta$, and $\Lambda_{\rm c}=\tfrac12[\max(e_0\cup F)-\min(e_0\cup F)]$, so that both matrices, shifted by the midpoint $c$ of the smallest interval containing $e_0\cup F$, have norm at most $\Lambda_{\rm c}$. Regularity gives two growth estimates~\cite{stahl1992general}. For every $\theta>0$ there is $C_\theta$ with
\begin{equation}\label{eq:B_BW}
|p^{(0)}_n(E)|\le C_\theta\,\ee^{n[g_{e_0}(E)+\theta]},\qquad E\in F,\ n\ge0,
\end{equation}
and $|p^{(0)}_n(E)|^{1/n}\to\ee^{g_{e_0}(E)}$ for $E$ outside the convex hull of $e_0$. As $F$ is compact and at positive distance from $e_0$, $g_*=\max_Fg_{e_0}>0$.

\emph{Lanczos coefficients.} Let $\eta_n=\eta\,\ee^{2n(g_*+\theta)}$ and $\eta\le\frac12$. In the basis $p^{(0)}_0,\dots,p^{(0)}_n$ the Gram matrix of $\mu_\eta$ is $(1-\eta)(\mathrm{Id}+M)$, with $M_{jl}=\frac{\eta}{1-\eta}\int p^{(0)}_jp^{(0)}_l\,\dd\mu_F$, and Eq.~\eqref{eq:B_BW} gives $|M_{jl}|\le2\eta C_\theta^2\ee^{(j+l)(g_*+\theta)}$, hence $\|M\|_{\rm HS}\le C'_\theta\eta_n$ for the Hilbert--Schmidt norm. Let $\mathrm{Id}+M=\mathsf L\mathsf L^{\rm T}$ be the Cholesky factorization, which orthonormalizes the first $n+1$ polynomials of $\mu_0$ with respect to $\mu_\eta$, with $\mathsf L=\mathrm{Id}+X$ lower triangular and positive on the diagonal. Then $X=\mathrm{low}(M-XX^{\rm T})$, where $\mathrm{low}$ keeps the strictly lower triangle and half the diagonal. Since $\|\mathrm{low}(A)\|_{\rm HS}\le\|A\|_{\rm HS}$, the contraction principle gives $\|X\|_{\rm HS}\le2\|M\|_{\rm HS}$ when $\|M\|_{\rm HS}\le\frac18$, so this block of orthogonalizations is stable below the threshold, where $\eta_n$ is small. The orthonormal polynomials of $\mu_\eta$ are $(1-\eta)^{-1/2}\mathsf L^{-1}(p^{(0)}_0,\dots,p^{(0)}_n)^{\rm T}$, with positive leading coefficients. Multiplying by $E$ and using the recursion of $\mu_0$ shows that the rows $j<n$ of the Jacobi matrix of $\mu_\eta$ coincide with those of $\mathsf L^{-1}\JJ_0^{(n)}\mathsf L$, where $\JJ_0^{(n)}$ is the truncation of $\JJ_0$ to the Krylov sites $\le n$, because the recursion adds a multiple of $p^{(0)}_{n+1}$ only in row $n$ and $\mathsf L^{-1}$ is lower triangular. Since $\mathsf L^{-1}\JJ_0^{(n)}\mathsf L-\JJ_0^{(n)}=\mathsf L^{-1}[\JJ_0^{(n)},X]$ and $\|\mathsf L^{-1}\|\le2$, where $[\JJ_0^{(n)},X]=[\JJ_0^{(n)}-c,X]$ with the midpoint $c$ defined above, for $m<n$
\begin{equation}\label{eq:B_param}
|a^{(\eta)}_m-a^{(0)}_m|,\ |b^{(\eta)}_{m+1}-b^{(0)}_{m+1}|\le8\Lambda_{\rm c}\|M\|_{\rm HS}\le C_\theta\eta_n
\end{equation}
whenever $\eta_n\le1/C_\theta$. The differences of the Lanczos coefficients are bounded by $2\Lambda_{\rm c}$, so after enlarging $C_\theta$ Eq.~\eqref{eq:B_param} holds for every $n$, showing that the Lanczos coefficients of $\mu_\eta$ and $\mu_0$ agree to within $C_\theta\eta\,\ee^{2n(g_*+\theta)}$ up to depth $n$.

\emph{Time window.} Both Jacobi matrices have their spectra in the smallest interval containing $e_0\cup F$, of half-width $\Lambda_{\rm c}$, so the light cone~\eqref{eq:A_lightcone} holds for both with this $\Lambda_{\rm c}$. Take $n=\lfloor(1-\theta_1/2)n_*\rfloor$ and $T=(1-\theta_1)n_*/\Lambda_{\rm c}$. Choose $\beta>1$ with $\beta(1-\theta_1)<1-\theta_1/2$ and $\theta>0$ with $(1-\theta_1/2)(1+\theta/g_*)<1$. Throughout $|t|\le T$, $n-1\ge\beta\Lambda_{\rm c}|t|$ for small $\eta$, and the bound in Eq.~\eqref{eq:B_param} is $\Order(\eta^c)$ for some $c>0$. In Duhamel's formula for the difference of the states evolved from site zero, the difference of the matrices acting on the sites below $n-1$ is bounded by $3C_\theta\eta^c$. On the remaining sites this difference is bounded by $2\Lambda_{\rm c}$, and the norm there of the evolving reference state is $\Order(\ee^{-c_\beta n})$ by Eq.~\eqref{eq:A_lightcone}. The difference of the two states therefore has norm $\Order(|t|[\eta^c+\ee^{-c_\beta n}])$. In the difference of their Krylov complexities the first $n$ sites contribute at most $2n$ times this norm, and the sum over the remaining sites is $\Order(n\ee^{-2c_\beta n})$. Both bounds vanish uniformly on $[-T,T]$ as $\eta\to0$.

\emph{Sharp concentration and the coefficient change.} In the orthonormal basis of $\mu_0$, the numerator of Eq.~\eqref{eq:resolution_fraction} is $(1-\eta)$ times the quadratic form of $M$, and the normalization uses $(1-\eta)(\mathrm{Id}+M)$. Hence $S_n=\|M\|/(1+\|M\|)$. The existing bound on $M$ gives the limit for $n\le(1-\theta_1)n_*$. To obtain the converse, put $k$ roots in $e_0$ at equilibrium quantiles and denote the corresponding monic polynomial by $Q_k$. The counting distribution of the roots tends to the equilibrium measure of $e_0$. At any maximizer $E_*\in F$ of $g$, this convergence gives $k^{-1}\ln|Q_k(E_*)|\to\ln\mathrm{cap}(e_0)+g_*$. On $e_0$, the limsup of $k^{-1}\ln\|Q_k\|_{\infty,e_0}$ is at most $\ln\mathrm{cap}(e_0)$. Indeed, take a convergent subsequence of maximizing points, truncate the logarithmic kernel below at a finite level, and then remove that truncation. The logarithmic potential of the equilibrium measure is constant on $e_0$. Thus for any $0<\epsilon<g_*$ there is a fixed $k$ and a polynomial $P=Q_k/\|Q_k\|_{\infty,e_0}$ with $|P(E)|>\ee^{k(g_*-\epsilon)}$ on a neighbourhood of $E_*$ of positive $\mu_F$ measure. The power $P^{\lfloor n/k\rfloor}$ has norm at most one in $L^2(\mu_0)$ and squared norm on $F$ at least $c_\epsilon\ee^{2n(g_*-\epsilon)}$. Testing the quadratic form of $M$ with this polynomial proves $S_n\to1$ at $n\ge(1+\theta_1)n_*$ with $\epsilon$ small enough.

For the coefficient statement take $n=\lceil(1+\theta_1/2)n_*\rceil$ and identify a maximizing unit vector $v_n$ with its first $n+1$ coordinates in the $\mu_\eta$ chain. Choose a fixed real polynomial $R$ with $|R|\le1/8$ on $e_0$ and $|R-1|\le1/8$ on $F$. Polynomial approximation of the indicator on the separated compact sets gives such an $R$. Then
\begin{equation}\label{eq:resolve_coefficients}
\|(R(\JJ_\eta)-R(\JJ_0))v_n\|
\ge \tfrac78\sqrt{S_n}-\tfrac18.
\end{equation}
A telescoping expansion of the powers in $R$ bounds the left side by a fixed constant times the largest change of a Jacobi coefficient through depth $n+\deg R$. Each intermediate vector is supported within this depth and the two matrices have bounded norm. Since $n+\deg R\le\lceil(1+\theta_1)n_*\rceil$ for small $\eta$, at least one coefficient at or before the depth $\lceil(1+\theta_1)n_*\rceil$ changes by a fixed amount. The argument uses no density of $\mu_F$ and no lower bound on the original off-diagonal coefficients.

\emph{Polynomials at an energy of the added band.} The local comparison in Fig.~\ref{fig:electrostatics}(b) concerns a point $E_*\in F$ outside the convex hull of $e_0$ near which $\mu_F$ has a density bounded below, $\mu_F\ge c'\dd E$ on an interval $I\subset F$ with endpoint $E_*$. Let $g=g_{e_0}(E_*)$. By the Christoffel variational principle~\cite{simon2008cd}, $\mathsf K_n(E_*,E_*)^{-1}=\min\{\int|f|^2\dd\mu:\deg f\le n,\ f(E_*)=1\}$, so $\mathsf K_n(E_*,E_*)$ decreases as $\mu$ increases. For $\dd E$ on $I$ the Legendre polynomials give $\mathsf K_n(E_*,E_*)=(n+1)^2/|I|$ at the endpoint, and $\mu_\eta\ge \eta c'\,\dd E$ on $I$, so
\begin{equation}\label{eq:B_pw}
|p^{(\eta)}_n(E_*)|^2\le\mathsf K^{(\eta)}_n(E_*,E_*)\le\frac{(n+1)^2}{\eta\,c'|I|},
\end{equation}
whereas $|p^{(0)}_n(E_*)|=\ee^{n[g+o(1)]}$. For $n\ge(1+\theta_2)\ln(1/\eta)/(2g)$, with $\theta_2>0$ fixed, $\eta\ge\ee^{-2ng/(1+\theta_2)}$, and therefore
\begin{equation}\label{eq:B_sep}
|p^{(0)}_n(E_*)|^2\ge c'|I|(n+1)^{-2}\ee^{2n[g\theta_2/(1+\theta_2)-o(1)]}\,|p^{(\eta)}_n(E_*)|^2,
\end{equation}
an exponentially large separation in $n$ (immediate when $p^{(\eta)}_n(E_*)=0$). The same holds whenever $\mathsf K_n(E_*,E_*)$ of $\mu_F$ grows at most polynomially in $n$. Thus Eq.~\eqref{eq:B_param} controls the coefficient changes below the resolution depth, while above the stated threshold the two degree-$n$ polynomials are exponentially separated at $E_*$.\qed

\section{Lommel spectral data, fibres and long strings}\label{app:fibre}

This appendix derives the single-fibre statements of Secs.~\ref{sec:model_fibres} and~\ref{sec:fibre}. On $n\ge1$, $S\ket n=\ket{n+1}$ is the shift and $N\ket n=n\ket n$, so that $H_0=V_0+\chi[N+\tfrac x2(S+S^\dagger)]$ in the gauge of Eq.~\eqref{eq:meson_chain}.

\begin{figure}[t]
\centering
\includegraphics[width=\columnwidth]{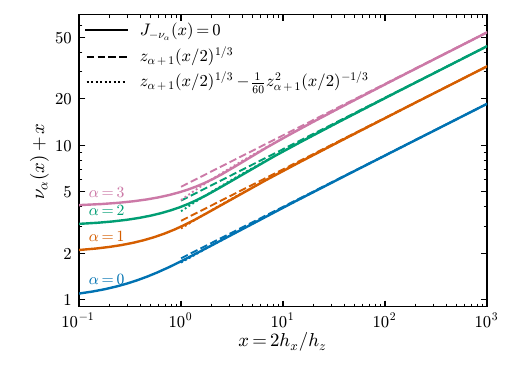}
\caption{Zero-momentum meson levels from strong to weak confinement. Solid lines show $\nu_\alpha(x)+x$, with $\nu_\alpha(x)$ the zeros of $\nu\mapsto J_{-\nu}(x)$, for $\alpha=0,\dots,3$. The shift by $x$ measures the energy of meson $\alpha$ from the bottom $V_0-2h$ of the two-kink continuum without tension, in units of $\chi$. At strong confinement $\nu_\alpha\to\alpha+1$, the energy of the length state $\ket{\alpha+1}$. At weak confinement the levels approach $z_{\alpha+1}(x/2)^{1/3}$ (dashed), with $z_j$ the magnitudes of the zeros of the Airy function, the spectrum of two kinks bound by the tension in the continuum limit (Sec.~\ref{sec:fibre_lommel}). The next order of Eq.~\eqref{eq:airy} (dotted) lowers the relative deviation at $x=10$ from between $1.4$ and $4.5\%$ to below $0.5\%$.}
\label{fig:airy}
\end{figure}

\paragraph*{Lommel spectral data.}
With $E=V_0+\chi\nu$ and $\psi(0)\equiv0$, the eigenvalue equation of $H_0$ is
\begin{equation}\label{eq:C_rec}
\tfrac x2\big[\psi(n+1)+\psi(n-1)\big]=(\nu-n)\,\psi(n).
\end{equation}
By the recursion $J_{\mu-1}+J_{\mu+1}=(2\mu/x)J_\mu$~\cite{watson1944}, Eq.~\eqref{eq:C_rec} is solved for all $n\in\mathbb Z$ by $f_n=(-1)^nJ_{n-\nu}(x)$, which decays faster than any exponential as $n\to\infty$, and by $J_{\nu-n}(x)$, which grows factorially [$(-1)^nY_{n-\nu}(x)$ for integer $\nu$]. $H_0$ has compact resolvent since $V(n)\to\infty$, and its bounded hopping makes the square-summable solution unique up to a factor. Hence $E$ is a level exactly when $f$ obeys the wall condition $f_0=J_{-\nu}(x)=0$, the meson is $\psi_\alpha\propto f$, and every level is simple, since a solution is fixed by $\psi(1)$. For non-real $\zeta=V_0+\chi\nu$, $f$ solves Eq.~\eqref{eq:C_rec} for $n\ge2$ and misses at $n=1$ only the term $hf_0$ removed by the wall, $(H_0-\zeta)f=-hf_0\ket1$, so that the Weyl function, the diagonal resolvent element of the shortest string, is
\begin{equation}\label{eq:C_weyl}
\begin{split}
m_1(\zeta)&=\bra1(H_0-\zeta)^{-1}\ket1
=-\frac{f_1}{hf_0}=\frac{J_{1-\nu}(x)}{h\,J_{-\nu}(x)} .
\end{split}
\end{equation}
As $m_1=\sum_\alpha w^{(1)}_\alpha/(E_\alpha-\zeta)$ has simple poles with positive spectral weights, the zeros of $\nu\mapsto J_{-\nu}(x)$ are real and simple and $J_{1-\nu_\alpha}(x)\neq0$. The residue at $E_\alpha$ gives $w^{(1)}_\alpha=-(2/x)J_{1-\nu_\alpha}(x)/\partial_\nu J_{-\nu}(x)|_{\nu_\alpha}$, and $w^{(r)}_\alpha=w^{(1)}_\alpha(f_r/f_1)^2$ is Eq.~\eqref{eq:lommel_w}. Equating $w^{(1)}_\alpha$ with $f_1^2/\sum_nf_n^2$ gives the norm $\sum_{n\ge1}J_{n-\nu_\alpha}(x)^2=-\tfrac x2J_{1-\nu_\alpha}(x)\,\partial_\nu J_{-\nu}(x)|_{\nu_\alpha}$. This derivation is the characteristic-function construction of Refs.~\cite{stampach2013,stampach2015} in the present gauge. The Lanczos data of $\ket1$ are $a_{n-1}=V(n)$ and $b_n=h$, so $p_n=\tfrac{2(\nu-n)}{x}p_{n-1}-p_{n-2}$, and $(-1)^np_n$ obeys the Lommel recursion with the initial values of $R_{n,1-\nu}(x)$, so that $p_n=(-1)^nR_{n,1-\nu}(x)$. Since $\psi_\alpha(r)=p_{r-1}(E_\alpha)\psi_\alpha(1)$, the bracket of Eq.~\eqref{eq:ldos} is a Lommel polynomial, $J_{r-\nu_\alpha}(x)/J_{1-\nu_\alpha}(x)=R_{r-1,1-\nu_\alpha}(x)$.
At weak confinement, $x\to\infty$, inverting the expansion of the Bessel zeros at large order gives
\begin{equation}\label{eq:airy}
\nu_\alpha(x)=-x+z_{\alpha+1}\Big(\frac x2\Big)^{1/3}-\frac{z_{\alpha+1}^2}{60}\Big(\frac x2\Big)^{-1/3}+\Order\big(x^{-1}\big),
\end{equation}
with $-z_j$ the $j$th zero of the Airy function $\mathrm{Ai}$. The first two terms are the Airy levels of Sec.~\ref{sec:fibre_lommel}, and Fig.~\ref{fig:airy} compares the Airy levels and the next order with the exact levels.

\paragraph*{Bounded complexity of one fibre.}
Let $\mu=\sum_{\alpha\ge0}w_\alpha\delta_{E_\alpha}$ be a pure-point measure with increasing atoms. In Eq.~\eqref{eq:depth_projection} take for $f$ the polynomial of degree $\ell$ that interpolates $\ee^{-\ii Et}$ at a set $I_\ell$ of $\ell+1$ atoms. Since the interpolated values have unit modulus, $|f(E_\alpha)|$ is at most the Lebesgue function $\mathcal L_{I_\ell}(E_\alpha)=\sum_{j\in I_\ell}\prod_{i\in I_\ell,\,i\ne j}|E_\alpha-E_i|/|E_j-E_i|$ of the nodes, and, uniformly in $t$,
\begin{equation}\label{eq:C_bounded}
1-\Phi_\ell(t)\le\sum_{\alpha\notin I_\ell}w_\alpha\big[1+\mathcal L_{I_\ell}(E_\alpha)\big]^2,
\end{equation}
the device that App.~\ref{app:strong} uses for the uniform tail. In a momentum fibre three facts control the right side, and none depends on the distance to the wall. (i) Consecutive levels are more than $\chi$ apart (Sec.~\ref{sec:bands_structure}). (ii) Each level lies within $2h$ below the energy of the length state $\ket{\alpha+1}$, $V(\alpha+1)-2h\le E_\alpha\le V(\alpha+1)$, where the upper bound is $\nu_\alpha<\alpha+1$ and the lower one is Weyl's inequality for the hopping, whose norm is at most $2h$. (iii) The energy moments of the string $\ket r$ about its own energy are bounded by counting paths uniformly in $r$. Expanding $(H-V(r))^k\ket r$ in paths of hops (amplitude at most $h$, two directions) and diagonal steps [amplitude $|V(n)-V(r)|$, at most $\chi$ times the number of hops made so far] gives $\sum_\alpha w_\alpha(E_\alpha-V(r))^{2k}\le B_k^2$, with $B_k=\sum_j\binom kj(2h)^j(\chi j)^{k-j}$.

Take for $I_\ell$ the $\ell+1$ consecutive levels containing the level $r-1$, centred on this level as far as the wall allows. For a level $\alpha$ outside $I_\ell$ at index distance $d$ from $I_\ell$, (i) and (ii) give $|E_j-E_i|\ge\chi|j-i|$ and $|E_\alpha-E_i|\le\chi(|\alpha-i|+x)$, so that $\mathcal L_{I_\ell}(E_\alpha)\le2^\ell\binom{\ell+d+\lceil x\rceil}{\ell}\le2^{2\ell+d+\lceil x\rceil}$. A level at index distance $m=|\alpha+1-r|$ lies outside $I_\ell$ only for $\ell<2m$, and then $d\le m$, so summing Eq.~\eqref{eq:C_bounded} over $\ell$ gives
\begin{equation}\label{eq:C_uniform}
\begin{split}
K_r(t)&\le4^{1+\lceil x\rceil}\sum_{m\ge1}2m\,4^{5m}\,\widetilde W_m(r),\\
\widetilde W_m(r)&=\sum_{|\alpha+1-r|=m}w_\alpha .
\end{split}
\end{equation}
By (ii) a level at index distance $m$ has $|E_\alpha-V(r)|\ge\chi(m-x)$, so for $m>x$, (iii) and Chebyshev's inequality give $\sum_{|\alpha+1-r|\ge m}w_\alpha\le[\tilde B_k(x)/(m-x)^k]^2$ for every $k\ge1$, with $\tilde B_k(x)=B_k/\chi^k=\sum_j\binom kjx^jj^{k-j}$ (the finitely many terms $1\le m\le x$, empty for $x<1$, are bounded directly by $\widetilde W_m(r)\le1$). Because $\tilde B_0(x)=1$ is independent of $x$ while every $\tilde B_k(x)$ with $k\ge1$ vanishes at $x=0$, applying Cauchy's estimate to the entire function $f(s)=\exp(xs\,\ee^s)-1=\sum_{k\ge1}\tilde B_k(x)s^k/k!$ on $|s|=\rho$ gives $\tilde B_k(x)\le k!\,\rho^{-k}[\exp(x\rho\,\ee^\rho)-1]$ for all $k\ge1$. Choosing $\rho=4$ (so $2\rho=8>5\ln4\simeq6.93$) and $k\simeq\rho(m-x)$ makes these tails fall as $m\,\ee^{-8m}\,[\exp(4x\ee^4)-1]^2$ up to a prefactor of order $\ee^{8x}$, bounded as $x\to0$, faster than $4^{-5m}$. The sum in Eq.~\eqref{eq:C_uniform} therefore converges to a bound $C(x)$ depending neither on $r$ nor on $t$ with $C(x)=\Order(x^2)$ as $x\to0$, which is Eq.~\eqref{eq:fibre_bound}. This closed form, with its factor $[\exp(4x\ee^4)-1]^2$, proves the uniformity in $r$ but is far from sharp. The choice of nodes matters. Interpolating at the lowest levels makes the interpolation errors at the string's own levels grow exponentially in $r$, whereas nodes centred on the string keep every estimate local in energy. The complexity of one fibre is therefore bounded uniformly in time and in the length of the string. As the tails of the sum $K=\sum_\ell(1-\Phi_\ell)$ vanish uniformly, it is a uniform limit of almost periodic functions and hence almost periodic. Numerically, Eq.~\eqref{eq:C_bounded} with centred nodes, exact Lebesgue functions and the unit cap $1-\Phi_\ell\le1$ gives $1.90$, $7.09$ and $18.8$ at $x=\tfrac12$, $1$ and $2$ for $r$ from $1$ to $48$, while the maximum of $K_r$ over twenty Bloch periods rises monotonically with $r$ to $1.0446$, $4.1936$ and $7.9146$, the maxima of the Stark--Bessel chain, reached at $r=5$, $8$ and $14$. Without the cap the sum is $1.90$, $16.4$ and $1.6\times10^3$. At $x=4$ the Lebesgue sums lose accuracy in double precision.

\paragraph*{Momentum fibres.}
To first order in $h_x/J$ the states $\ket{i,n}$, $i\in\mathbb Z$, $n\ge1$, form a closed sector with $H=V+X$, where $X$ moves one kink by one site with amplitude $-h_x$. The hopping part $X$ is bounded, so $H$ is self-adjoint on the domain of $V$. The transform $\hat f(k,n)=\sum_i\ee^{\ii k(i+n/2)}f(i,n)$ is unitary onto $L^2(\dd k/2\pi)\otimes\ell^2(\mathbb N)$. The two moves that lengthen the string, $\ket{i,n}\to\ket{i-1,n+1}$ and $\ket{i,n+1}$, differ by a unit translation of the centre of mass. They acquire the phases $\ee^{\mp\ii k/2}$ and add to $2\cos(k/2)$, and so do the shortening moves. Fibre $k$ thus carries $V-2h_x\cos(k/2)(S+S^\dagger)$, which the gauge $\ket n\to(-1)^n\ket n$ turns into $H_k$ for $|k|<\pi$. The localized string $\ket{i_0,r}$ has the unimodular component $(-1)^r\ee^{\ii k(i_0+r/2)}\ket r$ in every fibre, so $\bra{i_0,r}F(H)\ket{i_0,r}=\int\frac{\dd k}{2\pi}\bra rF(H_k)\ket r$ for bounded $F$. For resolvents, Stieltjes inversion turns this into Eq.~\eqref{eq:fibre}. As $H_k=V_0+\chi[N+\tfrac{x_k}2(S+S^\dagger)]$, the fibre measure is the zero-momentum one at the parameter $x_k$,
\begin{equation}\label{eq:C_fibre}
\mu_{k,r}=\sum_\alpha w^{(r)}_\alpha(x_k)\,\delta_{V_0+\chi\nu_\alpha(x_k)} .
\end{equation}
\paragraph*{Long strings.}
Let $H_\infty$ be the chain on $\mathbb Z$ with $V(n)=V_0+\chi n$ for all $n$. The half-line chain is $H_\infty-V_{\rm wall}$ with $V_{\rm wall}=h(\ket0\!\bra1+\ket1\!\bra0)$. A path of $j$ steps from $r$ back to $r$ visits $n\le0$ only if $j\ge2r$, and $H^j\ket r$ reaches site $0$ only for $j\ge r$. The two chains therefore share the moments of order $\le2r-1$, the coefficients $a_0,\dots,a_{r-1}$ and $b_1,\dots,b_{r-1}$, and the vectors $\ket{K_0},\dots,\ket{K_{r-1}}$. The wall first enters through the single path that runs straight to site $0$ and back, which lowers $b_r^2$ by $h^{2r}/(b_1\cdots b_{r-1})^2$. On $\mathbb Z$ the eigenstates are the Wannier--Stark states $(-1)^nJ_{n-m}(x)$ at $V_0+\chi m$~\cite{wannier1960,fukuyama1973}, Eq.~\eqref{eq:C_rec} at integer $\nu=m$, and $\ket r$ meets the one centred at $r+m$ with probability $J_m(x)^2$, which gives Eq.~\eqref{eq:stark_bessel}. The return amplitude $J_0(z)$ of Eq.~\eqref{eq:C_bloch} gives the moments $M_2=2h^2$, $M_4=2h^2(\chi^2+3h^2)$ and $M_6=2h^2(\chi^4+15\chi^2h^2+10h^4)$. For a symmetric measure the norms of $E$, $E^2-b_1^2$ and $E^3-(b_1^2+b_2^2)E$ give
\begin{equation}\label{eq:C_b123}
\begin{gathered}
b_1^2=M_2,\qquad b_2^2=M_4/M_2-M_2,\\
b_3^2=\frac{M_2M_6-M_4^2}{M_2(M_4-M_2^2)},
\end{gathered}
\end{equation}
the first rows of Table~\ref{tab:stark_bessel}. Exact symbolic Lanczos continues Table~\ref{tab:stark_bessel} to
\begin{equation}\label{eq:C_b56}
\begin{aligned}
b_5^2&=\frac{h^2(h^2+\chi^2)(h^6+134h^4\chi^2+300h^2\chi^4+3600\chi^6)}{(h^2+9\chi^2)(h^6+41h^4\chi^2+12h^2\chi^4+36\chi^6)},\\
b_6^2&=\frac{h^2+9\chi^2}{h^6+41h^4\chi^2+12h^2\chi^4+36\chi^6}\\
&\quad\times\frac{1}{h^6+134h^4\chi^2+300h^2\chi^4+3600\chi^6}\\
&\quad\times\big(h^{12}+356h^{10}\chi^2+3054h^8\chi^4+110232h^6\chi^6\\
&\qquad\quad+38520h^4\chi^8-21600h^2\chi^{10}+129600\chi^{12}\big).
\end{aligned}
\end{equation}

To compare all Krylov sites uniformly in $r$, take $f$ in Eq.~\eqref{eq:depth_projection} to be $\ee^{-\ii V(r)t}$ times the Taylor polynomial of degree $\ell$ of $\ee^{-\ii(E-V(r))t}$, whose error is at most $|(E-V(r))t|^{\ell+1}/(\ell+1)!$. The path count (iii) above bounds the norm of $(H-V(r))^k\ket r$ by $B_k$. The generating function $\sum_kB_ks^k/k!=\exp(2hs\,\ee^{\chi s})$ is entire with positive coefficients, so Cauchy's estimate $B_k\le k!\,\rho^{-k}\exp(2h\rho\,\ee^{\chi\rho})$ gives, for every $\rho>0$,
\begin{equation}\label{eq:C_tail}
1-\Phi_\ell(t)\le\Big(\frac{|t|}{\rho}\Big)^{2\ell+2}\exp\big(4h\rho\,\ee^{\chi\rho}\big),
\end{equation}
for both chains and every $r$, and for the displacement since $\Kry_\ell\subseteq\Ball_\ell$. The bound holds verbatim on the two-kink lattice, where each configuration has four neighbours with amplitude $h_x$ and $4h_x=2h$. The argument is general. Whenever $\|(H-c)^k\psi\|\le k!\,\rho^{-k}F(\rho)$ for every $k\ge0$ and $\rho>0$, as Cauchy's estimate gives when the norms $\|(H-c)^k\psi\|$ are bounded by numbers $B_k$ whose exponential generating function $F(s)=\sum_kB_ks^k/k!$ is entire, the same Taylor polynomial gives $1-\Phi_\ell(t)\le F(\rho)^2(|t|/\rho)^{2\ell+2}$ for every $\rho>0$. Equation~\eqref{eq:C_tail} is the case $F(\rho)=\exp(2h\rho\,\ee^{\chi\rho})$, and App.~\ref{app:depth} applies the bound to local spin flips, whose generating function is entire because in one dimension nested commutators grow only at the two ends of their support. In higher dimensions local operators can reach infinite size in finite Euclidean time~\cite{avdoshkin2020euclidean}, the corresponding generating function has a finite radius of convergence, and such bounds hold only at short times. By Duhamel's formula the half-line minus full-line evolution of $\ket r$ is $+\ii\int_0^t\ee^{-\ii(H_\infty-V_{\rm wall})(t-t')}V_{\rm wall}\ee^{-\ii H_\infty t'}\ket r\,\dd t'$, which involves only the full-line amplitudes on the removed bond, of moduli $|J_r(z)|$ and $|J_{r-1}(z)|$ by Eq.~\eqref{eq:C_bloch}. With $|J_m(z)|\le(|z|/2)^m/m!\le x^m/m!$, for $r\ge x$ the two states differ in norm by at most $2h|t|x^{r-1}/(r-1)!$, and $|\Phi^{(r)}_\ell-\Phi^\infty_\ell|$ by at most twice this bound for $\ell<r-1$. Splitting $K=\sum_\ell(1-\Phi_\ell)$ into $\ell<r-1$ and $\ell\ge r-1$ (for $t\ne0$, so that $\rho=\gamma_0|t|>0$, since at $t=0$ both complexities vanish) and bounding both tails by Eq.~\eqref{eq:C_tail} with $\rho=\gamma_0|t|$ gives, for every $\gamma_0>1$,
\begin{equation}\label{eq:C_conv}
\begin{split}
|K_r-K_\infty|\le{}&\frac{4(r-1)h|t|\,x^{r-1}}{(r-1)!}\\
&+\frac{2\gamma_0^{-2r}}{1-\gamma_0^{-2}}\exp\big(4h\gamma_0|t|\,\ee^{\chi\gamma_0|t|}\big),
\end{split}
\end{equation}
and the same bound for $|\Dstr-D_\infty|$. The convergence is uniform for $|t|\le T$ and faster than any exponential in $r$.

\paragraph*{Bloch amplitudes and the persistent excess.}
On $\mathbb Z$, with energies measured from $V(r)$ and the string placed at $0$, $H=\chi N+h(S_{\mathbb Z}+S_{\mathbb Z}^\dagger)$ with $S_{\mathbb Z}\ket n=\ket{n+1}$. The generating function $\Psi=\sum_m\psi_m\ee^{\ii m\theta}$ of the amplitudes $\psi_m=\bra m\ee^{-\ii Ht}\ket0$ obeys $\partial_t\Psi+\chi\partial_\theta\Psi=-2\ii h\cos\theta\,\Psi$, with $\Psi=1$ at $t=0$, so the tension drifts the momentum $\theta$ conjugate to string length at rate $\chi$. Integration along $\theta-\chi t=\text{const}$ gives $\Psi=\exp[-\ii z\cos(\theta-\chi t/2)]$, and the Jacobi--Anger expansion gives
\begin{equation}\label{eq:C_bloch}
\psi_m(t)=(-\ii)^mJ_m(z)\,\ee^{-\ii m\chi t/2},\quad z=\frac{4h}{\chi}\sin\frac{\chi t}{2}.
\end{equation}
Thus $|\psi_m|=|J_m(z)|$, the return amplitude is $J_0(z)$, and $J_{-m}=(-1)^mJ_m$ gives $\psi_{-m}/\psi_m=\ee^{\ii m\chi t}$. On $\mathbb Z$, $\Ball_1\ominus\Kry_1$ is spanned by $(\ket1-\ket{-1})/\sqrt2$, and the $\ell=1$ term of Eq.~\eqref{eq:gap_identity} gives $K_\infty-D_\infty\ge\tfrac12J_1(z)^2|1-\ee^{\ii\chi t}|^2$, which is Eq.~\eqref{eq:persistent}. The series~\eqref{eq:Gx} follows from $J_1(y)^2=\tfrac{y^2}4-\tfrac{y^4}{16}+\tfrac{5y^6}{768}-\cdots$ and $\pi^{-1}\int_0^\pi\sin^{2j}u\,\dd u=\binom{2j}{j}4^{-j}$.

\section{Band theory of localized strings}\label{app:bands}

This appendix derives the band structure, closed-form local density of states, density zeros, and long-string limits of Sec.~\ref{sec:bands}, together with the ballistic centre of mass and the rms speed of localized strings used in Sec.~\ref{sec:dyn_regimes}.

\paragraph*{Virial identity and bands.}
By Eq.~\eqref{eq:C_fibre}, the results of Sec.~\ref{sec:bands} follow from the zero-momentum data of App.~\ref{app:fibre}, read as functions of the parameter $y=x_k\in[0,x]$. On the half line $S^\dagger S=1$, $SS^\dagger=1-\ket1\!\bra1$ and $[N,S-S^\dagger]=S+S^\dagger$, so that
\begin{equation}\label{eq:D_comm}
[H_k,S-S^\dagger]=\chi(S+S^\dagger)+2h_k\ket1\!\bra1 .
\end{equation}
The expectation of this commutator vanishes in a meson, so $\bra{\psi_\alpha}S+S^\dagger\ket{\psi_\alpha}=-x_kw^{(1)}_\alpha$, showing that the kinetic energy of the relative motion is fixed by the probability that the two kinks touch. With $\partial H_k/\partial x_k=\tfrac\chi2(S+S^\dagger)$, the Hellmann--Feynman theorem gives Eq.~\eqref{eq:virial}. Differentiating $J_{-\nu_\alpha(x)}(x)=0$, with $\partial_xJ_{-\nu}=-J_{1-\nu}$ at a zero, gives the same result through Eq.~\eqref{eq:lommel_w}. As $|k|$ grows to $\pi$, $x_k$ falls to $0$ and every $\nu_\alpha$ rises, so band $\alpha$ runs from $V_0+\chi\nu_\alpha(x)$ to $V(\alpha+1)$, and $\dd x_k/\dd k=-\tfrac x2\sin\tfrac k2$ gives $\partial_kE_\alpha=\tfrac{\chi x^2}8\sin k\,w^{(1)}_\alpha(x_k)$, which is Eq.~\eqref{eq:group_velocity}. Near $k=\pm\pi$, meson $\alpha$ is the length state $\ket{\alpha+1}$, which reaches the wall through $\alpha$ virtual hops of amplitude $\chi y/2$ over the denominators $\chi,2\chi,\dots,\alpha\chi$. Hence $w^{(1)}_\alpha=(y/2)^{2\alpha}/(\alpha!)^2\,[1+\Order(y^2)]$, and Eq.~\eqref{eq:virial} integrates to
\begin{multline}\label{eq:D_top}
\nu_\alpha(y)=\alpha+1
-\frac{(y/2)^{2\alpha+2}}{\alpha!\,(\alpha+1)!}\big[1+\Order(y^2)\big],
\end{multline}
the flat band top of Sec.~\ref{sec:bands_structure} with $y\simeq x(\pi-|k|)/2$.

\paragraph*{Gaps and overlaps.}
The Weyl function~\eqref{eq:C_weyl} increases between its poles, so its zeros strictly interlace the levels. By the Schur complement, $m_1(\zeta)^{-1}=V(1)-\zeta-h_k^2m_2(\zeta)$ with $m_2$ the Weyl function of the sites $n\ge2$. The zeros of $m_1$ are therefore the levels of that chain, which is $H_k+\chi$ after $n\to n-1$. Removing the shortest string lifts the ladder by one tension quantum, and interlacing gives $E_\alpha<E_\alpha+\chi<E_{\alpha+1}$ whenever $h_k>0$, that is, for $|k|<\pi$. At $k=\pm\pi$ the spacing is exactly $\chi$. Equivalently, $\nu_{\alpha+1}(y)-\nu_\alpha(y)>1$ for $y>0$. For an integer $n\ge0$, $\nu=n$ is a zero of $J_{-\nu}(y)$ exactly when $J_n(y)=0$. The ordered levels start at $\nu_\beta(0)=\beta+1$ and decrease strictly, so those above $n$ cross it one after another, the lowest first, proving Eq.~\eqref{eq:cross_main} ($\nu_\beta(y)=n\iff y=j_{n,\beta+1-n}$ for $0\le n\le\beta$). The bottom of band $\beta$ therefore falls below the top $\alpha+1$ of band $\alpha<\beta$ when $x>j_{\alpha+1,\beta-\alpha}$, first for bands $0$ and $1$ at $j_{1,1}$.

\paragraph*{Density of states.}
Band $\alpha$ contributes the one-dimensional density of states weighted by the overlap of the string with the meson, $\rho^{(r)}_\alpha(E)=w^{(r)}_\alpha(x_k)/(\pi|\partial_kE_\alpha|)$, at the momentum $k\in(0,\pi)$ where the band has energy $E$. With Eq.~\eqref{eq:group_velocity} and $\sin k=2y\sqrt{x^2-y^2}/x^2$,
\begin{equation}\label{eq:D_rho}
\rho^{(r)}_\alpha(E)=\frac{4}{\pi\chi}\,\frac{1}{y\sqrt{x^2-y^2}}\,\frac{w^{(r)}_\alpha(y)}{w^{(1)}_\alpha(y)}
\end{equation}
at $\nu_\alpha(y)=(E-V_0)/\chi$, and the sum over the bands that cover $E$ is Eq.~\eqref{eq:ldos}. The numerator is the weight of the string in the meson of momentum $k$, the denominator the wall weight that enters through the group velocity, and the two coincide for $r=1$. Each $\nu_\alpha$ is strictly monotone, so no energy carries an atom and the measure is absolutely continuous. At a band bottom, $\sqrt{x^2-y^2}\simeq2[(E-E_\alpha(0))/\chi w^{(1)}_\alpha(x)]^{1/2}$ by Eq.~\eqref{eq:virial}, so $\rho^{(r)}_\alpha(E)\simeq\tfrac{2}{\pi x}w^{(r)}_\alpha(x)/\{\chi w^{(1)}_\alpha(x)[E-E_\alpha(0)]\}^{1/2}$. If $w^{(r)}_\alpha(x)=0$, then $\nu_{\alpha'}(x)=\nu_\alpha(x)-r$ is also a meson order and differentiating $J_{r-\nu_\alpha(y)}(y)$ at $y=x$ using Eq.~\eqref{eq:virial} and $\partial_y J_\mu=-J_{\mu+1}$ at a zero gives $\frac{\dd}{\dd y}J_{r-\nu_\alpha(y)}(y)\big|_{y=x}=J_{r+1-\nu_\alpha(x)}(x)[w^{(1)}_\alpha(x)/w^{(1)}_{\alpha'}(x)-1]$. Whenever $w^{(1)}_\alpha(x)\ne w^{(1)}_{\alpha'}(x)$ (a simple node, which holds automatically for the symmetric family below because reflection symmetry gives $w^{(1)}_\alpha<w^{(1)}_{\alpha'}$, and generically otherwise), $w^{(r)}_\alpha(y)\propto(x-y)^2\propto[E-E_\alpha(0)]^2$ and $\rho^{(r)}_\alpha(E)$ vanishes as $[E-E_\alpha(0)]^{3/2}$. A node of order $k$ vanishes as $[E-E_\alpha(0)]^{2k-1/2}$. At a band top the band is flat to order $(\pi-|k|)^{2\alpha+2}$ by Eq.~\eqref{eq:D_top}, so its density of states diverges as $[V(\alpha+1)-E]^{-(2\alpha+1)/(2\alpha+2)}$. The string reaches the top meson only through $m=|r-\alpha-1|$ virtual hops, $w^{(r)}_\alpha\simeq(y/2)^{2m}/(m!)^2$, which contributes the factor $[V(\alpha+1)-E]^{2m/(2\alpha+2)}$ and gives the exponent~\eqref{eq:vanhove} of this band's weighted contribution $\rho^{(r)}_\alpha$, which adds to the contributions of any overlapping bands in Eq.~\eqref{eq:ldos}.

\paragraph*{Zeros.}
Each $w^{(r)}_\alpha(y)$ is real-analytic for $y>0$ and positive for small $y$, so it vanishes only at isolated momenta, and every band weight $W_\alpha(r)$ is positive. The contribution~\eqref{eq:D_rho} of band $\beta$ vanishes exactly where $J_{-\nu}(y)=J_{r-\nu}(y)=0$, that is, where $\nu-r$ is also a meson order at the same $y$, $\nu_\beta(y)-\nu_\alpha(y)=r$ for some $\alpha$. Such a point is a zero of $w^{(r)}$ when no other band covers its energy, as for all bands when $x<j_{1,1}$. By Eq.~\eqref{eq:cross_main} the first integer crossed by level $\beta$ is $\beta$, at $j_{\beta,1}\ge j_{0,1}$, so for $y<j_{0,1}$ every order lies in $(\beta,\beta+1)$. With spacings larger than one, $\nu_\beta-\nu_\alpha\in(\beta-\alpha,\beta-\alpha+1)$ is then never an integer, and there are no zeros for $x<j_{0,1}$. Above $j_{0,1}$ coincidences occur, generically at non-integer orders. One family is explicit. At $y=j_{n,s}$ the meson $\beta=n-1+s$ has $\nu=n$ by Eq.~\eqref{eq:cross_main}, and its wave function $(-1)^mJ_{m-n}(y)$ is the full-line Wannier--Stark state centred at $n$, which vanishes at the wall and, by the reflection $m\to2n-m$, at $m=2n$. Every band that covers $V(n)$ in its interior does so at such a $y$. If $x=j_{n,s}$, then $V(n)$ is the bottom edge of band $\beta=n-1+s$, where the coincident meson $\alpha'$ with $\nu_{\alpha'}=-n$ obeys $w^{(1)}_\beta(x)<w^{(1)}_{\alpha'}(x)$ by symmetry, so the node is simple and $\rho^{(2n)}_\beta$ vanishes as $[E-V(n)]^{3/2}$; and band $n-1$ ends at $V(n)$ with $\gamma=1/(2n)>0$ (Eq.~\eqref{eq:vanhove} with $r=2n$ and $\alpha=n-1$). These cases together prove Eq.~\eqref{eq:node_2n} for every $x$.

\paragraph*{Long localized strings.}
Label configurations by the positions $i$ and $i+n$ of their two kinks. A path from the initial string, with kinks at $i_L$ and $i_R=i_L+r$, reaches length $0$ only after $r$ steps, so the light-cone argument and Eq.~\eqref{eq:C_tail} reduce the limit of long strings to $V_0+\chi n+X$ on $\mathbb Z^2$, namely two Wannier--Stark chains with tilt $\chi$, hopping $h_x$ and Bessel parameter $x/2$. The product state has the convolution of two Stark--Bessel measures, the first form of Eq.~\eqref{eq:cm}, with Fourier transform
\begin{equation}\label{eq:D_cm_gen}
\sum_mc_m\ee^{-\ii m\theta}=\Big[\sum_jJ_j(\tfrac x2)^2\ee^{-\ii j\theta}\Big]^2=J_0\big(x\sin\tfrac\theta2\big)^2
\end{equation}
by Neumann's addition theorem $\sum_jJ_j(u)^2\ee^{-\ii j\theta}=J_0(2u\sin\frac\theta2)$. At $\theta=\chi t$ the right side of Eq.~\eqref{eq:D_cm_gen} is the product of two single-kink return amplitudes. The same theorem at $x_k$, followed by Neumann's integral $J_0(v)^2=\pi^{-1}\int_0^\pi J_0(2v\cos\phi)\,\dd\phi$ with $\phi=k/2$, gives $\int\frac{\dd k}{2\pi}\sum_mJ_m(x_k)^2\ee^{-\ii m\theta}=J_0(x\sin\frac\theta2)^2$, which proves the second form. Each $c_m$ is positive, since $J_m(y)^2>0$ for small $y>0$. A convolution of two symmetric measures with moments $M^{(1)}_{2j}$ has $M_2=2M^{(1)}_2$, $M_4=2M^{(1)}_4+6(M^{(1)}_2)^2$ and $M_6=2M^{(1)}_6+30M^{(1)}_2M^{(1)}_4$. With the Stark--Bessel moments at $h\to h_x$ these relations give $M_2=4h_x^2$, $M_4=4h_x^2(\chi^2+9h_x^2)$ and $M_6=4h_x^2(\chi^4+45\chi^2h_x^2+100h_x^4)$, and Eq.~\eqref{eq:C_b123} gives the coefficients $b_1^2$, $b_2^2$ and $b_3^2$ of Sec.~\ref{sec:bands_deep}.

\paragraph*{Tension mode and short times.}
For $r\ge2$ the first shell consists of $L_\pm$ (left kink to $i_L\pm1$) and $R_\pm$ (right kink to $i_R\pm1$), of which $L_-$ and $R_+$ lengthen the string. $\Kry_1$ contains the symmetric sum of the four first-shell states. The reflection about the centre of the initial string, which sends a kink at site $j$ to site $i_L+i_R-j$, commutes with $H$ and exchanges $L_-\leftrightarrow R_+$ and $L_+\leftrightarrow R_-$, so the antisymmetric combinations stay empty, and of $\Ball_1\ominus\Kry_1$ only the tension mode $A=\tfrac12(\ket{L_-}+\ket{R_+}-\ket{L_+}-\ket{R_-})$ is populated. In the limit of long strings $\braket A\psi=\psi_0(\psi_{+1}-\psi_{-1})$, with the single-kink amplitudes~\eqref{eq:C_bloch} at $h\to h_x$, and Eq.~\eqref{eq:gap_identity} gives $K-\Dg\ge4J_0(z/2)^2J_1(z/2)^2\sin^2(\chi t/2)$. The four first-shell energies $V(r\pm1)$ carry equal weights and no two first-shell states are adjacent, so Eq.~\eqref{eq:first_shell} with $b_1^2=4h_x^2$ gives Eq.~\eqref{eq:tension_loc}.

For $r=1$ the shortening moves are absent, the two first-shell states share the energy $V(2)$, and the reflection keeps their difference empty, so the $\ell=1$ term of Eq.~\eqref{eq:gap_identity} vanishes identically. The second shell holds three strings of length $3$, reached by $1$, $2$ and $1$ paths and summed with these weights into $\ket{v_3}$, and the two translated strings of length $1$, summed into $\ket{v_1}$. The second-shell parts of $H^2\ket s$ and $H^3\ket s$ are $h_x^2(\ket{v_3}+\ket{v_1})$ and $h_x^2(U_3\ket{v_3}+U_1\ket{v_1})$, with the path energies $U_3=V(1)+V(2)+V(3)$ and $U_1=2V(1)+V(2)$, and their other parts lie in $\Kry_1$ by symmetry. The component of $H^3\ket s$ in $\Ball_2\ominus\Kry_2$ is therefore
\begin{equation}\label{eq:D_shell2}
\tfrac14h_x^2(U_3-U_1)\big(\ket{v_3}-3\ket{v_1}\big),
\end{equation}
of squared norm $\tfrac32h_x^4[V(3)-V(1)]^2$, since $\|v_3\|^2=6$ and $\|v_1\|^2=2$. This component is populated with the amplitude $(-\ii t)^3/3!$, the real $t^4$ amplitude does not interfere with this imaginary amplitude, and the next shell enters at order $t^8$, so $K-\Dg=h_x^4[V(3)-V(1)]^2t^6/24+\Order(t^8)$. The zero-momentum string $\ket1$, by contrast, is the first site of its own Krylov chain and has $K=\Dstr$ exactly.

\paragraph*{Ballistic centre of mass.} In the infinite two-kink model the rms speed of Eq.~\eqref{eq:vrms} is positive for every finite $r$ and $h_x,h_z>0$. With the transform in App.~\ref{app:fibre}, the centre-of-mass operator is $X_{\rm cm}=-\ii\partial_k$ and the velocity $\ii[H,X_{\rm cm}]$ acts on each fibre as $-\partial_k H_k$, so the limit of $X_{\rm cm}(t)/t$ on the initial state is determined by the time average of the Heisenberg velocity. On a fibre with simple meson levels this average converges strongly to its diagonal part, since on an individual eigenvector each off-diagonal oscillation averages to zero and dominated square summation gives convergence in norm. Finite linear combinations are dense and $\partial_kH_k$ is bounded uniformly in $k$, so dominated convergence gives the same limit on the direct integral. The diagonal entries are $-\partial_k E_\alpha$ by the Hellmann--Feynman theorem, and reflection makes the limiting mean vanish for a localized string, so its velocity variance is the square of Eq.~\eqref{eq:vrms}. Each band is nonflat and carries positive weight. The next paragraph gives the speed of a long string.

\paragraph*{Speed of a long string.}
Put $j=\alpha+1$ and write $\psi_j$ for the normalized fibre eigenvector at order $\nu_{j-1}(y)$, $y=x_k$. Weyl's inequality gives $|\nu_{j-1}-j|\le x$. The recurrence bounds $M_d=\sup_{|n-j|\ge d}|\psi_j(n)|$ by $M_d\le x M_{d-1}/(d-x)$ for $d>x$. Iteration gives $|\psi_j(n)|\le C_x A_x^{|n-j|}/|n-j|!$ for finite constants uniform in $j$ and $k$. Equation~\eqref{eq:group_velocity} bounds $v_{\rm rms}^2/\chi^2$ by a constant times the momentum average of $\sum_j|\psi_j(r)|^2|\psi_j(1)|^4$. For $j\le r$, combine $(r-j)!(j-1)!=(r-1)!/\binom{r-1}{j-1}$ and use $\binom{r-1}{j-1}\le2^{r-1}$. The sum is bounded by $C_x^r/[(r-1)!]^2$ after enlarging $C_x$. For $j>r$, the fourth power of the wall tail alone is smaller on this scale.

For a matching lower bound use the lowest meson on a fixed momentum interval where $y_*/2\le y\le y_*$, $y_*=\min(x,1/8)$, and $|\sin k|$ is bounded below. The hopping can be gauged negative, so the ground-state components $\phi(n)$ are strictly positive. The recurrence gives $\phi(n)\ge (y/2)\phi(n-1)/(n-\nu_0)$ for $n\ge2$. Now $|\nu_0-1|\le y_*$ and $\phi(1)^2\ge1-4y_*^2$, because $\|(N-1)\phi\|\le2y_*$. Thus $\phi(r)\ge\exp[-r\ln r-\Order_x(r)]$ uniformly on the chosen interval. This contribution to Eq.~\eqref{eq:vrms} proves Eq.~\eqref{eq:vrms_long}. More generally the upper estimate restricted to $j\ge\epsilon r$ incurs a stronger factorial suppression for every fixed $\epsilon>0$, since the denominator includes the additional $(j-1)!^2$. The rms speed is therefore governed on this logarithmic scale by lengths small compared to $r$.

\paragraph*{Deconfined limit of the rms speed.}Take $t\to\infty$ first at fixed $r$ and $h_x$, and then $h_z\to0$. At fixed momentum away from $k=\pi$ put $y=x|\cos(k/2)|$, so that the levels solve $J_{-\nu}(y)=0$, and write $\mu=-\nu$ and $q=\arccos(\mu/y)$. For $|\mu/y|\le1-\delta$ the uniform asymptotics of $J_\mu(y)$ and $\partial_\mu J_\mu(y)$ that follow from Schl\"afli's integral give, at a root, $\tfrac y2w^{(1)}_\alpha(y)\to\sin q/q$ for the exact Lommel weight. The group velocity of the meson therefore tends to $h\sin(k/2)\sin q/q$, the free centre-of-mass velocity $h\sin(k/2)\cos q$ averaged over the orbit in $q$. The distribution of $\nu/y$ in the fibre tends, moment by moment, to that of the free half-line, $(2/\pi)\sin^2(rq)\,\dd q$, which has no atoms at the edges, and the uniform bound $|\partial E_\alpha/\partial k|\le2h_x|\sin(k/2)|$ permits bounded convergence over $k$. Hence
\begin{equation}\label{eq:vrms_deconfined}
\lim_{h_z\to0}\frac{v_{\rm rms}^2}{h_x^2}=C_r=\frac4\pi\int_0^\pi\sin^2(rq)\Big(\frac{\sin q}{q}\Big)^2\dd q ,
\end{equation}
with the long-time limit taken first. Extended to infinity the integral gives exactly one for every integer $r\ge1$, by $\int_0^\infty(1-\cos aq)q^{-2}\dd q=\pi|a|/2$, and the discarded tail lies between $0$ and $4/\pi^2$, so $1-4/\pi^2<C_r<1$. Free kinks at $h_z=0$ have $v_{\rm rms}^2/h_x^2=\tfrac12$ for $r=1$ and $1$ for $r\ge2$, so weak confinement raises the long-time rms speed of the shortest string and lowers that of every longer one. Direct quadrature gives $C_r^{1/2}=0.92504$, $0.94957$ and $0.95014$ for $r=1$, $2$ and $4$.

\section{Strong confinement}\label{app:strong}

This appendix derives the dimerized Krylov chain, uniform tail bound, level-doubling identity, long localized strings, and Krylov edge-mode identity of Secs.~\ref{sec:fibre_strong} and~\ref{sec:bands_deep}. We set $\chi=1$ in this appendix, so energies are in units of $\chi$ and times in units of $1/\chi$.

\paragraph*{Hierarchical measures.}
For $\eps=x^2/4=h^2/\chi^2\ll1$ the Stark--Bessel weights $J_m(x)^2=\eps^{|m|}/(|m|!)^2\,[1+\Order(\eps)]$ fall by a factor of order $\eps$ from one Wannier--Stark state to the next. For a discrete measure $\sigma=\sum_m\sigma_m\delta_{\zeta_m}$, Heine's formula writes the Hankel determinants and the monic orthogonal polynomials as sums over sets $I$ of $n$ atoms~\cite{szego1939},
\begin{align}
\mathcal D_n&=\sum_{|I|=n}\sigma_I\Delta_I^2,\\
F_n(\zeta)&=\frac{1}{\mathcal D_n}\sum_{|I|=n}\sigma_I\Delta_I^2\prod_{m\in I}(\zeta-\zeta_m),\label{eq:E_heine}
\end{align}
with $\sigma_I=\prod_{m\in I}\sigma_m$, $\Delta_I$ the Vandermonde determinant of the atoms in $I$, and $\|F_n\|^2=\mathcal D_{n+1}/\mathcal D_n$. An orthogonal polynomial is thus an average of the polynomials that vanish on $n$ atoms, weighted by the measure those atoms carry and by their spread. Let $\sigma_m=\eps^m\tilde\sigma_m[1+\Order(\eps)]$ with $\tilde\sigma_m>0$, decaying fast enough to dominate the Vandermonde factors, as the factorials in $J_m(x)^2$ do. A set $I=\{m_0<\dots<m_{n-1}\}$ is then suppressed by $\eps^{\sum_i(m_i-i)}$ relative to $I_0=\{0,\dots,n-1\}$, and the only set with $\sum_i(m_i-i)=1$ is $I'=\{0,\dots,n-2,n\}$. At leading order $F_n$ vanishes on the $n$ heaviest atoms, and the first correction trades the lightest of them for the next one. For $F_{j+1}=(\zeta-\varrho_j)F_j-\beta_jF_{j-1}$ this expansion gives
\begin{align}
\beta_j&=\frac{\sigma_j}{\sigma_{j-1}}\,\frac{\prod_{l<j}(\zeta_j-\zeta_l)^2}{\prod_{l<j-1}(\zeta_{j-1}-\zeta_l)^2}\,\big[1+\Order(\eps)\big],\label{eq:E_lambda}\\
\varrho_j&=\zeta_j-\frac{\beta_j}{\zeta_j-\zeta_{j-1}}+\frac{\beta_{j+1}}{\zeta_{j+1}-\zeta_j}+\Order(\eps^2).\label{eq:E_eta}
\end{align}
Equation~\eqref{eq:E_lambda} is the ratio of $\|F_j\|^2=\sigma_j\prod_{l<j}(\zeta_j-\zeta_l)^2[1+\Order(\eps)]$ to $\|F_{j-1}\|^2$. For Eq.~\eqref{eq:E_eta}, $I'$ has the relative weight $\beta_j/(\zeta_j-\zeta_{j-1})^2$, so the coefficient of $\zeta^{j-1}$ in $F_j$ is $-\sum_{l<j}\zeta_l-\beta_j/(\zeta_j-\zeta_{j-1})+\Order(\eps^2)$, and $\varrho_j$ is this coefficient minus that of $\zeta^j$ in $F_{j+1}$.

\paragraph*{The strong-confinement chain.}
A symmetric measure has monic orthogonal polynomials $Q_{2j}(E)=F_j(E^2)$ and $Q_{2j+1}(E)=E\,G_j(E^2)$~\cite{chihara1978}, where $F_j$ and $G_j$ are orthogonal for the image $\sigma$ of the measure under $E\to E^2$ and for $\sigma'=\zeta\,\sigma$, respectively. The even and odd Krylov sites thus carry the two moment problems, for $\sigma$ and for $\sigma'$. Inserting these forms of $Q_n$ into $Q_{n+1}=EQ_n-b_n^2Q_{n-1}$ gives
\begin{align}
\varrho_j&=b_{2j}^2+b_{2j+1}^2,&\beta_j&=b_{2j-1}^2b_{2j}^2,\\
\varrho'_j&=b_{2j+1}^2+b_{2j+2}^2,&\beta'_j&=b_{2j}^2b_{2j+1}^2,\label{eq:E_split}
\end{align}
with primes for $G_j$. For $\mu_{\rm SB}$, $\sigma$ has atoms $m^2$ with $\sigma_0=J_0(x)^2$ and $\sigma_m=2J_m(x)^2$, and $\sigma'$ has atoms $(m+1)^2$ with weights $2(m+1)^2J_{m+1}(x)^2$, so that at leading order in $\eps$ and fixed $j$, $\sigma_j/\sigma_{j-1}=\eps/j^2$ for $j\ge2$, $\sigma_1/\sigma_0=2\eps$ and $\sigma'_j/\sigma'_{j-1}=\eps/j^2$. With $\prod_{l<j}(j^2-l^2)=j\,(2j-1)!$ and $\prod_{i=1}^j[(j+1)^2-i^2]=j!\,(2j+1)!/(j+1)!$, Eq.~\eqref{eq:E_lambda} gives, to first order,
\begin{equation}\label{eq:E_lam}
\begin{gathered}
\beta_1=2\eps,\qquad\beta_j=4\eps(2j-1)^2\quad(j\ge2),\\
\beta'_j=4\eps j^2(2j+1)^2/(j+1)^2 .
\end{gathered}
\end{equation}
At leading order $\varrho_j=j^2$, while $\beta_j$ and $\beta'_j$ are of order $\eps$, so the even coefficients are large and the odd ones small. Thus $b_{2j}^2=j^2+\Order(\eps)$, and $b_{2j+1}^2=\beta'_j/b_{2j}^2$ is Eq.~\eqref{eq:strong_odd}. Equation~\eqref{eq:E_eta} gives $\varrho_j=j^2+8\eps+\Order(\eps^2)$ for $j\ge2$ and $\varrho_1=1+10\eps+\Order(\eps^2)$. Thus $b_{2j}^2=\varrho_j-b_{2j+1}^2$ gives Eq.~\eqref{eq:strong_even}. The first two Lanczos coefficients, $b_1^2=2\eps$ and $b_2^2=1+\eps$, follow exactly from Table~\ref{tab:stark_bessel}. At leading order, $\ket{K_{2j-1}}$ and $\ket{K_{2j}}$ are the odd and even combinations of the Wannier--Stark states at $\pm j$, which $H$ maps onto each other with amplitude $j$. These couplings are the strong bonds, and the weak bonds join successive pairs.

\paragraph*{Uniform tail.}
Since $\Phi_\ell$ increases with $\ell$, $\sum_{\ell\ge2}(1-\Phi_\ell)\le2\sum_{M\ge1}(1-\Phi_{2M})$. The interpolation bound~\eqref{eq:C_bounded} with $\ell=2M$ and the atoms $|m|\le M$ as nodes, whose Lebesgue function is $\mathcal L_M(m)=\sum_{|l|\le M}|L^{(M)}_l(m)|$, with $L^{(M)}_l$ their Lagrange basis polynomials, gives, uniformly in $t$,
\begin{equation}\label{eq:E_tail}
\sum_{\ell\ge2}(1-\Phi_\ell)\le2\sum_{M\ge1}\sum_{|m|>M}J_m(x)^2\big[1+\mathcal L_M(m)\big]^2 .
\end{equation}
For $m>M$, $|L^{(M)}_l(m)|=\frac{2M+1}{m-l}\binom{2M}{M+l}\binom{m+M}{2M+1}$, so $\mathcal L_M(m)\le(2M+1)4^M\binom{m+M}{2M+1}$ grows only exponentially in $m$, and the double sum converges for every $x$. The leading term of the sum, from $M=1$ and $m=\pm2$ with $\mathcal L_1(2)=1+3+3=7$, is $2\cdot2\cdot64\cdot\eps^2/4=64\eps^2$, and the rest is $\Order(\eps^3)$. The bound is attained at leading order. The best quadratic must match the heavy atoms $0,\pm1$ to order $\eps$, so $1-\Phi_2$ is the interpolation error at $\pm2$, $8s^4\pm4\ii s^2\sin t$ with $s=\sin(t/2)$, squared and weighted by $\eps^2/4$, that is, $32\eps^2s^6$. The best cubic on the atoms $0,\pm1,\pm2$, of weights $w_m$, leaves the error $|\mathcal E_t[-2,\dots,2]|^2/\sum_mw_m^{-1}\prod_{l\neq m}(m-l)^{-2}$, where the fourth divided difference of the plane wave $\mathcal E_t(m)=\ee^{-\ii mt}$ is $\tfrac23s^4$, so $1-\Phi_3=32\eps^2s^8$. The tail is therefore $32\eps^2(s^6+s^8)+\Order(\eps^3)$, which reaches $64\eps^2$ at half a Bloch period.

\paragraph*{Dynamics and level doubling.}
By Eq.~\eqref{eq:E_tail}, $K_\infty=(1-\Phi_0)+(1-\Phi_1)+\Order(\eps^2)$ uniformly in $t$. Here $\varphi_0=J_0(z)$, and differentiating $\sum_mJ_m(x)^2\ee^{-\ii m\theta}=J_0(2x\sin\frac\theta2)$ with respect to $\theta$ gives exactly $\varphi_1=-\ii\sqrt2\cos(t/2)J_1(z)$. With $z^2=16\eps s^2$,
\begin{equation}\label{eq:E_earlytails}
\begin{aligned}
1-\Phi_0&=1-J_0(z)^2=8\eps s^2+\Order(\eps^2),\\
1-\Phi_1&=1-\Phi_0-2(1-s^2)J_1(z)^2=8\eps s^4+\Order(\eps^2),
\end{aligned}
\end{equation}
which gives $K_\infty$ in Eq.~\eqref{eq:strong_dyn}, and $D_\infty=\sum_m|m|J_m(z)^2=2J_1(z)^2+\Order(\eps^2)=8\eps s^2+\Order(\eps^2)$. With $\langle s^2\rangle=\tfrac12$ and $\langle s^4\rangle=\tfrac38$, the leading Bloch averages are $\langle K_\infty\rangle=7\eps$, $\langle D_\infty\rangle=4\eps$ and $\langle K_\infty-D_\infty\rangle=3\eps$. Time-resolved, $K_\infty-D_\infty=8\eps s^4$ coincides at this order with the bound $2J_1(z)^2s^2$ of Eq.~\eqref{eq:persistent}.

At leading order $F_j=\prod_{l<j}(\zeta-l^2)$ and $G_j=\prod_{l=1}^j(\zeta-l^2)$, so $p_{2j-1}$ and $p_{2j}$ vanish on the atoms with $|m|<j$ and, up to weight $\Order(\eps)$, live on the pair $\pm j$ in its odd and even combinations. Each Wannier--Stark state sits on its own site up to weight $\Order(\eps)$, so $\ket{K_{2j-1}}$ and $\ket{K_{2j}}$ are concentrated in the shell $|n-r|=j$ up to weight $\Order(\eps)$. The exact identity~\eqref{eq:E_doubling} follows in one line from $K+P_{\rm odd}=\sum_n2\lceil n/2\rceil|\varphi_n|^2=2\sum_{j\ge0}(1-\Phi_{2j})$, $\Dstr=\sum_{j\ge0}(1-P_{\le j})$ and $P_{\le0}=\Phi_0$. At leading order only $j=1$ contributes, with $1-P_{\le1}=2J_2(z)^2=8\eps^2s^4$, so that $K_\infty-2D_\infty+P_{\rm odd}=16\eps^2s^4(4s^2-1)+\Order(\eps^3)$, whose supremum over time is $48\eps^2$ and whose Bloch average is $14\eps^2$.

\paragraph*{Long localized strings.}
The $m$ kink moves can be shared between the two kinks in $\sum_j\binom mj^2=\binom{2m}m$ ways, so $c_m=(\eps/4)^m\binom{2m}m/(m!)^2\,[1+\Order(\eps)]$. At leading order and fixed $j$, $\sigma_j/\sigma_{j-1}=\eps(2j-1)/(2j^3)$ for $j\ge2$ and $\sigma_1/\sigma_0=\eps$, and Eq.~\eqref{eq:E_lambda} gives $\beta_1=\eps$, $\beta_j=2\eps(2j-1)^3/j$ and $\beta'_j=2\eps j^2(2j+1)^3/(j+1)^3$. Thus $b_{2j+1}^2=8h_x^2(2j+1)^3/(j+1)^3+\Order(h_x^4/\chi^2)$ for $j\ge1$, whose leading term tends to $64h_x^2=16h^2$ as $j$ increases. The expansion holds at fixed $j$, and the tail~\eqref{eq:E_tail} with $c_m$ in place of $J_m(x)^2$ is $24\eps^2+\Order(\eps^3)$. From Eq.~\eqref{eq:D_cm_gen}, $\varphi_0=J_0(z/2)^2$ and $\varphi_1=-2\ii\cos(t/2)J_0(z/2)J_1(z/2)$ exactly, and with $(z/2)^2=4\eps s^2$ they give $K=4\eps s^2(1+s^2)+\Order(\eps^2)$, while $\Dg=2\sum_j|j|J_j(z/2)^2=4\eps s^2+\Order(\eps^2)$. These values of $K$ and $\Dg$ are half the zero-momentum values, because both are linear in the weight $c_1=\eps/2$ of the neighbouring atoms, half of $J_1(x)^2$. The ratio of Bloch averages again tends to $7/4$ as $\eps\to0$, and the tension-mode bound of App.~\ref{app:bands} equals $K-\Dg=4\eps s^4$ at this order.
\paragraph*{Edge-mode identity.} Let $\mu$ be symmetric under $E\to-E$, so that $p_n(-E)=(-1)^np_n(E)$ and all $a_n$ vanish, and assume that polynomials are dense in $L^2(\mu)$ and that there is an atom of weight $w_0>0$ at $E=0$. At $E=0$ the recursion reads $b_{n+1}p_{n+1}(0)=-b_np_{n-1}(0)$, whence $p_{2j+1}(0)=0$ and $p_{2j}(0)=(-1)^j\prod_{l=1}^jb_{2l-1}/b_{2l}$. The density assumption makes $\ket{K_n}\mapsto p_n$ unitary onto $L^2(\mu)$. The map sends $H$ to multiplication by $E$ and the spectral projector $\Pi_{\{0\}}$ onto $E=0$ to multiplication by the indicator of $\{0\}$. Hence $\braket{K_n}{\Pi_{\{0\}}K_0}=w_0p_n(0)$ and $\|\Pi_{\{0\}}K_0\|^2=w_0$, and Parseval's identity gives $w_0=w_0^2\sum_np_n(0)^2$, that is, $w_0^{-1}=\sum_{j\ge0}\prod_{l\le j}(b_{2l-1}/b_{2l})^2$, which is Eq.~\eqref{eq:edge_mode} with $w_0=J_0(x)^2$. For the Stark--Bessel measure and that of a long localized string, the factorial tails satisfy the Carleman condition for essential self-adjointness. If $w_0=0$, the series diverges for these measures, since its convergence would make the formal zero-energy solution an eigenvector. The normalized zero mode $\Pi_{\{0\}}\ket{K_0}/\sqrt{w_0}$ has Krylov amplitudes $u_n=\sqrt{w_0}\,p_n(0)$. For the equally spaced Stark--Bessel atoms $E_m$ of weights $w_m$, the Bloch-period average of $|\varphi_n|^2$ is $\sum_mw_m^2p_n(E_m)^2$. Positivity permits summing under the period integral, so $\langle K\rangle=\sum_mw_m\langle n\rangle_m$, with $\langle n\rangle_m=\sum_nn\,w_mp_n(E_m)^2$ the mean depth of the normalized eigenvector at $E_m$. The first nonzero-depth probability of the zero mode is $u_2^2=w_0b_1^2/b_2^2=2\eps+\Order(\eps^2)$. The leading contribution of the zero mode to the mean is $4\eps$. The modes at $\pm\chi$, of weight $\eps$ each, sit half on Krylov site $n=1$ and half on site $n=2$ and contribute $3\eps$. At $x=0.1$ the exact chain gives $3.995\eps$ and $3.007\eps$ of $\langle K_\infty\rangle=7.007\eps$. Numerically, the edge-mode identity~\eqref{eq:edge_mode} holds to better than $10^{-95}$ for $0.2\le x\le3$, for the Stark--Bessel measure and for the measure of a long localized string with $w_0=c_0$. As $x\to j_{0,1}$ the partial sums follow the partial sums at $j_{0,1}$, which diverge super-exponentially, until they reach $1/w_0$, and the mode sits at the depth where they reach this value. The maximum of $u_{2j}^2$ lies at Krylov site $12$, $18$, $24$ and $26$ for $x=2$, $2.3$, $2.39$ and $2.41$, at site $22$ for $x=3$ and $2$ for $x=4$, and at sites $48$ to $56$ for $5.4\le x\le5.6$, around $j_{0,2}\simeq5.520$.

\paragraph*{Depth of a vanishing mode.}The super-exponential growth of the partial sums of Eq.~\eqref{eq:edge_mode} at $x=j_{0,1}$ fixes the depth scale. Fix $m$ and let $x$ approach a positive zero of $J_m$, so that $w=w_m=J_m(x)^2\to0$, while the atoms outside a fixed block around $E_m$ keep weights of factorial size, $w_j\ge c^{2|j|}/(|j|!)^2$ with $c>0$. Then
\begin{equation}\label{eq:E_vanishing_depth}
\langle n\rangle_m=\big[1+o(1)\big]\,\frac{\ln(1/w)}{\ln\ln(1/w)},
\end{equation}
so $w\langle n\rangle_m\to0$. For the upper bound, the interpolation bound behind Eq.~\eqref{eq:E_tail} at a single $M$, with $\ell=2M$ and $J_j(x)^2\le(x/2)^{2|j|}/(|j|!)^2$, gives $1-\Phi_\ell(t)\le\exp[-\ell\ln\ell+\Order(\ell)]$, uniformly in $t$ and in $x$ near the zero, and monotonicity extends the bound to odd $\ell$. The Bloch average of $1-\Phi_\ell$ is $\sum_jw_j\sum_{n>\ell}w_jp_n(E_j)^2$, at least $w$ times the tail $\sum_{n>\ell}u_n^2$ of the normalized mode, $u_n=\sqrt w\,p_n(E_m)$. Hence $\sum_{n>\ell}u_n^2\le\min\{1,\exp[\ln(1/w)-\ell\ln\ell+\Order(\ell)]\}$, and summing over $\ell$ bounds $\langle n\rangle_m$ by $(1+\epsilon)\ln(1/w)/\ln\ln(1/w)+o(1)$ for every $\epsilon>0$. For the lower bound, the weight of the mode on the sites $n\le\ell$ is $w\,\mathsf K_\ell(E_m,E_m)$. A polynomial $P$ of degree $\ell$ is fixed by its values at $\ell+1$ atoms $E_{z_i}$ outside the block, with $|z_i|\le\ell/2+\Order(1)$, and with the Lagrange basis $L_i$ of these nodes $P(E_m)=\sum_iP(E_{z_i})L_i(E_m)$. The Cauchy--Schwarz inequality then gives $\mathsf K_\ell(E_m,E_m)\le\sum_iL_i(E_m)^2/w_{z_i}\le\exp[\ell\ln\ell+\Order(\ell)]$, since $|L_i(E_m)|\le\ee^{\Order(\ell)}$ and each node weight is at least $\exp[-\ell\ln\ell-\Order(\ell)]$. The mode thus carries weight $o(1)$ on the sites below $(1-\epsilon)\ln(1/w)/\ln\ln(1/w)$, and $\epsilon\to0$ proves Eq.~\eqref{eq:E_vanishing_depth}. This leading order is approached logarithmically. For $m=0$ near $j_{0,1}$, Lanczos chains at $140$ to $480$ digits give $\langle n\rangle_0=86.0$, $133.1$ and $212.4$ at $w=10^{-50.6}$, $10^{-100.6}$ and $10^{-200.6}$, between $3.5$ and $2.8$ times the right side of Eq.~\eqref{eq:E_vanishing_depth}, because $\ln\mathsf K_\ell(E_0,E_0)-\ell\ln\ell$ stays near $-3.2\,\ell$ over the sampled range, before the bound $\mathsf K_\ell(E_0,E_0)\le1/w$ is felt. These depths satisfy $\langle n\rangle_0(\ln\langle n\rangle_0-c)=\ln(1/w)$ with $c$ between $3.10$ and $3.18$.
\section{Second-order meson chain}\label{app:sw}

At first order in $h_x$ a flip next to a kink moves the kink by one site, and these moves give the meson chain~\eqref{eq:meson_chain}. At second order a string also makes virtual excursions out of the two-kink sector, which renormalize its energy, let a kink move by two sites and act differently at the ends of the chain. Next-nearest-neighbour hops of the string length appear in the second-order treatment of the two-kink model~\cite{rutkevich2008} and in second-order Hamiltonians conserving the number of domain walls, derived for meson collisions and kicked Ising chains~\cite{karpov2020,collura2022}. We derive the chain of one string at momentum $k=2\pi m/L$ on a ring of $L\ge3$ sites, with lengths $1\le n\le L-1$.

With $H=H_{\rm diag}+X$, where $H_{\rm diag}$ is the diagonal part of Eq.~\eqref{eq:H} and $X=-h_x\sum_i\sigma^x_i$, the Schrieffer--Wolff transformation~\cite{schrieffer1966,bravyi2011} removes the off-resonant one-flip couplings between kink sectors. The second-order effective matrix element between two-kink configurations $c$ and $c'$ is
\begin{multline}\label{eq:FSW}
\bra{c'}H_{\rm eff}\ket c=\bra{c'}H\ket c\\
+\frac12\sum_vX_{c'v}X_{vc}\Big(\frac{1}{E_c-E_v}+\frac{1}{E_{c'}-E_v}\Big),
\end{multline}
where $v$ runs over configurations with a kink number other than two, $X_{vc}=\bra vX\ket c$, and $E$ are energies under $H_{\rm diag}$. A flip next to a kink moves it within the sector. Any other flip creates two kinks, at the cost $\Delta_+=V_0+\chi=4J+2h_z$ outside the string and $\Delta_-=V_0-\chi=4J-2h_z$ inside it. The denominators in Eq.~\eqref{eq:FSW} are $\pm\Delta_\pm$, so $|h_z|<2J$ keeps the inter-sector one-flip denominators nonzero. The computation gives the second-order diagonal block in kink number. The autonomous use of this block also requires residual couplings out of the block to be off resonance on the times of interest. Two isolated flipped spins, at energy $2\Delta_+$, are degenerate with the string of length $2+2J/h_z$ when this length is an integer below $L$ ($n=12$ at $L=14$, $h_z=0.2$), and the two- and four-kink energy ranges overlap once $(L-3)h_z>2J$. One-flip denominators alone give no protection against higher-order resonances.\footnote{For example, at $h_z=J$ flipping two adjacent interior spins restores two sites and creates a pair at equal unperturbed energy, and the two paths through a one-spin intermediate give the inter-sector matrix element $-h_x^2/J$ at second order.}

\paragraph*{Bulk.} For $2\le n\le L-2$ the string has $L-n-2$ pair-creating flips outside and $n-2$ inside, at distance at least two from both kinks. Measured from the polarized state, whose energy is lowered by $Lh_x^2/\Delta_+$, the potential of the string becomes
\begin{align}
V^{(2)}(n)&=V(n)+h_x^2\Big(\frac{n+2}{\Delta_+}-\frac{n-2}{\Delta_-}\Big)\\
&=V_0+\frac{4h_x^2J}{4J^2-h_z^2}+n\Big(\chi-\frac{h_x^2h_z}{4J^2-h_z^2}\Big).\label{eq:FV2}
\end{align}
The string remains linearly confined, with a tension lowered by $h_x^2(\Delta_-^{-1}-\Delta_+^{-1})$, since virtual flips are cheaper inside a reversed domain. A kink moves by two sites through a flip two sites away followed by the flip in between. The intermediate configuration lies $\Delta_+$ above the shorter and $\Delta_-$ above the longer string, so each such move has the amplitude $-\tfrac12h_x^2(\Delta_+^{-1}+\Delta_-^{-1})$, and with the centre-of-mass phases $\ee^{\pm\ii k}$ of the two kinks
\begin{equation}\label{eq:Ft2}
t_2(k)=-h_x^2\cos k\,\Big(\frac{1}{\Delta_+}+\frac{1}{\Delta_-}\Big)=-\frac{2h_x^2J\cos k}{4J^2-h_z^2},
\end{equation}
which the gauge $\ket n\to(-1)^n\ket n$ leaves unchanged. Two flips change the length by $0$ or $\pm2$, so by the parity of the number of hops the one-site hop $h_k$ receives no second-order correction and no hops longer than two sites arise. At $h_z=0$ these terms are those of two free kinks, each with the energy shift $h_x^2/(2J)$ and the two-site hop $-h_x^2/(4J)$ of the second-order expansion of the kink dispersion $2(J^2+h_x^2-2Jh_x\cos p)^{1/2}$, an independent check of Eq.~\eqref{eq:FSW} besides the numerical one below.

\paragraph*{Endpoints.} The shortest string is a single flipped spin, with $L-3$ outside flips, none inside, and two further processes. Removing the spin leads to the polarized state, $\Delta_+=V(1)$ below, from which the spin can be re-created at any site. This process contributes $+h_x^2/\Delta_+$ for every displacement $d$, $d=0$ included. Flipping a second spin at $|d|\ge2$ and restoring the first passes through a two-magnon configuration $\Delta_+$ above and contributes $-h_x^2/\Delta_+$. The two contributions cancel for $|d|\ge2$. At $k=0$ the cancellation takes place between the coherent coupling $\sqrt L\,h_x$ to the polarized state, worth $Lh_x^2/\Delta_+$, and the exchange term $-(L-3)h_x^2/\Delta_+$. What remains, an on-site shift and a nearest-neighbour hop of strength $h_x^2/\Delta_+$, gives $(1+2\cos k)h_x^2/\Delta_+$. The flipped spin also lacks three of the energy-lowering virtual flips of the polarized state, on its own site and its two neighbours, which adds $3h_x^2/\Delta_+$, so the shortest string has energy $V(1)+(4+2\cos k)h_x^2/\Delta_+$. The longest string, a single unflipped spin, is the mirror image with $\Delta_+\leftrightarrow\Delta_-$. Relative to Eq.~\eqref{eq:FV2} the endpoints are shifted by
\begin{equation}\label{eq:Fends}
\begin{aligned}
\delta V(1;k)&=(1+2\cos k)\frac{h_x^2}{\Delta_+}-\frac{h_x^2}{\Delta_-},\\
\delta V(L-1;k)&=(1+2\cos k)\frac{h_x^2}{\Delta_-}-\frac{h_x^2}{\Delta_+}.
\end{aligned}
\end{equation}
In the gauge of Eq.~\eqref{eq:meson_chain} the second-order chain is
\begin{multline}\label{eq:FHk}
H^{(2)}_k=\sum_{n=1}^{L-1}V^{(2)}_k(n)\ket n\!\bra n+h_k\sum_{n=1}^{L-2}\big(\ket n\!\bra{n+1}+{\rm h.c.}\big)\\
+t_2(k)\sum_{n=1}^{L-3}\big(\ket n\!\bra{n+2}+{\rm h.c.}\big),
\end{multline}
with $V^{(2)}_k(n)=V^{(2)}(n)$ for $2\le n\le L-2$ and $V^{(2)}(n)+\delta V(n;k)$ at $n=1$ and $n=L-1$. On the infinite chain only the endpoint $n=1$ remains.

\paragraph*{Checks.} The projection~\eqref{eq:FSW}, evaluated numerically over the full configuration space, reproduces every element of $H^{(2)}_k$ to $2\times10^{-15}$ for $L=16$, $h_x=0.1$, $h_z=0.05$ at $k=2\pi m/16$ with $m=0,1,3,5$, and for $L=14$, $h_z=0.2$ at $h_x=0.1$ and at $h_x=0.17$, a generic value ($k=0$). Elements with $|n-n'|\ge3$ vanish. At $L=16$ and $k=0$, $t_2=-8/1599\simeq-0.0050031270$, $\delta V(1;0)=38/7995\simeq0.0047529706$ and $\delta V(L-1;0)=14/2665\simeq0.0052532833$. The eigenvalues of $H^{(2)}_0$ reproduce the two-kink levels of the exact zero-momentum spectrum ($L=16$, $h_z=0.05$) to $3.9\times10^{-3}$, $5.0\times10^{-4}$, $6.4\times10^{-5}$, $6.2\times10^{-6}$ and $4.7\times10^{-7}$ for $h_x=0.2$, $0.1$, $0.05$, $0.025$ and $0.0125$, against $5.0\times10^{-2}$ down to $2.2\times10^{-4}$ for the first-order chain. Halving $h_x$ at fixed $h_z$ lowers the residual by factors of $7.8$, $7.8$, $10.3$ and $13.2$, approaching the factor $16$ of a fourth-order residual. Conjugation by $\prod_i\sigma^z_i$ reverses the sign of $h_x$, so the spectrum is even in $h_x$ as a set, and the isolated eigenvalue branches at these parameters inherit this evenness, consistent with a leading fourth-order residual.

\paragraph*{Meson weights in the full chain.} Each meson of the full chain is matched to a two-kink meson by its maximal squared overlap $Q_\alpha$, which exceeds $0.979$ in every case, far above the value $1/2$ that makes the assignment unique. A bare string, prepared by flipping spins, has a weight reduced by the meson overlap in this approximation. Dividing by $Q_\alpha$ compensates for that reduction and leaves a first-order error of about $0.021$ (Table~\ref{tab:fs}). The second-order chain reduces that error to between $0.0037$ and $0.0053$, brings the near-node $0.0006$ ($r=2$, $\alpha=1$) to $0.0022$, against $0.0021$ in the full chain, and reproduces the meson gaps to $5\times10^{-4}$. What is left grows with $L$ like the weight $Lh_x^2/(4J+2h_z)^2$ of vacuum pairs in the ring and is largest for the shortest strings, which couple coherently to the vacuum at zero momentum with amplitude $\sqrt L\,h_x$~\cite{jiang2026lr}.

\begin{table}[t]
\caption{Accuracy of the meson weights~\eqref{eq:lommel_w} in the full chain ($h_x=0.1$, $h_z=0.05$), showing the largest absolute deviation over $r\le8$ and the six lowest mesons for the first-order meson chain, after division by the squared overlap $Q_\alpha$ of the exact meson with the meson of the chain used, and with the second-order meson chain of App.~\ref{app:sw}. The third row is the smallest overlap $Q_0$, ``excluding $r=1$'' omits the shortest string, ``raw'' rows are not divided by $Q_\alpha$, and the last row is the weight of vacuum pairs in the ring.}
\label{tab:fs}
\begin{ruledtabular}
\begin{tabular}{lcccc}
& $L=14$ & $16$ & $18$ & $20$\\\hline
first order, raw & 0.0243 & 0.0246 & 0.0255 & 0.0268\\
first order, $\div Q_\alpha$ & 0.0215 & 0.0213 & 0.0212 & 0.0210\\
overlap $Q_0$ & 0.986 & 0.984 & 0.982 & 0.980\\
second order, $\div Q_\alpha$ & 0.0037 & 0.0042 & 0.0048 & 0.0053\\
\quad excluding $r=1$ & 0.0023 & 0.0027 & 0.0031 & 0.0034\\
second order, raw & 0.0083 & 0.0096 & 0.0109 & 0.0122\\
$Lh_x^2/(4J+2h_z)^2=L/1681$ & 0.0083 & 0.0095 & 0.0107 & 0.0119\\
\end{tabular}
\end{ruledtabular}
\end{table}

\section{\texorpdfstring{Depth bounds on the full ladder and in the full chain}{Depth bounds on the full ladder and in the full chain}}\label{app:depth}

This appendix proves the two asymptotic statements of the main text that rest on screening and locality, the growth~\eqref{eq:ladder_log_growth} of a localized string on the full meson ladder (Sec.~\ref{sec:dyn_ladder}) and the volume dependence of local and bare spin flips in the full chain (Sec.~\ref{sec:local_vacuum}). Both compare the projection~\eqref{eq:depth_projection} with an explicit polynomial or moment bound.

\paragraph*{Quantitative growth on the full meson ladder.}
The measure $\mu_{\rm loc}$ has unbounded support, which Sec.~\ref{sec:general} excluded, but finite moments of all orders, since its band weights decay as $\ee^{-2\alpha\ln\alpha}$. The even moments $m_{2k}$ of $\mu_{\rm loc}$ grow at most as $[Ck/\ln k]^{2k}$, so Carleman's condition $\sum_km_{2k}^{-1/(2k)}=\infty$ holds, the measure is determined by its moments and polynomials are dense in $L^2(\mu_{\rm loc})$. The Krylov basis is therefore complete, and Eqs.~\eqref{eq:K_def} and~\eqref{eq:depth_projection} apply to this unbounded support.
Fix $x>0$ and the length $r$ of a localized string in the infinite two-kink model. For a cutoff $\alpha_c$, let $\mu_{\le\alpha_c}$ be the unnormalized sum of the band contributions through $\alpha_c$, $e_{\le\alpha_c}$ its support, and $W_{\le\alpha_c}$ its mass. Denote by $\Phi_\ell^{\le\alpha_c}$ the corresponding probability for the normalized truncated measure. Comparing the same polynomial residual over the two measures gives
\begin{equation}\label{eq:D_filteredlower}
1-\Phi_\ell(t)\ge W_{\le\alpha_c}\big[1-\Phi^{\le\alpha_c}_\ell(t)\big].
\end{equation}
This bounds the full-ladder depth tail by those of the truncations, so every lower bound for a truncated ladder carries over to the full ladder. The lower bound below controls the projection at a time-dependent depth directly through the Green function, at a cutoff $M=\lfloor\sqrt\tau\rfloor$ tied to the time, so the cutoff and the time go to infinity together. The upper bound constructs a polynomial adapted to the narrow high bands. We work in dimensionless energy $\nu=(E-V_0)/\chi$ and time $\tau=\chi t$, which leave the polynomial subspaces and their projection probabilities invariant.

\paragraph*{Retained intervals.} Set $y_0=\min(x/2,1/8)>0$, write $j=\alpha+1$, and retain in band $j-1$ the interval $I_j$ swept by $y\in[y_0/2,y_0]$. Weyl's bound gives $|\nu_{j-1}(y)-j|\le y$. For the normalized fibre eigenvector $\psi$, the eigenvalue equation gives $\|(N-j)\psi\|\le2y$, hence $|\psi(j)|^2\ge1-4y_0^2$. The transfers through sites $1,\dots,j-1$, starting from $\psi(0)=0$, have norm at most $C_x j$ on this range of $y$, so $|\psi(j)|\le(C_x j)^{j-1}|\psi(1)|$. Integrating Eq.~\eqref{eq:virial} gives $|I_j|\ge \exp(-C_x'j\ln j)$ for large $j$. Each interval lies within $y_0$ of $j$. Moreover, the ratio $\psi(r)/\psi(1)$ in Eq.~\eqref{eq:D_rho} is, up to sign, the characteristic polynomial of the dimensionless first $r-1$ sites divided by $(y/2)^{r-1}$. The zeros of this polynomial stay bounded at fixed $r,x$. The dimensionless density of $\mu_{\rm loc}$ on $I_j$ is therefore bounded below by a positive constant for all sufficiently large $j$. This lower bound is on density per unit energy. The integrated weight is small because the interval is narrow. The transfer estimate for $|\psi(1)|$, the degree-$r-1$ ratio above and the factorial envelope of App.~\ref{app:bands} also give $\ln[1/W_\alpha(r)]=2\alpha\ln\alpha+\Order_x(\alpha)$ at fixed $r$, for the band weight $W_\alpha(r)$ of Sec.~\ref{sec:bands_rules}.

Take a fixed closed interval $I_{\mathrm{low}}$ in the interior of the spectrum, away from all band edges and density zeros. Let $e_M$ consist of $I_{\mathrm{low}}$ and the intervals $I_j$ for $j_0\le j\le M$, with $j_0$ large enough that they are disjoint from $I_{\mathrm{low}}$ and satisfy the bounds above. For $p$ of degree at most $n$ with $\|p\|_{L^2(\mu_{\rm loc})}\le1$, the Nikolskii inequality for the Legendre polynomials of each interval gives
\begin{equation}\label{eq:D_poly_bound}
\|p\|_{L^\infty(e_M)}\le C(n+1)\exp(CM\ln M).
\end{equation}
Indeed, on an interval $I$ concentration of a degree-$n$ polynomial is bounded by $(n+1)/\sqrt{|I|}$ times its Lebesgue $L^2(I)$ norm, and the density on each retained interval bounds that norm uniformly.

\paragraph*{Green-function estimate.} The Green function $g_{e_M}$ is small near $I_{\mathrm{low}}$. To see this, translate the energy so the retained intervals lie near $j+d$ with $d>x+1$ chosen so the translated spectrum is strictly positive, and invert the plane by $\nu\mapsto1/(\nu+d)$. For a large integer $M_0$, group the intervals $M_0\le j<2^{N_{\rm blk}} M_0$ with $N_{\rm blk}=\lfloor\sqrt{\ln M_0}\rfloor$. In the coordinate $\zeta=M_0/(\nu+d)$, assign equal mass $1/N_{\rm blk}$ to the $N_{\rm blk}$ dyadic blocks and distribute each block's mass equally among the equilibrium measures of its intervals. Consider the Green potential of this probability measure in $|\zeta|<2$. The disk kernel is $\ln|(4-\zeta\bar\zeta')/(2(\zeta-\zeta'))|$. At $|\zeta|=2^{-N_{\rm blk}}/8$ the average contribution from block $\beta$ is bounded below by $\beta\ln2-C$, before multiplication by $1/N_{\rm blk}$, because $|\zeta'|$ on that block is of order $2^{-\beta}$. The full potential is thus at least $cN_{\rm blk}$. On the intervals the self term is at most $C(\ln M_0+N_{\rm blk})/N_{\rm blk}$, because the logarithmic capacity of an interval is a quarter of its length and the mass at index $i$ is of order $1/(N_{\rm blk}i)$. For $\zeta'$ in a different interval $j$, the inverted separation from interval $i$ is at least $cM_0|i-j|/(ij)$. For $j/i$ outside $[1/2,2]$ the logarithmic kernel is bounded by $C(1+N_{\rm blk})$. For comparable indices the extra term $\max\{0,\ln(i/|i-j|)\}$ contributes at most $C/N_{\rm blk}$, since its sum over the comparable indices is $\Order(i)$. The potential is bounded above on the intervals by $C[N_{\rm blk}+(\ln M_0+N_{\rm blk})/N_{\rm blk}]$. The potential is harmonic off the intervals and vanishes on $|\zeta|=2$. A harmonic function equals the mean of its values where a Brownian path started at the given point first leaves the domain (optional stopping), so from the inner circle the probability of hitting an interval before the outer circle is bounded below by a positive constant independent of $M_0$.

Iterate with $M_0$ replaced by $2^{N_{\rm blk}+6}M_0$. The annuli of radii from $2^{-N_{\rm blk}}/(8M_0)$ to $2/M_0$ in the inverted plane are disjoint, and the increments of $\sqrt{\ln M_0}$ are bounded above and below by positive constants. There are thus at least $c'\sqrt{\ln M}-C$ complete tests below the auxiliary cutoff $M$, which the next paragraph ties to $\tau$. By the strong Markov property, under which a Brownian path starts afresh at each such stopping time, the probability, starting at $0$, of reaching any fixed small circle enclosing these tests before hitting the retained intervals is at most $C\exp(-c\sqrt{\ln M})$. The constants in the exponent depend on $x$. The choice of the circle and the first block affects the prefactor only.

Let $D_M$ be the complement on the sphere of the inverted set $e_M$. Conformal invariance and symmetry of the Green kernel give
\begin{equation}\label{eq:D_G_screen}
g_{e_M}(z)=G_{D_M}\bigl(0,1/(z+d)\bigr)
\le C_{I_{\mathrm{low}}}\exp(-c\sqrt{\ln M})
\end{equation}
for $z$ in a fixed small complex neighbourhood of $I_{\mathrm{low}}$, off $e_M$. In detail, place the fixed circle strictly inside the minimum of $|1/(z+d)|$ on that neighbourhood. The kernel, as a function of its first argument inside the circle, is harmonic off the retained intervals and vanishes on them. Stop at the circle or an interval. On the circle the kernel is bounded by that of the complement of the fixed inverted $I_{\mathrm{low}}$, whose arguments range over separated compact sets and which is continuous with zero value on the interval. The probability bound gives Eq.~\eqref{eq:D_G_screen}. On any closed $[\nu_1,\nu_2]\subset\intr I_{\mathrm{low}}$, reflection of the upper-half-plane Green function across $I_{\mathrm{low}}$ and the interior gradient bound improve the right side to $C_{\nu_1,\nu_2}\xi\exp(-c\sqrt{\ln M})$ at $z=\nu+\ii\xi$, $\nu_1\le \nu\le \nu_2$, $0\le\xi\le\xi_0$, for a fixed sufficiently small $\xi_0>0$.

The same normal-derivative estimate controls the actual cutoff measure, since $e_M$ is contained in the dimensionless support through band $M-1$. Monotonicity in Proposition~\ref{prop:measure}(b) bounds the equilibrium charge of a fixed interior interval by that for $e_M$. Equivalently, a Brownian path that hits any fixed bounded low-energy window must avoid all the enclosed high-band tests. In particular,
\begin{equation}\label{eq:D_charge_cutoff}
\int_{I}\omega_{e_{\le\alpha_c}}(E)\,\dd E
\le C_I\exp[-c\sqrt{\ln\alpha_c}]
\end{equation}
for any fixed compact low-energy window $I$. To bound the slope, choose $I$ inside an occupied band where the density is positive. Let $K_{\le\alpha_c}$ be the complexity of the normalized cutoff measure and $w_{\le\alpha_c}$ its density before normalization. Cauchy--Schwarz and Eq.~\eqref{eq:slope} give
\begin{equation}\label{eq:D_cutoff_slope}
W_{\le\alpha_c}\lim_{t\to\infty}\frac{K_{\le\alpha_c}(t)}{t}
\ge \frac{\big(\int_I\sqrt{w_{\le\alpha_c}(E)}\,\dd E\big)^2}
{\pi\int_I\omega_{e_{\le\alpha_c}}(E)\,\dd E}.
\end{equation}
The numerator is bounded away from zero because the cutoff includes the chosen band's contribution for all large $\alpha_c$. The cutoff slopes thus grow at least as a constant times $\exp(c\sqrt{\ln\alpha_c})$.

\paragraph*{Projection at time $\tau$.} Take $M=\lfloor\sqrt\tau\rfloor$, and use the Bernstein--Walsh bound $|p(z)|\le\|p\|_{L^\infty(e_M)}\exp[n g_{e_M}(z)]$ for a polynomial of degree $n$, with Eq.~\eqref{eq:D_poly_bound} at
\begin{equation}\label{eq:D_depth_fast}
n_\tau=\left\lfloor\tau\,\exp(c_-\sqrt{\ln\tau})\right\rfloor,
\end{equation}
for any sufficiently small fixed $c_->0$ depending on $x$. The exponent in the Green bound is independent of the low-energy test interval, so the same $c_-$ works throughout. The bound on the normal derivative gives $n_\tau g_{e_M}(\nu+\ii\xi)\le \tau\xi/2$ for large $\tau$, so
\begin{equation}\label{eq:D_complex_band}
|p(\nu+\ii\xi)\ee^{\ii\tau(\nu+\ii\xi)}|
\le C(n_\tau+1)\exp(CM\ln M-\tau\xi/2).
\end{equation}
All constants are uniform in the choice of the norm-one polynomial of degree at most $n_\tau$. The dimensionless density $w$ of $\mu_{\rm loc}$ is real analytic on $I_{\mathrm{low}}$ and extends to the rectangle above $[\nu_1,\nu_2]$ at small enough height $\xi_0$. Only finitely many bands meet $I_{\mathrm{low}}$, and in each covering band Eq.~\eqref{eq:virial} has nonzero derivative for the inverse change of variables.

To shift a localized oscillation into this rectangle, fix $0<\epsilon<1/2$, choose $N=\lceil A_1M\rceil$, $k_0=\lfloor\epsilon N\rfloor$, and define
\begin{equation}\label{eq:D_cutoff}
B_N(s)=\sum_{j=k_0}^{N-k_0}\binom{N}{j}s^j(1-s)^{N-j},
\quad s=\frac{z-\nu_1}{\nu_2-\nu_1}.
\end{equation}
On $[0,1]$ this binomial probability is bounded by one and converges almost everywhere to $\mathbf 1_{(\epsilon,1-\epsilon)}$. On the top of the rectangle $|B_N|\le C^N$. On its vertical sides the zero of order $k_0$ at the interval endpoint gives $|B_N|\le C^N\xi^{k_0}$, with $C$ independent of $N$. Shift the contour of $\int_{\nu_1}^{\nu_2} p(\nu)\ee^{\ii\tau\nu}B_N(s)w(\nu)\,\dd \nu$ upward by $\xi_0$. The top edge is bounded by $\exp[-\tau \xi_0/2+\Order(M\ln M)]$. The two sides are bounded by
\begin{equation}\label{eq:D_vertical}
C(n_\tau+1)\exp(CM\ln M+C'N)\,k_0!\,(2/\tau)^{k_0+1}.
\end{equation}
Since $k_0\sim\epsilon A_1\sqrt\tau$, the logarithm of this bound is at most $\tfrac12(C-\epsilon A_1+o(1))M\ln\tau$, which tends to $-\infty$ for fixed $A_1$ sufficiently large. This proves that the degree-$n_\tau$ projection of $B_N(s)\mathbf 1_{[\nu_1,\nu_2]}(\nu)\ee^{-\ii\tau\nu}$ tends to zero in $L^2(\mu_{\rm loc})$, by duality with all norm-one polynomials. The same holds for the oscillation restricted to the inner interval where $B_N\to1$, by bounded convergence and contractivity of the projection. Such inner-interval indicators span a dense subspace of $L^2(\mu_{\rm loc})$, since the band edges and isolated density zeros carry no mass. Approximating the constant function by that span proves the full-ladder lower bounds
\begin{equation}\label{eq:D_fullsuperlinear}
\lim_{t\to\infty}\Phi_{n_{\chi t}}(t)=0,\qquad
K(t)\ge n_{\chi t}[1-o(1)] .
\end{equation}
Every depth quantile $n_q$ with $0<q<1$ exceeds $n_{\chi t}$ at sufficiently large times. The upper estimate uses the same narrow bands to construct a polynomial approximant.

\paragraph*{Upper bound from the narrow bands.}
The factorial envelope of App.~\ref{app:bands} bounds both the width and the weight of band $j-1$ by $\exp[-2j\ln j+\Order(j)]$. For the width, integrate the wall weight in Eq.~\eqref{eq:virial} over $0\le y\le x$. For the mass, average $|\psi_j(r)|^2$ over momentum. Shift the dimensionless energy by a fixed integer to put the entire spectrum in $u\ge0$. Label the high bands by their shifted upper endpoints $j$, which are integers, since band $\alpha$ ends at $\nu=\alpha+1$. For any $a<2$, each sufficiently high band now lies in $[j-\exp(-a j\ln j),j]$ and has mass at most $\exp(-a j\ln j)$. The energy shift changes only the phase of the evolution. We will approximate the phase on the low-energy window while controlling the error on each narrow band above this window.

Fix ${c_+}>\sqrt{2}$ and choose $4/{c_+}^2<a<2$, an interval that is nonempty exactly when ${c_+}>\sqrt2$. For integers $m\ge B\tau$, set ${j_-}=\lceil A_2(m/\tau)^{1/4}\rceil$ and ${j_+}=\lceil m\exp({c_+}\sqrt{\ln m})\rceil$. Here the band labels $j_-$ and $j_+$ serve as cutoffs. The power $\tfrac14$ in $j_-$ is a convenient choice that keeps the cost of the Taylor approximation on $[0,j_-]$ subordinate, while the multiplicities $k_j$ on the high bands set the coefficient $c_+$ of the bound. Choose fixed constants $A_0$, $A_2$ and $B$ in that order to meet the estimates below. Use the product
\begin{equation}\label{eq:D_upper_product}
\begin{gathered}
f(s)=\frac{\exp[c_+(\sqrt{\ln s}-\sqrt{\ln j_-})]}{s\sqrt{\ln s}},\\
k_j=1+\lfloor A_0 m f(j)\rfloor,\quad A(u)=\prod_{j=j_-}^{j_+}(1-u/j)^{k_j}.
\end{gathered}
\end{equation}
The approximating polynomial is $PA\tilde A$, where $P$ is the degree-$m$ Taylor polynomial of $\ee^{-\ii\tau u}$ and $\tilde A$ that of $1/A$, both at zero. A sufficiently large $B$ makes $\ee\tau {j_-}/(m+1)\le 1/2$ uniformly in $m\ge B\tau$. The real-axis Taylor remainder then gives an error at most $2^{-(m+1)}$ for $P$ on $[0,{j_-}]$. The coefficients of $1/A$ are nonnegative, so $0\le A\tilde A\le1$ on $[0,{j_-}]$ and, for $u\le {j_-}/2$,
\begin{equation}\label{eq:D_upper_reciprocal}
0\le1-A(u)\tilde A(u)\le (2/3)^m\,\frac{A(u)}{A(3u/2)} .
\end{equation}
To obtain this inequality, compare the positive remainder of the series at $u$ and at $3u/2$. The logarithm of the ratio is at most $C {j_-}\sum_{j={j_-}}^{j_+} k_j/j$ since $3u/(2j)\le3/4$. For $A_2$ large, $f$ decreases and $f(s)\le(s/{j_-})^{1/2}/(s\sqrt{\ln {j_-}})$. The log ratio and $\ln\tilde A({j_-}/2)$ are both bounded above by $C[{j_-}\ln {j_+}+A_0 m/\sqrt{\ln {j_-}}]$. Since ${j_-}=\Order(m^{1/4})$ for $\tau\ge1$, taking $A_2$ large makes each logarithm smaller than $\tfrac12 m\ln(3/2)$ for sufficiently large $m$. Thus $PA\tilde A$ has exponentially small error on $[0,{j_-}/2]$ and magnitude at most two on $[{j_-}/2,{j_-}]$.

On band $j$ with ${j_-}\le j\le {j_+}$, the factor carrying the root at $j$ contributes at most $\exp(-ak_j j\ln j)$ to $|A|$. Roots above $j$ have factors of magnitude at most one. Those below $j$ contribute at most $\prod_{i={j_-}}^{j-1}(j/i)^{k_i}$. One root per integer costs at most $\exp(j)$ by $\sum_{i=1}^{j-1}\ln(j/i)\le j$. For the additional roots, put ${\vartheta}=\sqrt{\ln j}$. Then
\begin{equation}\label{eq:D_upper_profile}
\begin{aligned}
&\int_{j_-}^j f(s)\ln(j/s)\,\dd s\\
&\qquad\le 4{\vartheta}\!\int_{\sqrt{\ln {j_-}}}^{\vartheta}
({\vartheta}-z)\,\ee^{c_+(z-\sqrt{\ln j_-})}\,\dd z\\
&\qquad\le \frac{4}{c_+^2}\,\vartheta\,\ee^{c_+(\vartheta-\sqrt{\ln j_-})}.
\end{aligned}
\end{equation}
The decreasing integrand bounds the discrete sum by the integral plus $f({j_-})\ln(j/{j_-})$. The endpoint term, divided by ${\vartheta}\exp[{c_+}({\vartheta}-\sqrt{\ln {j_-}})]$, is bounded by $2/(\ee{c_+} {j_-}\sqrt{\ln {j_-}})$. The same profile times $A_0m$ bounds $k_j j\ln j$ from below. For ${j_-}\le u\le j$, taking absolute values in the Taylor polynomial gives $|P(u)|\le (j/{j_-})^m\ee^{\tau {j_-}}$, and positivity gives $|\tilde A(u)|\le\tilde A({j_-}/2)(2j/{j_-})^m$. Thus the logarithm of $|P\tilde A|$ is at most $Cm+2m\ln(j/{j_-})$ with $C$ fixed. Since $\ln(j/{j_-})\le2{\vartheta}({\vartheta}-\sqrt{\ln {j_-}})$, this log cost is bounded by a constant times $m{\vartheta}\exp[{c_+}({\vartheta}-\sqrt{\ln {j_-}})]$. Choose $A_0$ large enough that this cost is less than half the margin $a-4/{c_+}^2$ times the profile including $A_0$. With $A_2$ large the discrete endpoint costs less than the remaining margin. The root at $j$ absorbs both costs, giving $|PA\tilde A|\le\ee^j$ on these high bands. The part of band ${j_-}$ below ${j_-}$ uses the earlier bound by two.

For $u\ge {j_+}$, use $\ln|A(u)|\le\sum_{i={j_-}}^{j_+} k_i\ln(u/i)$. Split $\ln(u/i)=\ln(u/{j_+})+\ln({j_+}/i)$. The baseline sum with one root per integer is at most ${j_+}[1+\ln(u/{j_+})]$. For the additional roots use Eq.~\eqref{eq:D_upper_profile} at $j={j_+}$ and $\sum_{i={j_-}}^{j_+} f(i)\le C\exp[{c_+}(\sqrt{\ln {j_+}}-\sqrt{\ln {j_-}})]$, by the same integral test. In particular $m\exp({c_+}\sqrt{\ln {j_+}})\le C {j_+}$. Including $P\tilde A$, whose log cost is at most $Cm+2m\ln(u/{j_-})$, gives
\begin{equation}\label{eq:D_upper_far}
\ln|PA\tilde A(u)|\le C {j_+}[\sqrt{\ln {j_+}}+\ln(u/{j_+})].
\end{equation}
The right side is $o(u\ln u)$ uniformly for $u\ge {j_+}$. The mass bound above ${j_+}$ therefore absorbs the polynomial growth. The sum of the multiplicities also gives $\deg(PA\tilde A)\le C {j_+}$.

Combine the exponentially small error on $[0,{j_-}/2]$ with the width and mass bounds above ${j_-}/2$. The integral of the squared error above ${j_-}/2$ is at most $C\exp(-c{j_-}\ln {j_-})$, using the magnitude bound $\ee^j$ on band $j$ for ${j_-}\le j\le {j_+}$ and Eq.~\eqref{eq:D_upper_far} beyond ${j_+}$. As ${j_-}\ge A_2(m/\tau)^{1/4}$, the projection identity gives
\begin{equation}\label{eq:D_upper_residual}
\begin{aligned}
1-\Phi_{d_m}(t)&\le C(\tau/m)^3,\\
d_m&=\lceil C m\exp({c_+}\sqrt{\ln m})\rceil .
\end{aligned}
\end{equation}
To sum the tails, take $m_s=2^s\lceil B\tau\rceil$. Monotonicity of $\Phi_n$ in $n$ gives
\begin{equation}\label{eq:D_upper_growth}
\begin{aligned}
K(t)&\le d_{m_0}+C\sum_{s\ge1}2^{-3s}d_{m_s}\\
&\le C'\tau\,\ee^{c_+\sqrt{\ln\tau}}.
\end{aligned}
\end{equation}
For the last inequality, $\sqrt{\ln m_s}-\sqrt{\ln m_0}\le\sqrt{s\ln 2}$. After factoring out $m_0\exp({c_+}\sqrt{\ln m_0})$, the remaining series is summable because $2^{-2s}$ dominates $\exp({c_+}\sqrt{s\ln 2})$. By Markov's inequality, $n_q(t)\le\lceil K(t)/(1-q)\rceil$. The upper estimate holds for every ${c_+}>\sqrt{2}$. Together with Eq.~\eqref{eq:D_fullsuperlinear}, it proves Eq.~\eqref{eq:ladder_log_growth}.\qed

\paragraph*{Wiener's criterion for a ladder of bands.}The criterion quoted in Sec.~\ref{sec:dyn_ladder} is that a ladder of bands $I_j$ at unit spacing with widths $w_j<1$ is thin at infinity exactly when $\sum_j\ln j/\ln(1/w_j)$ converges. Sufficiency follows from two standard properties of the logarithmic capacity $\mathrm{cap}$~\cite{ransford1995}. On the dyadic shell of bands with $2^{n-1}\le j<2^n$, the subadditivity of $1/\ln(d/\mathrm{cap})$ over sets of diameter at most $d$, with $\mathrm{cap}(I_j)=w_j/4$, bounds the capacity of the shell. The inversion $z\mapsto1/z$ is Lipschitz with constant $4^{1-n}$ there and contracts capacity by that factor, so the $n$th term of Wiener's series is at most $n\sum_j1/\ln(1/w_j)$, summed over the shell, and the ladder is thin when the series converges. The condition is also necessary, since on each shell the charge with masses proportional to $1/\ln(1/w_j)$ bounds $\ln(1/\mathrm{cap})$ of the inverted shell above by a constant times $n$ plus $1/\sum_j\ln(1/w_j)^{-1}$, which makes the $n$th Wiener term at least of order $\min(1,n\sum_j1/\ln(1/w_j))$. For widths $\exp[-j(\ln j)^p]$ the series converges exactly when $p>2$. The bands of the meson ladder, which narrow as $\exp(-2j\ln j)$, keep widths of at least $\exp(-C'_xj\ln j)$ on the retained intervals, so the equal-mass measure on the bands of the $n$th dyadic shell has logarithmic energy of order $n$. This bounds $\ln(1/\mathrm{cap})$ of the inverted shell by a multiple of $n$ and keeps every term of Wiener's series bounded below, the property that the Green-function estimate of this appendix makes quantitative.

\paragraph*{Depth bounds for local and bare spin flips.}
This paragraph proves the two locality statements of Sec.~\ref{sec:local_vacuum}: the Krylov complexity of a block flipped on the exact ground state is bounded uniformly in $L$ on each fixed time interval, whereas that of the bare string, the same block flipped on the polarized state, is of order $L$. For a local operator $O$ of norm one acting on $r$ consecutive sites, group $H$ into terms $h_j$ on $(j,j+1)$, with $\|h_j\|\le J_{\rm loc}=J+h_x+h_z$. In a nonzero word of $m$ commutators, track the interval containing the original support and the terms already used. A step that enlarges this interval has at most two choices. After $p$ enlargements the other steps have at most $r+p$ choices. These bounds also hold when a ring is filled. Thus the number of words with $p$ enlargements is majorized by $N_{m+1,p}=(r+p)N_{m,p}+2N_{m,p-1}$, with $N_{0,p}=\mathbf 1_{p=0}$ and $N_{m,-1}=0$. The exponential generating function at fixed $p$ is $\ee^{rz}[2(\ee^z-1)]^p/p!$, as follows by differentiating it and using the recursion. Summing over $p$ gives $F_r(z)=\exp[rz+2(\ee^z-1)]$. This counting argument is the boundary-growth count for local commutators, adapted to a block~\cite{avdoshkin2020euclidean}.

For the block flipped on the exact ground state, $(H-E_\Omega)^m O\ket\Omega=\operatorname{ad}_H^m(O)\ket\Omega$ by induction. Each commutator costs at most a factor $2J_{\rm loc}$. Positivity of the generating coefficients gives, at every $\rho>0$,
\begin{equation}\label{eq:ground_local_moments}
\big\|(H-E_\Omega)^m O\ket\Omega\big\|
\le m!\,\rho^{-m} F_r(2J_{\rm loc}\rho).
\end{equation}
For a unitary $O$, a block of flipped spins for instance, the moment bound of App.~\ref{app:fibre}, with $c=E_\Omega$ and $F(\rho)=F_r(2J_{\rm loc}\rho)$, gives
\begin{equation}\label{eq:ground_local_tail}
1-\Phi_\ell(t)\le F_r(2J_{\rm loc}\rho)^2(|t|/\rho)^{2\ell+2}.
\end{equation}
Choose $\rho$ larger than the largest $|t|$ in the interval of interest and sum over $\ell$. Only $H\ket\Omega=E_\Omega\ket\Omega$ enters here, so Eqs.~\eqref{eq:ground_local_moments} and~\eqref{eq:ground_local_tail} hold for a local unitary acting on any eigenstate of $H$, with its eigenvalue in place of $E_\Omega$. Along a locally convergent sequence of ground states, one along which the expectation value of every local operator converges, each energy moment measured from $E_\Omega$ converges, since each moment is the expectation of $O^\dagger\operatorname{ad}_H^m(O)$ with finite support. Equation~\eqref{eq:ground_local_moments} ensures tightness, meaning that no spectral weight escapes to infinite energy, uniform integrability of each moment, so that the moments of the limiting measure are the limits of the moments, and determinacy of the limiting measure by its moments through Carleman's criterion, since the moments grow at most factorially. Measuring energies from $E_\Omega$, for fixed $\ell$ the projection error depends continuously on the Gram matrix and the overlaps $\int(E-E_\Omega)^j\ee^{-\ii(E-E_\Omega)t}\dd\mu(E)$ when the limiting Gram matrix is invertible. If it is singular, the limiting measure has at most $\ell$ support points. Testing the polynomial interpolating the exponential at those points gives vanishing limiting error. The square roots of the errors are equicontinuous in time by the uniform second moment. Equation~\eqref{eq:ground_local_tail} therefore permits the limit of the summed tails, uniformly on compact time intervals.

For the bare product string, let $s_j=\pm1$ be the initial spins and use the single-site projectors $\Pi_j=(1-s_j\sigma_j^z)/2$. In the evolving state, $\sum_j \Pi_j$ measures graph distance from the prepared spin configuration. The commutator count bounds the Taylor remainder of $\Pi_j(t)$ after order $m$ by $\Order_T((T/\rho)^{m+1})$ for $|t|\le T<\rho$. For two sites at cyclic distance $d$, Taylor truncations at $m=\lfloor d/3\rfloor$ have disjoint supports for large $d$. The covariance of the two truncations in the initial product state vanishes. The remainders give a summable bound in $d$, and hence $\Var_s(\sum_j \Pi_j(t))=\Order_T(L)$ in the initial product state. At sites far from the reversed block the truncated expectation agrees with that in the polarized product quench, so the graph distance per site has mean tending to that quench's one-site flip probability $p_{\rm flip}(t)$. This function is analytic by the same commutator majorant. The amplitude to flip the site starts at order $h_xt$ and time reflection makes the probability even, so $p_{\rm flip}(t)=h_x^2t^2+\Order(t^4)$. The possible real zeros of $p_{\rm flip}$ are isolated.

At any fixed time with $p_{\rm flip}(t)>0$, graph distance per site converges in probability to $p_{\rm flip}(t)$ by the variance bound. Since the depth-$\ell$ Krylov space is contained in the radius-$\ell$ graph ball, $\Phi_{\lfloor\theta L\rfloor}(t)\to0$ for every $0<\theta<p_{\rm flip}(t)$. The commutator of the Jacobi matrix with the depth operator has norm at most $2\sup_n b_n\le 2J_{\rm loc}L$, so $K(t)\le2J_{\rm loc}L|t|$. The lower tail and this mean bound, with Markov's inequality for the upper quantiles, prove the statements of Sec.~\ref{sec:local_vacuum}.\qed\par The argument never uses the reversed block and so applies verbatim to the global quench from the polarized state, whose complexity and depth quantiles are therefore also of order $L$ at every fixed time with $p_{\rm flip}(t)>0$.

\paragraph*{Kink content of a bare string in a large ring.}Fix $J,h_x,h_z>0$, write $Z_i=\sigma^z_i$, $X_i=\sigma^x_i$ and $P_i^-=(1-Z_iZ_{i+1})/2$ for the projector on a kink at bond $(i,i+1)$, and let $m=\langle N_{\rm kink}\rangle$, with $N_{\rm kink}=\sum_iP_i^-$, in an eigenstate of $H$ on the ring. An operator $A_i=f_i(Z_{i-1},Z_{i+1})X_i$ maps the range of $P_i^-$ into its complement and back, so $|\langle A_i\rangle|\le2\|A_i\|\sqrt{\langle P_i^-\rangle}$, and the Cauchy--Schwarz inequality gives $\sum_i|\langle A_i\rangle|\le2\max_i\|A_i\|\sqrt{Lm}$. Stationarity of $\sum_i\sigma^y_i$ in the eigenstate gives $h_x\langle\sum_iZ_i\rangle=\langle\sum_i[h_z+J(Z_{i-1}+Z_{i+1})]X_i\rangle$, so $|\langle\sum_iZ_i\rangle|\le2(h_z+2J)\sqrt{Lm}/h_x$ and $|\langle\sum_iX_i\rangle|\le2\sqrt{Lm}$. Since $\sum_i\langle Z_iZ_{i+1}\rangle=L-2m$, every eigenstate with $m\le3$ has energy $E\ge-JL-2[h_x+h_z(h_z+2J)/h_x]\sqrt{3L}$. The bare string of length $r$ has mean energy $-JL-h_zL+V(r)$ and variance $Lh_x^2$, so for large $L$ these eigenstates lie at least $h_zL/2$ above its mean, and Chebyshev's inequality bounds its total weight on them by $4h_x^2/(h_z^2L)$. The bound covers the meson window of App.~\ref{app:methods}, whose eigenstates have mean kink number between $1$ and $3$, for any choice of eigenbasis within degenerate eigenspaces.

\paragraph*{First Lanczos coefficient of a block on the ground state.}With $Z_i=\sigma^z_i$ and $X_i=\sigma^x_i$, the flip $O=\prod_{i\in B}X_i$ of a block $B$ of $r<L$ sites reverses $Z_i$ on the block and hence the two bonds at its ends, so $O^\dagger HO-H=2h_z\sum_{i\in B}Z_i+2J\sum_{(i,i+1)\in\partial B}Z_iZ_{i+1}$, and $b_1(O\Omega)$ is the standard deviation of this operator in $\ket\Omega$ (Sec.~\ref{sec:fc_weights}). For $h_x>0$ the ground state of the ring is unique, because the Hamiltonian is irreducible with nonpositive off-diagonal elements in the basis of spin configurations, and the ground state is hence translation invariant. Let $q=(1-\langle Z_iZ_{i+1}\rangle)/2$ be its density of kinks and $p=(1-\langle Z_i\rangle)/2$ its density of reversed spins. Comparison with the energy of the polarized product state gives $2Jq+2h_zp\le h_x\langle X_i\rangle$, and since $X_i$ exchanges the configurations with and without a kink on a bond next to site $i$, $\langle X_i\rangle\le2\sqrt{q(1-q)}$. Hence $J\sqrt q\le h_x$. Each boundary bond then contributes a standard deviation $2J(1-\langle Z_iZ_{i+1}\rangle^2)^{1/2}=4J\sqrt{q(1-q)}\le4h_x$ and each site of the block at most $2h_z$, so the triangle inequality gives $b_1(O\Omega)\le8h_x+2rh_z$ for every $L>r$. By Chebyshev's inequality the weight of $O\ket\Omega$ at energies more than $\Delta$ from its mean is then at most $(8h_x+2rh_z)^2/\Delta^2$, whatever the ring size.

\section{Numerical methods}\label{app:methods}

This appendix documents the software, multiprecision checks, equilibrium-measure solvers, full-chain exact diagonalization protocols, and symbolic checks behind the figures and tables. The appendix also collects the parameter-resolved values behind statements of Secs.~\ref{sec:dynamics} and~\ref{sec:fullchain}.

\paragraph*{Software and test measures.} Multiprecision work uses MPFR~\cite{fousse2007mpfr} through Julia~\cite{bezanson2017julia}, together with mpmath (v1.3.0)~\cite{mpmath}; double-precision work uses Python with NumPy (v2.2.2)~\cite{harris2020numpy} and SciPy (v1.18.1)~\cite{virtanen2020scipy}; symbolic work uses SymPy (v1.13.1)~\cite{meurer2017sympy}. Each semicircle band of the measures of Sec.~\ref{sec:general} is discretized by $2400$ Gauss--Chebyshev nodes of the second kind, exact to polynomial degree $4799$. The Stieltjes procedure~\cite{gautschi1982} in $320$-bit arithmetic gives the exact Lanczos coefficients to depth $1700$, and $K(t)$ is computed in double precision on the truncated chain, whose last $50$ Krylov sites carry less than $10^{-11}$ up to $t=900$. Slopes are differences of $K$ between grid times $100$ to $200$ apart, and $2\bar b$ is twice the mean of $b_n$ over the second half of the chain. Between $t=300$ and $900$ the slopes lie between $1.19394$ and $1.19399$ for the two-band measure of Fig.~\ref{fig:velocity}, against $1.193981$ from Eq.~\eqref{eq:slope}, and between $1.41145$ and $1.41152$ with the weak band, against $1.411505$. Moving $30\%$ of a semicircle on $[-2,2]$ onto $[\tfrac52,\tfrac{13}{5}]$ gives $1.42937$ against $1.429411$. At $t=900$ the depth distribution deviates from Eq.~\eqref{eq:velocity_law} by at most $4.6\times10^{-3}$ for $u\le1.2$ and $0.041$ near the largest velocity, decaying as $1/t$. The weak band first changes a Lanczos coefficient by $10^{-6}$ at $b_{39}$ and by order $0.1$ at $b_{45}$, against $\ln(10^{34})/(2g)\simeq38.3$ and $\ln(10^{40})/(2g)\simeq45.1$ (at midpoint $E=3.05$, and with the maximum $g_*$ on the band the second value is the resolution depth $n_*\simeq44.1$), and the change grows by $\ee^{2g}\simeq7.7$ per site. A component with density $\propto E^\gamma$ inside the support of a semicircle, discretized by midpoint nodes in the angle variable, leaves a slope deficit decaying as $t^{-(1+\gamma)}$, from $2.9\%$ to $1.0\%$ between $t=100$ and $1000$ for $\gamma=-\frac12$, and from $0.62\%$ to $0.12\%$ for $\gamma=-\frac14$.

\paragraph*{Equilibrium densities.} The coefficients of $q$ in Eq.~\eqref{eq:omega} solve the $N_b-1$ linear gap conditions, whose integrals are evaluated after a cosine substitution that removes the endpoint singularities, by $400$-node Gauss--Chebyshev quadrature for test measures and adaptive $50$-digit quadrature for meson bands up to $\alpha_c=20$. The density $\omega$ integrates to one within $10^{-12}$. The Green function above the bands is $g(E)=\int_{\max e}^{E}|q|/\sqrt R\,\dd E'$. For a filtered localized string, band $\alpha$ is $[E_\alpha(0),V(\alpha+1)]$, with $E_\alpha(0)$ from $50$-digit Sturm bisection of the zero-momentum chain for the direct quadrature at $\alpha_c\le20$. Overlapping bands are merged, and the predicted slope sums $w\,v(E)$ over the atoms of the discretized measure. For cutoffs $\alpha_c>20$, where the widths $\Delta E_\alpha$ of the narrow bands fall below $10^{-26}\chi$ (to $9\times10^{-101}\chi$ at $\alpha_c=50$), the $50$-digit quadrature fails. We store the band widths separately from the centres, finding the widths from the Bessel roots up to $\alpha=15$ and the corrected integer-order Bessel ratio above that index. Hyperbolic cosine substitutions at the gap endpoints remove the narrow-band singularities. The gap conditions are then solved at $60$ to $80$ digits with $q$ expanded in Chebyshev polynomials. The computation of the slope keeps the bands above $\alpha=14$ in the equilibrium problem and neglects their direct spectral weights in the final average. Treating each narrow band ($\alpha\ge8$) instead as an arcsine charge of its exact width, with self-potential $\ln(4\chi/\Delta E_\alpha)$, and the wide bands ($\alpha\le7$) by $16$ Chebyshev modes agrees with this to $2\times10^{-8}$. The two routes reproduce the quadrature slopes for $\alpha_c\le20$ to within $3\times10^{-6}$, the error of the momentum discretization, and give $0.049163$ at $\alpha_c=30$ and $0.056969$ at $\alpha_c=50$. At $x=4$ the leading-order width of Eq.~\eqref{eq:D_top} exceeds the exact width of band $8$ by a factor of $2.5$, so the computation uses the exact widths. The late slopes of Sec.~\ref{sec:dyn_growth} at $\alpha_c=30$ and $50$, $0.04854$ and $0.05638$, lie $1.3\%$ and $1.0\%$ below these predictions, those at $\alpha_c\le16$ lie $3\%$ below, and over the longer windows of the $\alpha_c\le20$ runs the slopes come within $0.8$ to $1.7\%$ of their predictions.

\paragraph*{Localized strings and exact chains.} The fibre moments $\langle E^j\rangle$ are even polynomials in $u=\cos(k/2)$ of degree at most $j$, since a closed walk of the string length has an even number of hops. The midpoint rule with $N_k$ nodes in $k/2\in(0,\pi/2)$ integrates them exactly in exact arithmetic for $j\le4N_k-1$, so the average of the $N_k$ sampled fibre measures has the Lanczos coefficients of $\mu_{\rm loc}$ for $n<2N_k$, and truncating each fibre at length $N_n$ keeps those with $n<N_n-r$. Rounding in the recursion and the finite depth of the chain are separate errors, checked below. Chains with $N_k=300$ and $201$ agree to $3\times10^{-246}$ through $n=299$. The recursion runs without reorthogonalization on the $N_k\times N_n$ site basis in MPFR arithmetic and is checked by doubling the precision. To depth $400$ ($N_k=201$, $N_n=r+402$), $1024$- and $2048$-bit chains agree to $10^{-10}$ at every site for all $30$ points with $x\in\{\tfrac12,1,2,4,8\}$ and $r\in\{1,2,4,6,10,16\}$. To depth $1200$ ($N_k=601$, $N_n=r+1202$) six mobile strings were run at $3072$ bits. At $x=4$, $r=6$ a $4608$-bit run agrees in $543$ of $925$ digits at $n=1199$ and gives the same $K$. Filtered, reweighted and windowed measures use eigenpairs of the momentum fibres ($N_k=450$) refined by Rayleigh-quotient iteration in MPFR, then Lanczos at $1024$ bits to depths from $800$ to $1200$. Runs at $2048$ bits or with $N_k=650$ give the same $K$. We report $K$ up to the point at which the probability on the last $20$ sites reaches $10^{-10}$ on the time grid. At $x=4$, $r=6$ this criterion gives a window of $14.4\,T_B$. The criterion monitors occupation near the boundary of the truncated evolution. The higher-precision tests separately check the coefficients and the propagation at fixed depth. The precision lost grows with depth. The $1024$-bit chain at $x=4$, $r=6$ keeps $295$ of its $308$ digits at $n=100$ and $216$ at $n=399$, because the coefficients at depth $n$ respond to separated band weights down to about $\ee^{-2ng}$, with $g$ the Green function at those bands (Sec.~\ref{sec:dyn_robust}). In double precision a site-basis recursion with full reorthogonalization escapes the exact Krylov chain~\cite{eckseler2025} at $n=84$ and overestimates $K$ by $2\%$, $11\%$ and $15\%$ at $t=250$, $500$ and $750$. A recursion built on weights from double-precision eigenvectors departs at depths between $14$ and $19$. These depths mark the observed onset of precision error at these parameters, whereas the resolution threshold of Proposition~\ref{prop:measure} is proved for the exact measure.

\paragraph*{Displacements, slopes and short times.} Length and centre-of-mass distributions are propagated exactly in double precision on the equivalent antiperiodic ring of $2N_k$ centre-of-mass sites, with $N_k=400$ to $1257$, at least $1.25$ light cones at $40\,T_B$, and $N_n=r+\lceil2x\rceil+48$. The norm is conserved to $1.2\times10^{-14}$, and an independent propagation on the lattice of kink positions agrees digit for digit. Slopes of $K$ use its one-period averages, taking consecutive differences for the full measure, least-squares slopes over the last third of the window for filtered ones and differences four periods apart against the exact equilibrium prediction. The zeros of $p_n$ are the eigenvalues of the truncated $n\times n$ Jacobi matrix, and the local band-edge reach $a_n+2b_n$, the upper band edge of a uniform chain with the local coefficients $a_n$ and $b_n$, estimates the largest Ritz zero, which Gershgorin's theorem bounds by $\max_m(a_m+b_m+b_{m+1})$. At $x=4$, $r=6$, on the $4608$-bit chain, $\max_{m<n}(a_m+2b_m)$, expressed as the band index $(E-V_0)/\chi-1$ of the energy it reaches, lies between $0.73n$ and $0.94n$ for $n$ from $100$ to $1200$, above the largest zero of $p_{1200}$, which lies just above band $\alpha=586$. Sturm sequences count $13$ zeros of $p_{1200}$ on band $\alpha=8$, $6$ on $\alpha=20$ and $3$ on $\alpha=50$, whose width is $9\times10^{-101}\chi$. The velocity of the resolved support in Sec.~\ref{sec:dyn_growth} places an arcsine density on each occupied group of overlapping bands, with mass equal to its share of zeros. On the filtered measures at $x=4$, $r=6$ this velocity lies between $1$ and $3\%$ below the exact equilibrium prediction. The coefficient of Eq.~\eqref{eq:tension_loc} is the constant term of a quadratic polynomial in $t^2$ fitted to $(K-\Dg)/t^4$ on $40$ times with $2h_xt\le0.3$.

\paragraph*{Zero-momentum strings in the full chain.} Each translation orbit of configurations (binary integers) is represented by its smallest rotation, and the orbit sizes $p_R$ enter as $\bra{R'}\sum_i\sigma^x_i\ket R=\sum_{i:\,{\rm rep}(\mathrm{flip}_iR)=R'}\sqrt{p_R/p_{R'}}$. The sector dimensions are $1182$, $4116$, $14602$ and $52488$ for $L=14$, $16$, $18$ and $20$, and the Hamiltonian matches the projected $2^L$-dimensional one to $5\times10^{-15}$ for $L$ from $8$ to $12$. We diagonalize densely for $L\le16$ and by sparse Lanczos ($14$ lowest states, residuals $10^{-13}$) for $L=18$, $20$. Spectral measures, with degenerate atoms merged, enter the Stieltjes procedure with two passes of full reorthogonalization. Configuration-space Lanczos gives $K(8)=8.1898890$ for the bare string of Sec.~\ref{sec:fc_bare} at every depth from $100$ to $300$, against $8.1898909$ from the measure. Taylor coefficients follow exactly from the moments. Full-chain mesons are matched to two-kink mesons by a Hungarian assignment of overlaps. Long-time averages are eigenbasis sums. $\Dg$ counts the flips separating a configuration from the initial string, minimized over translations for zero-momentum strings, while the length and centre-of-mass moments use the two-kink projection without renormalizing its probability. For the zero-momentum strings of Sec.~\ref{sec:fc_weights}: the near-node weights $0.0006$ ($r=2$, $\alpha=1$), $0.0072$ ($r=3$, $\alpha=3$) and $0.0007$ ($r=4$, $\alpha=4$) of the two-kink model appear as $0.0021$, $0.0062$ and $0.0006$ at $L=20$. For the bare string at $L=16$, $r=6$ and $x=4$, the Krylov excess reaches $6.20$ at $t=8$, past the initial transient $t\gtrsim3$ and before finite-ring reflections, against $0.61$ in the meson chain, and the Lanczos coefficients are $b_n^2=0.2,\,4.28,\,2.05,\,4.77,\,13.9,\,19.7,\dots$. At the strong-confinement point the four-kink levels lie at least $0.38$ from the Wannier--Stark atoms. The comparison with the Stark--Bessel chain keeps the atoms of the meson window defined below with weight above $10^{-5}$. This floor lies below the weight $J_2(x_{\rm eff})^2\simeq3.8\times10^{-5}$ of the atoms $m=\pm2$ and removes the $25$ multi-kink atoms interleaved in the window. The remaining atoms raise $\langle K\rangle$ by $2.8\%$ at long times, and $b_3^2$ from $0.084$, its value for the five Wannier--Stark atoms, to $0.203$, $128\%$ above the Stark--Bessel value $0.0890$.

\paragraph*{Localized strings in the full chain.} At point A the two-kink ring departs by $5\%$ from the infinite chain ($400$ open bonds) at times between $26$ and $49$ for $L=16$ and between $55$ and $64$ for $L=20$, so later times use the two-kink ring of equal size as reference. The routes are (R1) configuration-space Lanczos in the reflection-even sector ($L$ from $12$ to $20$, dimension $524\,800$ at $L=20$) with full reorthogonalization to depths from $2400$ to $2800$ and displacements from the rebuilt state, quoted while the last $20$ Krylov sites of the chain carry less than $10^{-10}$, to $t=300$ for $L\le16$ and to times from $177$ to $250$ for $L=18$, $20$; (R2) diagonalization of the momentum fibres for $L\le16$ and Lanczos on the exact atoms, modified in truncations and in tail-weight scans, $(1-\eta)\mu_{\rm win}+\eta\mu_{\rm out}$ from the normalized parts inside and outside the meson window; (R3) the two-kink model on the ring and on $400$ open bonds to depth $1200$. The comparison of regimes in Sec.~\ref{sec:fc_localized} uses the window averages over $[20\pi,40\pi]$ and $[40\pi,60\pi]$, the second and third Bloch periods of A, at all points, whereas $\langle K\rangle$ and $\kappa$ in Table~\ref{tab:kappa} and the factors in Fig.~\ref{fig:preparations} use $20\le t\le60\pi$, and the weight-floor rows of Table~\ref{tab:kappa} the third Bloch period. The onset scan uses the first sampled $t>5$ with $K(t)>1.1K_{\rm dressed}(t)+10^{-3}$.

The meson window holds the eigenstates with mean kink number between $1$ and $3$. No weight lies on states with a mean between $\frac52$ and $\frac72$, and for the zero-momentum string at $L=16$, $x=4$ the window is the $15$ mesons, with gaps of $2.30$ below and $2.08$ above. For the hull-charge estimates of Table~\ref{tab:kappa} and Fig.~\ref{fig:fullchain}(a), eigenstates above the weight floor ($10^{-28}$ for the full measure) outside the meson window are grouped by their rounded mean kink number $\mathrm{round}(\langle N_{\rm kink}\rangle)=4,6,\dots$ (an odd class $7$ appears only at C, $L=16$). The exact ground state and the false vacuum of reversed spins (class $0$), which are two isolated levels, and any class consisting of a single level have zero logarithmic capacity and are dropped, the hull $[E_{\min},E_{\max}]$ is taken for the meson window and each remaining kink class, overlapping hulls are merged, and $\lambda$ and $\kappa_v$ are computed from the exact equilibrium measure of the resulting intervals. At $h_z=0.45$, where two- and four-kink levels interleave, the meson window is the interval $E_{\rm WS}\pm\frac52\chi_{\rm eff}$ around the Wannier--Stark atom $m=0$, with $\chi_{\rm eff}$ the atom spacing, uniform to $2\times10^{-10}$. The window contains the atoms $m=0,\pm1,\pm2$ and excludes the pair-creation band near $E_{\rm WS}+4J-2h_z$. The dressed string is the normalized projection of the bare string onto the window, and $\kappa$ is the ratio of bare and dressed averages of $K$ over $20\le t\le60\pi$. The ratios to the two-kink ring quoted for $L=12$ to $20$ use the average of that ring instead. R1 and R2 agree to $3.5\times10^{-3}$ in $K\simeq70$ at $L=12$ and to $5\times10^{-4}$ at $L=16$; $128$- and $256$-bit Lanczos on the $L=12$ measures reproduces double precision to $6\times10^{-8}$ (bare) and $2\times10^{-14}$ (dressed) up to $t=127$; and the weight outside the window equals $h_x^2[(L-r-2)/\Delta_+^2+(r-2)/\Delta_-^2]$, set by the virtual flips of App.~\ref{app:sw}, to within $0.12\%$ for $r=2$, $4$ and $6$ at the three points on rings of $12$ and $14$ sites and at A on the ring of $16$ sites. The multiprecision check thus covers $L=12$ up to $t=127$. For $L=14$ and $16$ over the full averaging window the error budget of $\kappa$ is the agreement of routes R1 and R2. At $L=16$ and $18$ an independent implementation of route R1 and, at point A, a route through Gauss quadratures of the momentum fibres reproduce $\langle K\rangle$ to $0.16\%$, while at $L=20$ the quadrature reproduces route R1 at A and C within $0.15\%$. Atoms between $10^{-32}$ and $10^{-30}$ shift the bare $K(300)$ by $2\%$ ($L=16$, A, $r=2$) yet leave $\kappa$ unaffected. A Chebyshev filter~\cite{weisse2006} leaves an out-of-window residue near $10^{-30}$ and gives $K(300)=48$ against the exact $17.8$ ($L=12$, A, $r=6$), so dressed complexities come from exact measures.

For the localized strings of Sec.~\ref{sec:fc_localized}: the two windows of the comparison of regimes, $20\pi\le t\le40\pi$ and $40\pi\le t\le60\pi$ ($20\pi\simeq62.8$, $60\pi\simeq188.5$), span Bloch periods $4$ to $12$ at B and $8$ to $24$ at C. The window-averaged $K$ of the dressed string agrees with the two-kink ring to within $1$ to $6\%$ ($8\%$ at B, $r=2$), and second-order hopping lowers the spread of the string centre at B, $r=2$, by $13$ to $17\%$. At A the bare-to-dressed ratio of averages over a Bloch period stays constant to $\pm3\%$ over four Bloch periods. At B, $1/\lambda=3.3$ with all atoms and between $4.2$ and $4.5$ without those carrying the last $10^{-6}$ of the weight, and for the mobile string at B, $r=2$, the full support gives $1/\lambda=3.27$ against $\kappa=3.11$. At C, for $L=12$ and $r=6$, the ratio of the bare to the dressed complexity rises from $2.05$ to $2.64$ over five windows of length $20\pi$; the window component of the bare string carries $81\%$ of $\langle K\rangle$ over $40\pi\le t\le60\pi$, against $87\%$ over $20\le t\le60\pi$, so the four- and six-kink components carry $13$ to $19\%$; and the exact $\kappa$ at $L=16$ lies between $2.01$ and $2.48$.

\paragraph*{Blocks flipped on the exact ground state.}The spectral measure of a block flipped on the exact ground state has high-energy tails far below double precision. A double-precision Lanczos run populates them at the rounding level, near $10^{-32}$, and the chain resolves them within a few dozen sites, which raises the late-window $K$. An inaccurate ground state adds to this excess. At $L=14$, point A, $r=2$, the late-window $K$ lies $8.8\%$ above its $256$-bit value with the ground state of a standard sparse eigensolver and $3.6\%$ above the same value with a positivity-preserving power iteration, which reproduces the $256$-bit ground state to $6\times10^{-15}$ in every component. Discarding atoms below a fixed weight floor instead removes weight that the chain genuinely resolves and lowers $K$, by $15\%$ at $L=12$, point A, $r=2$. We therefore compute ground states and chains at A in $512$-bit arithmetic, with a Chebyshev filter for the ground state and the three-term recurrence for the chain, and check them against $256$-bit chains with full reorthogonalization at $L=12$ and $14$, whose window averages they reproduce within $3\times10^{-7}$. At $L=16$ the window averages of the $256$- and $512$-bit three-term chains differ by $4\times10^{-4}$. At $L=18$ the double-precision values exceed the multiprecision values by up to $11\%$. The bare string, whose measure carries weight above the rounding level throughout, gives the same window average in $256$-bit and double precision to $10^{-12}$ at $L=12$. The ratios of the block flipped on $\ket\Omega$ to the two-kink ring (Sec.~\ref{sec:fc_localized}) are listed in Table~\ref{tab:rings}. At C double precision agrees with $256$-bit chains to $0.06\%$ at $L=12$.

\paragraph*{Symbolic computations.} Table~\ref{tab:stark_bessel} follows from the exact Stieltjes procedure over rational functions of $h$ and $\chi$, with moments from path counting checked against the Taylor series of $J_0(z(t))$. Numerics at $60$ digits agree to $10^{-60}$. Equations~\eqref{eq:strong_even} and~\eqref{eq:strong_odd} agree to the stated order with the exact $b_n^2$ for $n\le13$, rational in $\eps$ and reproduced by $300$- and $400$-digit Stieltjes procedures at $\eps=10^{-6}$ to $10^{-12}$ to $12$ digits. Symbolic expansion of $K-\Dstr$ on local chains with free on-site energies reproduces Eq.~\eqref{eq:tension_k0} identically, with no term of order $t^5$.

\bibliography{references}

\begin{thebibliography}{105}%
\makeatletter
\providecommand \@ifxundefined [1]{%
 \@ifx{#1\undefined}
}%
\providecommand \@ifnum [1]{%
 \ifnum #1\expandafter \@firstoftwo
 \else \expandafter \@secondoftwo
 \fi
}%
\providecommand \@ifx [1]{%
 \ifx #1\expandafter \@firstoftwo
 \else \expandafter \@secondoftwo
 \fi
}%
\providecommand \natexlab [1]{#1}%
\providecommand \enquote  [1]{``#1''}%
\providecommand \bibnamefont  [1]{#1}%
\providecommand \bibfnamefont [1]{#1}%
\providecommand \citenamefont [1]{#1}%
\providecommand \href@noop [0]{\@secondoftwo}%
\providecommand \href [0]{\begingroup \@sanitize@url \@href}%
\providecommand \@href[1]{\@@startlink{#1}\@@href}%
\providecommand \@@href[1]{\endgroup#1\@@endlink}%
\providecommand \@sanitize@url [0]{\catcode `\\12\catcode `\$12\catcode
  `\&12\catcode `\#12\catcode `\^12\catcode `\_12\catcode `\%12\relax}%
\providecommand \@@startlink[1]{}%
\providecommand \@@endlink[0]{}%
\providecommand \url  [0]{\begingroup\@sanitize@url \@url }%
\providecommand \@url [1]{\endgroup\@href {#1}{\urlprefix }}%
\providecommand \urlprefix  [0]{URL }%
\providecommand \Eprint [0]{\href }%
\providecommand \doibase [0]{https://doi.org/}%
\providecommand \selectlanguage [0]{\@gobble}%
\providecommand \bibinfo  [0]{\@secondoftwo}%
\providecommand \bibfield  [0]{\@secondoftwo}%
\providecommand \translation [1]{[#1]}%
\providecommand \BibitemOpen [0]{}%
\providecommand \bibitemStop [0]{}%
\providecommand \bibitemNoStop [0]{.\EOS\space}%
\providecommand \EOS [0]{\spacefactor3000\relax}%
\providecommand \BibitemShut  [1]{\csname bibitem#1\endcsname}%
\let\auto@bib@innerbib\@empty
%</preamble>
\bibitem [{\citenamefont {McCoy}\ and\ \citenamefont {Wu}(1978)}]{mccoywu1978}%
  \BibitemOpen
  \bibfield  {author} {\bibinfo {author} {\bibfnamefont {B.~M.}\ \bibnamefont
  {McCoy}}\ and\ \bibinfo {author} {\bibfnamefont {T.~T.}\ \bibnamefont {Wu}},\
  }\bibfield  {title} {\bibinfo {title} {Two-dimensional {I}sing field theory
  in a magnetic field: Breakup of the cut in the two-point function},\ }\href
  {https://doi.org/10.1103/PhysRevD.18.1259} {\bibfield  {journal} {\bibinfo
  {journal} {Phys. Rev. D}\ }\textbf {\bibinfo {volume} {18}},\ \bibinfo
  {pages} {1259} (\bibinfo {year} {1978})}\BibitemShut {NoStop}%
\bibitem [{\citenamefont {Shiba}(1980)}]{shiba1980quantization}%
  \BibitemOpen
  \bibfield  {author} {\bibinfo {author} {\bibfnamefont {H.}~\bibnamefont
  {Shiba}},\ }\bibfield  {title} {\bibinfo {title} {Quantization of magnetic
  excitation continuum due to interchain coupling in nearly one-dimensional
  {I}sing-like antiferromagnets},\ }\href {https://doi.org/10.1143/PTP.64.466}
  {\bibfield  {journal} {\bibinfo  {journal} {Prog. Theor. Phys.}\ }\textbf
  {\bibinfo {volume} {64}},\ \bibinfo {pages} {466} (\bibinfo {year}
  {1980})}\BibitemShut {NoStop}%
\bibitem [{\citenamefont {Kj{\"a}ll}\ \emph {et~al.}(2011)\citenamefont
  {Kj{\"a}ll}, \citenamefont {Pollmann},\ and\ \citenamefont
  {Moore}}]{kjall2011bound}%
  \BibitemOpen
  \bibfield  {author} {\bibinfo {author} {\bibfnamefont {J.~A.}\ \bibnamefont
  {Kj{\"a}ll}}, \bibinfo {author} {\bibfnamefont {F.}~\bibnamefont
  {Pollmann}},\ and\ \bibinfo {author} {\bibfnamefont {J.~E.}\ \bibnamefont
  {Moore}},\ }\bibfield  {title} {\bibinfo {title} {Bound states and {$E_8$}
  symmetry effects in perturbed quantum {I}sing chains},\ }\href
  {https://doi.org/10.1103/PhysRevB.83.020407} {\bibfield  {journal} {\bibinfo
  {journal} {Phys. Rev. B}\ }\textbf {\bibinfo {volume} {83}},\ \bibinfo
  {pages} {020407(R)} (\bibinfo {year} {2011})}\BibitemShut {NoStop}%
\bibitem [{\citenamefont {Kormos}\ \emph {et~al.}(2017)\citenamefont {Kormos},
  \citenamefont {Collura}, \citenamefont {Tak{\'a}cs},\ and\ \citenamefont
  {Calabrese}}]{kormos2017}%
  \BibitemOpen
  \bibfield  {author} {\bibinfo {author} {\bibfnamefont {M.}~\bibnamefont
  {Kormos}}, \bibinfo {author} {\bibfnamefont {M.}~\bibnamefont {Collura}},
  \bibinfo {author} {\bibfnamefont {G.}~\bibnamefont {Tak{\'a}cs}},\ and\
  \bibinfo {author} {\bibfnamefont {P.}~\bibnamefont {Calabrese}},\ }\bibfield
  {title} {\bibinfo {title} {Real-time confinement following a quantum quench
  to a non-integrable model},\ }\href {https://doi.org/10.1038/nphys3934}
  {\bibfield  {journal} {\bibinfo  {journal} {Nat. Phys.}\ }\textbf {\bibinfo
  {volume} {13}},\ \bibinfo {pages} {246} (\bibinfo {year} {2017})}\BibitemShut
  {NoStop}%
\bibitem [{\citenamefont {Coldea}\ \emph {et~al.}(2010)\citenamefont {Coldea},
  \citenamefont {Tennant}, \citenamefont {Wheeler}, \citenamefont {Wawrzynska},
  \citenamefont {Prabhakaran}, \citenamefont {Telling}, \citenamefont
  {Habicht}, \citenamefont {Smeibidl},\ and\ \citenamefont
  {Kiefer}}]{coldea2010}%
  \BibitemOpen
  \bibfield  {author} {\bibinfo {author} {\bibfnamefont {R.}~\bibnamefont
  {Coldea}}, \bibinfo {author} {\bibfnamefont {D.~A.}\ \bibnamefont {Tennant}},
  \bibinfo {author} {\bibfnamefont {E.~M.}\ \bibnamefont {Wheeler}}, \bibinfo
  {author} {\bibfnamefont {E.}~\bibnamefont {Wawrzynska}}, \bibinfo {author}
  {\bibfnamefont {D.}~\bibnamefont {Prabhakaran}}, \bibinfo {author}
  {\bibfnamefont {M.}~\bibnamefont {Telling}}, \bibinfo {author} {\bibfnamefont
  {K.}~\bibnamefont {Habicht}}, \bibinfo {author} {\bibfnamefont
  {P.}~\bibnamefont {Smeibidl}},\ and\ \bibinfo {author} {\bibfnamefont
  {K.}~\bibnamefont {Kiefer}},\ }\bibfield  {title} {\bibinfo {title} {Quantum
  criticality in an {I}sing chain: Experimental evidence for emergent {E}$_8$
  symmetry},\ }\href {https://doi.org/10.1126/science.1180085} {\bibfield
  {journal} {\bibinfo  {journal} {Science}\ }\textbf {\bibinfo {volume}
  {327}},\ \bibinfo {pages} {177} (\bibinfo {year} {2010})}\BibitemShut
  {NoStop}%
\bibitem [{\citenamefont {Morris}\ \emph {et~al.}(2014)\citenamefont {Morris},
  \citenamefont {Vald{\'e}s~Aguilar}, \citenamefont {Ghosh}, \citenamefont
  {Koohpayeh}, \citenamefont {Krizan}, \citenamefont {Cava}, \citenamefont
  {Tchernyshyov}, \citenamefont {McQueen},\ and\ \citenamefont
  {Armitage}}]{morris2014hierarchy}%
  \BibitemOpen
  \bibfield  {author} {\bibinfo {author} {\bibfnamefont {C.~M.}\ \bibnamefont
  {Morris}}, \bibinfo {author} {\bibfnamefont {R.}~\bibnamefont
  {Vald{\'e}s~Aguilar}}, \bibinfo {author} {\bibfnamefont {A.}~\bibnamefont
  {Ghosh}}, \bibinfo {author} {\bibfnamefont {S.~M.}\ \bibnamefont
  {Koohpayeh}}, \bibinfo {author} {\bibfnamefont {J.}~\bibnamefont {Krizan}},
  \bibinfo {author} {\bibfnamefont {R.~J.}\ \bibnamefont {Cava}}, \bibinfo
  {author} {\bibfnamefont {O.}~\bibnamefont {Tchernyshyov}}, \bibinfo {author}
  {\bibfnamefont {T.~M.}\ \bibnamefont {McQueen}},\ and\ \bibinfo {author}
  {\bibfnamefont {N.~P.}\ \bibnamefont {Armitage}},\ }\bibfield  {title}
  {\bibinfo {title} {Hierarchy of bound states in the one-dimensional
  ferromagnetic {I}sing chain {CoNb$_2$O$_6$} investigated by high-resolution
  time-domain terahertz spectroscopy},\ }\href
  {https://doi.org/10.1103/PhysRevLett.112.137403} {\bibfield  {journal}
  {\bibinfo  {journal} {Phys. Rev. Lett.}\ }\textbf {\bibinfo {volume} {112}},\
  \bibinfo {pages} {137403} (\bibinfo {year} {2014})}\BibitemShut {NoStop}%
\bibitem [{\citenamefont {Grenier}\ \emph {et~al.}(2015)\citenamefont
  {Grenier}, \citenamefont {Petit}, \citenamefont {Simonet}, \citenamefont
  {Can{\'e}vet}, \citenamefont {Regnault}, \citenamefont {Raymond},
  \citenamefont {Canals}, \citenamefont {Berthier},\ and\ \citenamefont
  {Lejay}}]{grenier2015zeeman}%
  \BibitemOpen
  \bibfield  {author} {\bibinfo {author} {\bibfnamefont {B.}~\bibnamefont
  {Grenier}}, \bibinfo {author} {\bibfnamefont {S.}~\bibnamefont {Petit}},
  \bibinfo {author} {\bibfnamefont {V.}~\bibnamefont {Simonet}}, \bibinfo
  {author} {\bibfnamefont {E.}~\bibnamefont {Can{\'e}vet}}, \bibinfo {author}
  {\bibfnamefont {L.-P.}\ \bibnamefont {Regnault}}, \bibinfo {author}
  {\bibfnamefont {S.}~\bibnamefont {Raymond}}, \bibinfo {author} {\bibfnamefont
  {B.}~\bibnamefont {Canals}}, \bibinfo {author} {\bibfnamefont
  {C.}~\bibnamefont {Berthier}},\ and\ \bibinfo {author} {\bibfnamefont
  {P.}~\bibnamefont {Lejay}},\ }\bibfield  {title} {\bibinfo {title}
  {Longitudinal and transverse {Z}eeman ladders in the {I}sing-like chain
  antiferromagnet {BaCo$_2$V$_2$O$_8$}},\ }\href
  {https://doi.org/10.1103/PhysRevLett.114.017201} {\bibfield  {journal}
  {\bibinfo  {journal} {Phys. Rev. Lett.}\ }\textbf {\bibinfo {volume} {114}},\
  \bibinfo {pages} {017201} (\bibinfo {year} {2015})}\BibitemShut {NoStop}%
\bibitem [{\citenamefont {Tan}\ \emph {et~al.}(2021)\citenamefont {Tan},
  \citenamefont {Becker}, \citenamefont {Liu}, \citenamefont {Pagano},
  \citenamefont {Collins}, \citenamefont {De}, \citenamefont {Feng},
  \citenamefont {Kaplan}, \citenamefont {Kyprianidis}, \citenamefont
  {Lundgren}, \citenamefont {Morong}, \citenamefont {Whitsitt}, \citenamefont
  {Gorshkov},\ and\ \citenamefont {Monroe}}]{tan2021}%
  \BibitemOpen
  \bibfield  {author} {\bibinfo {author} {\bibfnamefont {W.~L.}\ \bibnamefont
  {Tan}}, \bibinfo {author} {\bibfnamefont {P.}~\bibnamefont {Becker}},
  \bibinfo {author} {\bibfnamefont {F.}~\bibnamefont {Liu}}, \bibinfo {author}
  {\bibfnamefont {G.}~\bibnamefont {Pagano}}, \bibinfo {author} {\bibfnamefont
  {K.~S.}\ \bibnamefont {Collins}}, \bibinfo {author} {\bibfnamefont
  {A.}~\bibnamefont {De}}, \bibinfo {author} {\bibfnamefont {L.}~\bibnamefont
  {Feng}}, \bibinfo {author} {\bibfnamefont {H.~B.}\ \bibnamefont {Kaplan}},
  \bibinfo {author} {\bibfnamefont {A.}~\bibnamefont {Kyprianidis}}, \bibinfo
  {author} {\bibfnamefont {R.}~\bibnamefont {Lundgren}}, \bibinfo {author}
  {\bibfnamefont {W.}~\bibnamefont {Morong}}, \bibinfo {author} {\bibfnamefont
  {S.}~\bibnamefont {Whitsitt}}, \bibinfo {author} {\bibfnamefont {A.~V.}\
  \bibnamefont {Gorshkov}},\ and\ \bibinfo {author} {\bibfnamefont
  {C.}~\bibnamefont {Monroe}},\ }\bibfield  {title} {\bibinfo {title}
  {Domain-wall confinement and dynamics in a quantum simulator},\ }\href
  {https://doi.org/10.1038/s41567-021-01194-3} {\bibfield  {journal} {\bibinfo
  {journal} {Nat. Phys.}\ }\textbf {\bibinfo {volume} {17}},\ \bibinfo {pages}
  {742} (\bibinfo {year} {2021})}\BibitemShut {NoStop}%
\bibitem [{\citenamefont {Vovrosh}\ and\ \citenamefont
  {Knolle}(2021)}]{vovrosh2021}%
  \BibitemOpen
  \bibfield  {author} {\bibinfo {author} {\bibfnamefont {J.}~\bibnamefont
  {Vovrosh}}\ and\ \bibinfo {author} {\bibfnamefont {J.}~\bibnamefont
  {Knolle}},\ }\bibfield  {title} {\bibinfo {title} {Confinement and
  entanglement dynamics on a digital quantum computer},\ }\href
  {https://doi.org/10.1038/s41598-021-90849-5} {\bibfield  {journal} {\bibinfo
  {journal} {Sci. Rep.}\ }\textbf {\bibinfo {volume} {11}},\ \bibinfo {pages}
  {11577} (\bibinfo {year} {2021})}\BibitemShut {NoStop}%
\bibitem [{\citenamefont {De}\ \emph {et~al.}(2026)\citenamefont {De},
  \citenamefont {Lerose}, \citenamefont {Luo}, \citenamefont {Surace},
  \citenamefont {Schuckert}, \citenamefont {Bennewitz}, \citenamefont {Ware},
  \citenamefont {Morong}, \citenamefont {Collins}, \citenamefont {Davoudi},
  \citenamefont {Gorshkov}, \citenamefont {Katz},\ and\ \citenamefont
  {Monroe}}]{de2026string}%
  \BibitemOpen
  \bibfield  {author} {\bibinfo {author} {\bibfnamefont {A.}~\bibnamefont
  {De}}, \bibinfo {author} {\bibfnamefont {A.}~\bibnamefont {Lerose}}, \bibinfo
  {author} {\bibfnamefont {D.}~\bibnamefont {Luo}}, \bibinfo {author}
  {\bibfnamefont {F.~M.}\ \bibnamefont {Surace}}, \bibinfo {author}
  {\bibfnamefont {A.}~\bibnamefont {Schuckert}}, \bibinfo {author}
  {\bibfnamefont {E.~R.}\ \bibnamefont {Bennewitz}}, \bibinfo {author}
  {\bibfnamefont {B.}~\bibnamefont {Ware}}, \bibinfo {author} {\bibfnamefont
  {W.}~\bibnamefont {Morong}}, \bibinfo {author} {\bibfnamefont {K.~S.}\
  \bibnamefont {Collins}}, \bibinfo {author} {\bibfnamefont {Z.}~\bibnamefont
  {Davoudi}}, \bibinfo {author} {\bibfnamefont {A.~V.}\ \bibnamefont
  {Gorshkov}}, \bibinfo {author} {\bibfnamefont {O.}~\bibnamefont {Katz}},\
  and\ \bibinfo {author} {\bibfnamefont {C.}~\bibnamefont {Monroe}},\
  }\bibfield  {title} {\bibinfo {title} {String-breaking dynamics in a quantum
  simulator},\ }\href {https://doi.org/10.1038/s41567-026-03422-0} {\bibfield
  {journal} {\bibinfo  {journal} {Nat. Phys.}\ }\textbf {\bibinfo {volume}
  {22}},\ \bibinfo {pages} {1823} (\bibinfo {year} {2026})}\BibitemShut
  {NoStop}%
\bibitem [{\citenamefont {Gonz{\'a}lez-Cuadra}\ \emph
  {et~al.}(2025)\citenamefont {Gonz{\'a}lez-Cuadra}, \citenamefont {Hamdan},
  \citenamefont {Zache}, \citenamefont {Braverman}, \citenamefont
  {Kornja{\v{c}}a}, \citenamefont {Lukin}, \citenamefont {Cant{\'u}},
  \citenamefont {Liu}, \citenamefont {Wang}, \citenamefont {Keesling},
  \citenamefont {Lukin}, \citenamefont {Zoller},\ and\ \citenamefont
  {Bylinskii}}]{gonzalezcuadra2025}%
  \BibitemOpen
  \bibfield  {author} {\bibinfo {author} {\bibfnamefont {D.}~\bibnamefont
  {Gonz{\'a}lez-Cuadra}}, \bibinfo {author} {\bibfnamefont {M.}~\bibnamefont
  {Hamdan}}, \bibinfo {author} {\bibfnamefont {T.~V.}\ \bibnamefont {Zache}},
  \bibinfo {author} {\bibfnamefont {B.}~\bibnamefont {Braverman}}, \bibinfo
  {author} {\bibfnamefont {M.}~\bibnamefont {Kornja{\v{c}}a}}, \bibinfo
  {author} {\bibfnamefont {A.}~\bibnamefont {Lukin}}, \bibinfo {author}
  {\bibfnamefont {S.~H.}\ \bibnamefont {Cant{\'u}}}, \bibinfo {author}
  {\bibfnamefont {F.}~\bibnamefont {Liu}}, \bibinfo {author} {\bibfnamefont
  {S.-T.}\ \bibnamefont {Wang}}, \bibinfo {author} {\bibfnamefont
  {A.}~\bibnamefont {Keesling}}, \bibinfo {author} {\bibfnamefont {M.~D.}\
  \bibnamefont {Lukin}}, \bibinfo {author} {\bibfnamefont {P.}~\bibnamefont
  {Zoller}},\ and\ \bibinfo {author} {\bibfnamefont {A.}~\bibnamefont
  {Bylinskii}},\ }\bibfield  {title} {\bibinfo {title} {Observation of string
  breaking on a $(2+1)${D} {R}ydberg quantum simulator},\ }\href
  {https://doi.org/10.1038/s41586-025-09051-6} {\bibfield  {journal} {\bibinfo
  {journal} {Nature}\ }\textbf {\bibinfo {volume} {642}},\ \bibinfo {pages}
  {321} (\bibinfo {year} {2025})}\BibitemShut {NoStop}%
\bibitem [{\citenamefont {Cochran}\ \emph {et~al.}(2025)\citenamefont
  {Cochran}, \citenamefont {Jobst}, \citenamefont {Rosenberg}, \citenamefont
  {Lensky}, \citenamefont {Gyawali}, \citenamefont {Eassa} \emph
  {et~al.}}]{cochran2025}%
  \BibitemOpen
  \bibfield  {author} {\bibinfo {author} {\bibfnamefont {T.~A.}\ \bibnamefont
  {Cochran}}, \bibinfo {author} {\bibfnamefont {B.}~\bibnamefont {Jobst}},
  \bibinfo {author} {\bibfnamefont {E.}~\bibnamefont {Rosenberg}}, \bibinfo
  {author} {\bibfnamefont {Y.~D.}\ \bibnamefont {Lensky}}, \bibinfo {author}
  {\bibfnamefont {G.}~\bibnamefont {Gyawali}}, \bibinfo {author} {\bibfnamefont
  {N.}~\bibnamefont {Eassa}}, \emph {et~al.},\ }\bibfield  {title} {\bibinfo
  {title} {Visualizing dynamics of charges and strings in $(2+1)${D} lattice
  gauge theories},\ }\href {https://doi.org/10.1038/s41586-025-08999-9}
  {\bibfield  {journal} {\bibinfo  {journal} {Nature}\ }\textbf {\bibinfo
  {volume} {642}},\ \bibinfo {pages} {315} (\bibinfo {year}
  {2025})}\BibitemShut {NoStop}%
\bibitem [{\citenamefont {Parker}\ \emph {et~al.}(2019)\citenamefont {Parker},
  \citenamefont {Cao}, \citenamefont {Avdoshkin}, \citenamefont {Scaffidi},\
  and\ \citenamefont {Altman}}]{parker2019}%
  \BibitemOpen
  \bibfield  {author} {\bibinfo {author} {\bibfnamefont {D.~E.}\ \bibnamefont
  {Parker}}, \bibinfo {author} {\bibfnamefont {X.}~\bibnamefont {Cao}},
  \bibinfo {author} {\bibfnamefont {A.}~\bibnamefont {Avdoshkin}}, \bibinfo
  {author} {\bibfnamefont {T.}~\bibnamefont {Scaffidi}},\ and\ \bibinfo
  {author} {\bibfnamefont {E.}~\bibnamefont {Altman}},\ }\bibfield  {title}
  {\bibinfo {title} {A universal operator growth hypothesis},\ }\href
  {https://doi.org/10.1103/PhysRevX.9.041017} {\bibfield  {journal} {\bibinfo
  {journal} {Phys. Rev. X}\ }\textbf {\bibinfo {volume} {9}},\ \bibinfo {pages}
  {041017} (\bibinfo {year} {2019})}\BibitemShut {NoStop}%
\bibitem [{\citenamefont {Balasubramanian}\ \emph {et~al.}(2022)\citenamefont
  {Balasubramanian}, \citenamefont {Caputa}, \citenamefont {Mag{\'a}n},\ and\
  \citenamefont {Wu}}]{balasubramanian2022}%
  \BibitemOpen
  \bibfield  {author} {\bibinfo {author} {\bibfnamefont {V.}~\bibnamefont
  {Balasubramanian}}, \bibinfo {author} {\bibfnamefont {P.}~\bibnamefont
  {Caputa}}, \bibinfo {author} {\bibfnamefont {J.~M.}\ \bibnamefont
  {Mag{\'a}n}},\ and\ \bibinfo {author} {\bibfnamefont {Q.}~\bibnamefont
  {Wu}},\ }\bibfield  {title} {\bibinfo {title} {Quantum chaos and the
  complexity of spread of states},\ }\href
  {https://doi.org/10.1103/PhysRevD.106.046007} {\bibfield  {journal} {\bibinfo
   {journal} {Phys. Rev. D}\ }\textbf {\bibinfo {volume} {106}},\ \bibinfo
  {pages} {046007} (\bibinfo {year} {2022})}\BibitemShut {NoStop}%
\bibitem [{\citenamefont {Nandy}\ \emph {et~al.}(2025)\citenamefont {Nandy},
  \citenamefont {Matsoukas-Roubeas}, \citenamefont {Mart{\'{\i}}nez-Azcona},
  \citenamefont {Dymarsky},\ and\ \citenamefont {del Campo}}]{nandy2025review}%
  \BibitemOpen
  \bibfield  {author} {\bibinfo {author} {\bibfnamefont {P.}~\bibnamefont
  {Nandy}}, \bibinfo {author} {\bibfnamefont {A.~S.}\ \bibnamefont
  {Matsoukas-Roubeas}}, \bibinfo {author} {\bibfnamefont {P.}~\bibnamefont
  {Mart{\'{\i}}nez-Azcona}}, \bibinfo {author} {\bibfnamefont {A.}~\bibnamefont
  {Dymarsky}},\ and\ \bibinfo {author} {\bibfnamefont {A.}~\bibnamefont {del
  Campo}},\ }\bibfield  {title} {\bibinfo {title} {Quantum dynamics in {K}rylov
  space: Methods and applications},\ }\href
  {https://doi.org/10.1016/j.physrep.2025.05.001} {\bibfield  {journal}
  {\bibinfo  {journal} {Phys. Rep.}\ }\textbf {\bibinfo {volume}
  {1125--1128}},\ \bibinfo {pages} {1} (\bibinfo {year} {2025})}\BibitemShut
  {NoStop}%
\bibitem [{\citenamefont {Rabinovici}\ \emph {et~al.}(2026)\citenamefont
  {Rabinovici}, \citenamefont {S{\'a}nchez-Garrido}, \citenamefont {Shir},\
  and\ \citenamefont {Sonner}}]{rabinovici2025review}%
  \BibitemOpen
  \bibfield  {author} {\bibinfo {author} {\bibfnamefont {E.}~\bibnamefont
  {Rabinovici}}, \bibinfo {author} {\bibfnamefont {A.}~\bibnamefont
  {S{\'a}nchez-Garrido}}, \bibinfo {author} {\bibfnamefont {R.}~\bibnamefont
  {Shir}},\ and\ \bibinfo {author} {\bibfnamefont {J.}~\bibnamefont {Sonner}},\
  }\bibfield  {title} {\bibinfo {title} {Krylov complexity},\ }\bibfield
  {journal} {\bibinfo  {journal} {Rev. Mod. Phys.}\ }\href
  {https://doi.org/10.1103/jt5n-1x37} {10.1103/jt5n-1x37} (\bibinfo {year}
  {2026}),\ \Eprint {https://arxiv.org/abs/2507.06286} {arXiv:2507.06286
  [hep-th]} \BibitemShut {NoStop}%
\bibitem [{\citenamefont {Jiang}\ \emph
  {et~al.}(2026{\natexlab{a}})\citenamefont {Jiang}, \citenamefont {Halimeh},\
  and\ \citenamefont {Srivatsa}}]{jiang2026prd}%
  \BibitemOpen
  \bibfield  {author} {\bibinfo {author} {\bibfnamefont {X.}~\bibnamefont
  {Jiang}}, \bibinfo {author} {\bibfnamefont {J.~C.}\ \bibnamefont {Halimeh}},\
  and\ \bibinfo {author} {\bibfnamefont {N.~S.}\ \bibnamefont {Srivatsa}},\
  }\bibfield  {title} {\bibinfo {title} {{K}rylov complexity and confinement},\
  }\href {https://doi.org/10.1103/1gsg-zb8h} {\bibfield  {journal} {\bibinfo
  {journal} {Phys. Rev. D}\ }\textbf {\bibinfo {volume} {113}},\ \bibinfo
  {pages} {L031503} (\bibinfo {year} {2026}{\natexlab{a}})}\BibitemShut
  {NoStop}%
\bibitem [{\citenamefont {Jiang}\ \emph
  {et~al.}(2026{\natexlab{b}})\citenamefont {Jiang}, \citenamefont {Halimeh},\
  and\ \citenamefont {Srivatsa}}]{jiang2026lr}%
  \BibitemOpen
  \bibfield  {author} {\bibinfo {author} {\bibfnamefont {X.}~\bibnamefont
  {Jiang}}, \bibinfo {author} {\bibfnamefont {J.~C.}\ \bibnamefont {Halimeh}},\
  and\ \bibinfo {author} {\bibfnamefont {N.~S.}\ \bibnamefont {Srivatsa}},\
  }\href@noop {} {\bibinfo {title} {Mesons, confinement, and complexity: A
  {K}rylov space perspective on the long-range {I}sing chain}} (\bibinfo {year}
  {2026}{\natexlab{b}}),\ \Eprint {https://arxiv.org/abs/2610.36054}
  {arXiv:2610.36054} \BibitemShut {NoStop}%
\bibitem [{\citenamefont {Fatemiabhari}\ and\ \citenamefont
  {Nunez}(2026)}]{fatemiabhari2026univ}%
  \BibitemOpen
  \bibfield  {author} {\bibinfo {author} {\bibfnamefont {A.}~\bibnamefont
  {Fatemiabhari}}\ and\ \bibinfo {author} {\bibfnamefont {C.}~\bibnamefont
  {Nunez}},\ }\bibfield  {title} {\bibinfo {title} {{K}rylov complexity,
  confinement and universality},\ }\href
  {https://doi.org/10.1007/JHEP07(2026)035} {\bibfield  {journal} {\bibinfo
  {journal} {J. High Energy Phys.}\ }\textbf {\bibinfo {volume} {2026}}\bibinfo
   {number} { (07)},\ \bibinfo {pages} {035}}\BibitemShut {NoStop}%
\bibitem [{\citenamefont {Anegawa}\ \emph {et~al.}(2024)\citenamefont
  {Anegawa}, \citenamefont {Iizuka},\ and\ \citenamefont
  {Nishida}}]{anegawa2024}%
  \BibitemOpen
\bibfield  {number} {  }\bibfield  {author} {\bibinfo {author} {\bibfnamefont
  {T.}~\bibnamefont {Anegawa}}, \bibinfo {author} {\bibfnamefont
  {N.}~\bibnamefont {Iizuka}},\ and\ \bibinfo {author} {\bibfnamefont
  {M.}~\bibnamefont {Nishida}},\ }\bibfield  {title} {\bibinfo {title}
  {{K}rylov complexity as an order parameter for deconfinement phase
  transitions at large {$N$}},\ }\href
  {https://doi.org/10.1007/JHEP04(2024)119} {\bibfield  {journal} {\bibinfo
  {journal} {J. High Energy Phys.}\ }\textbf {\bibinfo {volume} {2024}}\bibinfo
   {number} { (04)},\ \bibinfo {pages} {119}}\BibitemShut {NoStop}%
\bibitem [{\citenamefont {Qu}(2026)}]{qu2026geodesic}%
  \BibitemOpen
\bibfield  {number} {  }\bibfield  {author} {\bibinfo {author} {\bibfnamefont
  {L.-C.}\ \bibnamefont {Qu}},\ }\href@noop {} {\bibinfo {title} {A geodesic
  distance interpretation of {L}anczos coefficients}} (\bibinfo {year}
  {2026}),\ \Eprint {https://arxiv.org/abs/2608.16982} {arXiv:2608.16982
  [hep-th]} \BibitemShut {NoStop}%
\bibitem [{\citenamefont {Turchi}\ \emph {et~al.}(1982)\citenamefont {Turchi},
  \citenamefont {Ducastelle},\ and\ \citenamefont
  {Tr{\'e}glia}}]{turchi1982recursion}%
  \BibitemOpen
  \bibfield  {author} {\bibinfo {author} {\bibfnamefont {P.}~\bibnamefont
  {Turchi}}, \bibinfo {author} {\bibfnamefont {F.}~\bibnamefont {Ducastelle}},\
  and\ \bibinfo {author} {\bibfnamefont {G.}~\bibnamefont {Tr{\'e}glia}},\
  }\bibfield  {title} {\bibinfo {title} {Band gaps and asymptotic behaviour of
  continued fraction coefficients},\ }\href
  {https://doi.org/10.1088/0022-3719/15/13/017} {\bibfield  {journal} {\bibinfo
   {journal} {J. Phys. C: Solid State Phys.}\ }\textbf {\bibinfo {volume}
  {15}},\ \bibinfo {pages} {2891} (\bibinfo {year} {1982})}\BibitemShut
  {NoStop}%
\bibitem [{\citenamefont {Murugan}\ \emph {et~al.}(2026)\citenamefont
  {Murugan}, \citenamefont {Van~Zyl},\ and\ \citenamefont
  {Watanabe}}]{murugan2026spectral}%
  \BibitemOpen
  \bibfield  {author} {\bibinfo {author} {\bibfnamefont {J.}~\bibnamefont
  {Murugan}}, \bibinfo {author} {\bibfnamefont {H.~J.~R.}\ \bibnamefont
  {Van~Zyl}},\ and\ \bibinfo {author} {\bibfnamefont {M.}~\bibnamefont
  {Watanabe}},\ }\href@noop {} {\bibinfo {title} {Spectral topology and
  universal {K}rylov dynamics}} (\bibinfo {year} {2026}),\ \Eprint
  {https://arxiv.org/abs/2608.07258} {arXiv:2608.07258 [hep-th]} \BibitemShut
  {NoStop}%
\bibitem [{\citenamefont {Lerose}\ \emph {et~al.}(2020)\citenamefont {Lerose},
  \citenamefont {Surace}, \citenamefont {Mazza}, \citenamefont {Perfetto},
  \citenamefont {Collura},\ and\ \citenamefont {Gambassi}}]{lerose2020}%
  \BibitemOpen
  \bibfield  {author} {\bibinfo {author} {\bibfnamefont {A.}~\bibnamefont
  {Lerose}}, \bibinfo {author} {\bibfnamefont {F.~M.}\ \bibnamefont {Surace}},
  \bibinfo {author} {\bibfnamefont {P.~P.}\ \bibnamefont {Mazza}}, \bibinfo
  {author} {\bibfnamefont {G.}~\bibnamefont {Perfetto}}, \bibinfo {author}
  {\bibfnamefont {M.}~\bibnamefont {Collura}},\ and\ \bibinfo {author}
  {\bibfnamefont {A.}~\bibnamefont {Gambassi}},\ }\bibfield  {title} {\bibinfo
  {title} {Quasilocalized dynamics from confinement of quantum excitations},\
  }\href {https://doi.org/10.1103/PhysRevB.102.041118} {\bibfield  {journal}
  {\bibinfo  {journal} {Phys. Rev. B}\ }\textbf {\bibinfo {volume} {102}},\
  \bibinfo {pages} {041118(R)} (\bibinfo {year} {2020})}\BibitemShut {NoStop}%
\bibitem [{\citenamefont {Mazza}\ \emph {et~al.}(2019)\citenamefont {Mazza},
  \citenamefont {Perfetto}, \citenamefont {Lerose}, \citenamefont {Collura},\
  and\ \citenamefont {Gambassi}}]{mazza2019suppression}%
  \BibitemOpen
  \bibfield  {author} {\bibinfo {author} {\bibfnamefont {P.~P.}\ \bibnamefont
  {Mazza}}, \bibinfo {author} {\bibfnamefont {G.}~\bibnamefont {Perfetto}},
  \bibinfo {author} {\bibfnamefont {A.}~\bibnamefont {Lerose}}, \bibinfo
  {author} {\bibfnamefont {M.}~\bibnamefont {Collura}},\ and\ \bibinfo {author}
  {\bibfnamefont {A.}~\bibnamefont {Gambassi}},\ }\bibfield  {title} {\bibinfo
  {title} {Suppression of transport in nondisordered quantum spin chains due to
  confined excitations},\ }\href {https://doi.org/10.1103/PhysRevB.99.180302}
  {\bibfield  {journal} {\bibinfo  {journal} {Phys. Rev. B}\ }\textbf {\bibinfo
  {volume} {99}},\ \bibinfo {pages} {180302(R)} (\bibinfo {year}
  {2019})}\BibitemShut {NoStop}%
\bibitem [{\citenamefont {West}\ \emph {et~al.}(2025)\citenamefont {West},
  \citenamefont {Dowling}, \citenamefont {Southwell}, \citenamefont {Sevior},
  \citenamefont {Usman}, \citenamefont {Modi},\ and\ \citenamefont
  {Quella}}]{west2025}%
  \BibitemOpen
  \bibfield  {author} {\bibinfo {author} {\bibfnamefont {M.}~\bibnamefont
  {West}}, \bibinfo {author} {\bibfnamefont {N.}~\bibnamefont {Dowling}},
  \bibinfo {author} {\bibfnamefont {A.}~\bibnamefont {Southwell}}, \bibinfo
  {author} {\bibfnamefont {M.}~\bibnamefont {Sevior}}, \bibinfo {author}
  {\bibfnamefont {M.}~\bibnamefont {Usman}}, \bibinfo {author} {\bibfnamefont
  {K.}~\bibnamefont {Modi}},\ and\ \bibinfo {author} {\bibfnamefont
  {T.}~\bibnamefont {Quella}},\ }\bibfield  {title} {\bibinfo {title} {A
  graph-theoretic approach to chaos and complexity in quantum systems},\ }\href
  {https://doi.org/10.21468/SciPostPhysCore.8.4.081} {\bibfield  {journal}
  {\bibinfo  {journal} {SciPost Phys. Core}\ }\textbf {\bibinfo {volume} {8}},\
  \bibinfo {pages} {081} (\bibinfo {year} {2025})}\BibitemShut {NoStop}%
\bibitem [{\citenamefont {Chowdhury}\ and\ \citenamefont
  {Mahapatra}(2026{\natexlab{a}})}]{cm2026driven}%
  \BibitemOpen
  \bibfield  {author} {\bibinfo {author} {\bibfnamefont {A.}~\bibnamefont
  {Chowdhury}}\ and\ \bibinfo {author} {\bibfnamefont {A.~P.}\ \bibnamefont
  {Mahapatra}},\ }\href@noop {} {\bibinfo {title} {Driven {K}rylov complexity:
  bounded-drive {L}anczos growth and {I}sing {K}ibble--{Z}urek ramps}},\
  \bibinfo {howpublished} {Zenodo preprint,
  \href{https://doi.org/10.5281/zenodo.25051611}{doi:10.5281/zenodo.25051611}}
  (\bibinfo {year} {2026}{\natexlab{a}})\BibitemShut {NoStop}%
\bibitem [{\citenamefont {Viswanath}\ and\ \citenamefont
  {M{\"u}ller}(1994)}]{viswanath1994recursion}%
  \BibitemOpen
  \bibfield  {author} {\bibinfo {author} {\bibfnamefont {V.~S.}\ \bibnamefont
  {Viswanath}}\ and\ \bibinfo {author} {\bibfnamefont {G.}~\bibnamefont
  {M{\"u}ller}},\ }\href {https://doi.org/10.1007/978-3-540-48651-0} {\emph
  {\bibinfo {title} {The Recursion Method: Application to Many-Body
  Dynamics}}},\ \bibinfo {series} {Lecture Notes in Physics Monographs}, Vol.\
  \bibinfo {volume} {m23}\ (\bibinfo  {publisher} {Springer},\ \bibinfo
  {address} {Berlin, Heidelberg},\ \bibinfo {year} {1994})\BibitemShut
  {NoStop}%
\bibitem [{\citenamefont {M{\"u}ck}\ and\ \citenamefont
  {Yang}(2022)}]{muck2022}%
  \BibitemOpen
  \bibfield  {author} {\bibinfo {author} {\bibfnamefont {W.}~\bibnamefont
  {M{\"u}ck}}\ and\ \bibinfo {author} {\bibfnamefont {Y.}~\bibnamefont
  {Yang}},\ }\bibfield  {title} {\bibinfo {title} {Krylov complexity and
  orthogonal polynomials},\ }\href
  {https://doi.org/10.1016/j.nuclphysb.2022.115948} {\bibfield  {journal}
  {\bibinfo  {journal} {Nucl. Phys. B}\ }\textbf {\bibinfo {volume} {984}},\
  \bibinfo {pages} {115948} (\bibinfo {year} {2022})}\BibitemShut {NoStop}%
\bibitem [{\citenamefont {Stieltjes}(1885)}]{stieltjes1885lame}%
  \BibitemOpen
  \bibfield  {author} {\bibinfo {author} {\bibfnamefont {T.~J.}\ \bibnamefont
  {Stieltjes}},\ }\bibfield  {title} {\bibinfo {title} {Sur certains
  polyn{\^o}mes qui v{\'e}rifient une {\'e}quation diff{\'e}rentielle
  lin{\'e}aire du second ordre et sur la th{\'e}orie des fonctions de
  {L}am{\'e}},\ }\href {https://doi.org/10.1007/BF02400421} {\bibfield
  {journal} {\bibinfo  {journal} {Acta Math.}\ }\textbf {\bibinfo {volume}
  {6}},\ \bibinfo {pages} {321} (\bibinfo {year} {1885})}\BibitemShut {NoStop}%
\bibitem [{\citenamefont {Stahl}\ and\ \citenamefont
  {Totik}(1992)}]{stahl1992general}%
  \BibitemOpen
  \bibfield  {author} {\bibinfo {author} {\bibfnamefont {H.}~\bibnamefont
  {Stahl}}\ and\ \bibinfo {author} {\bibfnamefont {V.}~\bibnamefont {Totik}},\
  }\href {https://doi.org/10.1017/CBO9780511759420} {\emph {\bibinfo {title}
  {General Orthogonal Polynomials}}}\ (\bibinfo  {publisher} {Cambridge
  University Press},\ \bibinfo {address} {Cambridge},\ \bibinfo {year}
  {1992})\BibitemShut {NoStop}%
\bibitem [{\citenamefont {Simon}(2007)}]{simon2007equilibrium}%
  \BibitemOpen
  \bibfield  {author} {\bibinfo {author} {\bibfnamefont {B.}~\bibnamefont
  {Simon}},\ }\bibfield  {title} {\bibinfo {title} {Equilibrium measures and
  capacities in spectral theory},\ }\href
  {https://doi.org/10.3934/ipi.2007.1.713} {\bibfield  {journal} {\bibinfo
  {journal} {Inverse Probl. Imaging}\ }\textbf {\bibinfo {volume} {1}},\
  \bibinfo {pages} {713} (\bibinfo {year} {2007})}\BibitemShut {NoStop}%
\bibitem [{\citenamefont {Remling}(2011)}]{remling2011jacobi}%
  \BibitemOpen
  \bibfield  {author} {\bibinfo {author} {\bibfnamefont {C.}~\bibnamefont
  {Remling}},\ }\bibfield  {title} {\bibinfo {title} {The absolutely continuous
  spectrum of {J}acobi matrices},\ }\href
  {https://doi.org/10.4007/annals.2011.174.1.4} {\bibfield  {journal} {\bibinfo
   {journal} {Ann. Math.}\ }\textbf {\bibinfo {volume} {174}},\ \bibinfo
  {pages} {125} (\bibinfo {year} {2011})}\BibitemShut {NoStop}%
\bibitem [{\citenamefont {Christiansen}\ \emph {et~al.}(2011)\citenamefont
  {Christiansen}, \citenamefont {Simon},\ and\ \citenamefont
  {Zinchenko}}]{christiansen2011szego}%
  \BibitemOpen
  \bibfield  {author} {\bibinfo {author} {\bibfnamefont {J.~S.}\ \bibnamefont
  {Christiansen}}, \bibinfo {author} {\bibfnamefont {B.}~\bibnamefont
  {Simon}},\ and\ \bibinfo {author} {\bibfnamefont {M.}~\bibnamefont
  {Zinchenko}},\ }\bibfield  {title} {\bibinfo {title} {Finite gap {J}acobi
  matrices, {II}. {T}he {S}zeg{\H{o}} class},\ }\href
  {https://doi.org/10.1007/s00365-010-9094-7} {\bibfield  {journal} {\bibinfo
  {journal} {Constr. Approx.}\ }\textbf {\bibinfo {volume} {33}},\ \bibinfo
  {pages} {365} (\bibinfo {year} {2011})}\BibitemShut {NoStop}%
\bibitem [{\citenamefont {Christiansen}\ \emph {et~al.}(2010)\citenamefont
  {Christiansen}, \citenamefont {Simon},\ and\ \citenamefont
  {Zinchenko}}]{christiansen2010torus}%
  \BibitemOpen
  \bibfield  {author} {\bibinfo {author} {\bibfnamefont {J.~S.}\ \bibnamefont
  {Christiansen}}, \bibinfo {author} {\bibfnamefont {B.}~\bibnamefont
  {Simon}},\ and\ \bibinfo {author} {\bibfnamefont {M.}~\bibnamefont
  {Zinchenko}},\ }\bibfield  {title} {\bibinfo {title} {Finite gap {J}acobi
  matrices, {I}. {T}he isospectral torus},\ }\href
  {https://doi.org/10.1007/s00365-009-9057-z} {\bibfield  {journal} {\bibinfo
  {journal} {Constr. Approx.}\ }\textbf {\bibinfo {volume} {32}},\ \bibinfo
  {pages} {1} (\bibinfo {year} {2010})}\BibitemShut {NoStop}%
\bibitem [{\citenamefont {Thouless}(1972)}]{thouless1972relation}%
  \BibitemOpen
  \bibfield  {author} {\bibinfo {author} {\bibfnamefont {D.~J.}\ \bibnamefont
  {Thouless}},\ }\bibfield  {title} {\bibinfo {title} {A relation between the
  density of states and range of localization for one dimensional random
  systems},\ }\href {https://doi.org/10.1088/0022-3719/5/1/010} {\bibfield
  {journal} {\bibinfo  {journal} {J. Phys. C: Solid State Phys.}\ }\textbf
  {\bibinfo {volume} {5}},\ \bibinfo {pages} {77} (\bibinfo {year}
  {1972})}\BibitemShut {NoStop}%
\bibitem [{\citenamefont {Last}\ and\ \citenamefont
  {Simon}(2008)}]{last2008fine}%
  \BibitemOpen
  \bibfield  {author} {\bibinfo {author} {\bibfnamefont {Y.}~\bibnamefont
  {Last}}\ and\ \bibinfo {author} {\bibfnamefont {B.}~\bibnamefont {Simon}},\
  }\bibfield  {title} {\bibinfo {title} {Fine structure of the zeros of
  orthogonal polynomials {IV}: {A} priori bounds and clock behavior},\ }\href
  {https://doi.org/10.1002/cpa.20185} {\bibfield  {journal} {\bibinfo
  {journal} {Comm. Pure Appl. Math.}\ }\textbf {\bibinfo {volume} {61}},\
  \bibinfo {pages} {486} (\bibinfo {year} {2008})}\BibitemShut {NoStop}%
\bibitem [{\citenamefont {Totik}(2009)}]{totik2009}%
  \BibitemOpen
  \bibfield  {author} {\bibinfo {author} {\bibfnamefont {V.}~\bibnamefont
  {Totik}},\ }\bibfield  {title} {\bibinfo {title} {Universality and fine zero
  spacing on general sets},\ }\href {https://doi.org/10.1007/s11512-008-0071-3}
  {\bibfield  {journal} {\bibinfo  {journal} {Ark. Mat.}\ }\textbf {\bibinfo
  {volume} {47}},\ \bibinfo {pages} {361} (\bibinfo {year} {2009})}\BibitemShut
  {NoStop}%
\bibitem [{\citenamefont {Asch}\ and\ \citenamefont
  {Knauf}(1998)}]{asch1998motion}%
  \BibitemOpen
  \bibfield  {author} {\bibinfo {author} {\bibfnamefont {J.}~\bibnamefont
  {Asch}}\ and\ \bibinfo {author} {\bibfnamefont {A.}~\bibnamefont {Knauf}},\
  }\bibfield  {title} {\bibinfo {title} {Motion in periodic potentials},\
  }\href {https://doi.org/10.1088/0951-7715/11/1/011} {\bibfield  {journal}
  {\bibinfo  {journal} {Nonlinearity}\ }\textbf {\bibinfo {volume} {11}},\
  \bibinfo {pages} {175} (\bibinfo {year} {1998})}\BibitemShut {NoStop}%
\bibitem [{\citenamefont {Damanik}\ \emph {et~al.}(2015)\citenamefont
  {Damanik}, \citenamefont {Lukic},\ and\ \citenamefont
  {Yessen}}]{damanik2015quantum}%
  \BibitemOpen
  \bibfield  {author} {\bibinfo {author} {\bibfnamefont {D.}~\bibnamefont
  {Damanik}}, \bibinfo {author} {\bibfnamefont {M.}~\bibnamefont {Lukic}},\
  and\ \bibinfo {author} {\bibfnamefont {W.}~\bibnamefont {Yessen}},\
  }\bibfield  {title} {\bibinfo {title} {Quantum dynamics of periodic and
  limit-periodic {J}acobi and block {J}acobi matrices with applications to some
  quantum many body problems},\ }\href
  {https://doi.org/10.1007/s00220-015-2346-4} {\bibfield  {journal} {\bibinfo
  {journal} {Commun. Math. Phys.}\ }\textbf {\bibinfo {volume} {337}},\
  \bibinfo {pages} {1535} (\bibinfo {year} {2015})}\BibitemShut {NoStop}%
\bibitem [{\citenamefont {Fillman}(2017)}]{fillman2017ballistic}%
  \BibitemOpen
  \bibfield  {author} {\bibinfo {author} {\bibfnamefont {J.}~\bibnamefont
  {Fillman}},\ }\bibfield  {title} {\bibinfo {title} {Ballistic transport for
  limit-periodic {J}acobi matrices with applications to quantum many-body
  problems},\ }\href {https://doi.org/10.1007/s00220-016-2785-6} {\bibfield
  {journal} {\bibinfo  {journal} {Commun. Math. Phys.}\ }\textbf {\bibinfo
  {volume} {350}},\ \bibinfo {pages} {1275} (\bibinfo {year}
  {2017})}\BibitemShut {NoStop}%
\bibitem [{\citenamefont {Ge}\ and\ \citenamefont
  {Kachkovskiy}(2023)}]{ge2023ballistic}%
  \BibitemOpen
  \bibfield  {author} {\bibinfo {author} {\bibfnamefont {L.}~\bibnamefont
  {Ge}}\ and\ \bibinfo {author} {\bibfnamefont {I.}~\bibnamefont
  {Kachkovskiy}},\ }\bibfield  {title} {\bibinfo {title} {Ballistic transport
  for one-dimensional quasiperiodic {S}chr{\"o}dinger operators},\ }\href
  {https://doi.org/10.1002/cpa.22078} {\bibfield  {journal} {\bibinfo
  {journal} {Comm. Pure Appl. Math.}\ }\textbf {\bibinfo {volume} {76}},\
  \bibinfo {pages} {2577} (\bibinfo {year} {2023})}\BibitemShut {NoStop}%
\bibitem [{\citenamefont {Landau}\ and\ \citenamefont
  {Pollak}(1962)}]{landau1962prolate}%
  \BibitemOpen
  \bibfield  {author} {\bibinfo {author} {\bibfnamefont {H.~J.}\ \bibnamefont
  {Landau}}\ and\ \bibinfo {author} {\bibfnamefont {H.~O.}\ \bibnamefont
  {Pollak}},\ }\bibfield  {title} {\bibinfo {title} {Prolate spheroidal wave
  functions, {F}ourier analysis and uncertainty---{III}: The dimension of the
  space of essentially time- and band-limited signals},\ }\href
  {https://doi.org/10.1002/j.1538-7305.1962.tb03279.x} {\bibfield  {journal}
  {\bibinfo  {journal} {Bell Syst. Tech. J.}\ }\textbf {\bibinfo {volume}
  {41}},\ \bibinfo {pages} {1295} (\bibinfo {year} {1962})}\BibitemShut
  {NoStop}%
\bibitem [{\citenamefont {Slepian}(1983)}]{slepian1983comments}%
  \BibitemOpen
  \bibfield  {author} {\bibinfo {author} {\bibfnamefont {D.}~\bibnamefont
  {Slepian}},\ }\bibfield  {title} {\bibinfo {title} {Some comments on
  {F}ourier analysis, uncertainty and modeling},\ }\href
  {https://doi.org/10.1137/1025078} {\bibfield  {journal} {\bibinfo  {journal}
  {SIAM Rev.}\ }\textbf {\bibinfo {volume} {25}},\ \bibinfo {pages} {379}
  (\bibinfo {year} {1983})}\BibitemShut {NoStop}%
\bibitem [{\citenamefont {Dymarsky}\ and\ \citenamefont
  {Gorsky}(2020)}]{dymarsky2020chaos}%
  \BibitemOpen
  \bibfield  {author} {\bibinfo {author} {\bibfnamefont {A.}~\bibnamefont
  {Dymarsky}}\ and\ \bibinfo {author} {\bibfnamefont {A.}~\bibnamefont
  {Gorsky}},\ }\bibfield  {title} {\bibinfo {title} {Quantum chaos as
  delocalization in {K}rylov space},\ }\href
  {https://doi.org/10.1103/PhysRevB.102.085137} {\bibfield  {journal} {\bibinfo
   {journal} {Phys. Rev. B}\ }\textbf {\bibinfo {volume} {102}},\ \bibinfo
  {pages} {085137} (\bibinfo {year} {2020})}\BibitemShut {NoStop}%
\bibitem [{\citenamefont {Uvarov}(1969)}]{uvarov1969connection}%
  \BibitemOpen
  \bibfield  {author} {\bibinfo {author} {\bibfnamefont {V.~B.}\ \bibnamefont
  {Uvarov}},\ }\bibfield  {title} {\bibinfo {title} {The connection between
  systems of polynomials orthogonal with respect to different distribution
  functions},\ }\href {https://doi.org/10.1016/0041-5553(69)90124-4} {\bibfield
   {journal} {\bibinfo  {journal} {USSR Comput. Math. Math. Phys.}\ }\textbf
  {\bibinfo {volume} {9}},\ \bibinfo {pages} {25} (\bibinfo {year}
  {1969})}\BibitemShut {NoStop}%
\bibitem [{\citenamefont {Ferretti}\ \emph {et~al.}(2026)\citenamefont
  {Ferretti}, \citenamefont {Paris},\ and\ \citenamefont
  {Benedetti}}]{ferretti2026}%
  \BibitemOpen
  \bibfield  {author} {\bibinfo {author} {\bibfnamefont {E.}~\bibnamefont
  {Ferretti}}, \bibinfo {author} {\bibfnamefont {M.~G.~A.}\ \bibnamefont
  {Paris}},\ and\ \bibinfo {author} {\bibfnamefont {C.}~\bibnamefont
  {Benedetti}},\ }\href@noop {} {\bibinfo {title} {Symmetry and quasi-gauge
  invariance of {K}rylov complexity}} (\bibinfo {year} {2026}),\ \Eprint
  {https://arxiv.org/abs/2611.16474} {arXiv:2611.16474 [quant-ph]} \BibitemShut
  {NoStop}%
\bibitem [{\citenamefont {Chowdhury}\ and\ \citenamefont
  {Mahapatra}(2026{\natexlab{b}})}]{cm2026christoffel}%
  \BibitemOpen
  \bibfield  {author} {\bibinfo {author} {\bibfnamefont {A.}~\bibnamefont
  {Chowdhury}}\ and\ \bibinfo {author} {\bibfnamefont {A.~P.}\ \bibnamefont
  {Mahapatra}},\ }\href@noop {} {\bibinfo {title} {Polynomial initial-state
  jumps and {C}hristoffel transforms in {K}rylov complexity}} (\bibinfo {year}
  {2026}{\natexlab{b}}),\ \Eprint {https://arxiv.org/abs/2607.05294v3}
  {arXiv:2607.05294v3 [hep-th]} \BibitemShut {NoStop}%
\bibitem [{\citenamefont {Fogedby}(1978)}]{fogedby1978}%
  \BibitemOpen
  \bibfield  {author} {\bibinfo {author} {\bibfnamefont {H.~C.}\ \bibnamefont
  {Fogedby}},\ }\bibfield  {title} {\bibinfo {title} {The {I}sing chain in a
  skew magnetic field},\ }\href {https://doi.org/10.1088/0022-3719/11/13/025}
  {\bibfield  {journal} {\bibinfo  {journal} {J. Phys. C: Solid State Phys.}\
  }\textbf {\bibinfo {volume} {11}},\ \bibinfo {pages} {2801} (\bibinfo {year}
  {1978})}\BibitemShut {NoStop}%
\bibitem [{\citenamefont {Rutkevich}(2008)}]{rutkevich2008}%
  \BibitemOpen
  \bibfield  {author} {\bibinfo {author} {\bibfnamefont {S.~B.}\ \bibnamefont
  {Rutkevich}},\ }\bibfield  {title} {\bibinfo {title} {Energy spectrum of
  bound-spinons in the quantum {I}sing spin-chain ferromagnet},\ }\href
  {https://doi.org/10.1007/s10955-008-9495-1} {\bibfield  {journal} {\bibinfo
  {journal} {J. Stat. Phys.}\ }\textbf {\bibinfo {volume} {131}},\ \bibinfo
  {pages} {917} (\bibinfo {year} {2008})}\BibitemShut {NoStop}%
\bibitem [{\citenamefont {Rutkevich}(2010)}]{rutkevich2010}%
  \BibitemOpen
  \bibfield  {author} {\bibinfo {author} {\bibfnamefont {S.~B.}\ \bibnamefont
  {Rutkevich}},\ }\bibfield  {title} {\bibinfo {title} {On the weak confinement
  of kinks in the one-dimensional quantum ferromagnet {C}o{N}b$_2${O}$_6$},\
  }\href {https://doi.org/10.1088/1742-5468/2010/07/P07015} {\bibfield
  {journal} {\bibinfo  {journal} {J. Stat. Mech.}\ }\textbf {\bibinfo {volume}
  {2010}},\ \bibinfo {pages} {P07015} (\bibinfo {year} {2010})}\BibitemShut
  {NoStop}%
\bibitem [{\citenamefont {Pfeuty}(1970)}]{pfeuty1970}%
  \BibitemOpen
  \bibfield  {author} {\bibinfo {author} {\bibfnamefont {P.}~\bibnamefont
  {Pfeuty}},\ }\bibfield  {title} {\bibinfo {title} {The one-dimensional
  {I}sing model with a transverse field},\ }\href
  {https://doi.org/10.1016/0003-4916(70)90270-8} {\bibfield  {journal}
  {\bibinfo  {journal} {Ann. Phys. (N.Y.)}\ }\textbf {\bibinfo {volume} {57}},\
  \bibinfo {pages} {79} (\bibinfo {year} {1970})}\BibitemShut {NoStop}%
\bibitem [{\citenamefont {Verdel}\ \emph {et~al.}(2020)\citenamefont {Verdel},
  \citenamefont {Liu}, \citenamefont {Whitsitt}, \citenamefont {Gorshkov},\
  and\ \citenamefont {Heyl}}]{verdel2020}%
  \BibitemOpen
  \bibfield  {author} {\bibinfo {author} {\bibfnamefont {R.}~\bibnamefont
  {Verdel}}, \bibinfo {author} {\bibfnamefont {F.}~\bibnamefont {Liu}},
  \bibinfo {author} {\bibfnamefont {S.}~\bibnamefont {Whitsitt}}, \bibinfo
  {author} {\bibfnamefont {A.~V.}\ \bibnamefont {Gorshkov}},\ and\ \bibinfo
  {author} {\bibfnamefont {M.}~\bibnamefont {Heyl}},\ }\bibfield  {title}
  {\bibinfo {title} {Real-time dynamics of string breaking in quantum spin
  chains},\ }\href {https://doi.org/10.1103/PhysRevB.102.014308} {\bibfield
  {journal} {\bibinfo  {journal} {Phys. Rev. B}\ }\textbf {\bibinfo {volume}
  {102}},\ \bibinfo {pages} {014308} (\bibinfo {year} {2020})}\BibitemShut
  {NoStop}%
\bibitem [{\citenamefont {Krasznai}\ and\ \citenamefont
  {Tak{\'a}cs}(2024)}]{krasznai2024}%
  \BibitemOpen
  \bibfield  {author} {\bibinfo {author} {\bibfnamefont {A.}~\bibnamefont
  {Krasznai}}\ and\ \bibinfo {author} {\bibfnamefont {G.}~\bibnamefont
  {Tak{\'a}cs}},\ }\bibfield  {title} {\bibinfo {title} {Escaping fronts in
  local quenches of a confining spin chain},\ }\href
  {https://doi.org/10.21468/SciPostPhys.16.5.138} {\bibfield  {journal}
  {\bibinfo  {journal} {SciPost Phys.}\ }\textbf {\bibinfo {volume} {16}},\
  \bibinfo {pages} {138} (\bibinfo {year} {2024})}\BibitemShut {NoStop}%
\bibitem [{\citenamefont {Liu}\ \emph {et~al.}(2019)\citenamefont {Liu},
  \citenamefont {Lundgren}, \citenamefont {Titum}, \citenamefont {Pagano},
  \citenamefont {Zhang}, \citenamefont {Monroe},\ and\ \citenamefont
  {Gorshkov}}]{liu2019confined}%
  \BibitemOpen
  \bibfield  {author} {\bibinfo {author} {\bibfnamefont {F.}~\bibnamefont
  {Liu}}, \bibinfo {author} {\bibfnamefont {R.}~\bibnamefont {Lundgren}},
  \bibinfo {author} {\bibfnamefont {P.}~\bibnamefont {Titum}}, \bibinfo
  {author} {\bibfnamefont {G.}~\bibnamefont {Pagano}}, \bibinfo {author}
  {\bibfnamefont {J.}~\bibnamefont {Zhang}}, \bibinfo {author} {\bibfnamefont
  {C.}~\bibnamefont {Monroe}},\ and\ \bibinfo {author} {\bibfnamefont {A.~V.}\
  \bibnamefont {Gorshkov}},\ }\bibfield  {title} {\bibinfo {title} {Confined
  quasiparticle dynamics in long-range interacting quantum spin chains},\
  }\href {https://doi.org/10.1103/PhysRevLett.122.150601} {\bibfield  {journal}
  {\bibinfo  {journal} {Phys. Rev. Lett.}\ }\textbf {\bibinfo {volume} {122}},\
  \bibinfo {pages} {150601} (\bibinfo {year} {2019})}\BibitemShut {NoStop}%
\bibitem [{\citenamefont {Caputa}\ \emph {et~al.}(2026)\citenamefont {Caputa},
  \citenamefont {Di~Giulio},\ and\ \citenamefont {Loc}}]{caputa2025symmetry}%
  \BibitemOpen
  \bibfield  {author} {\bibinfo {author} {\bibfnamefont {P.}~\bibnamefont
  {Caputa}}, \bibinfo {author} {\bibfnamefont {G.}~\bibnamefont {Di~Giulio}},\
  and\ \bibinfo {author} {\bibfnamefont {T.~Q.}\ \bibnamefont {Loc}},\
  }\bibfield  {title} {\bibinfo {title} {Symmetry-resolved spread complexity},\
  }\href {https://doi.org/10.1007/JHEP02(2026)189} {\bibfield  {journal}
  {\bibinfo  {journal} {J. High Energy Phys.}\ }\textbf {\bibinfo {volume}
  {2026}}\bibinfo  {number} { (02)},\ \bibinfo {pages} {189}}\BibitemShut
  {NoStop}%
\bibitem [{\citenamefont {{\v{S}}tampach}\ and\ \citenamefont
  {{\v{S}}{\v{t}}ov{\'{\i}}{\v{c}}ek}(2014)}]{stampach2014}%
  \BibitemOpen
\bibfield  {number} {  }\bibfield  {author} {\bibinfo {author} {\bibfnamefont
  {F.}~\bibnamefont {{\v{S}}tampach}}\ and\ \bibinfo {author} {\bibfnamefont
  {P.}~\bibnamefont {{\v{S}}{\v{t}}ov{\'{\i}}{\v{c}}ek}},\ }\bibfield  {title}
  {\bibinfo {title} {Orthogonal polynomials associated with {C}oulomb wave
  functions},\ }\href {https://doi.org/10.1016/j.jmaa.2014.04.049} {\bibfield
  {journal} {\bibinfo  {journal} {J. Math. Anal. Appl.}\ }\textbf {\bibinfo
  {volume} {419}},\ \bibinfo {pages} {231} (\bibinfo {year}
  {2014})}\BibitemShut {NoStop}%
\bibitem [{\citenamefont {Maki}(1968)}]{maki1968}%
  \BibitemOpen
  \bibfield  {author} {\bibinfo {author} {\bibfnamefont {D.}~\bibnamefont
  {Maki}},\ }\bibfield  {title} {\bibinfo {title} {On constructing distribution
  functions: With applications to {L}ommel polynomials and {B}essel
  functions},\ }\href {https://doi.org/10.1090/S0002-9947-1968-0219769-0}
  {\bibfield  {journal} {\bibinfo  {journal} {Trans. Amer. Math. Soc.}\
  }\textbf {\bibinfo {volume} {130}},\ \bibinfo {pages} {281} (\bibinfo {year}
  {1968})}\BibitemShut {NoStop}%
\bibitem [{\citenamefont {Wannier}(1960)}]{wannier1960}%
  \BibitemOpen
  \bibfield  {author} {\bibinfo {author} {\bibfnamefont {G.~H.}\ \bibnamefont
  {Wannier}},\ }\bibfield  {title} {\bibinfo {title} {Wave functions and
  effective hamiltonian for {B}loch electrons in an electric field},\ }\href
  {https://doi.org/10.1103/PhysRev.117.432} {\bibfield  {journal} {\bibinfo
  {journal} {Phys. Rev.}\ }\textbf {\bibinfo {volume} {117}},\ \bibinfo {pages}
  {432} (\bibinfo {year} {1960})}\BibitemShut {NoStop}%
\bibitem [{\citenamefont {Fukuyama}\ \emph {et~al.}(1973)\citenamefont
  {Fukuyama}, \citenamefont {Bari},\ and\ \citenamefont
  {Fogedby}}]{fukuyama1973}%
  \BibitemOpen
  \bibfield  {author} {\bibinfo {author} {\bibfnamefont {H.}~\bibnamefont
  {Fukuyama}}, \bibinfo {author} {\bibfnamefont {R.~A.}\ \bibnamefont {Bari}},\
  and\ \bibinfo {author} {\bibfnamefont {H.~C.}\ \bibnamefont {Fogedby}},\
  }\bibfield  {title} {\bibinfo {title} {Tightly bound electrons in a uniform
  electric field},\ }\href {https://doi.org/10.1103/PhysRevB.8.5579} {\bibfield
   {journal} {\bibinfo  {journal} {Phys. Rev. B}\ }\textbf {\bibinfo {volume}
  {8}},\ \bibinfo {pages} {5579} (\bibinfo {year} {1973})}\BibitemShut
  {NoStop}%
\bibitem [{\citenamefont {Hartmann}\ \emph {et~al.}(2004)\citenamefont
  {Hartmann}, \citenamefont {Keck}, \citenamefont {Korsch},\ and\ \citenamefont
  {Mossmann}}]{hartmann2004}%
  \BibitemOpen
  \bibfield  {author} {\bibinfo {author} {\bibfnamefont {T.}~\bibnamefont
  {Hartmann}}, \bibinfo {author} {\bibfnamefont {F.}~\bibnamefont {Keck}},
  \bibinfo {author} {\bibfnamefont {H.~J.}\ \bibnamefont {Korsch}},\ and\
  \bibinfo {author} {\bibfnamefont {S.}~\bibnamefont {Mossmann}},\ }\bibfield
  {title} {\bibinfo {title} {Dynamics of {B}loch oscillations},\ }\href
  {https://doi.org/10.1088/1367-2630/6/1/002} {\bibfield  {journal} {\bibinfo
  {journal} {New J. Phys.}\ }\textbf {\bibinfo {volume} {6}},\ \bibinfo {pages}
  {2} (\bibinfo {year} {2004})}\BibitemShut {NoStop}%
\bibitem [{\citenamefont {Camargo}\ \emph {et~al.}(2023)\citenamefont
  {Camargo}, \citenamefont {Jahnke}, \citenamefont {Kim},\ and\ \citenamefont
  {Nishida}}]{camargo2023}%
  \BibitemOpen
  \bibfield  {author} {\bibinfo {author} {\bibfnamefont {H.~A.}\ \bibnamefont
  {Camargo}}, \bibinfo {author} {\bibfnamefont {V.}~\bibnamefont {Jahnke}},
  \bibinfo {author} {\bibfnamefont {K.-Y.}\ \bibnamefont {Kim}},\ and\ \bibinfo
  {author} {\bibfnamefont {M.}~\bibnamefont {Nishida}},\ }\bibfield  {title}
  {\bibinfo {title} {Krylov complexity in free and interacting scalar field
  theories with bounded power spectrum},\ }\href
  {https://doi.org/10.1007/JHEP05(2023)226} {\bibfield  {journal} {\bibinfo
  {journal} {J. High Energy Phys.}\ }\textbf {\bibinfo {volume} {2023}}\bibinfo
   {number} { (05)},\ \bibinfo {pages} {226}}\BibitemShut {NoStop}%
\bibitem [{\citenamefont {Avdoshkin}\ \emph {et~al.}(2024)\citenamefont
  {Avdoshkin}, \citenamefont {Dymarsky},\ and\ \citenamefont
  {Smolkin}}]{avdoshkin2024qft}%
  \BibitemOpen
\bibfield  {number} {  }\bibfield  {author} {\bibinfo {author} {\bibfnamefont
  {A.}~\bibnamefont {Avdoshkin}}, \bibinfo {author} {\bibfnamefont
  {A.}~\bibnamefont {Dymarsky}},\ and\ \bibinfo {author} {\bibfnamefont
  {M.}~\bibnamefont {Smolkin}},\ }\bibfield  {title} {\bibinfo {title}
  {{K}rylov complexity in quantum field theory, and beyond},\ }\href
  {https://doi.org/10.1007/JHEP06(2024)066} {\bibfield  {journal} {\bibinfo
  {journal} {J. High Energy Phys.}\ }\textbf {\bibinfo {volume} {2024}}\bibinfo
   {number} { (06)},\ \bibinfo {pages} {066}}\BibitemShut {NoStop}%
\bibitem [{\citenamefont {Rabinovici}\ \emph {et~al.}(2022)\citenamefont
  {Rabinovici}, \citenamefont {S{\'a}nchez-Garrido}, \citenamefont {Shir},\
  and\ \citenamefont {Sonner}}]{rabinovici2022loc}%
  \BibitemOpen
\bibfield  {number} {  }\bibfield  {author} {\bibinfo {author} {\bibfnamefont
  {E.}~\bibnamefont {Rabinovici}}, \bibinfo {author} {\bibfnamefont
  {A.}~\bibnamefont {S{\'a}nchez-Garrido}}, \bibinfo {author} {\bibfnamefont
  {R.}~\bibnamefont {Shir}},\ and\ \bibinfo {author} {\bibfnamefont
  {J.}~\bibnamefont {Sonner}},\ }\bibfield  {title} {\bibinfo {title} {Krylov
  localization and suppression of complexity},\ }\href
  {https://doi.org/10.1007/JHEP03(2022)211} {\bibfield  {journal} {\bibinfo
  {journal} {J. High Energy Phys.}\ }\textbf {\bibinfo {volume} {2022}}\bibinfo
   {number} { (03)},\ \bibinfo {pages} {211}}\BibitemShut {NoStop}%
\bibitem [{\citenamefont {Su}\ \emph {et~al.}(1979)\citenamefont {Su},
  \citenamefont {Schrieffer},\ and\ \citenamefont {Heeger}}]{su1979solitons}%
  \BibitemOpen
\bibfield  {number} {  }\bibfield  {author} {\bibinfo {author} {\bibfnamefont
  {W.~P.}\ \bibnamefont {Su}}, \bibinfo {author} {\bibfnamefont {J.~R.}\
  \bibnamefont {Schrieffer}},\ and\ \bibinfo {author} {\bibfnamefont {A.~J.}\
  \bibnamefont {Heeger}},\ }\bibfield  {title} {\bibinfo {title} {Solitons in
  polyacetylene},\ }\href {https://doi.org/10.1103/PhysRevLett.42.1698}
  {\bibfield  {journal} {\bibinfo  {journal} {Phys. Rev. Lett.}\ }\textbf
  {\bibinfo {volume} {42}},\ \bibinfo {pages} {1698} (\bibinfo {year}
  {1979})}\BibitemShut {NoStop}%
\bibitem [{\citenamefont {Asb{\'o}th}\ \emph {et~al.}(2016)\citenamefont
  {Asb{\'o}th}, \citenamefont {Oroszl{\'a}ny},\ and\ \citenamefont
  {P{\'a}lyi}}]{asboth2016topological}%
  \BibitemOpen
  \bibfield  {author} {\bibinfo {author} {\bibfnamefont {J.~K.}\ \bibnamefont
  {Asb{\'o}th}}, \bibinfo {author} {\bibfnamefont {L.}~\bibnamefont
  {Oroszl{\'a}ny}},\ and\ \bibinfo {author} {\bibfnamefont {A.}~\bibnamefont
  {P{\'a}lyi}},\ }\href {https://doi.org/10.1007/978-3-319-25607-8} {\emph
  {\bibinfo {title} {A Short Course on Topological Insulators}}},\ \bibinfo
  {series} {Lecture Notes in Physics}, Vol.\ \bibinfo {volume} {919}\ (\bibinfo
   {publisher} {Springer},\ \bibinfo {address} {Cham},\ \bibinfo {year}
  {2016})\BibitemShut {NoStop}%
\bibitem [{\citenamefont {Yates}\ \emph
  {et~al.}(2020{\natexlab{a}})\citenamefont {Yates}, \citenamefont {Abanov},\
  and\ \citenamefont {Mitra}}]{yates2020lifetime}%
  \BibitemOpen
  \bibfield  {author} {\bibinfo {author} {\bibfnamefont {D.~J.}\ \bibnamefont
  {Yates}}, \bibinfo {author} {\bibfnamefont {A.~G.}\ \bibnamefont {Abanov}},\
  and\ \bibinfo {author} {\bibfnamefont {A.}~\bibnamefont {Mitra}},\ }\bibfield
   {title} {\bibinfo {title} {Lifetime of almost strong edge-mode operators in
  one-dimensional, interacting, symmetry protected topological phases},\ }\href
  {https://doi.org/10.1103/PhysRevLett.124.206803} {\bibfield  {journal}
  {\bibinfo  {journal} {Phys. Rev. Lett.}\ }\textbf {\bibinfo {volume} {124}},\
  \bibinfo {pages} {206803} (\bibinfo {year} {2020}{\natexlab{a}})}\BibitemShut
  {NoStop}%
\bibitem [{\citenamefont {Yates}\ \emph
  {et~al.}(2020{\natexlab{b}})\citenamefont {Yates}, \citenamefont {Abanov},\
  and\ \citenamefont {Mitra}}]{yates2020dynamics}%
  \BibitemOpen
  \bibfield  {author} {\bibinfo {author} {\bibfnamefont {D.~J.}\ \bibnamefont
  {Yates}}, \bibinfo {author} {\bibfnamefont {A.~G.}\ \bibnamefont {Abanov}},\
  and\ \bibinfo {author} {\bibfnamefont {A.}~\bibnamefont {Mitra}},\ }\bibfield
   {title} {\bibinfo {title} {Dynamics of almost strong edge modes in spin
  chains away from integrability},\ }\href
  {https://doi.org/10.1103/PhysRevB.102.195419} {\bibfield  {journal} {\bibinfo
   {journal} {Phys. Rev. B}\ }\textbf {\bibinfo {volume} {102}},\ \bibinfo
  {pages} {195419} (\bibinfo {year} {2020}{\natexlab{b}})}\BibitemShut
  {NoStop}%
\bibitem [{\citenamefont {Menzler}\ and\ \citenamefont
  {Jha}(2026)}]{menzler2026}%
  \BibitemOpen
  \bibfield  {author} {\bibinfo {author} {\bibfnamefont {H.~G.}\ \bibnamefont
  {Menzler}}\ and\ \bibinfo {author} {\bibfnamefont {R.}~\bibnamefont {Jha}},\
  }\href@noop {} {\bibinfo {title} {{K}rylov edge spectroscopy of
  symmetry-protected topological phases}} (\bibinfo {year} {2026}),\ \Eprint
  {https://arxiv.org/abs/2609.10676} {arXiv:2609.10676 [quant-ph]} \BibitemShut
  {NoStop}%
\bibitem [{\citenamefont {Simon}(2008)}]{simon2008cd}%
  \BibitemOpen
  \bibfield  {author} {\bibinfo {author} {\bibfnamefont {B.}~\bibnamefont
  {Simon}},\ }\bibfield  {title} {\bibinfo {title} {The
  {C}hristoffel--{D}arboux kernel},\ }\href
  {https://doi.org/10.1090/pspum/079/2500498} {\bibfield  {journal} {\bibinfo
  {journal} {Proc. Sympos. Pure Math.}\ }\textbf {\bibinfo {volume} {79}},\
  \bibinfo {pages} {295} (\bibinfo {year} {2008})}\BibitemShut {NoStop}%
\bibitem [{\citenamefont {Watson}(1944)}]{watson1944}%
  \BibitemOpen
  \bibfield  {author} {\bibinfo {author} {\bibfnamefont {G.~N.}\ \bibnamefont
  {Watson}},\ }\href@noop {} {\emph {\bibinfo {title} {A Treatise on the Theory
  of {B}essel Functions}}},\ \bibinfo {edition} {2nd}\ ed.\ (\bibinfo
  {publisher} {Cambridge University Press},\ \bibinfo {address} {Cambridge},\
  \bibinfo {year} {1944})\BibitemShut {NoStop}%
\bibitem [{\citenamefont {Ransford}(1995)}]{ransford1995}%
  \BibitemOpen
  \bibfield  {author} {\bibinfo {author} {\bibfnamefont {T.}~\bibnamefont
  {Ransford}},\ }\href {https://doi.org/10.1017/CBO9780511623776} {\emph
  {\bibinfo {title} {Potential Theory in the Complex Plane}}}\ (\bibinfo
  {publisher} {Cambridge University Press},\ \bibinfo {address} {Cambridge},\
  \bibinfo {year} {1995})\BibitemShut {NoStop}%
\bibitem [{\citenamefont {Iizuka}\ and\ \citenamefont
  {Nishida}(2023)}]{iizuka2023ipmatrix2}%
  \BibitemOpen
  \bibfield  {author} {\bibinfo {author} {\bibfnamefont {N.}~\bibnamefont
  {Iizuka}}\ and\ \bibinfo {author} {\bibfnamefont {M.}~\bibnamefont
  {Nishida}},\ }\bibfield  {title} {\bibinfo {title} {{K}rylov complexity in
  the {IP} matrix model. {P}art {II}},\ }\href
  {https://doi.org/10.1007/JHEP11(2023)096} {\bibfield  {journal} {\bibinfo
  {journal} {J. High Energy Phys.}\ }\textbf {\bibinfo {volume} {2023}}\bibinfo
   {number} { (11)},\ \bibinfo {pages} {096}}\BibitemShut {NoStop}%
\bibitem [{\citenamefont {Dorner}\ \emph {et~al.}(2013)\citenamefont {Dorner},
  \citenamefont {Clark}, \citenamefont {Heaney}, \citenamefont {Fazio},
  \citenamefont {Goold},\ and\ \citenamefont {Vedral}}]{dorner2013extracting}%
  \BibitemOpen
\bibfield  {number} {  }\bibfield  {author} {\bibinfo {author} {\bibfnamefont
  {R.}~\bibnamefont {Dorner}}, \bibinfo {author} {\bibfnamefont {S.~R.}\
  \bibnamefont {Clark}}, \bibinfo {author} {\bibfnamefont {L.}~\bibnamefont
  {Heaney}}, \bibinfo {author} {\bibfnamefont {R.}~\bibnamefont {Fazio}},
  \bibinfo {author} {\bibfnamefont {J.}~\bibnamefont {Goold}},\ and\ \bibinfo
  {author} {\bibfnamefont {V.}~\bibnamefont {Vedral}},\ }\bibfield  {title}
  {\bibinfo {title} {Extracting quantum work statistics and fluctuation
  theorems by single-qubit interferometry},\ }\href
  {https://doi.org/10.1103/PhysRevLett.110.230601} {\bibfield  {journal}
  {\bibinfo  {journal} {Phys. Rev. Lett.}\ }\textbf {\bibinfo {volume} {110}},\
  \bibinfo {pages} {230601} (\bibinfo {year} {2013})}\BibitemShut {NoStop}%
\bibitem [{\citenamefont {Mazzola}\ \emph {et~al.}(2013)\citenamefont
  {Mazzola}, \citenamefont {De~Chiara},\ and\ \citenamefont
  {Paternostro}}]{mazzola2013measuring}%
  \BibitemOpen
  \bibfield  {author} {\bibinfo {author} {\bibfnamefont {L.}~\bibnamefont
  {Mazzola}}, \bibinfo {author} {\bibfnamefont {G.}~\bibnamefont {De~Chiara}},\
  and\ \bibinfo {author} {\bibfnamefont {M.}~\bibnamefont {Paternostro}},\
  }\bibfield  {title} {\bibinfo {title} {Measuring the characteristic function
  of the work distribution},\ }\href
  {https://doi.org/10.1103/PhysRevLett.110.230602} {\bibfield  {journal}
  {\bibinfo  {journal} {Phys. Rev. Lett.}\ }\textbf {\bibinfo {volume} {110}},\
  \bibinfo {pages} {230602} (\bibinfo {year} {2013})}\BibitemShut {NoStop}%
\bibitem [{\citenamefont {Eckseler}\ \emph {et~al.}(2025)\citenamefont
  {Eckseler}, \citenamefont {Pieper},\ and\ \citenamefont
  {Schnack}}]{eckseler2025}%
  \BibitemOpen
  \bibfield  {author} {\bibinfo {author} {\bibfnamefont {J.}~\bibnamefont
  {Eckseler}}, \bibinfo {author} {\bibfnamefont {M.}~\bibnamefont {Pieper}},\
  and\ \bibinfo {author} {\bibfnamefont {J.}~\bibnamefont {Schnack}},\
  }\bibfield  {title} {\bibinfo {title} {Escaping the {K}rylov space during the
  finite-precision {L}anczos algorithm},\ }\href
  {https://doi.org/10.1103/k94p-vls8} {\bibfield  {journal} {\bibinfo
  {journal} {Phys. Rev. E}\ }\textbf {\bibinfo {volume} {112}},\ \bibinfo
  {pages} {025306} (\bibinfo {year} {2025})}\BibitemShut {NoStop}%
\bibitem [{\citenamefont {Seetharaman}\ \emph {et~al.}(2025)\citenamefont
  {Seetharaman}, \citenamefont {Singh},\ and\ \citenamefont
  {Nath}}]{seetharaman2025}%
  \BibitemOpen
  \bibfield  {author} {\bibinfo {author} {\bibfnamefont {S.}~\bibnamefont
  {Seetharaman}}, \bibinfo {author} {\bibfnamefont {C.}~\bibnamefont {Singh}},\
  and\ \bibinfo {author} {\bibfnamefont {R.}~\bibnamefont {Nath}},\ }\bibfield
  {title} {\bibinfo {title} {Properties of {K}rylov state complexity in qubit
  dynamics},\ }\href {https://doi.org/10.1103/PhysRevD.111.076014} {\bibfield
  {journal} {\bibinfo  {journal} {Phys. Rev. D}\ }\textbf {\bibinfo {volume}
  {111}},\ \bibinfo {pages} {076014} (\bibinfo {year} {2025})}\BibitemShut
  {NoStop}%
\bibitem [{\citenamefont {Caputa}\ \emph {et~al.}(2022)\citenamefont {Caputa},
  \citenamefont {Magan},\ and\ \citenamefont
  {Patramanis}}]{caputa2022geometry}%
  \BibitemOpen
  \bibfield  {author} {\bibinfo {author} {\bibfnamefont {P.}~\bibnamefont
  {Caputa}}, \bibinfo {author} {\bibfnamefont {J.~M.}\ \bibnamefont {Magan}},\
  and\ \bibinfo {author} {\bibfnamefont {D.}~\bibnamefont {Patramanis}},\
  }\bibfield  {title} {\bibinfo {title} {Geometry of {K}rylov complexity},\
  }\href {https://doi.org/10.1103/PhysRevResearch.4.013041} {\bibfield
  {journal} {\bibinfo  {journal} {Phys. Rev. Research}\ }\textbf {\bibinfo
  {volume} {4}},\ \bibinfo {pages} {013041} (\bibinfo {year}
  {2022})}\BibitemShut {NoStop}%
\bibitem [{\citenamefont {Avdoshkin}\ and\ \citenamefont
  {Dymarsky}(2020)}]{avdoshkin2020euclidean}%
  \BibitemOpen
  \bibfield  {author} {\bibinfo {author} {\bibfnamefont {A.}~\bibnamefont
  {Avdoshkin}}\ and\ \bibinfo {author} {\bibfnamefont {A.}~\bibnamefont
  {Dymarsky}},\ }\bibfield  {title} {\bibinfo {title} {Euclidean operator
  growth and quantum chaos},\ }\href
  {https://doi.org/10.1103/PhysRevResearch.2.043234} {\bibfield  {journal}
  {\bibinfo  {journal} {Phys. Rev. Research}\ }\textbf {\bibinfo {volume}
  {2}},\ \bibinfo {pages} {043234} (\bibinfo {year} {2020})},\ \Eprint
  {https://arxiv.org/abs/1911.09672} {arXiv:1911.09672} \BibitemShut {NoStop}%
\bibitem [{\citenamefont {Anshu}(2016)}]{anshu2016concentration}%
  \BibitemOpen
  \bibfield  {author} {\bibinfo {author} {\bibfnamefont {A.}~\bibnamefont
  {Anshu}},\ }\bibfield  {title} {\bibinfo {title} {Concentration bounds for
  quantum states with finite correlation length on quantum spin lattice
  systems},\ }\href {https://doi.org/10.1088/1367-2630/18/8/083011} {\bibfield
  {journal} {\bibinfo  {journal} {New J. Phys.}\ }\textbf {\bibinfo {volume}
  {18}},\ \bibinfo {pages} {083011} (\bibinfo {year} {2016})},\ \Eprint
  {https://arxiv.org/abs/1508.07873} {arXiv:1508.07873} \BibitemShut {NoStop}%
\bibitem [{\citenamefont {Rakhmanov}(1996)}]{rakhmanov1996equilibrium}%
  \BibitemOpen
  \bibfield  {author} {\bibinfo {author} {\bibfnamefont {E.~A.}\ \bibnamefont
  {Rakhmanov}},\ }\bibfield  {title} {\bibinfo {title} {Equilibrium measure and
  the distribution of zeros of the extremal polynomials of a discrete
  variable},\ }\href {https://doi.org/10.1070/SM1996v187n08ABEH000153}
  {\bibfield  {journal} {\bibinfo  {journal} {Sb. Math.}\ }\textbf {\bibinfo
  {volume} {187}},\ \bibinfo {pages} {1213} (\bibinfo {year}
  {1996})}\BibitemShut {NoStop}%
\bibitem [{\citenamefont {Dragnev}\ and\ \citenamefont
  {Saff}(1997)}]{dragnev1997constrained}%
  \BibitemOpen
  \bibfield  {author} {\bibinfo {author} {\bibfnamefont {P.~D.}\ \bibnamefont
  {Dragnev}}\ and\ \bibinfo {author} {\bibfnamefont {E.~B.}\ \bibnamefont
  {Saff}},\ }\bibfield  {title} {\bibinfo {title} {Constrained energy problems
  with applications to orthogonal polynomials of a discrete variable},\ }\href
  {https://doi.org/10.1007/BF02843160} {\bibfield  {journal} {\bibinfo
  {journal} {J. Anal. Math.}\ }\textbf {\bibinfo {volume} {72}},\ \bibinfo
  {pages} {223} (\bibinfo {year} {1997})}\BibitemShut {NoStop}%
\bibitem [{\citenamefont {Lubinsky}(2009)}]{lubinsky2009}%
  \BibitemOpen
  \bibfield  {author} {\bibinfo {author} {\bibfnamefont {D.~S.}\ \bibnamefont
  {Lubinsky}},\ }\bibfield  {title} {\bibinfo {title} {A new approach to
  universality limits involving orthogonal polynomials},\ }\href
  {https://doi.org/10.4007/annals.2009.170.915} {\bibfield  {journal} {\bibinfo
   {journal} {Ann. Math.}\ }\textbf {\bibinfo {volume} {170}},\ \bibinfo
  {pages} {915} (\bibinfo {year} {2009})}\BibitemShut {NoStop}%
\bibitem [{\citenamefont {Guarneri}(1989)}]{guarneri1989spectral}%
  \BibitemOpen
  \bibfield  {author} {\bibinfo {author} {\bibfnamefont {I.}~\bibnamefont
  {Guarneri}},\ }\bibfield  {title} {\bibinfo {title} {Spectral properties of
  quantum diffusion on discrete lattices},\ }\href
  {https://doi.org/10.1209/0295-5075/10/2/001} {\bibfield  {journal} {\bibinfo
  {journal} {Europhys. Lett.}\ }\textbf {\bibinfo {volume} {10}},\ \bibinfo
  {pages} {95} (\bibinfo {year} {1989})}\BibitemShut {NoStop}%
\bibitem [{\citenamefont {Last}(1996)}]{last1996quantum}%
  \BibitemOpen
  \bibfield  {author} {\bibinfo {author} {\bibfnamefont {Y.}~\bibnamefont
  {Last}},\ }\bibfield  {title} {\bibinfo {title} {Quantum dynamics and
  decompositions of singular continuous spectra},\ }\href
  {https://doi.org/10.1006/jfan.1996.0155} {\bibfield  {journal} {\bibinfo
  {journal} {J. Funct. Anal.}\ }\textbf {\bibinfo {volume} {142}},\ \bibinfo
  {pages} {406} (\bibinfo {year} {1996})}\BibitemShut {NoStop}%
\bibitem [{\citenamefont {Jones}\ and\ \citenamefont
  {Wolff}(1988)}]{jones1988hausdorff}%
  \BibitemOpen
  \bibfield  {author} {\bibinfo {author} {\bibfnamefont {P.~W.}\ \bibnamefont
  {Jones}}\ and\ \bibinfo {author} {\bibfnamefont {T.~H.}\ \bibnamefont
  {Wolff}},\ }\bibfield  {title} {\bibinfo {title} {Hausdorff dimension of
  harmonic measures in the plane},\ }\href {https://doi.org/10.1007/BF02392296}
  {\bibfield  {journal} {\bibinfo  {journal} {Acta Math.}\ }\textbf {\bibinfo
  {volume} {161}},\ \bibinfo {pages} {131} (\bibinfo {year}
  {1988})}\BibitemShut {NoStop}%
\bibitem [{\citenamefont {Makarov}(1985)}]{makarov1985distortion}%
  \BibitemOpen
  \bibfield  {author} {\bibinfo {author} {\bibfnamefont {N.~G.}\ \bibnamefont
  {Makarov}},\ }\bibfield  {title} {\bibinfo {title} {On the distortion of
  boundary sets under conformal mappings},\ }\href
  {https://doi.org/10.1112/plms/s3-51.2.369} {\bibfield  {journal} {\bibinfo
  {journal} {Proc. London Math. Soc.}\ }\textbf {\bibinfo {volume} {s3-51}},\
  \bibinfo {pages} {369} (\bibinfo {year} {1985})}\BibitemShut {NoStop}%
\bibitem [{\citenamefont {Fonseca}\ and\ \citenamefont
  {Zamolodchikov}(2006)}]{fonseca2006ising}%
  \BibitemOpen
  \bibfield  {author} {\bibinfo {author} {\bibfnamefont {P.}~\bibnamefont
  {Fonseca}}\ and\ \bibinfo {author} {\bibfnamefont {A.}~\bibnamefont
  {Zamolodchikov}},\ }\href@noop {} {\bibinfo {title} {Ising spectroscopy {I}:
  {M}esons at {$T<T_c$}}} (\bibinfo {year} {2006}),\ \Eprint
  {https://arxiv.org/abs/hep-th/0612304} {arXiv:hep-th/0612304} \BibitemShut
  {NoStop}%
\bibitem [{\citenamefont {{'t Hooft}}(1974)}]{thooft1974mesons}%
  \BibitemOpen
  \bibfield  {author} {\bibinfo {author} {\bibfnamefont {G.}~\bibnamefont {{'t
  Hooft}}},\ }\bibfield  {title} {\bibinfo {title} {A two-dimensional model for
  mesons},\ }\href {https://doi.org/10.1016/0550-3213(74)90088-1} {\bibfield
  {journal} {\bibinfo  {journal} {Nucl. Phys. B}\ }\textbf {\bibinfo {volume}
  {75}},\ \bibinfo {pages} {461} (\bibinfo {year} {1974})}\BibitemShut
  {NoStop}%
\bibitem [{\citenamefont {{\v{S}}tampach}\ and\ \citenamefont
  {{\v{S}}{\v{t}}ov{\'{\i}}{\v{c}}ek}(2013)}]{stampach2013}%
  \BibitemOpen
  \bibfield  {author} {\bibinfo {author} {\bibfnamefont {F.}~\bibnamefont
  {{\v{S}}tampach}}\ and\ \bibinfo {author} {\bibfnamefont {P.}~\bibnamefont
  {{\v{S}}{\v{t}}ov{\'{\i}}{\v{c}}ek}},\ }\bibfield  {title} {\bibinfo {title}
  {The characteristic function for {J}acobi matrices with applications},\
  }\href {https://doi.org/10.1016/j.laa.2013.01.021} {\bibfield  {journal}
  {\bibinfo  {journal} {Linear Algebra Appl.}\ }\textbf {\bibinfo {volume}
  {438}},\ \bibinfo {pages} {4130} (\bibinfo {year} {2013})}\BibitemShut
  {NoStop}%
\bibitem [{\citenamefont {{\v{S}}tampach}\ and\ \citenamefont
  {{\v{S}}{\v{t}}ov{\'{\i}}{\v{c}}ek}(2015)}]{stampach2015}%
  \BibitemOpen
  \bibfield  {author} {\bibinfo {author} {\bibfnamefont {F.}~\bibnamefont
  {{\v{S}}tampach}}\ and\ \bibinfo {author} {\bibfnamefont {P.}~\bibnamefont
  {{\v{S}}{\v{t}}ov{\'{\i}}{\v{c}}ek}},\ }\bibfield  {title} {\bibinfo {title}
  {Special functions and spectrum of {J}acobi matrices},\ }\href
  {https://doi.org/10.1016/j.laa.2013.06.024} {\bibfield  {journal} {\bibinfo
  {journal} {Linear Algebra Appl.}\ }\textbf {\bibinfo {volume} {464}},\
  \bibinfo {pages} {38} (\bibinfo {year} {2015})}\BibitemShut {NoStop}%
\bibitem [{\citenamefont {Szeg{\H{o}}}(1939)}]{szego1939}%
  \BibitemOpen
  \bibfield  {author} {\bibinfo {author} {\bibfnamefont {G.}~\bibnamefont
  {Szeg{\H{o}}}},\ }\href {https://doi.org/10.1090/coll/023} {\emph {\bibinfo
  {title} {Orthogonal Polynomials}}},\ \bibinfo {series} {Colloquium
  Publications}, Vol.~\bibinfo {volume} {23}\ (\bibinfo  {publisher} {American
  Mathematical Society},\ \bibinfo {address} {Providence},\ \bibinfo {year}
  {1939})\BibitemShut {NoStop}%
\bibitem [{\citenamefont {Chihara}(1978)}]{chihara1978}%
  \BibitemOpen
  \bibfield  {author} {\bibinfo {author} {\bibfnamefont {T.~S.}\ \bibnamefont
  {Chihara}},\ }\href@noop {} {\emph {\bibinfo {title} {An Introduction to
  Orthogonal Polynomials}}}\ (\bibinfo  {publisher} {Gordon and Breach},\
  \bibinfo {address} {New York},\ \bibinfo {year} {1978})\BibitemShut {NoStop}%
\bibitem [{\citenamefont {Karpov}\ \emph {et~al.}(2022)\citenamefont {Karpov},
  \citenamefont {Zhu}, \citenamefont {Heller},\ and\ \citenamefont
  {Heyl}}]{karpov2020}%
  \BibitemOpen
  \bibfield  {author} {\bibinfo {author} {\bibfnamefont {P.~I.}\ \bibnamefont
  {Karpov}}, \bibinfo {author} {\bibfnamefont {G.-Y.}\ \bibnamefont {Zhu}},
  \bibinfo {author} {\bibfnamefont {M.~P.}\ \bibnamefont {Heller}},\ and\
  \bibinfo {author} {\bibfnamefont {M.}~\bibnamefont {Heyl}},\ }\bibfield
  {title} {\bibinfo {title} {Spatiotemporal dynamics of particle collisions in
  quantum spin chains},\ }\href
  {https://doi.org/10.1103/PhysRevResearch.4.L032001} {\bibfield  {journal}
  {\bibinfo  {journal} {Phys. Rev. Research}\ }\textbf {\bibinfo {volume}
  {4}},\ \bibinfo {pages} {L032001} (\bibinfo {year} {2022})}\BibitemShut
  {NoStop}%
\bibitem [{\citenamefont {Collura}\ \emph {et~al.}(2022)\citenamefont
  {Collura}, \citenamefont {De~Luca}, \citenamefont {Rossini},\ and\
  \citenamefont {Lerose}}]{collura2022}%
  \BibitemOpen
  \bibfield  {author} {\bibinfo {author} {\bibfnamefont {M.}~\bibnamefont
  {Collura}}, \bibinfo {author} {\bibfnamefont {A.}~\bibnamefont {De~Luca}},
  \bibinfo {author} {\bibfnamefont {D.}~\bibnamefont {Rossini}},\ and\ \bibinfo
  {author} {\bibfnamefont {A.}~\bibnamefont {Lerose}},\ }\bibfield  {title}
  {\bibinfo {title} {Discrete time-crystalline response stabilized by
  domain-wall confinement},\ }\href
  {https://doi.org/10.1103/PhysRevX.12.031037} {\bibfield  {journal} {\bibinfo
  {journal} {Phys. Rev. X}\ }\textbf {\bibinfo {volume} {12}},\ \bibinfo
  {pages} {031037} (\bibinfo {year} {2022})}\BibitemShut {NoStop}%
\bibitem [{\citenamefont {Schrieffer}\ and\ \citenamefont
  {Wolff}(1966)}]{schrieffer1966}%
  \BibitemOpen
  \bibfield  {author} {\bibinfo {author} {\bibfnamefont {J.~R.}\ \bibnamefont
  {Schrieffer}}\ and\ \bibinfo {author} {\bibfnamefont {P.~A.}\ \bibnamefont
  {Wolff}},\ }\bibfield  {title} {\bibinfo {title} {Relation between the
  {A}nderson and {K}ondo {H}amiltonians},\ }\href
  {https://doi.org/10.1103/PhysRev.149.491} {\bibfield  {journal} {\bibinfo
  {journal} {Phys. Rev.}\ }\textbf {\bibinfo {volume} {149}},\ \bibinfo {pages}
  {491} (\bibinfo {year} {1966})}\BibitemShut {NoStop}%
\bibitem [{\citenamefont {Bravyi}\ \emph {et~al.}(2011)\citenamefont {Bravyi},
  \citenamefont {DiVincenzo},\ and\ \citenamefont {Loss}}]{bravyi2011}%
  \BibitemOpen
  \bibfield  {author} {\bibinfo {author} {\bibfnamefont {S.}~\bibnamefont
  {Bravyi}}, \bibinfo {author} {\bibfnamefont {D.~P.}\ \bibnamefont
  {DiVincenzo}},\ and\ \bibinfo {author} {\bibfnamefont {D.}~\bibnamefont
  {Loss}},\ }\bibfield  {title} {\bibinfo {title} {{S}chrieffer--{W}olff
  transformation for quantum many-body systems},\ }\href
  {https://doi.org/10.1016/j.aop.2011.06.004} {\bibfield  {journal} {\bibinfo
  {journal} {Ann. Phys. (N.Y.)}\ }\textbf {\bibinfo {volume} {326}},\ \bibinfo
  {pages} {2793} (\bibinfo {year} {2011})}\BibitemShut {NoStop}%
\bibitem [{\citenamefont {Fousse}\ \emph {et~al.}(2007)\citenamefont {Fousse},
  \citenamefont {Hanrot}, \citenamefont {Lef{\`e}vre}, \citenamefont
  {P{\'e}lissier},\ and\ \citenamefont {Zimmermann}}]{fousse2007mpfr}%
  \BibitemOpen
  \bibfield  {author} {\bibinfo {author} {\bibfnamefont {L.}~\bibnamefont
  {Fousse}}, \bibinfo {author} {\bibfnamefont {G.}~\bibnamefont {Hanrot}},
  \bibinfo {author} {\bibfnamefont {V.}~\bibnamefont {Lef{\`e}vre}}, \bibinfo
  {author} {\bibfnamefont {P.}~\bibnamefont {P{\'e}lissier}},\ and\ \bibinfo
  {author} {\bibfnamefont {P.}~\bibnamefont {Zimmermann}},\ }\bibfield  {title}
  {\bibinfo {title} {{MPFR}: A multiple-precision binary floating-point library
  with correct rounding},\ }\href {https://doi.org/10.1145/1236463.1236468}
  {\bibfield  {journal} {\bibinfo  {journal} {ACM Trans. Math. Softw.}\
  }\textbf {\bibinfo {volume} {33}},\ \bibinfo {pages} {13} (\bibinfo {year}
  {2007})}\BibitemShut {NoStop}%
\bibitem [{\citenamefont {Bezanson}\ \emph {et~al.}(2017)\citenamefont
  {Bezanson}, \citenamefont {Edelman}, \citenamefont {Karpinski},\ and\
  \citenamefont {Shah}}]{bezanson2017julia}%
  \BibitemOpen
  \bibfield  {author} {\bibinfo {author} {\bibfnamefont {J.}~\bibnamefont
  {Bezanson}}, \bibinfo {author} {\bibfnamefont {A.}~\bibnamefont {Edelman}},
  \bibinfo {author} {\bibfnamefont {S.}~\bibnamefont {Karpinski}},\ and\
  \bibinfo {author} {\bibfnamefont {V.~B.}\ \bibnamefont {Shah}},\ }\bibfield
  {title} {\bibinfo {title} {Julia: A fresh approach to numerical computing},\
  }\href {https://doi.org/10.1137/141000671} {\bibfield  {journal} {\bibinfo
  {journal} {SIAM Rev.}\ }\textbf {\bibinfo {volume} {59}},\ \bibinfo {pages}
  {65} (\bibinfo {year} {2017})}\BibitemShut {NoStop}%
\bibitem [{\citenamefont {{The mpmath development team}}(2023)}]{mpmath}%
  \BibitemOpen
  \bibfield  {author} {\bibinfo {author} {\bibnamefont {{The mpmath development
  team}}},\ }\href@noop {} {\bibinfo {title} {{mpmath}: a {P}ython library for
  arbitrary-precision floating-point arithmetic (version 1.3.0)}},\ \bibinfo
  {howpublished} {\url{https://mpmath.org/}} (\bibinfo {year}
  {2023})\BibitemShut {NoStop}%
\bibitem [{\citenamefont {Harris}\ \emph {et~al.}(2020)\citenamefont {Harris},
  \citenamefont {Millman}, \citenamefont {van~der Walt}, \citenamefont
  {Gommers}, \citenamefont {Virtanen}, \citenamefont {Cournapeau},
  \citenamefont {Wieser}, \citenamefont {Taylor}, \citenamefont {Berg},
  \citenamefont {Smith}, \citenamefont {Kern}, \citenamefont {Picus},
  \citenamefont {Hoyer}, \citenamefont {van Kerkwijk}, \citenamefont {Brett},
  \citenamefont {Haldane}, \citenamefont {del R{\'{\i}}o}, \citenamefont
  {Wiebe}, \citenamefont {Peterson}, \citenamefont {G{\'e}rard-Marchant},
  \citenamefont {Sheppard}, \citenamefont {Reddy}, \citenamefont {Weckesser},
  \citenamefont {Abbasi}, \citenamefont {Gohlke},\ and\ \citenamefont
  {Oliphant}}]{harris2020numpy}%
  \BibitemOpen
  \bibfield  {author} {\bibinfo {author} {\bibfnamefont {C.~R.}\ \bibnamefont
  {Harris}}, \bibinfo {author} {\bibfnamefont {K.~J.}\ \bibnamefont {Millman}},
  \bibinfo {author} {\bibfnamefont {S.~J.}\ \bibnamefont {van~der Walt}},
  \bibinfo {author} {\bibfnamefont {R.}~\bibnamefont {Gommers}}, \bibinfo
  {author} {\bibfnamefont {P.}~\bibnamefont {Virtanen}}, \bibinfo {author}
  {\bibfnamefont {D.}~\bibnamefont {Cournapeau}}, \bibinfo {author}
  {\bibfnamefont {E.}~\bibnamefont {Wieser}}, \bibinfo {author} {\bibfnamefont
  {J.}~\bibnamefont {Taylor}}, \bibinfo {author} {\bibfnamefont
  {S.}~\bibnamefont {Berg}}, \bibinfo {author} {\bibfnamefont {N.~J.}\
  \bibnamefont {Smith}}, \bibinfo {author} {\bibfnamefont {R.}~\bibnamefont
  {Kern}}, \bibinfo {author} {\bibfnamefont {M.}~\bibnamefont {Picus}},
  \bibinfo {author} {\bibfnamefont {S.}~\bibnamefont {Hoyer}}, \bibinfo
  {author} {\bibfnamefont {M.~H.}\ \bibnamefont {van Kerkwijk}}, \bibinfo
  {author} {\bibfnamefont {M.}~\bibnamefont {Brett}}, \bibinfo {author}
  {\bibfnamefont {A.}~\bibnamefont {Haldane}}, \bibinfo {author} {\bibfnamefont
  {J.~F.}\ \bibnamefont {del R{\'{\i}}o}}, \bibinfo {author} {\bibfnamefont
  {M.}~\bibnamefont {Wiebe}}, \bibinfo {author} {\bibfnamefont
  {P.}~\bibnamefont {Peterson}}, \bibinfo {author} {\bibfnamefont
  {P.}~\bibnamefont {G{\'e}rard-Marchant}}, \bibinfo {author} {\bibfnamefont
  {K.}~\bibnamefont {Sheppard}}, \bibinfo {author} {\bibfnamefont
  {T.}~\bibnamefont {Reddy}}, \bibinfo {author} {\bibfnamefont
  {W.}~\bibnamefont {Weckesser}}, \bibinfo {author} {\bibfnamefont
  {H.}~\bibnamefont {Abbasi}}, \bibinfo {author} {\bibfnamefont
  {C.}~\bibnamefont {Gohlke}},\ and\ \bibinfo {author} {\bibfnamefont {T.~E.}\
  \bibnamefont {Oliphant}},\ }\bibfield  {title} {\bibinfo {title} {Array
  programming with {NumPy}},\ }\href
  {https://doi.org/10.1038/s41586-020-2649-2} {\bibfield  {journal} {\bibinfo
  {journal} {Nature}\ }\textbf {\bibinfo {volume} {585}},\ \bibinfo {pages}
  {357} (\bibinfo {year} {2020})}\BibitemShut {NoStop}%
\bibitem [{\citenamefont {Virtanen}\ \emph {et~al.}(2020)\citenamefont
  {Virtanen}, \citenamefont {Gommers}, \citenamefont {Oliphant}, \citenamefont
  {Haberland}, \citenamefont {Reddy}, \citenamefont {Cournapeau}, \citenamefont
  {Burovski}, \citenamefont {Peterson}, \citenamefont {Weckesser},
  \citenamefont {Bright}, \citenamefont {van~der Walt}, \citenamefont {Brett},
  \citenamefont {Wilson}, \citenamefont {Millman}, \citenamefont {Mayorov},
  \citenamefont {Nelson}, \citenamefont {Jones}, \citenamefont {Kern},
  \citenamefont {Larson}, \citenamefont {Carey}, \citenamefont {Polat},
  \citenamefont {Feng}, \citenamefont {Moore}, \citenamefont {VanderPlas},
  \citenamefont {Laxalde}, \citenamefont {Perktold}, \citenamefont {Cimrman},
  \citenamefont {Henriksen}, \citenamefont {Quintero}, \citenamefont {Harris},
  \citenamefont {Archibald}, \citenamefont {Ribeiro}, \citenamefont
  {Pedregosa}, \citenamefont {van Mulbregt},\ and\ \citenamefont {{SciPy 1.0
  Contributors}}}]{virtanen2020scipy}%
  \BibitemOpen
  \bibfield  {author} {\bibinfo {author} {\bibfnamefont {P.}~\bibnamefont
  {Virtanen}}, \bibinfo {author} {\bibfnamefont {R.}~\bibnamefont {Gommers}},
  \bibinfo {author} {\bibfnamefont {T.~E.}\ \bibnamefont {Oliphant}}, \bibinfo
  {author} {\bibfnamefont {M.}~\bibnamefont {Haberland}}, \bibinfo {author}
  {\bibfnamefont {T.}~\bibnamefont {Reddy}}, \bibinfo {author} {\bibfnamefont
  {D.}~\bibnamefont {Cournapeau}}, \bibinfo {author} {\bibfnamefont
  {E.}~\bibnamefont {Burovski}}, \bibinfo {author} {\bibfnamefont
  {P.}~\bibnamefont {Peterson}}, \bibinfo {author} {\bibfnamefont
  {W.}~\bibnamefont {Weckesser}}, \bibinfo {author} {\bibfnamefont
  {J.}~\bibnamefont {Bright}}, \bibinfo {author} {\bibfnamefont {S.~J.}\
  \bibnamefont {van~der Walt}}, \bibinfo {author} {\bibfnamefont
  {M.}~\bibnamefont {Brett}}, \bibinfo {author} {\bibfnamefont
  {J.}~\bibnamefont {Wilson}}, \bibinfo {author} {\bibfnamefont {K.~J.}\
  \bibnamefont {Millman}}, \bibinfo {author} {\bibfnamefont {N.}~\bibnamefont
  {Mayorov}}, \bibinfo {author} {\bibfnamefont {A.~R.~J.}\ \bibnamefont
  {Nelson}}, \bibinfo {author} {\bibfnamefont {E.}~\bibnamefont {Jones}},
  \bibinfo {author} {\bibfnamefont {R.}~\bibnamefont {Kern}}, \bibinfo {author}
  {\bibfnamefont {E.}~\bibnamefont {Larson}}, \bibinfo {author} {\bibfnamefont
  {C.~J.}\ \bibnamefont {Carey}}, \bibinfo {author} {\bibfnamefont
  {{\.I}.}~\bibnamefont {Polat}}, \bibinfo {author} {\bibfnamefont
  {Y.}~\bibnamefont {Feng}}, \bibinfo {author} {\bibfnamefont {E.~W.}\
  \bibnamefont {Moore}}, \bibinfo {author} {\bibfnamefont {J.}~\bibnamefont
  {VanderPlas}}, \bibinfo {author} {\bibfnamefont {D.}~\bibnamefont {Laxalde}},
  \bibinfo {author} {\bibfnamefont {J.}~\bibnamefont {Perktold}}, \bibinfo
  {author} {\bibfnamefont {R.}~\bibnamefont {Cimrman}}, \bibinfo {author}
  {\bibfnamefont {I.}~\bibnamefont {Henriksen}}, \bibinfo {author}
  {\bibfnamefont {E.~A.}\ \bibnamefont {Quintero}}, \bibinfo {author}
  {\bibfnamefont {C.~R.}\ \bibnamefont {Harris}}, \bibinfo {author}
  {\bibfnamefont {A.~M.}\ \bibnamefont {Archibald}}, \bibinfo {author}
  {\bibfnamefont {A.~H.}\ \bibnamefont {Ribeiro}}, \bibinfo {author}
  {\bibfnamefont {F.}~\bibnamefont {Pedregosa}}, \bibinfo {author}
  {\bibfnamefont {P.}~\bibnamefont {van Mulbregt}},\ and\ \bibinfo {author}
  {\bibnamefont {{SciPy 1.0 Contributors}}},\ }\bibfield  {title} {\bibinfo
  {title} {{SciPy} 1.0: fundamental algorithms for scientific computing in
  {Python}},\ }\href {https://doi.org/10.1038/s41592-019-0686-2} {\bibfield
  {journal} {\bibinfo  {journal} {Nat. Methods}\ }\textbf {\bibinfo {volume}
  {17}},\ \bibinfo {pages} {261} (\bibinfo {year} {2020})}\BibitemShut
  {NoStop}%
\bibitem [{\citenamefont {Meurer}\ \emph {et~al.}(2017)\citenamefont {Meurer},
  \citenamefont {Smith}, \citenamefont {Paprocki}, \citenamefont
  {{\v{C}}ert{\'{\i}}k}, \citenamefont {Kirpichev}, \citenamefont {Rocklin},
  \citenamefont {Kumar}, \citenamefont {Ivanov}, \citenamefont {Moore},
  \citenamefont {Singh}, \citenamefont {Rathnayake}, \citenamefont {Vig},
  \citenamefont {Granger}, \citenamefont {Muller}, \citenamefont {Bonazzi},
  \citenamefont {Gupta}, \citenamefont {Vats}, \citenamefont {Johansson},
  \citenamefont {Pedregosa}, \citenamefont {Curry}, \citenamefont {Terrel},
  \citenamefont {Rou{\v{c}}ka}, \citenamefont {Saboo}, \citenamefont
  {Fernando}, \citenamefont {Kulal}, \citenamefont {Cimrman},\ and\
  \citenamefont {Scopatz}}]{meurer2017sympy}%
  \BibitemOpen
  \bibfield  {author} {\bibinfo {author} {\bibfnamefont {A.}~\bibnamefont
  {Meurer}}, \bibinfo {author} {\bibfnamefont {C.~P.}\ \bibnamefont {Smith}},
  \bibinfo {author} {\bibfnamefont {M.}~\bibnamefont {Paprocki}}, \bibinfo
  {author} {\bibfnamefont {O.}~\bibnamefont {{\v{C}}ert{\'{\i}}k}}, \bibinfo
  {author} {\bibfnamefont {S.~B.}\ \bibnamefont {Kirpichev}}, \bibinfo {author}
  {\bibfnamefont {M.}~\bibnamefont {Rocklin}}, \bibinfo {author} {\bibfnamefont
  {A.}~\bibnamefont {Kumar}}, \bibinfo {author} {\bibfnamefont
  {S.}~\bibnamefont {Ivanov}}, \bibinfo {author} {\bibfnamefont {J.~K.}\
  \bibnamefont {Moore}}, \bibinfo {author} {\bibfnamefont {S.}~\bibnamefont
  {Singh}}, \bibinfo {author} {\bibfnamefont {T.}~\bibnamefont {Rathnayake}},
  \bibinfo {author} {\bibfnamefont {S.}~\bibnamefont {Vig}}, \bibinfo {author}
  {\bibfnamefont {B.~E.}\ \bibnamefont {Granger}}, \bibinfo {author}
  {\bibfnamefont {R.~P.}\ \bibnamefont {Muller}}, \bibinfo {author}
  {\bibfnamefont {F.}~\bibnamefont {Bonazzi}}, \bibinfo {author} {\bibfnamefont
  {H.}~\bibnamefont {Gupta}}, \bibinfo {author} {\bibfnamefont
  {S.}~\bibnamefont {Vats}}, \bibinfo {author} {\bibfnamefont {F.}~\bibnamefont
  {Johansson}}, \bibinfo {author} {\bibfnamefont {F.}~\bibnamefont
  {Pedregosa}}, \bibinfo {author} {\bibfnamefont {M.~J.}\ \bibnamefont
  {Curry}}, \bibinfo {author} {\bibfnamefont {A.~R.}\ \bibnamefont {Terrel}},
  \bibinfo {author} {\bibfnamefont {{\v{S}}.}~\bibnamefont {Rou{\v{c}}ka}},
  \bibinfo {author} {\bibfnamefont {A.}~\bibnamefont {Saboo}}, \bibinfo
  {author} {\bibfnamefont {I.}~\bibnamefont {Fernando}}, \bibinfo {author}
  {\bibfnamefont {S.}~\bibnamefont {Kulal}}, \bibinfo {author} {\bibfnamefont
  {R.}~\bibnamefont {Cimrman}},\ and\ \bibinfo {author} {\bibfnamefont
  {A.}~\bibnamefont {Scopatz}},\ }\bibfield  {title} {\bibinfo {title}
  {{SymPy}: symbolic computing in {Python}},\ }\href
  {https://doi.org/10.7717/peerj-cs.103} {\bibfield  {journal} {\bibinfo
  {journal} {PeerJ Comput. Sci.}\ }\textbf {\bibinfo {volume} {3}},\ \bibinfo
  {pages} {e103} (\bibinfo {year} {2017})}\BibitemShut {NoStop}%
\bibitem [{\citenamefont {Gautschi}(1982)}]{gautschi1982}%
  \BibitemOpen
  \bibfield  {author} {\bibinfo {author} {\bibfnamefont {W.}~\bibnamefont
  {Gautschi}},\ }\bibfield  {title} {\bibinfo {title} {On generating orthogonal
  polynomials},\ }\href {https://doi.org/10.1137/0903018} {\bibfield  {journal}
  {\bibinfo  {journal} {SIAM J. Sci. Stat. Comput.}\ }\textbf {\bibinfo
  {volume} {3}},\ \bibinfo {pages} {289} (\bibinfo {year} {1982})}\BibitemShut
  {NoStop}%
\bibitem [{\citenamefont {Wei{\ss}e}\ \emph {et~al.}(2006)\citenamefont
  {Wei{\ss}e}, \citenamefont {Wellein}, \citenamefont {Alvermann},\ and\
  \citenamefont {Fehske}}]{weisse2006}%
  \BibitemOpen
  \bibfield  {author} {\bibinfo {author} {\bibfnamefont {A.}~\bibnamefont
  {Wei{\ss}e}}, \bibinfo {author} {\bibfnamefont {G.}~\bibnamefont {Wellein}},
  \bibinfo {author} {\bibfnamefont {A.}~\bibnamefont {Alvermann}},\ and\
  \bibinfo {author} {\bibfnamefont {H.}~\bibnamefont {Fehske}},\ }\bibfield
  {title} {\bibinfo {title} {The kernel polynomial method},\ }\href
  {https://doi.org/10.1103/RevModPhys.78.275} {\bibfield  {journal} {\bibinfo
  {journal} {Rev. Mod. Phys.}\ }\textbf {\bibinfo {volume} {78}},\ \bibinfo
  {pages} {275} (\bibinfo {year} {2006})}\BibitemShut {NoStop}%
\end{thebibliography}%

\end{document}